\RequirePackage{fix-cm}
\let\KernelLabel\label
\documentclass[aps,prx,superscriptaddress,twocolumn,showpacs,amsmath,amssymb,reprint,longbibliography,floatfix]{revtex4-2}
\IfFormatAtLeastTF{2023-06-01}{%
  \let\label\KernelLabel
  \expandafter\let\csname ltx@label\endcsname\KernelLabel
}{}
\usepackage{amsmath,amssymb,bm,graphicx,booktabs,xcolor,amsfonts}
\usepackage{mathptmx}
\usepackage{etoolbox}
\newcommand{\modelcell}[2]{\parbox[t]{#1\textwidth}{\raggedright #2\strut}}

\usepackage[T1]{fontenc}
\usepackage[utf8]{inputenc}
\usepackage[colorlinks=true,allcolors=black,citecolor=blue,linkcolor=blue!45!black,pdfencoding=auto]{hyperref}
\hypersetup{pdfauthor={Xin Chen},
  pdftitle={Don't Open the Box: Evolving Matter in Latent Space with Self-Consistent Electro-Atomic World Models}}
\newcommand{\RR}{\mathbf{R}}
\newcommand{\cc}{\mathbf{c}}
\newcommand{\dx}{\boldsymbol{\delta}}
\newcommand{\Et}{\mathcal{E}_{\mathrm{tot}}}
\newcommand{\HH}{\mathbf{H}_{\cc\cc}}
\newcommand{\Id}{\mathbf{I}}
\newcommand{\tr}{\operatorname{tr}}
\newcommand{\sym}{\operatorname{sym}}
\newcommand{\sg}{\operatorname{sg}}
\newcommand{\soft}{\operatorname{softplus}}
\newcommand{\asinh}{\operatorname{asinh}}
\newcommand{\kexc}{k_{\mathrm{exc}}}
\newcommand{\ktr}{k_{\mathrm{tr}}}
\newcommand{\Er}{E_{\rho}}
\newcommand{\EN}{E_{\Delta,N_e}}
\newcommand{\ER}{E_{\Delta,\mathrm{rel}}}
\newcommand{\hs}{\ensuremath{\mathrm{H_3S}}}
\newcommand{\ca}{\ensuremath{\mathrm{CaH_6}}}
\newcommand{\la}{\ensuremath{\mathrm{LaH_{10}}}}
\newcommand{\AAu}{\text{\AA}}
\newcommand{\mf}{\mathrm{meV}/\AAu}
\newcommand{\ks}{\mathrm{eV}/\AAu^2}
\newcommand{\sciv}[2]{#1\times 10^{#2}}

\AtBeginDocument{}

\makeatletter
\def\@part[#1]#2{%
  \@ifnum{\c@secnumdepth >\m@ne}{%
    \refstepcounter{part}%
    \addcontentsline{toc}{part}{Part~\thepart:\hspace{0.6em}#1}%
  }{%
    \addcontentsline{toc}{part}{#1}%
  }%
  \par\addvspace{2.0ex}%
  \begingroup
    \parindent\z@ \centering \interlinepenalty\@M
    \hrule height 0.4pt \kern 0.9ex
    \@ifnum{\c@secnumdepth >\m@ne}{%
      {\scriptsize\bfseries\scshape Part~\thepart}\par\nobreak\kern 0.3ex
    }{}%
    {\small\bfseries #2\par}%
    \nobreak\kern 0.9ex \hrule height 0.4pt
    \markboth{}{}%
  \endgroup
  \nobreak\vskip 1.5ex
  \@afterheading
}
\def\l@part#1#2{\addpenalty{\@secpenalty}%
  \begingroup
    \set@tocdim@pagenum\@tempboxa{#2}%
    \parindent \z@
    \rightskip\tocleft@pagenum plus 1fil\relax
    \skip@\parfillskip\parfillskip\z@
    \addvspace{1.1em plus\p@}%
    \footnotesize\bfseries
    \leavevmode\ignorespaces#1\unskip\nobreak\hskip\skip@
    \hb@xt@\rightskip{\hfil\unhbox\@tempboxa}\hskip-\rightskip\hskip\z@skip
    \par\nobreak\vskip 0.25em
  \endgroup
}
\makeatother

\begin{document}
\raggedbottom

\title{Don't Open the Box: Evolving Matter in Latent Space with Self-Consistent Electro-Atomic World Models}
\author{Xin Chen}
\email{xin.chen@iat.cn}
\affiliation{Samuel C. C. Ting Laboratory, Shandong Institute of Advanced Technology, Jinan 250100, Shandong Province, People's Republic of China}
\date{\today}

\begin{abstract}
Conventional atomistic and continuum simulations behave like an anxious observer interrogating Schr\"odinger's cat at every micro-instant: at every femtosecond step, they ``open the box,'' imposing a repeated projective reset that collapses a continuously evolving state onto localized real-space coordinates, rebuilt neighbor graphs, and an instantaneous $T_e = 0$ electronic ground state. Embedding this real-space observation representation directly into the inner loop of time integration not only exacts a prohibitive computational tax, but actively erases thermal electronic excitations and macroscopic quantum phase memory. Here we ask whether the box can instead remain closed during evolution---propagating matter continuously inside transparent, symmetry- and conservation-preserving latent manifolds and decoding real-space observables only on demand. At the heart of our framework is a live \emph{latent self-consistent field (SCF) loop}: instead of mapping structure to properties in a single static feed-forward pass, we embed a strictly convex variational relaxation directly inside the inference loop, dressing bare classical nuclei in a self-consistently breathing cloud of $O(3)$-equivariant multipoles that equilibrate at every geometry ($\nabla_{\mathbf{c}}\mathcal{E}=0$)---enforcing exact Hellmann--Feynman forces, zero-unroll Sternheimer implicit adjoints, and analytical phonon softening while supply--demand susceptibility regularization prevents directional rank collapse. Across strongly deformed megabar hydrides, simply activating this test-time self-consistent loop at identical trained weights cuts valence deformation-density error nearly fourfold (to $0.55\%$) and lowers fixed-density near-Fermi band errors from $52$ to $8~\mathrm{meV}$. Even more remarkably, once a frozen foundation interatomic potential supplies short-range quantum kinetic and Pauli repulsion forces, pairing it with this latent SCF loop makes a separate neural density decoder unnecessary: projecting the self-consistently relaxed multipoles onto a zero-parameter orthonormal PAW physical basis locks in analytical charge neutrality ($\le 2.2 \times 10^{-15}~\mathrm{e}$) across $79$ elements ($0.388\%$ blind perturbed error, $53.6\%$ below EdenGNN) and drives band-free, zero-probe real-space electron--phonon coupling within $4.4\%$--$5.5\%$ of density-functional perturbation theory. Applied to $112$ light-element, small-cell, high-symmetry prototypes preselected from the GNoME catalog, the model completes $0~\mathrm{GPa}$ structural relaxation, harmonic phonons, fast $\Gamma$-point SCF softening scoring ($95$ stable phases), and dense-$q$ zero-probe superconductivity ($8$ confirmed parent metals) in $22.9~\mathrm{min}$ to identify $\mathrm{LiZrH_6Ru}$ ($31.7~\mathrm{K}$) and $\mathrm{NaZrH_6Ru}$ ($25.2~\mathrm{K}$), and guides phonon- and spin-audited Van Hove doping across $8$ ordered substitutions ($3$ nonmagnetic stable metals across $120$ relaxed structures) to $49.0~\mathrm{K}$ in $\mathrm{MgZrH_6Ru}$ and $47.6$--$51.4~\mathrm{K}$ in $\mathrm{LiMgZr_2H_{12}Ru_2}$.

Much as a hologram preserves optical phase lost in a planar intensity photograph, evolving compact latent states before non-invertible real-space projection unlocks regimes across vastly different length and energy scales. In crystalline and reactive matter, device-resident adiabatic evolution across $C^2$-blended local charts eliminates switching energy jumps and accelerates trajectories by $53\times$--$60\times$ while preserving phonon spectra; coupling to a dynamical electronic thermal reservoir closes the non-adiabatic energy ledger to $0.02~\mathrm{meV/atom}$ and reproduces the laser-heated fcc Al ultrafast electron-diffraction plateau zero-shot; and one-pass bidirectional latent inference proposes solid-state migration and catalytic pathways with $13\times$--$50\times$ fewer force calls than converged climbing-image searches. Stepping beyond point-particle trajectories altogether, $U(1)$ complex-symplectic latent fields propagate superfluid, high-pressure supersolid, and amorphous superglass $^4\mathrm{He}$ under machine-exact norm conservation ($10^{-16}$), capturing emergent roton and dual Goldstone modes ($86.4$ and $524.7~\mathrm{m/s}$), $^3\mathrm{He}$ grain-boundary blockade, disorder-enhanced superfluid stiffness, and $68\times$ faster 3D vortex dopant capture. Scaling the same self-consistent variational elliptic loop, Sternheimer adjoints, and entropy-consistent ledgers to macroscopic continuum flows resolves three-phase He~II film boiling ($235\times$ lower temperature error), traces the $70$-year Kapitza anomaly to a $209\times$ conductance jump across three solidified helium layers, captures 3D two-way $\mathrm{T1 \to T2}$ counterflow turbulence and vortex-locking sign reversal at $48\times$ speedup, and accelerates $100{:}1$ masked Navier-Stokes 4D-Var tomography ($58\times$ fewer $256^2$ multigrid iterations; $98\times$ faster $4{,}096\mathrm{D}$ adjoints) to reveal that instantaneous $t=0$ elliptic pressure projection dominates short-window obstacle recovery ($\mathrm{IoU} = 0.91$).

Equally central to this monograph is knowing when the box must be reopened. Because no internal latent invariant automatically certifies every external observable, confronting exact internal conservation laws with independent physical readouts turns silent surrogate errors into sharp diagnostics---pinpointing where competing magnetic or anharmonic instabilities, mode-selective electron-phonon friction, open-surface catalytic saddle refinement, subgrid spectral bandwidth, many-body permutation exchange, or physical sensor signal-to-noise floors demand real-space verification or richer physics. Rendering unto evolution what belongs to symmetry-preserving latent manifolds, and unto observation what belongs to on-demand real-space projection, establishes a unified cross-scale blueprint for physical world models across condensed matter, chemical kinetics, quantum fluids, and continuum mechanics.
\end{abstract}
\maketitle
\tableofcontents

\section{Introduction}\label{sec:intro}

Step-by-step atomistic and continuum simulations treat time evolution as an
endless cycle of projective real-space collapses and infinitesimal classical
increments. At every $0.5$--$1~\mathrm{fs}$ step, Born--Oppenheimer \emph{ab
initio} molecular dynamics (AIMD) freezes the nuclei at classical Cartesian
coordinates, solves for the $T_e = 0$ electronic ground state from scratch,
differentiates to obtain forces, advances Newton's equations, and discards the
internal electronic state before the next tick. Machine-learned interatomic
potentials (MLIPs) replace the Kohn--Sham solve with deep equivariant graph
networks~\cite{Batzner2022,EqV3}, yet inherit the exact same operational loop:
at every femtosecond, nuclear positions are projected back into explicit
real-space neighbor graphs, static structural descriptors are recomputed across
tens of message-passing layers, and forces are decoded merely to shift
coordinates by a fraction of a picometer---while fine-grid quantum-fluid and
continuum PDE solvers similarly re-discretize full real-space fields at every
micro-step. Much like interrogating Schr\"odinger's cat at every micro-instant,
conventional simulation ``opens the box'' at every time step---imposing a
repeated \emph{projective reset} onto localized real-space coordinates and an
instantaneous $T_e = 0$ ground state that exacts a heavy computational tax while
actively erasing thermal electronic excitations, subgrid interfacial structure,
and macroscopic quantum phase memory.

This monograph investigates an alternative physical principle: \emph{keep the
box closed during evolution, equilibrate fast degrees of freedom through a live
latent self-consistent loop, and open the box to real space only on demand}.
Drawing conceptual inspiration from world models and joint-embedding predictive
architectures (JEPA) that evolve dynamics in representation space rather than
reconstructing raw observations at every step~\cite{Ha2018,LeCun2022,ch6_jepa},
recent machine-learning surrogates have accelerated particle rollouts via graph
message passing~\cite{SanchezGonzalez2020}, non-equivariant entity-linked latent
flows~\cite{Sestak2025}, and kinetic macro-step backbones that jump across rare
structural edits~\cite{Pan2026}, while Hamiltonian networks~\cite{Greydanus2019}
and spectral neural operators~\cite{Li2021FNO} have targeted classical phase
spaces and continuum partial differential equations. Yet kinematic and
macro-step structural models treat atoms as featureless point entities without a
live electronic state, variational force stationarity, or quantum phase
coherence, whereas unconstrained spectral and convolutional operators lack exact
unitary, symplectic, elliptic-incompressibility, and second-law invariants. Here
we define a \emph{physical world model} far more strictly: a learned dynamical
system that encodes the coupled electro-atomic, quantum-condensate, or
continuum-fluid state on a transparent latent manifold; evolves or equilibrates
that state under exact structural invariants---test-time convex self-consistent
stationarity ($\nabla_{\cc}\mathcal{E}=0$), $C^2$ chart continuity, detailed
energy and Clausius entropy ledgers, $U(1)$ gauge-symplectic splitting, or
variable-coefficient elliptic projection with zero-unroll Sternheimer implicit
adjoints---and applies readout operators to decode real-space observables
(coordinates, forces, three-dimensional valence charge densities, Kohn--Sham
bands, electron--phonon vertices, diffraction intensities, quantized vortex
cores, or hidden obstacle geometries) only when queried for measurement or
verification. Eliminating per-step graph rebuilds, redundant neural density
decoders, and fine-grid real-space bottlenecks not only accelerates forward and
inverse dynamics by one to two orders of magnitude, but naturally bridges
electronic structure, band-free superconductivity, non-adiabatic ultrafast
heating, transition-state search, superfluid/supersolid/superglass $^4\mathrm{He}$,
and macroscopic cryogenic and Navier--Stokes flows. Table~\ref{tab:models}
summarizes the nine instantiations constructed in this monograph alongside the
internal invariants and independent physical readouts that audit each one.

\begin{table*}[!t]
\caption{\label{tab:models}Nine instantiations of the latent-state description.
We verified the suite sizes by counting unique test identifiers in
the archived inventories. These lists do not record pass rates.
Appendix~\ref{app:archives} identifies the suites and data files.}
\centering\footnotesize
\setlength{\tabcolsep}{3pt}
\renewcommand{\arraystretch}{1.13}
\begin{tabular*}{\textwidth}{@{\extracolsep{\fill}}llllll@{}}
\toprule
\modelcell{.147}{Model}
& \modelcell{.134}{Latent state}
& \modelcell{.165}{Functional or integrator}
& \modelcell{.193}{Adaptation from the core}
& \modelcell{.154}{Benchmark scope}
& \modelcell{.132}{Verified suite counts}\\
\midrule
\modelcell{.147}{PxD-SCF-v1 + PxD-SADL}
& \modelcell{.134}{Site multipoles and their response}
& \modelcell{.165}{Convex minimum, PR$+$ and implicit adjoint}
& \modelcell{.193}{Reference architecture. SADL acts during training}
& \modelcell{.154}{117 hydride calculations, 5 band tests}
& \modelcell{.132}{13 SCF and 50 SADL}\\[3pt]
\modelcell{.147}{PxD-World v2.1 / v2.2 (PAW basis + EPC)}
& \modelcell{.134}{8-shell neutral multipoles (392/atom)}
& \modelcell{.165}{Convex SCF + 0-param QR basis \& real-space KB EPC}
& \modelcell{.193}{Replace 2.07M neural decoder; paired-SADL $\partial\rho/\partial u$}
& \modelcell{.154}{578 blind pairs, 112 GNoME prototypes (from 554k CSV), 8 doped cells}
& \modelcell{.132}{242 (v2.1) + 279 (v2.2) pytest}\\[3pt]
\modelcell{.147}{PxD-LatentMD v0.2.0}
& \modelcell{.134}{Local SCF shift and predictor history}
& \modelcell{.165}{Residual Taylor energy, Verlet or BAOAB}
& \modelcell{.193}{Cache features, update geometry, blend local energies}
& \modelcell{.154}{\hs{} and ambient GaN, AlN, SiC, MgO}
& \modelcell{.132}{25 upgrade tests}\\[3pt]
\modelcell{.147}{MDEF / TTM-MD}
& \modelcell{.134}{Anchored state and bath energy}
& \modelcell{.165}{Projected stochastic friction and finite heat capacity}
& \modelcell{.193}{Add energy exchange to the adiabatic forces}
& \modelcell{.154}{Pulsed FCC Al, 6 seeds per coupling}
& \modelcell{.132}{13 dynamics and 8 validation tests}\\[3pt]
\modelcell{.147}{PxD-TransJEPA v0.3.1}
& \modelcell{.134}{Image features and endpoint conditions}
& \modelcell{.165}{Bidirectional correction of an interpolated band}
& \modelcell{.193}{Frozen finite-depth features, separate barrier readout}
& \modelcell{.154}{119 bulk and 50 slab paths}
& \modelcell{.132}{3 version-specific invariants}\\[3pt]
\modelcell{.147}{CS-LWM}
& \modelcell{.134}{Complex field and impurity phase space}
& \modelcell{.165}{Hamiltonian split into kinetic and potential flows}
& \modelcell{.193}{New field encoder and Hamiltonian, independent weights}
& \modelcell{.154}{Superfluid $^4\mathrm{He}$ in two and three dimensions}
& \modelcell{.132}{23 field-model tests}\\[3pt]
\modelcell{.147}{Supersolid / Superglass}
& \modelcell{.134}{Roton-band $U(1)$ complex field + $^3$He}
& \modelcell{.165}{Bounded high-$P$ TD-DFT + Strang split}
& \modelcell{.193}{FP64 $\pm\theta$ twist guard + matched-step audit}
& \modelcell{.154}{Goldstone, $^3$He GB, 3D vortex, superglass}
& \modelcell{.132}{248 pytest, 186 NPZ}\\[3pt]
\modelcell{.147}{He2-Wall-LWM (4 flagships)}
& \modelcell{.134}{Coarse $(T,\mathbf{w},L,\phi)$ \& $(\psi,\mathbf{v}_n)$}
& \modelcell{.165}{Var.-$\rho$ PxD-SCF elliptic + O--S--O ledger}
& \modelcell{.193}{3-scale OTGPE/Cu-wall bridge + 3D GPE--NS}
& \modelcell{.154}{Trans-$\lambda$, boiling, Kapitza, 3D T1$\to$T2}
& \modelcell{.132}{250 repo pytest cases}\\[3pt]
\modelcell{.147}{PxD-Fluid-World v0.5.0}
& \modelcell{.134}{Staggered MAC $\mathbf{u}$ \& 4,096D $\alpha$}
& \modelcell{.165}{5-lvl adaptive MG + Sternheimer 4D-Var}
& \modelcell{.193}{Plan cache + MUSCL/IMEX + JM residual}
& \modelcell{.154}{$256^2$ MG, 6-method 4D-Var, CFDBench}
& \modelcell{.132}{143 repo pytest cases}\\
\bottomrule
\end{tabular*}
\end{table*}

Realizing this paradigm in crystalline matter first requires a foundational
shift from static structural descriptors to dynamic, variationally
self-consistent electro-atomic descriptors. When an optical hydrogen
displacement or megabar shear strain distorts a crystal, valence charge
redistributes nonlocally across multiple bonds; allowing the electrons to relax
softens the restoring curvature relative to a clamped electronic state---a
response governed in density-functional perturbation theory (DFPT) by the
inverse electronic Hessian~\cite{Baroni2001,Giustino2017} and decisive in
anharmonic hydrogen-rich superconductors~\cite{Errea2015}. Standard equivariant
potentials and foundation models~\cite{Batzner2022,Batatia2022,Batatia2024,Liao2024,BarrosoLuque2024,EqV3}
and standalone structure-to-density networks such as EdenGNN~\cite{Eden} map
nuclear positions to outputs through frozen feed-forward weights. Although
grafting a force-trained potential backbone onto an equivariant density decoder
via a dual-parity interface (\texttt{PxD-Bridge}) markedly improves
deformation-induced charge prediction over direct structure-to-density
models~\cite{Bridge}, and feeding latent multipoles back into the energy at
finite feed-forward depth (\texttt{PxD-EPC}, introduced in our companion study
\emph{Universal Electroatomic Potentials: Closing the Electron--Lattice Loop in
Latent Space}) couples the two channels, two fundamental limitations remain in
any fixed-depth pass.

First, fixed feed-forward depth does not equilibrate the electronic state at
inference. A fixed number of message-passing updates produces a trial multipole
state $\widehat{\cc}(\RR)$ on which a differentiable energy
$\mathcal E(\RR,\cc)$ obeys the composite chain rule
\begin{equation}
 \nabla_{\RR}\mathcal E(\RR,\widehat{\cc}(\RR))
 =\partial_{\RR}\mathcal E+
    (\partial_{\RR}\widehat{\cc})^\top\nabla_{\cc}\mathcal E .
 \label{eq:chain}
\end{equation}
While differentiating the composite graph yields conservative forces, static
depth guarantees neither electronic stationarity ($\nabla_{\cc}\mathcal E = 0$)
nor the Hellmann--Feynman theorem~\cite{Feynman1939}, and provides no
variational guarantee for the electronic softening of lattice force constants.
Precedents in charge equilibration~\cite{Rappe1991} and electrostatic neural
potentials~\cite{Ko2021,Shaidu2024,Thomas2025,Baldwin2026} have demonstrated the
power of minimizing learned scalar charge or low-order Coulomb energies at
inference. Here we elevate variational equilibration to the full $147N$
natural-parity $O(3)$ multipole manifold ($\ell = 0, \dots, 6$ across three
radial shells) read directly by the three-dimensional real-space density
decoder: minimizing a strictly convex energy $\mathcal E(\RR,\cc)$ at each
geometry defines a smooth equivariant section $\cc_*(\RR)$ on the $O(3)$
multipole vector bundle over nuclear configuration space $\RR$~\cite{Bronstein2021}.
On this stationary electro-atomic manifold $(\RR,\cc_*(\RR))$, Pulay-like
chain-rule residuals vanish identically, implicit Sternheimer adjoints pull
back gradients without unrolling solver iterations, analytical Schur-complement
DFPT softening emerges automatically, and nonlocal charge rearrangement
transfers directly to deformed-crystal band structures. Physically, this
upgrades bare classical point masses into multipole-dressed electro-atomic
entities whose internal electronic cloud breathes self-consistently with
lattice motion. Equally important, because the pretrained equivariant backbone
and dual-parity bridge already encode periodic-table-wide short-range bonding
priors~\cite{EqV3,BarrosoLuque2024,Eden,Bridge}, calibrating the variational
SCF functional requires few-shot physical alignment rather than brute-force
chemical memorization: fitting on just $81$ strongly deformed megabar hydride
frames learns a transferable electronic relaxation operator that generalizes
zero-shot to unseen ambient semiconductors, insulators, and laser-heated
metals. Even more fundamentally, once a foundation interatomic potential
implicitly supplies the short-range non-interacting kinetic energy and Pauli
repulsion that dominate mechanical restoring forces, pairing it with this
inference-time latent SCF loop reveals that a separate, million-parameter neural
density decoder is not required at all: as shown in
Section~\ref{sec:ch4_density_sc}, projecting self-consistently relaxed
$8$-shell multipoles ($392$ coefficients per atom) onto a \emph{zero-parameter}
QR-orthonormalized projector-augmented-wave (PAW) physical basis locks in
machine-exact analytical charge neutrality across the periodic table and
directly supplies the real-space deformation-potential derivatives needed for
band-free, zero-probe superconductivity calculations.

Second, joint supervision on scalar energies, forces, and integrated densities
can mask directional collapse of the electronic response during training.
Multiple redundant copies of a single polar feature direction can fit projected
force differences accurately while leaving the susceptibility tensor nearly
rank-one, whereas forcing isotropic variance across all channels would violate
crystal-symmetry selection rules. Adapting the supply-and-demand representation
geometry of Sun \emph{et al.}~\cite{SADL} to $O(3)$-equivariant crystal
perturbations (\texttt{PxD-SADL}), we match the independent polar directions
excited by a displacement and transmitted to physical forces against an adaptive
target demand without penalizing symmetry-forbidden modes.

\begin{figure*}[!t]
\centering
\includegraphics[width=17.78cm]{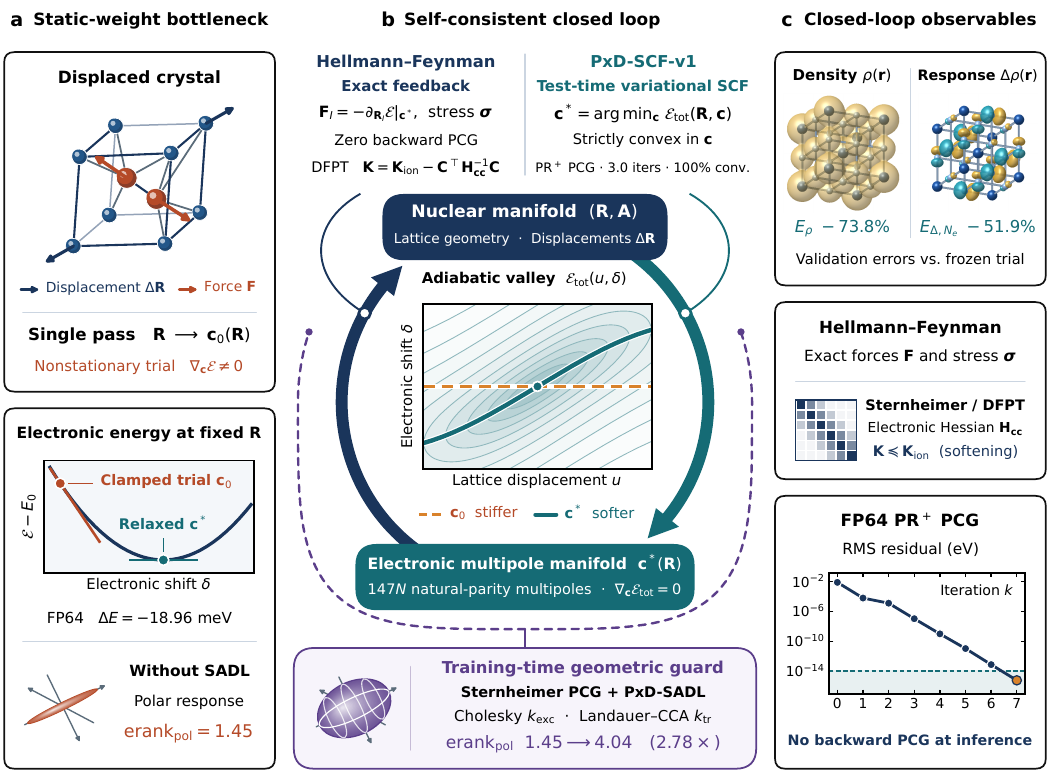}
\caption{\label{fig:arch}Closed-loop coupling of nuclear motion and electronic multipoles in PxD-World.
(a)~After a displacement (navy), a single pass can leave a nonzero
electronic gradient that contributes to the force (rust) through Eq.~\eqref{eq:chain}.
The schematic energy profile connects the FP64 endpoints at fixed geometry.
(b)~PxD-SCF-v1 closes the inner ring by relaxing the multipoles (teal)
and returning Hellmann--Feynman forces and stress to the lattice (navy).
In the schematic $(u,\delta)$ contour valley, the clamped trial (dashed
orange) and relaxed minimum (solid teal) meet at $u=0$, where relaxation
softens the lattice curvature. The dashed plum halo marks PxD-SADL
training. The needle in (a) and ellipsoid in (b) illustrate the increase
in polar effective rank across matched runs.
(c)~The 3D isosurfaces of valence density and its displacement response
are schematic. Gold and teal denote gain and loss in $\Delta\rho$.
Error changes are relative to the frozen trial. The electronic Hessian
governs DFPT softening. The FP64 RMS residual crosses $10^{-14}$~eV
(dashed line) at step seven, distinct from the FP32 validation mean in (b).
}
\end{figure*}

We unify inference-time variational multipole relaxation (\texttt{PxD-SCF-v1})
and supply--demand susceptibility regularization (\texttt{PxD-SADL}) into the core
self-consistent electro-atomic engine of \texttt{PxD-World} (Fig.~\ref{fig:arch}).
Why choose the particular physical problems studied in the remainder of this
monograph? Our primary motivation is straightforward: if a self-consistent
latent world model differs fundamentally---rather than merely incrementally---from
conventional step-by-step real-space simulation, its real test is not
accelerating solved toy benchmarks, but confronting \emph{long-standing open or
computationally deadlocked physical problems} whose bottlenecks stem directly
from traditional representation limits:
(i)~\emph{ambient-pressure hydride superconductivity and universal electronic
response without DFPT or Wannier bottlenecks}, where high-$T_c$ hydrides have
remained largely confined to megabar pressures while first-principles
electron--phonon screening across vast crystal catalogs has been blocked by the
prohibitive cost of dense DFPT grids and fragile Wannier disentanglement;
(ii)~\emph{far-from-equilibrium ultrafast laser heating and activated solid-state
or catalytic barriers}, where any $T_e = 0$ Born--Oppenheimer projection erases
the hot electronic bath responsible for non-adiabatic energy transfer, while
rare-event barrier searches remain trapped behind hundreds of real-space
chain-of-states DFT relaxations;
(iii)~\emph{real-time nonlinear dynamics of superfluid, high-pressure supersolid,
and amorphous superglass $^4\mathrm{He}$}, which have long sat in a theoretical
blind spot between classical MD (which lacks macroscopic quantum phase coherence
$\psi = \sqrt{\rho}\,e^{i\phi}$) and exact imaginary-time path-integral Monte
Carlo (which suffers a severe real-time sign problem for 3D vortex capture, dual
Goldstone sound splitting, $^3\mathrm{He}$ grain-boundary blockade, and quenched
superglass relaxation); and
(iv)~\emph{the $70$-year Kapitza interfacial thermal-resistance anomaly,
trans-$\lambda$ three-phase $\mathrm{He~II}$ film boiling, 3D two-way
$T1\to T2$ counterflow turbulence, and ill-posed sparse-sensor Navier--Stokes
tomography}, where decades-old debates over solidified helium boundary layers
versus surface-roughness roton scattering, subcritical quantum vortex-nucleation
thresholds, two-way normal-fluid turbulence, and short-window obstacle
identifiability from sparse noisy probes have lacked conservative, differentiable
multiscale engines. Because this new representational paradigm offers a genuine
chance to break these deadlocks, we pursue all four attempts systematically,
organizing the monograph into four progressive parts:
\begin{enumerate}
\item \textbf{Part~I --- Variational Electro-Atomic Foundation and
Superconductivity} (Sections~\ref{sec:methods}--\ref{sec:ch4_density_sc}):
Sections~\ref{sec:methods} and \ref{sec:results} establish strict convexity and
zero-unroll Sternheimer adjoint differentiation for \texttt{PxD-SCF-v1} +
\texttt{PxD-SADL} (Appendix~\ref{app:proof}), verify exact physical identities
to FP64 machine tolerance, and show across $117$ megabar hydride DFT
calculations and five deformed-crystal VASP \texttt{ICHARG=11} band structures
that activating the test-time SCF loop cuts deformation-density error nearly
fourfold (to $0.55\%$) and near-Fermi band error from $51.94$ to $8.04~\mathrm{meV}$.
Section~\ref{sec:ch4_density_sc} then eliminates the $2.07\times 10^6$-parameter
neural density decoder altogether: \texttt{PxD-World v2.1}
(Section~\ref{sec:ch3b_v21}) projects relaxed $8$-shell multipoles onto a
zero-parameter orthonormal PAW basis across $79$ elements, cutting blind
perturbed valence-density error across $578$ crystals to $0.388\%$ ($53.6\%$
below \texttt{EdenGNN}, $|\int\Delta\rho\,d^3r|\le 2.2\times 10^{-15}$~e), while
\texttt{PxD-World v2.2} (Section~\ref{sec:ch3b_supercond}) feeds these
analytical density derivatives into a norm-conserving plus Kleinman--Bylander
deformation potential to compute band-free, zero-probe superconductivity within
$4.4\%$--$5.5\%$ of DFPT on shared-phonon $\mathrm{H_3S}$ and $\mathrm{MgB_2}$
benchmarks, evaluate $112$
light-element, high-symmetry prototypes preselected from the $554{,}054$-entry
GNoME catalog at $0$~GPa in $22.9$~min---identifying $\mathrm{LiZrH_6Ru}$
($31.70$~K) and $\mathrm{NaZrH_6Ru}$ ($25.20$~K)---and guide phonon- and
spin-audited Van Hove doping across $8$ ordered substitutions to $49.04$~K in
$\mathrm{MgZrH_6Ru}$ and $47.63$--$51.44$~K in $\mathrm{LiMgZr_2H_{12}Ru_2}$.
\item \textbf{Part~II --- Latent Atomistic Dynamics and Kinetics}
(Sections~\ref{sec:ch4_md}--\ref{sec:ch6_neb}): Section~\ref{sec:ch4_md}
(\texttt{PxD-LatentMD}) caches deep equivariant backbone features inside local
electro-atomic charts while keeping warm-started multipole SCF relaxation live
and stitching chart handoffs to $C^2$ continuity, eliminating switching energy
jumps and achieving $53\times$--$60\times$ per-step speedups on ambient crystals
while preserving vibrational spectra. Section~\ref{sec:ch5_ttm}
(\texttt{MDEF/TTM-MD}) couples the anchored latent potential to a dynamical
Sommerfeld electronic thermal reservoir and projected fluctuation--dissipation
friction, conserving total non-adiabatic energy to $0.02~\mathrm{meV/atom}$ and
reproducing ultrafast electron-diffraction heating in laser-pumped fcc Al
zero-shot. Section~\ref{sec:ch6_neb} (\texttt{PxD-TransJEPA}) replaces iterative
real-space chain relaxations with one-pass bidirectional latent path inference
across $169$ held-out bulk-ion migration and heterogeneous-catalysis pathways at
$13\times$--$50\times$ lower force-call cost.
\item \textbf{Part~III --- Microscopic Quantum Condensates}
(Sections~\ref{sec:ch7_he4}--\ref{sec:ch9_supersolid}): Stepping outside
classical point-particle trajectories, Section~\ref{sec:ch7_he4}
(\texttt{CS-LWM}) compresses a bosonic order parameter
$\psi = \sqrt{\rho}\,e^{i\phi}$ exhibiting off-diagonal long-range
order~\cite{Yang1962} into a $U(1)$ phase-equivariant complex-symplectic
spectral field that conserves particle number to $1.26\times 10^{-16}$, recovers
the roton minimum without dispersion labels, and accelerates 3D Ag-dopant vortex
capture by $67.6\times$. Section~\ref{sec:ch9_supersolid} extends bounded
nonlocal $^4\mathrm{He}$ TD-DFT and roton-band \texttt{CS-LWM} to high cryogenic
pressures across five referee-audited campaigns, resolving Leggett-bounded
supersolid stiffness, dual Goldstone modes ($86.4$ and $524.7~\mathrm{m/s}$),
$^3\mathrm{He}$ grain-boundary superflow blockade ($-54.8\%$), 3D vortex
reconnection delay, disorder-enhanced amorphous superglass stiffness ($+8.8\%$),
and the fair matched-step dimensionality threshold between 2D and 3D/large-grid
evolution.
\item \textbf{Part~IV --- Macroscopic Continuum Flows and Inverse Tomography}
(Sections~\ref{sec:ch8_he2_macro}--\ref{sec:ch10_fluid}): Scaling the same
variational elliptic self-consistent projection (\texttt{PxD-SCF}) and
zero-unroll Sternheimer implicit adjoint to continuum fields,
Section~\ref{sec:ch8_he2_macro} (\texttt{He2-Wall-LWM}) couples $1{,}320$
microscopic \texttt{OTGPE} wall-vortex runs to eliminate an $83.8\%$ empirical
Vinen 3D quench-dome bias in the fine-grid oracle ($200\%$ on the $16^3$ coarse
grid; $78.2\times$ batch-8 GPU speedup; $79.0\times$ 25D wall-flux inversion), cuts three-phase $\mathrm{He~II}\leftrightarrow\mathrm{He~I}\leftrightarrow\mathrm{vapor}$
boiling temperature error by $235\times$ under exact \texttt{O--S--O} enthalpy
and Clausius ledgers, traces the $70$-year Kapitza anomaly to a $209\times$
conductance jump across three solidified helium layers, and captures 3D two-way
$T1\to T2$ counterflow turbulence and vortex-locking sign reversal at $48.0\times$
speedup. Finally, Section~\ref{sec:ch10_fluid} (\texttt{PxD-Fluid-World v0.5.0})
ports adaptive $5$-level multigrid \texttt{MaskedEllipticSCF} ($58\times$ fewer
$256^2$ iterations) and Sternheimer adjoints ($97.9\times$ faster $4{,}096\mathrm{D}$
gradients) to $100{:}1$ masked Navier--Stokes 4D-Var tomography, demonstrating
that instantaneous $t=0$ elliptic pressure projection ($\mathrm{IoU} = 0.91$)
dominates short-window obstacle recovery while exposing exact physical viscosity
SNR and continuity lower bounds.
\end{enumerate}
Crucially, the quantum-fluid and continuum models share neither network weights
nor atom-centered multipoles with the crystalline models; what unites all nine
instantiations is the architectural principle of equilibrating fast constraints
via a live self-consistent loop and evolving a compact physical representation
under exact symmetries and conservation laws before decoding real-space
observables. To isolate dynamical integration and path-inference operators
cleanly from upstream backbone changes, the atomistic trajectory and
transition-state modules (Sections~\ref{sec:ch4_md}--\ref{sec:ch6_neb}) evaluate
against frozen reference checkpoints (\texttt{Hyd81} and \texttt{DFT-1616}),
whereas the periodic-table physical-basis and band-free superconductivity
modules (\texttt{PxD-World v2.1/v2.2}, Section~\ref{sec:ch4_density_sc})
establish the standalone zero-decoder upgrade. This monograph presents the
unified mathematical blueprint and complete benchmark archive of the program;
individual self-contained modules will be expanded for specialized peer-reviewed
publication.

Throughout this work, we evaluate along two deliberate axes: causal
self-progression and fixed-weight or matched-resolution ablations (isolating
test-time variational SCF relaxation, analytical PAW projection, $C^2$ chart
blending, $U(1)$ symplectic splitting, or elliptic pressure projection against
frozen-trial and unconstrained neural controls), paired with direct
confrontation against first-principles, fine-grid oracle, or experimental
references (self-consistent VASP densities and non-hydride bands, Quantum
ESPRESSO DFPT Eliashberg functions and spin/phonon audits, full-oracle MD,
converged CI-NEB, FP64 twisted-boundary Leggett bounds and matched-step spectral
solvers, coupled \texttt{OTGPE}/HVBK/\texttt{GPE--NS} cryogenic oracles, sharp-wall
Navier--Stokes / CFDBench flows, and ultrafast electron diffraction). Testing
each world model simultaneously against its unconstrained control and independent
physical ground truth isolates both the genuine gains of self-consistent latent
evolution and the exact boundaries where real-space verification remains
indispensable, as synthesized in Section~\ref{sec:conclusion}.

\part{Variational Electro-Atomic Foundation and Superconductivity}

\section{Variational model and response geometry}\label{sec:methods}

\subsection{Variational self-consistent multipole potential (PxD-SCF-v1)}
\label{sec:scf}

\begin{figure*}[!t]
\centering
\includegraphics[width=17.78cm]{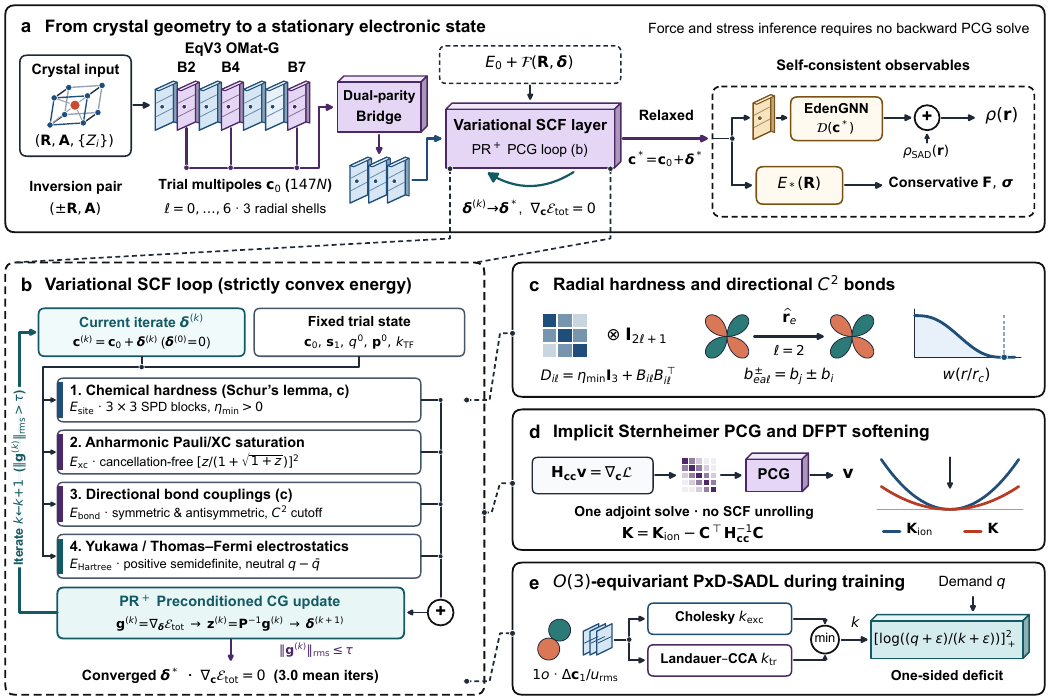}
\caption{\label{fig:mechanism}From atomic geometry to self-consistent observables.
(a)~The dual-parity bridge maps EqV3 features to 147 trial coefficients
per atom. The relaxed state determines the EdenGNN density and the
energy whose derivatives give forces and stress.
(b)~Preconditioned Polak--Ribi\`ere$+$ conjugate gradients minimize the sum
of the site, saturation, directional bond, and screened Hartree terms.
(c)~A positive-definite $3\times3$ hardness block mixes radial shells identically
for each $m$. Bond projections couple through a $C^2$ cutoff.
(d)~The electronic Hessian determines the Sternheimer adjoint without
unrolling the iterations. Its inverse also gives the reduction from
clamped (blue) to relaxed (red) curvature in the schematic DFPT comparison.
(e)~For the polar branch, PxD-SADL stacks displacement-normalized $1o$
differences and penalizes the smaller of excitation and transmission
only when it falls below the target demand $q$.}
\end{figure*}

Figure~\ref{fig:mechanism} shows how PxD-SCF-v1 relaxes the trial
multipoles and how PxD-SADL acts on their response during training.
We denote the stationary coefficients by $\cc_*$ (shown as $\cc^*$
in the figures).

\paragraph{Trial state and independent variables.}

For $N$ sites let $\RR$ denote the nuclear positions, $\mathbf A$ the
lattice matrix with row vectors, $\Omega=|\det\mathbf A|$, and $Z_i$ the atomic species.
We suppress the cell and species arguments below. The pretrained
EquiformerV3 backbone \cite{EqV3}, PxD-Bridge \cite{Bridge}, and
EdenGNN decoder \cite{Eden} supply the trial path in
Fig.~\ref{fig:mechanism}(a). The bridge evolves equivariant features from
$\mathbf h_0$ to $\mathbf h_1$ with screened potential and field feedback.
From this finite-depth calculation we retain site scalars $\mathbf s_1$,
trial multipoles $\cc_0$, trial charges and dipoles $(q^0,\mathbf p^0)$,
and a positive, cellwide inverse screening length $k_{\rm TF}$.
The unrelaxed energy is
\begin{equation}
 E_0=E_{\rm base}+\Delta E_{\rm epc}^{0}
               +E_{\rm scr}(q^0,\mathbf p^0;k_{\rm TF}).
 \label{eq:trial}
\end{equation}
All these quantities depend on geometry and parameters. They remain
fixed during the electronic minimization.

The independent variable $\dx=\cc-\cc_0$ has components
$\delta_{ia\ell m}$ on sites $i$, radial shells $a=1,2,3$, and
natural-parity irreducible representations of $O(3)$ with
$\ell=0,\ldots,6$, parity $(-1)^\ell$, and $d_\ell=2\ell+1$
components. This gives $3\sum_\ell d_\ell=147$ real degrees of freedom
per site. We write $x=\dx$ and use $x_{ia\ell}$ for a vector over $m$.
The self-consistent field (SCF) step minimizes
\begin{align}
 \Et(\RR,\cc_0+\dx)&=E_0+\mathcal F(\RR,x), \label{eq:total}\\
 \mathcal F&=-\mathbf b^\top x+\tfrac12 x^\top D x
       +E_{\rm xc}+E_{\rm bond}+E_{\rm H}. \label{eq:functional}
\end{align}
The first two terms of $\mathcal F$ constitute the site term in
Fig.~\ref{fig:mechanism}(b), with the trial electrostatic field absorbed into
$\mathbf b$. The physical state of the model is defined by
\begin{align}
 x_*&=\arg\min_x\mathcal F(\RR,x),\qquad \cc_*=\cc_0+x_*,\nonumber\\
 0&=\nabla_{\cc}\Et(\RR,\cc_*)=\nabla_x\mathcal F(\RR,x_*).
 \label{eq:root}
\end{align}
Since $\mathcal F(\RR,0)=0$, relaxation cannot raise the energy above
$E_0$. The final coefficients determine the valence density
$\rho_{\rm val}=\rho_{\rm SAD}+\mathcal D(\cc_*)$, where SAD denotes
the superposition of atomic densities. The density of states (DOS) at
the Fermi level is reevaluated with $\cc_*$, $\mathbf s_1$, and
$k_{\rm TF}$. The trial EPC head in Eq.~\eqref{eq:trial} is evaluated
only at the trial state.

\paragraph{Chemical hardness and local saturation.}

An isotropic linear operator acting on repeated copies of an irreducible
representation can mix copies, but must act identically on all $m$
by Schur's lemma. We choose this restricted form for the local hardness.
An invariant site network maps $[\mathbf s_{1i},\mathrm{emb}(Z_i)]$
to a hidden vector $s_i$ with a SiLU activation. From its affine
outputs $A_{i\ell}$ and $U_{ia\ell}$ we form
\begin{align}
 B_{i\ell}&=\Id_3+\tfrac1{10}A_{i\ell},&
 D_{i\ell}&=\eta_{\min}\Id_3+B_{i\ell}B_{i\ell}^{\top},\nonumber\\
 D&=\bigoplus_{i,\ell}D_{i\ell}\otimes\Id_{d_\ell},&
 u_{ia\ell}&=\soft(U_{ia\ell}). \label{eq:hardness}
\end{align}
The $3\times3$ blocks are symmetric positive definite (SPD) even for
singular $B_{i\ell}$ because $\eta_{\min}>0$. This floor also controls
directions invisible to the charge and dipole maps.

For a shell $s=(i,a,\ell)$ define $z_s=\|x_s\|^2/d_\ell$ and
$r_s=\sqrt{1+z_s}$. An anharmonic term models local saturation
associated with Pauli and exchange-correlation (XC) effects,
\begin{equation}
 E_{\rm xc}=\sum_s u_s\phi(z_s),\qquad
 \phi(z)=\left(\frac{z}{1+\sqrt{1+z}}\right)^2 .
 \label{eq:xc}
\end{equation}
This expression avoids subtracting nearly equal terms in
$(\sqrt{1+z}-1)^2$. It starts as $z^2/4$, hence is quartic in $x_s$,
and grows quadratically in $x_s$ at large amplitude. The coefficient
of $x_s$ in the gradient saturates at $2u_s/d_\ell$. This is a learned
local energy in coefficient space, with no assumed identification with
a particular density-functional approximation.

\paragraph{Directional bonds and the driving term.}

A directed periodic edge $e=(i,j,\mathbf n)$ has vector
$\mathbf r_e=\mathbf R_j-\mathbf R_i+\mathbf n\mathbf A$ and
$t_e=|\mathbf r_e|/r_c$. For $t\geq0$ use the envelope
\begin{equation}
 w(t)=(1-t)_+^3(1+3t+6t^2),\qquad y_+=\max(y,0).
 \label{eq:envelope}
\end{equation}
Its value and first two derivatives vanish at the cutoff.
The edge network applies an affine map and SiLU to
$[s_i,s_j,\{\sin(n\pi t_e)\}_{n=1}^{8}]$ to obtain $f_e$.
Let $Y_{\ell e}$ be component-normalized real spherical harmonics
on $\widehat{\mathbf r}_e$ in the cyclic $(y,z,x)$ basis, and set
$y_{\ell e}=Y_{\ell e}/\sqrt{d_\ell}$. The endpoint projections and
their even and odd combinations are
\begin{align}
 b_j&=y_{\ell e}^{\top}x_{ja\ell},&
 b_i&=(-1)^\ell y_{\ell e}^{\top}x_{ia\ell},\nonumber\\
 b^\pm_{ea\ell}&=b_j\pm b_i,&
 \kappa^\pm_{ea\ell}&=w(t_e)\soft[K^\pm_{a\ell}(f_e)] .
 \label{eq:bonds}
\end{align}
Here $K^\pm$ are learned affine outputs. Reversing the edge exchanges
the projections, so that the symmetric combination is unchanged and
the antisymmetric one changes sign. The energy is
\begin{equation}
 E_{\rm bond}=\tfrac14\sum_{e,a,\ell}\sum_{\nu=\pm}
       \kappa^\nu_{ea\ell}(b^\nu_{ea\ell})^2 .
 \label{eq:bondenergy}
\end{equation}
The sum includes both directions, retaining both endpoints even for
images of the same atom. Each contribution is a nonnegative quadratic
form. The SCF wrapper also enables $C^2$ cutoff tails in the bridge,
decoder, EPC head, and standalone backbone where supported.

An equivariant projection $P_\ell$ mixes the natural-parity channels
of $\mathbf h_1$ without bias. An affine edge output $V_{a\ell}$
provides a second source,
\begin{equation}
 b^{\rm loc}_{ia\ell}=(P_\ell h_{1i}^{(\ell)})_a+
    \sum_{e:i\to j}w(t_e)V_{a\ell}(f_e)Y_{\ell e}.
 \label{eq:drive}
\end{equation}
The unscaled harmonics in Eq.~\eqref{eq:drive} and the normalized
projections in Eq.~\eqref{eq:bonds} serve different purposes. The
former generate a vector source, the latter measure a bond component.

\paragraph{Neutral screened electrostatics.}

The linear map $M x=(Q,\mathbf P)$ from shifts to moment increments
uses learned shell weights $w_a^q,w_a^p$. With $\Pi$ restoring Cartesian
order from the cyclic basis,
\begin{align}
 \widetilde Q_i&=\sum_a w_a^q x_{ia00},&
 Q_i&=\widetilde Q_i-N^{-1}\sum_j\widetilde Q_j,\nonumber\\
 \mathbf P_i&=\Pi\sum_a w_a^p x_{ia1}. \label{eq:moments}
\end{align}
The trial charge undergoes the same neutral projection. Let
$\Phi^0=\partial_{q^0}E_{\rm scr}$ and
$\mathbf E^0=-\partial_{\mathbf p^0}E_{\rm scr}$. The complete drive is
\begin{equation}
 \mathbf b=\mathbf b^{\rm loc}-M^\top(\Phi^0,-\mathbf E^0).
 \label{eq:fielddrive}
\end{equation}
Thus the energy contains $+\sum_i(\Phi_i^0 Q_i-\mathbf E_i^0\cdot
\mathbf P_i)$. The transpose projects out a constant potential.

For reciprocal lattice vectors $\mathbf G$ of length $G$, Gaussian
width $\sigma_g$, and Coulomb prefactor $k_e$, define
\begin{align}
 S_{\mathbf G}(x)&=\sum_i(Q_i-\mathrm i\mathbf G\cdot\mathbf P_i)
                   e^{-\mathrm i\mathbf G\cdot\mathbf R_i},\nonumber\\
 W_G&=\frac{4\pi k_e}{\Omega}
    \frac{e^{-\sigma_g^2G^2}T(G)}{G^2+k_{\rm TF}^2},\nonumber\\
 E_{\rm H}&=\tfrac12\sum_{\mathbf G} W_G |S_{\mathbf G}(x)|^2 .
 \label{eq:hartree}
\end{align}
Here $T$ is the nonnegative $C^2$ reciprocal cutoff taper with
$T(0)=1$. The Yukawa kernel includes the finite zero mode, which
vanishes in the energy by neutrality. The inverse screening length follows from a softplus network
applied to the cell mean of the trial scalars, with a positive floor.
It remains fixed with respect to $x$ and retains its geometry
derivative.

The distinction between trial and incremental electrostatics matters
for stability. The trial screened energy subtracts a cell-independent
isolated-source self-energy $E_{\rm iso}$. Writing
$\mu_0=(q^0,\mathbf p^0)$, the quadratic expansion gives
\begin{align}
 &E_{\rm scr}(\mu_0+Mx)-E_{\rm scr}(\mu_0)+E_{\rm iso}(Mx)
 \nonumber\\
 &\qquad=(\Phi^0,-\mathbf E^0)^\top Mx+E_{\rm H}(x).
 \label{eq:self}
\end{align}
Consequently, the isolated-source term enters the trial fields, while
the incremental Hessian retains the entire positive semidefinite
reciprocal sum. The relaxed moments $\mu_0+Mx_*$ give the reported
potential and field. Equations~\eqref{eq:hardness}--\eqref{eq:hartree}
imply a unique electronic minimum at each geometry
(Appendix~\ref{app:proof}).

\paragraph{Preconditioned minimization.}

Let $A$ be the Hessian of the quadratic terms of $\mathcal F$.
With the shell coefficients $a_s$ from Eq.~\eqref{eq:xcderiv},
the residual of Eq.~\eqref{eq:root} has the form
\begin{equation}
 g(x)=Ax+\bigoplus_s a_s x_s-\mathbf b .
 \label{eq:residual}
\end{equation}
The nonlinear Polak--Ribi\`ere$+$ (PR$+$) iteration
\cite{Polak1969,Gilbert1992} starts from $x_0=0$,
$g_0=-\mathbf b$. Write $g_k=\nabla_x\mathcal F(x_k)$ and
$z_k^{\rm p}=D^{-1}g_k$, evaluated with the Cholesky factors of the
hardness blocks. With $p_0=-z_0^{\rm p}$ the updates are
\begin{align}
 x_{k+1}&=x_k+\alpha_k p_k,\nonumber\\
 \beta_k&=\left[
 \frac{(z_{k+1}^{\rm p})^\top(g_{k+1}-g_k)}
      {g_k^\top z_k^{\rm p}}\right]_+,\nonumber\\
 p_{k+1}&=-z_{k+1}^{\rm p}+\beta_k p_k .
 \label{eq:pr}
\end{align}
A nonnegative slope triggers a restart along $-z_k^{\rm p}$. With
$H_k=\nabla_x^2\mathcal F(x_k)$, Armijo backtracking
\cite{Armijo1966} starts at the local curvature step and halves it
until sufficient decrease,
\begin{align}
 \alpha_{\rm init}&=-\frac{g_k^\top p_k}{p_k^\top H_k p_k},&
 \Delta\mathcal F &\le 10^{-4}\alpha\,g_k^\top p_k .
 \label{eq:step}
\end{align}
We evaluate the change without subtracting total energies.
For $x=x_k$, $p=p_k$, define $\zeta_s=\|p_s\|^2/d_\ell$,
$\xi_s=2x_s^\top p_s/d_\ell$, and
\begin{align}
 \Delta z_s&=\alpha(\xi_s+\alpha\zeta_s),&
 \Delta r_s&=\frac{\Delta z_s}{\sqrt{1+z_s+\Delta z_s}+r_s} .
 \nonumber
\end{align}
The exact change is
\begin{align}
 \Delta\mathcal F
 &=\alpha g_k^\top p+\tfrac12\alpha^2p^\top A p \nonumber\\
 &\quad+\sum_s u_s\left[
   \alpha^2\frac{z_s\zeta_s}{r_s(1+r_s)}
    +\frac{(\Delta r_s)^2}{r_s}\right].
 \label{eq:change}
\end{align}
The stopping test uses the absolute root-mean-square (RMS) residual
$\|g_k\|/\sqrt{147N}$. An iteration cap of zero defines the frozen trial
counterfactual. A positive cap with required convergence reports failure
if the tolerance is missed.

\paragraph{Forces, stress and response.}

For a fixed shift, write $U(\RR,x)=\Et(\RR,\cc_0(\RR)+x)$ and
$E_*(\RR)=U(\RR,x_*(\RR))$. Since $U_x=0$ at the solution, the
Hellmann--Feynman or envelope derivative gives
\begin{align}
 \mathbf F_i&=-\left.\partial_{\mathbf R_i}U\right|_{x_*},&
 \boldsymbol{\sigma}&=\frac1{\Omega}
 \left.\sym\big(\partial_{\bm\epsilon} U\big)\right|_{x_*,\,0}.
 \label{eq:hf}
\end{align}
For strain, positions and lattice rows both multiply
$\Id+\sym\bm\epsilon$ on the right. Stress is positive in tension.
Holding $x_*$ fixed leaves every geometry dependence of the trial path,
basis, and kernel active. Ordinary force and stress inference requires
zero backward preconditioned conjugate-gradient (PCG) solves. This
identity is exact at stationarity. At finite tolerance the omitted
chain-rule term is proportional to the residual.

For a loss $\mathcal L(\theta,x_*)$ that depends on the electronic
solution, let $\HH=U_{xx}|_*$ and $\mathbf C=U_{x\RR}|_*$. The
Sternheimer-type adjoint \cite{Sternheimer1954,Baroni2001} obeys
\begin{align}
 \HH\mathbf v&=\nabla_{\cc}\mathcal L,\nonumber\\
 \frac{d\mathcal L}{d\theta}
 &=\partial_\theta\mathcal L-
    (\partial_\theta\nabla_x U)^\top\mathbf v .
 \label{eq:adjoint}
\end{align}
Here $\nabla_{\cc}=\nabla_x$ at fixed geometry and weights. All
explicit parameter derivatives are taken at fixed shift. For a force
loss we differentiate Eq.~\eqref{eq:hf} with the stationary shift
still connected to the implicit solution. A single linear PCG solve
suffices for the combined loss source at a given root. No nonlinear
iteration history enters the derivative.

Differentiating stationarity with respect to displacement instead gives
$\partial_{\RR}x_*=-\HH^{-1}\mathbf C$. The model analogue of the
DFPT force-constant matrix is the Schur complement
\begin{equation}
 \boxed{\mathbf K=\mathbf K_{\rm ion}
      -\mathbf C^\top\HH^{-1}\mathbf C},\qquad
 \mathbf K_{\rm ion}=U_{\RR\RR}|_* .
 \label{eq:soft}
\end{equation}
The clamped term includes the trial response at fixed $x=x_*$.
For any displacement $u$ the decrease in curvature is
$\|\HH^{-1/2}\mathbf C u\|^2$. This establishes softening relative to
that clamped derivative. Clamping the absolute multipoles would change
both blocks in the decomposition while leaving $\mathbf K$ unchanged.
In particular, the curvature on the entire $x=0$ trial surface is a
different reference.

\subsection{\texorpdfstring{$O(3)$}{O(3)}-equivariant supply--demand susceptibility geometry (PxD-SADL)}
\label{sec:sadl}

\paragraph{Two observation spaces.}

We adapt the representation geometry of \citet{SADL}
to matrices $H$ of electronic features and $Z$ of target observables.
Their rows must describe the same observations. There are two distinct
ways of making this identification in a crystal.

For the invariant branch each row is a site. Define the power
$P_{ia\ell}=\|c_{ia\ell}\|^2/d_\ell$ of the output coefficients,
which are relaxed for SCF. The site feature and target are
\begin{align}
 H_i&=[s_{1i},\{\asinh(c_{ia00})\}_a,
       \{\asinh(P_{ia\ell})\}_{\ell,a},q_i],\nonumber\\
 Z_i&=\|\mathbf F_i^{\rm DFT}\| .
 \label{eq:inv}
\end{align}
Here $q_i$ is the output charge. The 89 scalars include the bridge
features, signed monopoles, powers, and charge. We append the current
frame to a rolling history of detached training frames and center the
columns across sites. This tests variation about a common site mean.

For the odd-parity polar vector representation $1o$, we difference a
displaced structure and its reference in matching site order. Let $u$
be the minimum-image displacement, and define
$u_{\rm rms}=\sqrt{\max(\|u\|^2/N,u_{\rm floor}^2)}$.
Converting cyclic components to Cartesian order before stacking the
site and Cartesian indices, we use
\begin{align}
 H&=\frac{1}{u_{\rm rms}}
  [\Pi\Delta h_1^{(1o)},\Pi\Delta c_1,
       \Delta\mathbf p,\Delta\mathbf E],\nonumber\\
 Z&=\frac{1}{u_{\rm rms}}[u,\Delta\mathbf F^{\rm DFT}] .
 \label{eq:polar}
\end{align}
Here $\Delta c_1$ denotes all $\ell=1$ coefficient differences. The
$3N\times25$ matrix contains 20 latent vectors, three shell vectors,
a dipole, and a screened field. The force column is optional when
forming a displacement-only endpoint. The paired training data supply
the labeled force difference. These normalized finite differences
measure a directional susceptibility of the features.

We use \texttt{center=False} for Eq.~\eqref{eq:polar}. The reference
already defines the origin. Subtracting a mean over the $3N$ rows
would mix Cartesian axes and generally fail to commute with rotations.
Subtracting a separate site mean for each axis would remove uniform
polarization, including a possible infrared-active component at
$\Gamma$. Leaving the rows intact preserves that component and any
space-group-enforced zeros. Under $O\in O(3)$, both matrices transform
on the left by $\Id_N\otimes O$, leaving their self- and cross-Gram
matrices invariant. The scalar loss therefore has equivariant feature
gradients.

\paragraph{Excitation and transmission.}

For $U\in\mathbb R^{n\times d}$, let $b=1$ for centered rows and
$b=0$ otherwise, $X_U=U-b\mathbf 1\overline U$, and
$m_U=\min(d,n-b)$. Here $\overline U$ is the row mean. Denote the
smaller of $X^\top X$ and $XX^\top$ by $G(X)$, choosing by matrix
dimension. The nonzero spectra agree. With positive $\epsilon,\gamma$
define
\begin{align}
 e_U&=\max\{\|U\|_F^2/(nd),\epsilon\},\nonumber\\
 L_U L_U^\top&=\Id+\frac{\gamma}{n e_U}G(X_U),\nonumber\\
 \kexc(U)&=\frac{2\sum_j\log (L_U)_{jj}}
 {m_U\log(1+\gamma d/m_U)} .
 \label{eq:exc}
\end{align}
$L_U$ is lower triangular with positive diagonal. The uncentered
energy $e_U$ remains in the gradient. A common offset can therefore
reduce excitation in the centered branch. At fixed power the concavity
of the logarithm favors power spread among independent directions.

Excitation alone does not test whether the directions predict $Z$.
For $U,V\in\{H,Z\}$ set $C_{UV}=X_U^\top X_V/n$. Ridge-regularized
canonical correlation analysis (CCA) \cite{Hotelling1936} uses
\begin{align}
 \tau_U&=\max\{\tr C_{UU}/d_U,\epsilon\},\nonumber\\
 R_U R_U^\top&=C_{UU}+\rho_{\rm r}\tau_U\Id,\qquad \rho_{\rm r}>0,\nonumber\\
 R_H B&=C_{HZ},\qquad R_Z T^\top=B^\top .
 \label{eq:whiten}
\end{align}
The two triangular solves give $T=R_H^{-1}C_{HZ}R_Z^{-\top}$.
Writing $m=\min(d_H,d_Z,n-b)$, we define
\begin{align}
 L_T L_T^\top&=\Id+\gamma G(T),\nonumber\\
 \ktr(H,Z)&=\frac{2\sum_j\log(L_T)_{jj}}
                    {m\log(1+\gamma)} .
 \label{eq:tr}
\end{align}
Both scores are defined as zero if their mode count vanishes. The
Landauer--CCA terminology refers to summing contributions from
transmission channels \cite{Landauer1957}. Here each squared canonical
correlation contributes through a logarithm. The result is a
dimensionless statistical measure, with no conductance units.
Cholesky factors and triangular solves give a $C^\infty$ continuation
through threefold cubic degeneracies away from floor transitions
(Appendix~\ref{app:chol}).

\paragraph{Adaptive demand.}

We define supply as the smaller of the two scores,
$k=\min\{\kexc(H),\ktr(H,Z)\}$. The target sets both an
excitation $q_e=\kexc(Z)$ and a capacity $q_c=\ktr(Z,Z)$. A measured
readout can supply $q_r=[1-D_{\rm val}/\max(D_0,\epsilon_D)]_0^1$,
the clipped fractional reduction in distortion from a null predictor.
In its absence we use $q_r=q_c$. The adaptive rule is
\begin{align}
 q&=\sg\!\left(\min\{q_c,\sqrt{(q_r+\epsilon)(q_e+\epsilon)}\}\right),
 \nonumber\\
 \ell_{\rm SD}&=\left[\log\frac{q+\epsilon}{k+\epsilon}\right]_+^2 .
 \label{eq:gate}
\end{align}
$\sg$ stops the gradient. The target is also detached in transmission.
The implementation allows a fixed demand or an additional upper cap
from an initial calibration. The hydride comparisons use the adaptive
rule without calibration.

For $k<q$, $\partial_k\ell_{\rm SD}=-2\log[(q+\epsilon)/(k+\epsilon)]/
(k+\epsilon)$. Once $k\ge q$, the gradient vanishes. Thus a fixed
overall weight $\lambda_{\rm SD}$ on the sum of the available branch
losses gives a state-dependent penalty. A zero target gives zero
demand. Redundant target columns reduce the attainable transmission.
Neither case calls for arbitrary excitation of all channels.

\begin{figure*}[!t]
\centering
\includegraphics[width=17.78cm]{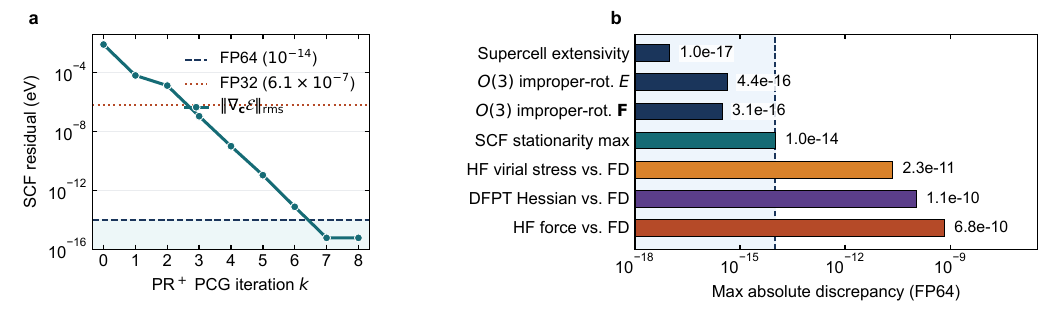}
\caption{\label{fig:fp}Standalone double-precision verification of variational convergence and exact physical identities in a compressed hydride test cell.
(a)~RMS electronic stationarity residual $\|\nabla_{\mathbf{c}}\mathcal{E}\|_{\mathrm{rms}}$ versus preconditioned Polak--Ribi\`ere$+$ CG iteration $k$, reaching the $10^{-14}\,\mathrm{eV}$ FP64 tolerance within seven iterations. The dotted horizontal line marks the separate FP32 production validation mean ($6.11\times 10^{-7}\,\mathrm{eV}$).
(b)~Maximum absolute errors across supercell extensivity, improper $O(3)$ rotation energy and force equivariance, SCF stationarity, Hellmann--Feynman virial stress and forces versus central finite differences, and the analytical DFPT phonon-softening Hessian row versus finite differences of reconverged forces. The zero replication error is plotted at the logarithmic floor of $10^{-17}$~eV/atom.}
\end{figure*}

For diagnosis only, let $\lambda_j$ be the positive eigenvalues of
$G(X_H)/n$ and $\pi_j=\lambda_j/\sum_l\lambda_l$. We report
\begin{equation}
 r_{\rm eff}=\exp\left[-\sum_j\pi_j\log\pi_j\right],
 \label{eq:rank}
\end{equation}
with zero for vanishing signal. Polar diagnostics are averaged over
pairs after computing each score. This effective rank counts independent
feature directions across the stacked rows. It can exceed the spatial
dimension and is distinct from the rank of a dielectric tensor.

\section{Electronic structure and hydride validation}\label{sec:results}

\subsection{Exact physical identities in FP64}\label{sec:fp}

\begin{table}[t]
\caption{\label{tab:fp}Standalone FP64 regression in the compressed hydride test cell.
The energy change is signed. The other rows give absolute discrepancies
or the maximum residual component. FD denotes central finite differences.
The last digits reproduce the recorded calculation.}
\centering
\footnotesize
\setlength{\tabcolsep}{2pt}
\begin{tabular*}{\columnwidth}{@{\extracolsep{\fill}}lrl@{}}
\toprule
Quantity & Value & Unit\\
\midrule
$\mathcal F(x_*)$ & $-0.018960156113267772$ & eV\\
$\|g_*\|_\infty$ & $\sciv{1.020364348569558}{-14}$ & eV\\
Force vs FD & $\sciv{6.839933602148518}{-10}$ & $\mathrm{eV}/\AAu$\\
Stress vs FD & $\sciv{2.2755198929563097}{-11}$ & $\mathrm{eV}/\AAu^3$\\
Hessian row vs FD & $\sciv{1.0571521436020248}{-10}$ & $\ks$\\
$O(3)$ energy & $\sciv{4.440892098500626}{-16}$ & eV\\
$O(3)$ force & $\sciv{3.122502256758253}{-16}$ & $\mathrm{eV}/\AAu$\\
Replication & $0.0$ & eV/atom\\
\bottomrule
\end{tabular*}
\end{table}

We first test derivatives of the model against the same model evaluated
at nearby geometries. This isolates implementation errors from the
accuracy of the fit to density-functional theory (DFT). The test uses
a standalone equivariant backbone in FP64 and a compressed test cell
containing one sulfur and four hydrogen atoms
with active electronic couplings. The RMS residual in
Fig.~\ref{fig:fp}(a) falls from $\sciv{8.1444}{-3}$ to
$\sciv{6.2518}{-16}$~eV. The independently converged solution in
Table~\ref{tab:fp} reports a maximum component, a different norm from
the RMS stopping criterion. The negative relaxation energy checks
the variational inequality.

We reconverge the electronic state on both sides of every displacement
and strain. Central differences of total energy check the Cartesian
forces and the independent Voigt stresses. Differencing all force
components along a selected Cartesian coordinate checks a row of the
analytical Hessian by symmetry. We also transform both lattice and
positions by an improper rotation and compare energies and correspondingly
transformed forces. Replicating the cell leaves the energy per atom
unchanged at the reported precision. These tests of
Eqs.~\eqref{eq:hf} and \eqref{eq:soft} do not compare the model
Hessian with a first-principles DFPT matrix.

Production FP32 inference uses the trained backbone. At epoch 8 the
SCF model with SADL converged on $100\%$ of the 36 validation
structures, with a mean of $3.0$ iterations and a mean RMS residual of
$\sciv{6.11}{-7}$~eV. This is the average of the individual residual
norms. The iteration count is an empirical result for these cells.

\subsection{Megabar hydrides and fixed-weight ablations}
\label{sec:bench}

\begin{table*}[t]
\caption{\label{tab:hyd}Within-group validation on the megabar hydrides.
The first column of values is the historical joint PxD-EPC model.
The middle pair of SCF columns uses identical SADL-trained weights with
relaxation disabled (\texttt{frozen\_trial}) and enabled. The last column
uses a separately trained control. Mechanical and DOS entries are mean
absolute errors. Indented rows resolve the preceding observable by material
in the same units. Density errors use Eq.~\eqref{eq:density}. The last
row gives the mean polar effective rank at epoch 8. A dash indicates an
unreported diagnostic.}
\centering
\small
\setlength{\tabcolsep}{3pt}
\begin{tabular*}{\textwidth}{@{\extracolsep{\fill}}lccccc@{}}
\toprule
 & v0.1.0 & PxD-EPC & PxD-SCF & PxD-SCF + SADL & PxD-SCF, no SADL\\
Observable & PxD-EPC & + SADL & frozen, 0 iter. & converged & converged\\
\midrule
Energy (meV/atom) & 2.220 & 2.394 & 3.613 & 2.433 & 2.363 \\
Stress (GPa) & 0.4084 & 0.4004 & 0.5926 & 0.4130 & 0.4093 \\
Force ($\mf$) & 19.82 & 19.08 & 18.25 & 18.16 & 18.13 \\
\quad \hs{} & 19.07 & 18.40 & 18.11 & 17.72 & 17.66 \\
\quad \ca{} & 16.40 & 15.91 & 15.59 & 15.44 & 15.39 \\
\quad \la{} & 24.00 & 22.95 & 21.05 & 21.32 & 21.33 \\
Paired $\Delta\mathbf F$ ($\mf$) & 19.59 & 19.03 & 18.21 & 18.10 & 18.07 \\
Optical secant ($\ks$) & --- & 0.3324 & 0.2933 & 0.2999 & 0.3080 \\
\midrule
$\Er$ (\%) & 0.9517 & 0.6028 & 2.1044 & 0.5510 & 0.5494 \\
\quad \hs{} & 1.2853 & 0.6113 & 2.3540 & 0.5602 & 0.5557 \\
\quad \ca{} & 0.7004 & 0.5491 & 1.6539 & 0.5012 & 0.4949 \\
\quad \la{} & 0.8692 & 0.6481 & 2.3055 & 0.5915 & 0.5975 \\
$\EN$ (\%) & 0.4159 & 0.3062 & 0.6093 & 0.2931 & 0.2939 \\
$\ER$ (\%) & 22.17 & 16.51 & 32.65 & 15.85 & 15.74 \\
$N(E_F)$ (states/eV/atom) & 0.02010 & 0.02251 & 0.01904 & 0.01902 & 0.01909 \\
\midrule
Polar $r_{\rm eff}$ & --- & 3.360 & --- & 4.038 & 1.451\\
\bottomrule
\end{tabular*}
\end{table*}

\begin{figure*}[!t]
\centering
\includegraphics[width=17.78cm]{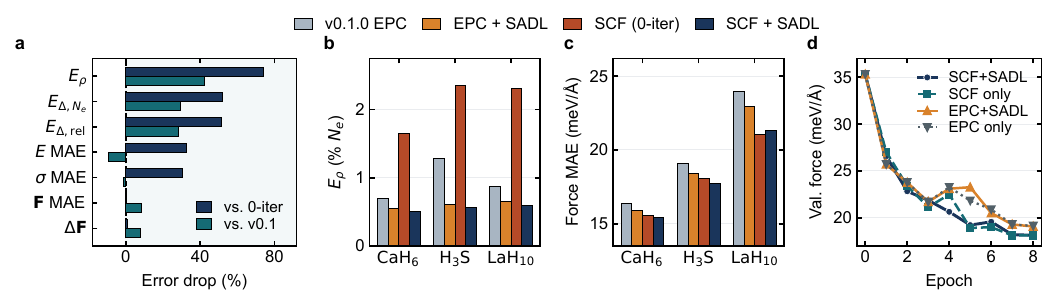}
\caption{\label{fig:hyd}Megabar hydride within-group validation benchmarks (36 crystals, 18 full-grid \texttt{CHGCAR}s) and causal ablation of test-time variational relaxation.
(a)~Relative error reductions achieved by converged PxD-SCF$+$SADL against its own zero-iteration frozen trial state (navy, isolating inference-time relaxation) and against the historical v0.1.0 PxD-EPC baseline (teal).
(b)~Per-system full-grid valence deformation-density error $E_\rho$ (\% of $N_e$) across \ca{}, \hs{}, and \la{}, showing uniform improvement from variational relaxation.
(c)~Per-system atomic force MAE across the three hydride families, highlighting improvements on \ca{} and \hs{} alongside the modest shift on \la{} ($21.05\to 21.32\,\mf$).
(d)~Within-group validation force MAE across training epochs $0\text{--}8$ for matched SCF and EPC runs with and without PxD-SADL.}
\end{figure*}

\paragraph{Data, selection, and error definitions.}

The benchmark comprises 117 single-point VASP 6.3.2 calculations
\cite{Kresse1996} using hard projector augmented-wave (PAW) data
\cite{Bloechl1994,Kresse1999} for the hydrides. The PAW choices are
\texttt{H\_h}, \texttt{S\_h}, \texttt{Ca\_sv}, and \texttt{La}.
The parent crystals are $Im\bar{3}m$ \hs{}, $Im\bar{3}m$ \ca{}, and
$Fm\bar{3}m$ \la{}. Their nominal pressure labels are respectively
$(140,175,210)$, $(150,185,215)$, and $(165,195,225)$~GPa.
The labels identify reference lattices across 140--225~GPa. They need
not equal the instantaneous pressure of a distorted structure.

The 81 training structures include equilibrium references, optical
displacements, and random perturbations, with both density-labeled
and mechanical-only frames. The 36 within-group validation crystals
sample larger mode displacements and unseen random distortions of the
same parents. They share reference structures with training. The
18 validation crystals with full-grid \texttt{CHGCAR} files enter
checkpoint selection through fixed density probes. We evaluate the
selected weights on the complete grids of those same crystals.
These are model-selection data, so the experiment measures
within-group accuracy with no independent test split.

For each grid define $D=\Omega(\rho_{\rm val}-\rho_{\rm SAD})$,
and let $\langle\cdot\rangle_g$ denote a uniform voxel average.
Use $\Delta$ for the difference between a perturbed structure and its
reference, and hats for predictions. With $N_e$ the valence electron
count, the per-frame percentages are
\begin{align}
 \Er&=100\frac{\langle|\widehat D-D|\rangle_g}{N_e},\nonumber\\
 A_\Delta&=\langle|\Delta\widehat D-\Delta D|\rangle_g,\nonumber\\
 \EN&=100\frac{A_\Delta}{N_e},\qquad
 \ER=100\frac{A_\Delta}
 {\max(\langle|\Delta D|\rangle_g,\epsilon_g)} .
 \label{eq:density}
\end{align}
The floor $\epsilon_g$ protects a vanishing denominator. The last
two errors share a numerator. A small fraction of all valence electrons
can still be a sizable fraction of the rearranged charge.

We average absolute force and stress errors over components within
each frame and then over frames. Energy uses the force-consistent VASP
free energy (\texttt{TOTEN}). Energy and DOS errors are normalized per
atom. Each paired force error compares the predicted and DFT changes
$\Delta\mathbf F$. For each of the nine optical displacement pairs
the finite-amplitude secant is
\begin{equation}
 k_{\rm sec}=-\frac{u^\top\Delta\mathbf F}{u^\top u}.
 \label{eq:secant}
\end{equation}
We report the mean absolute difference between the two secants. This
projection uses the full minimum-image displacement, without mass
weighting.

\begin{figure}[!t]
\centering
\includegraphics[width=8.60cm]{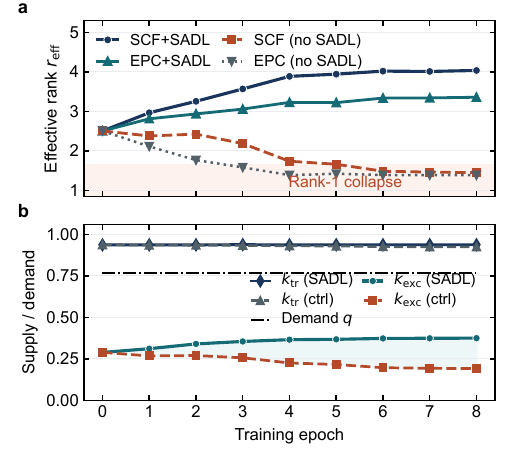}
\caption{\label{fig:sadl}Polar susceptibility rank recovery and supply--demand geometry during joint training.
(a)~Pair-averaged effective rank $\mathrm{erank}_{\mathrm{pol}}$ of the $1o$ polar response across training epochs $0\text{--}8$ for matched variational SCF and finite-depth EPC runs. Without SADL the ranks approach unity ($1.451$ and $1.386$), whereas PxD-SADL lifts $\mathrm{erank}_{\mathrm{pol}}$ to $4.038$ and $3.360$, respectively.
(b)~Normalized Cholesky excitation ($k_{\mathrm{exc}}$), Landauer--CCA transmission ($k_{\mathrm{tr}}$), and endpoint target demand ($q$) for the SCF pair. Transmission remains high while excitation separates cleanly under the one-sided supply--demand gate.}
\end{figure}

\paragraph{What changes when the electrons relax?}

Table~\ref{tab:hyd} and Fig.~\ref{fig:hyd} compare five evaluations.
The historical v0.1.0 PxD-EPC checkpoint predates changes to screening
and training. Its comparison with later generations combines multiple
changes. A more direct intervention uses the same SCF weights twice,
setting $x=0$ at both endpoints of every pair or solving for $x_*$ at
both. Even with zero iterations the trial map follows the geometry.
The intervention therefore removes precisely the variational correction
and the change in readouts induced by this correction.

The main effect is on the grid. Relaxation reduces $\Er$ from
$2.1044\%$ to $0.5510\%$ of the valence count.
The absolute paired error falls from $0.6093\%$ to $0.2931\%$ of
$N_e$, while the error relative to the redistributed density remains
$15.85\%$. The energy error falls from $3.613$ to
$2.433$~meV/atom and the stress error from $0.5926$ to
$0.4130$~GPa. The variational principle bounds the model
energy at fixed geometry. The improvement in agreement with DFT is
an empirical finding.

The mean force error changes from $18.25$ to $18.16~\mf$. It falls from $18.11$
to $17.72~\mf$ in \hs{} and from $15.59$ to $15.44~\mf$ in \ca{},
but rises from $21.05$ to $21.32~\mf$ in \la{}. The optical secant
error increases from $0.2933$ to $0.2999~\ks$. Averaging the absolute
errors of Eq.~\eqref{eq:secant} within each family reveals why.
The error decreases from $0.2166$ to $0.2043~\ks$ in \hs{} and
from $0.2061$ to $0.1994~\ks$ in \ca{}. In \la{} the frozen secants
already lie below DFT at every pressure. Relaxation lowers them further,
raising the error from $0.4573$ to $0.4958~\ks$. Equation~\eqref{eq:soft}
compares local derivatives at the same stationary state. It imposes
no ordering on errors of finite secants measured on two distinct
energy surfaces.

As a check on the role of training, we repeat the inference intervention
on the SCF checkpoint trained without SADL. Here $\Er$ falls from
$1.9342\%$ to $0.5494\%$ and the force error from $18.20$ to
$18.13~\mf$. The large density change and small force change thus
persist when the training penalty is absent.

\subsection{Polar response with and without SADL}

Figure~\ref{fig:sadl} compares training with and without PxD-SADL
within each architecture. Without the penalty, the polar effective
rank at epoch 8 is $1.386$ for the contemporary EPC control and
$1.451$ for SCF. With the penalty it reaches $3.360$ and $4.038$,
respectively. The $1.386$ result belongs
to a matched retraining run, separate from the historical checkpoint
in Table~\ref{tab:hyd}.

The scores identify which part of the loss responds. Without SADL the
mean SCF transmission is $0.9246$, well above mean demand $0.7686$,
yet excitation is only $0.1913$. A narrow force and displacement
target can be highly correlated with a small set of nearly redundant
features. With SADL, transmission reaches $0.9380$ and excitation
rises to $0.3749$. Thus excitation limits supply in both runs.
The penalty alleviates the concentration of spectral weight even
though mean supply remains below demand. A spectrum concentrated in one direction can still have full
algebraic rank.

The rank change is larger than the changes in most observable errors.
For the matched EPC runs, force error goes from $19.14$ to
$19.08~\mf$ and $\Er$ from $0.6060\%$ to $0.6028\%$.
For converged SCF, the corresponding changes are $18.13$ to
$18.16~\mf$ and $0.5494\%$ to $0.5510\%$. With SADL, SCF improves
the optical secant and $\EN$ errors, while energy, stress, and
$\ER$ errors increase slightly. The main evidence for SADL is the
recovery of diverse polar responses at comparable predictive accuracy.
The data do not establish statistical equivalence or a uniform
reduction in errors.

\subsection{Fixed-density bands of deformed hydrides}\label{sec:nscf}

Does a smaller integrated density error improve band energies near
the Fermi surface? We use five deformed structures from the same
within-group validation set. Optical displacements sample all three
hydride families. The additional rattled structures sample \hs{}
and \ca{}. At each geometry we put the pseudo-valence density
$\rho_{\rm SAD}+d$ on the reference FFT grid. We keep the PAW
one-center augmentation occupancies from the reference calculation
and use the fixed-density VASP protocol (\texttt{ICHARG=11}) of
\citet{Bridge}. This isolates the contribution of the grid to the
non-self-consistent (NSCF) eigenvalues. It also means that the
experiment still requires reference PAW information.

On identical high-symmetry paths we compare the converged VASP
reference with the relaxed and frozen densities of the same
\path{PxD-SCF-Hyd81-SADL.pt} checkpoint. Each relaxed prediction
uses three PR$+$ iterations. For each crystal the reference
eigenvalues define the states in the window. We first average the
absolute eigenvalue differences over those states, then give each
crystal equal weight. A second comparison subtracts the signed
mean offset separately for each crystal and window before taking
absolute values.

\begin{table*}[t]
\caption{\label{tab:nscf}VASP NSCF band errors on the five deformed
validation crystals. The near-Fermi window is $[-4.0,+2.25]$~eV
relative to $E_F^{\rm DFT}$. The state count refers to that window.
The three density errors refer to the atomic superposition, frozen
trial and converged model, in order. The final columns give MAEs in
meV, with offset-corrected values in parentheses. The archive gives
no aggregate aligned frozen error for the tighter window.}
\centering
\small
\begin{tabular*}{\textwidth}{@{\extracolsep{\fill}}llrcrr@{}}
\toprule
Crystal & Distortion & States & $\Er$ (\%) & Relaxed (aligned) & Frozen (aligned)\\
\midrule
\hs{} 175~GPa & Optical & 348 & $9.9895 / 2.4036 / 0.5555$ & $5.25$ ($5.01$) & $39.95$ ($25.18$)\\
\hs{} 175~GPa & Rattle  & 355 & $9.6955 / 2.3571 / 0.5309$ & $2.84$ ($2.72$) & $43.37$ ($19.61$)\\
\ca{} 185~GPa & Optical & 688 & $7.8379 / 1.6336 / 0.4923$ & $11.08$ ($6.71$) & $68.46$ ($33.02$)\\
\ca{} 185~GPa & Rattle  & 680 & $7.9854 / 1.6683 / 0.4962$ & $10.94$ ($8.43$) & $65.78$ ($10.44$)\\
\la{} 195~GPa & Optical & 420 & $8.0051 / 2.3008 / 0.5616$ & $10.09$ ($6.54$) & $42.12$ ($23.74$)\\
\midrule
Mean & Near $E_F$ & --- & $8.70 / 2.07 / 0.53$ & $\mathbf{8.04}$ ($5.88$) & $51.94$ ($22.40$)\\
Mean & $\pm1.5$~eV & --- & --- & $\mathbf{8.53}$ ($5.59$) & $54.74$ (---)\\
\bottomrule
\end{tabular*}
\end{table*}

\begin{figure*}[!t]
\centering
\includegraphics[width=17.78cm]{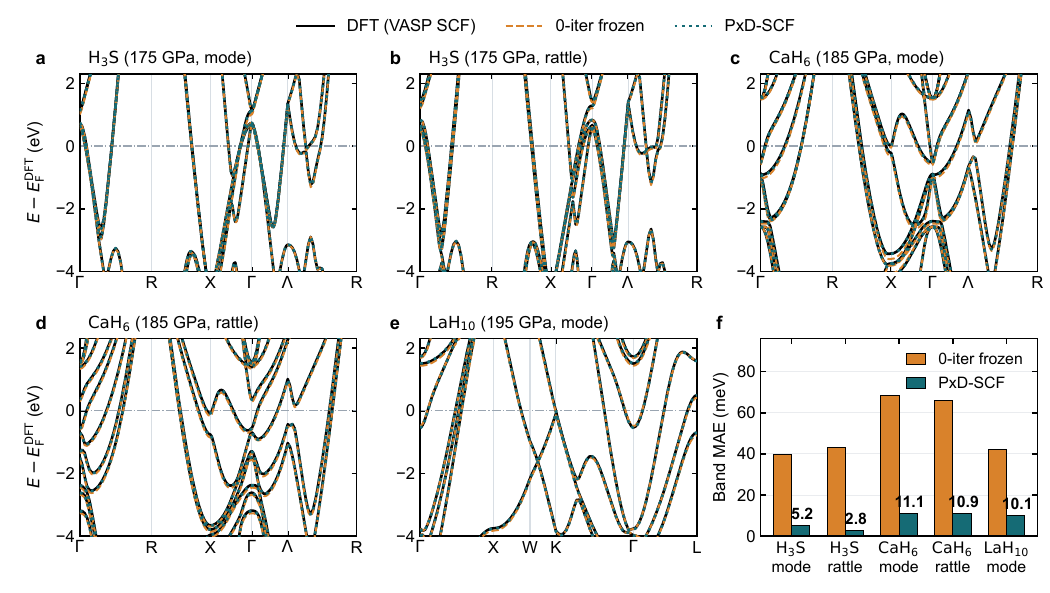}
\caption{\label{fig:nscf}Fixed-density Kohn--Sham bands on five deformed
validation crystals along standard high-symmetry paths
($\Gamma\text{--}R\text{--}X\text{--}\Gamma\text{--}\Lambda\text{--}R$ in the
conventional cubic cells of \hs{} and \ca{}, and
$\Gamma\text{--}X\text{--}W\text{--}K\text{--}\Gamma\text{--}L$ in primitive fcc
\la{}). (a)--(e) Self-consistent DFT reference bands (black solid) and one-shot
VASP \texttt{ICHARG=11} NSCF bands driven by zero-iteration frozen-trial
densities (\texttt{frozen\_trial}, orange dashed) or variationally relaxed
\texttt{PxD-SCF} densities (teal dotted). Energies are referenced to
$E_F^{\rm DFT}$ with shared PAW one-center occupancies. (f) Near-Fermi
($[-4.0,+2.25]$~eV relative to $E_F^{\rm DFT}$, matching Table~\ref{tab:nscf})
raw and mean-shift-aligned band MAEs across all five
deformed crystals, averaging $8.04$~meV ($5.88$~meV aligned) for
\texttt{PxD-SCF} versus $51.94$~meV ($22.40$~meV aligned) for frozen trial
multipoles.}
\end{figure*}

The relaxed densities reduce the mean $\Er$ from $2.07\%$ to
$0.53\%$ on this subset. Every crystal shows lower raw band MAE
after relaxation (Fig.~\ref{fig:nscf}). A common energy shift
accounts for part of the improvement. For example, subtracting
the offset for rattled \ca{} reduces the frozen error from
$65.78$ to $10.44$~meV. Even after alignment the five-crystal
mean falls from $22.40$ to $5.88$~meV upon relaxation
(Table~\ref{tab:nscf}). In the tighter window, the unaligned mean
falls from $54.74$ to $8.53$~meV. Thus the effect extends to
relative band energies in the presence of fixed augmentation data.

\subsection{Discussion: Dynamic electro-atomic descriptors and scope}\label{sec:discussion}

The hydride ablations isolate why upgrading static structural descriptors to
variationally self-consistent electro-atomic descriptors changes the fidelity of
electronic observables under deformation. Holding the trained weights strictly
fixed and disabling test-time multipole relaxation (\texttt{frozen\_trial})
barely alters the within-group force error ($18.25$ vs.\ $18.16~\mf$), because
the pretrained equivariant backbone already captures most of the restoring
force near equilibrium. Yet the same intervention degrades the deformation
charge density by nearly a factor of four ($2.1044\%$ vs.\ $0.5510\%$ of the
valence charge) and inflates the fixed-density VASP non-self-consistent
near-Fermi band error across the five deformed crystals by $6.5\times$
($51.94$ vs.\ $8.04$~meV raw; $22.40$ vs.\ $5.88$~meV aligned). Under strong
strain or optical phonon distortion, accurate band dispersion requires the
nonlocal, self-consistent rearrangement of valence charge across bonds---precisely
what test-time minimization of $\Et(\RR,\cc)$ supplies. Independently, disabling \texttt{PxD-SADL} during training allows the polar
susceptibility spectrum to collapse toward a nearly rank-one response (polar
$r_{\rm eff}$ falling from $4.038$ to $1.451$; Table~\ref{tab:hyd} and
Fig.~\ref{fig:sadl}) while scalar force and density errors remain almost unchanged.
A conventional force-only benchmark would be blind to both failure modes.
Conversely, the \la{} finite-displacement secants caution that superior
charge-density accuracy does not automatically guarantee superior vibrational
secants, since forces probe energy derivatives whereas $\Er$ integrates
real-space amplitude errors.

Strict convexity is a deliberate architectural choice with clear physical
trade-offs: it guarantees a unique stationary electronic state at every nuclear
geometry (without implying convexity in nuclear coordinates, so lattice
instabilities remain fully accessible), at the cost of excluding competing
electronic minima at fixed geometry and omitting explicit spin-density
channels. More broadly, our fixed-weight ablation clarifies the division of
labor between the interatomic potential backbone and the real-space density
readout. A strong force-trained backbone is indispensable because it implicitly
supplies the short-range quantum kinetic energy and Pauli repulsion that govern
over $99\%$ of the restoring force ($18.25$ vs.\ $18.16~\mf$). By contrast, a
separate neural density decoder such as EdenGNN is convenience rather than
necessity: while the neutral moment projection \texttt{q - q.mean()} does not
by itself enforce an electron-count sum rule on a neural-decoded grid,
replacing the neural decoder with an explicit linear expansion of $\cc_*(\RR)$
onto physical radial--spherical-harmonic atomic basis shells (as prototyped in
our native FP64 multipole decoder, Appendix~\ref{app:training}, and realized
across $79$ elements in Section~\ref{sec:ch3b_v21}) locks in exact grid charge
conservation by construction and eliminates neural-decoder distribution shift
on unseen elements.

A uniform electric field provides a direct extension. For a chosen
polarization branch with dipole $\mathbf p=\mathbf p^0_{\rm cell}+Jx$,
adding $-\mathbf E_{\rm ext}\cdot\mathbf p$ shifts the drive by
$J^\top\mathbf E_{\rm ext}$ and preserves the electronic Hessian at
fixed $x$. Evaluated at the zero-field minimum, the intrinsic
clamped-ion dipole response is $J\HH^{-1}J^\top$. Mixed position and
field derivatives yield Born effective charges $\mathbf Z^*$, and the
field response contributes to $\boldsymbol{\varepsilon}_\infty$
\cite{Gonze1997}. The software supports these derivatives and optional
background terms. Their accuracy requires insulating reference systems,
a consistent polarization branch, and separate DFPT validation.
Metallic hydride data cannot establish that accuracy. Constant-potential
electrochemistry would additionally require variable electrode charges,
a reservoir work term, and appropriate electrostatic boundary conditions
\cite{Siepmann1995}.

Finally, we distinguish the scope of our grid-level electronic archive from the
transferability of the aligned world model. Because \texttt{PxD-SCF-v1}
operates as a variational alignment layer atop periodic-table-pretrained
backbone, bridge, and readout weights (regularized against parameter drift
during the eight-epoch fit; Appendix~\ref{app:training}), the $81$ megabar
hydride frames calibrate the self-consistent multipole relaxation operator
rather than teaching interatomic bonding from scratch---explaining why the
frozen \texttt{Hyd81} checkpoint transfers zero-shot to ambient covalent and
polar crystals in Section~\ref{sec:ch4_md} and to laser-excited fcc Al in
Section~\ref{sec:ch5_ttm}. Nevertheless, direct full-grid \texttt{CHGCAR} and
fixed-density band validations here span three hydride families at a single
seed (\texttt{seed=42}) with shared equilibrium references, and $r_{\rm eff}$
depends on the chosen feature normalization. Extending explicit grid-density,
band-structure, and DFPT response audits to held-out chemical families across
the periodic table is addressed directly in Section~\ref{sec:ch3b_v21} below.

\section{Periodic-Table Physical-Basis Charge Reconstruction and Band-Free Superconductivity}\label{sec:ch4_density_sc}

Sections~\ref{sec:methods} and \ref{sec:results} demonstrated that test-time variational multipole relaxation cuts hydride deformation-density errors nearly fourfold, yet relied on a separately pretrained neural density decoder (\texttt{EdenGNN}, $2.07\times 10^6$ parameters) and a hydride-only benchmark. Here we show that a separate neural density model is unnecessary: a frozen foundation interatomic potential paired with a lightweight variational latent-SCF loop and a \emph{zero-parameter} analytical physical-basis projector reconstructs full three-dimensional valence charge densities across the periodic table with higher accuracy and stronger generalization (Sec.~\ref{sec:ch3b_v21}), and directly unlocks a band-free, zero-probe real-space electron--phonon coupling (EPC) engine that evaluates $112$ light-element, high-symmetry prototypes preselected from the $554{,}054$-entry GNoME catalog at ambient pressure in $22.9$~min and guides Van Hove electron doping to $\sim 49$--$51$~K at $0$~GPa (Sec.~\ref{sec:ch3b_supercond}).

\subsection{Higher Accuracy and Periodic-Table Generalization via Zero-Parameter Analytical Physical-Basis Projection (\texttt{PxD-World v2.1})}\label{sec:ch3b_v21}

\subsubsection{Introduction}

By the Hohenberg--Kohn theorem, the ground-state three-dimensional valence
charge density $\rho(\mathbf{r})$ is the foundational observable of condensed
matter---encoding covalent bond order, charge transfer, internal electric
fields, X-ray structure factors, and the Kohn--Sham effective potential from
which band structures and linear-response couplings derive. Yet predicting
deformed-crystal charge densities accurately across the periodic table has
remained caught between two long-standing bottlenecks. Conventional Kohn--Sham
DFT solves self-consistent eigenvalue equations whose $\mathcal{O}(N_e^3)$ cost
precludes rapid screening or million-atom response evaluation, whereas classical
orbital-free DFT historically stalled on transition metals and directional
covalent bonds due to the unknown non-interacting kinetic-energy functional
$T_s[\rho]$. Modern equivariant neural density predictors such as
\texttt{EdenGNN}~\cite{Eden} bypass Kohn--Sham diagonalization by mapping
crystal structures directly onto real-space grids, yet require millions of
voxel-supervised decoder parameters ($2.07\times 10^6$ in \texttt{EdenGNN}),
enforce no analytical charge-neutrality sum rule, and suffer pronounced
distribution shift on perturbed crystals across diverse $s/p/d/f$ chemistry.
Although Sections~\ref{sec:methods} and \ref{sec:results} established that
test-time variational multipole relaxation cuts megabar hydride
deformation-density errors nearly fourfold and lowers fixed-density near-Fermi
band errors from $51.94$ to $8.04$~meV, those benchmarks still relied on
\texttt{EdenGNN}'s pretrained neural decoder and covered only three hydride
families---leaving open both periodic-table universality and whether a separate
neural density model is fundamentally needed at all.

\begin{figure*}[t]
\centering
\includegraphics[width=17.78cm]{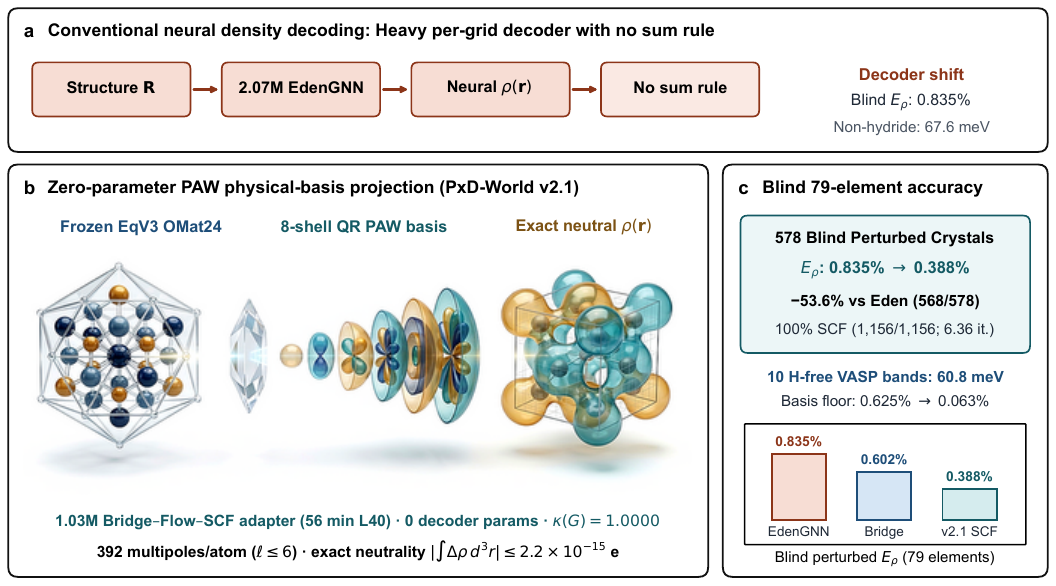}
\caption{\label{fig:ch3b_concept}\textbf{Eliminating the neural density decoder via zero-parameter analytical PAW physical-basis projection (\texttt{PxD-World v2.1}).}
(a)~Conventional neural density decoding relies on a heavy $2.07\times 10^6$-parameter \texttt{EdenGNN} decoder that lacks an exact grid charge sum rule and suffers decoder shift on blind perturbed crystals ($0.835\%$ $E_\rho$, $67.6$~meV aligned non-hydride band MAE).
(b)~In \texttt{PxD-World v2.1}, frozen \texttt{EquiformerV3 OMat24} representations ($0$ trainable parameters) feed a lightweight $1.03\times 10^6$-parameter Bridge--Flow--SCF adapter (trained in $56.3$~min on one NVIDIA L40) that outputs $392$ multipole coefficients per atom ($\ell\le 6$) into a zero-parameter QR-orthonormalized $8$-shell PAW physical basis ($\kappa_{\max}=1.0000$), projecting directly to an exact charge-neutral 3D valence density ($|\int\Delta\rho\,d^3r|\le \sciv{2.22}{-15}$~e).
(c)~Blind periodic-table payoff across $578$ perturbed crystals ($79$ elements): $E_\rho$ drops from $0.835\%$ (\texttt{EdenGNN}) and $0.602\%$ (\texttt{PxD-Bridge DFT-1616}) to $0.388\%$ ($568/578$ wins vs.\ \texttt{EdenGNN}, $100\%$ SCF convergence across $1{,}156$ grids), while aligned VASP \texttt{ICHARG=11} band MAE on $10$ strictly H-free non-hydride crystals improves to $60.8\text{--}63.5$~meV.}
\end{figure*}

From first-principles electronic-structure physics, the roles of the two halves
of the architecture are asymmetric. A strong foundation interatomic potential
such as \texttt{EquiformerV3} trained on \texttt{OMat24}~\cite{BarrosoLuque2024,EqV3}
is difficult to replace because it implicitly encodes the non-interacting
kinetic energy functional $T_s[\rho]$ and short-range Pauli repulsion---the
exact bottleneck that historically limited orbital-free DFT for covalent bonds
and transition metals. Indeed, our fixed-weight hydride ablation
(Table~\ref{tab:hyd}) showed that disabling test-time SCF relaxation barely
alters equilibrium restoring forces ($18.25$ vs.\ $18.16~\mf$), confirming that
the pretrained backbone already carries the overwhelming majority of short-range
mechanical forces while variational SCF governs nonlocal charge redistribution.
Conversely, decoding a smooth valence deformation density $\Delta\rho(\mathbf r)$
from atom-centered $O(3)$ multipoles is a purely linear physical projection: in
\texttt{PxD-World v2.1}, we replace the entire $2.07\times 10^6$-parameter
neural density decoder with a \emph{zero-parameter} analytical physical-basis
projector constructed by weighted QR orthonormalization of compact, PAW-scaled
radial shells (Fig.~\ref{fig:ch3b_concept}).

With both the \texttt{EquiformerV3 OMat24} backbone ($0$ trainable parameters)
and the analytical density decoder ($0$ trainable parameters) fixed, training
only a lightweight $1.03\times 10^6$-parameter adapter (dual-parity bridge,
single-step flow, multipole head, and variational SCF layer) on the $1{,}616$-crystal
\texttt{DFT-1616} dataset ($87$ elements) takes $56.31$~min on a single NVIDIA
L40 GPU. Evaluated strictly blind across $578$ reference and $578$ perturbed
crystals spanning $79$ elements, \texttt{PxD-World v2.1} reduces the mean
perturbed valence-density error to $0.3877\%$---$53.58\%$ lower than
\texttt{EdenGNN} (winning on $568/578$ crystals) and $35.59\%$ lower than
neural-decoder \texttt{PxD-Bridge DFT-1616} (winning on $566/578$ crystals)---%
while guaranteeing exact analytical charge neutrality
($|\sum_i q_i|\le \sciv{2.22}{-15}$~e), $100\%$ SCF convergence across all
$1{,}156$ blind grids, and lower aligned VASP \texttt{ICHARG=11} band errors
than both neural baselines on ten strictly H-free non-hydride crystals.

\subsubsection{Model and Methods}

\begin{figure*}[t]
\centering
\includegraphics[width=17.78cm]{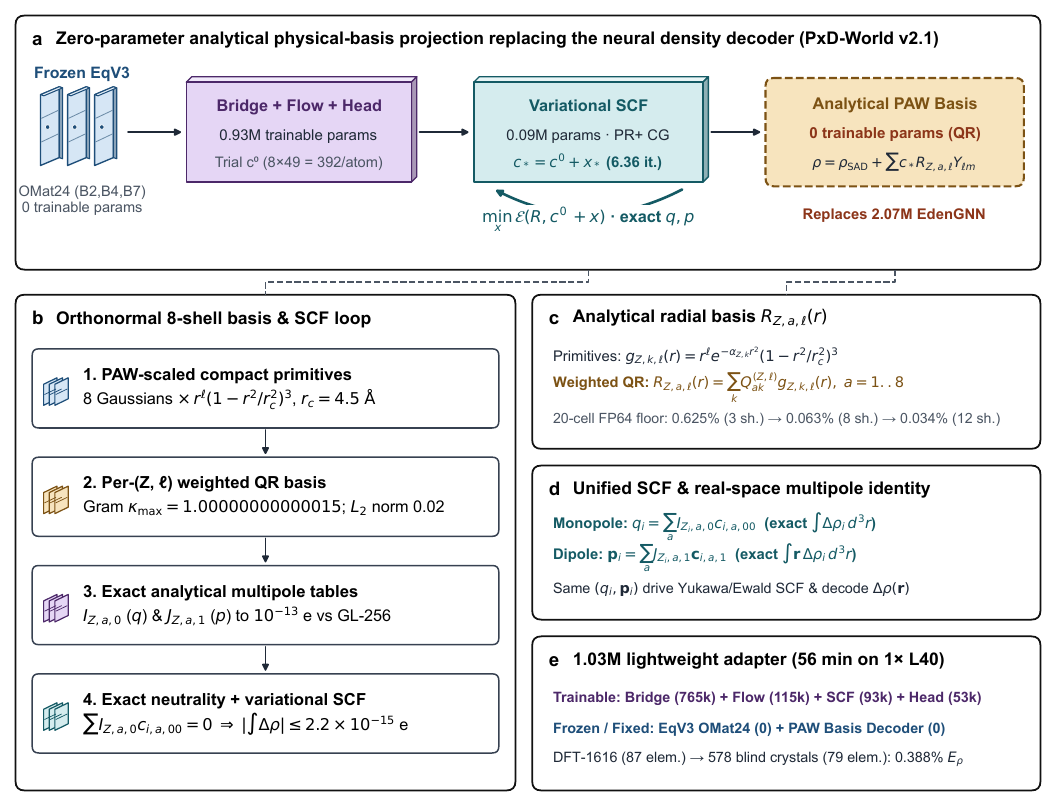}
\caption{\label{fig:ch3b_arch}\textbf{Mechanism of \texttt{PxD-World v2.1} combining a frozen foundation backbone, a lightweight variational SCF adapter, and a zero-parameter analytical PAW physical basis.}
(a)~End-to-end dataflow: frozen \texttt{EquiformerV3 OMat24} features at depths $2$, $4$, and $7$ enter a $0.93\times 10^6$-parameter Bridge--Flow--Head module producing $392$ trial multipole coefficients per atom ($8$ shells $\times$ $49$ solid harmonics), which are relaxed by a $0.09\times 10^6$-parameter variational SCF layer (explicit downward PR$+$ CG return arc, mean $6.36$ iterations) before linear projection onto the zero-parameter QR-orthonormalized PAW basis.
(b)~Four-stage analytical basis construction and neutrality-constrained variational SCF pipeline.
(c)~Compact $C^2$-tapered PAW-scaled primitives and per-$(Z,\ell)$ weighted QR orthonormalization.
(d)~Exact electrostatic identity linking the monopole $(q_i)$ and dipole $(\mathbf p_i)$ channels inside the Yukawa/Ewald SCF functional to the real-space integrals of $\Delta\rho(\mathbf r)$.
(e)~Parameter decomposition ($1{,}025{,}993$ trainable adapter parameters vs.\ $0$ backbone and $0$ decoder parameters; $56.31$~min training on one NVIDIA L40).}
\end{figure*}

\paragraph{Zero-parameter QR-orthonormalized PAW physical basis.}
Figure~\ref{fig:ch3b_arch} illustrates the \texttt{PxD-World v2.1} architecture.
For each atomic species $Z$ and angular momentum $\ell\in\{0,\dots,6\}$, we
construct $n_s$ nested PAW-scaled Gaussian radial primitives on $[0,r_c]$ with
$r_c=4.5~\text{\AA}$,
\begin{equation}
 g_{Z,k,\ell}(r) = r^\ell \exp\!\left(-\alpha_{Z,k} r^2\right)
 \left(1 - \frac{r^2}{r_c^2}\right)^3,
 \qquad k=1,\dots,n_s ,
 \label{eq:ch3b_prim}
\end{equation}
where the exponents $\alpha_{Z,k}$ are anchored to the VASP PAW \texttt{POTCAR}
atomic pseudo-valence radial scale (with a zero-parameter analytical
periodic-table fallback for $Z=1\text{--}118$ when \texttt{POTCAR} tables are
absent) and the cubic envelope $(1-r^2/r_c^2)^3$ guarantees $C^2$ smoothness at
the cutoff $r_c$. Weighted QR orthonormalization is applied independently for
each $(Z,\ell)$ channel with respect to the spherical volume measure
$r^2\,dr$,
\begin{equation}
 R_{Z,a,\ell}(r) = \sum_{k=1}^{n_s} Q_{ak}^{(Z,\ell)}\,g_{Z,k,\ell}(r),
 \qquad a=1,\dots,n_s ,
 \label{eq:ch3b_qr}
\end{equation}
scaled to a common radial $L_2$ norm of $0.02$. Across all $119$ species table
rows (an index-$0$ zero-padding row plus $Z=1\text{--}118$) and all seven angular degrees, the resulting single-center radial Gram
matrix achieves a maximum condition number of $\kappa_{\max} = 1.000000000000148$.

Given atom-centered multipole coefficients $c_{i,a,\ell m}$, the real-space
valence deformation density is reconstructed purely linearly with zero
trainable parameters,
\begin{equation}
 \widehat{\rho}(\mathbf r) = \rho_{\rm SAD}(\mathbf r)
 + \sum_{i,\mathbf T}\sum_{a=1}^{n_s}\sum_{\ell=0}^{6}\sum_{m=-\ell}^{\ell}
 c_{i,a,\ell m}\,R_{Z_i,a,\ell}(r_{i\mathbf T})\,
 Y_{\ell m}(\hat{\mathbf r}_{i\mathbf T}) .
 \label{eq:ch3b_field}
\end{equation}
Because the primitives in Eq.~\eqref{eq:ch3b_prim} admit closed-form beta and
confluent hypergeometric radial integrals, transforming those integrals by the
same QR matrix $Q^{(Z,\ell)}$ yields exact analytical monopole and Cartesian
dipole tables $I_{Z,a,0}$ and $J_{Z,a,1}$, verified against $256$-point
Gauss--Legendre quadrature to maximum discrepancies of $\sciv{1.09}{-13}$~e and
$\sciv{4.89}{-14}$~e$\cdot$\AA, respectively.

\paragraph{Exact neutrality and unified SCF electrostatic binding.}
For every site $i$, the analytical multipole integrals define the exact real-space
monopole charge and dipole moment of the decoded deformation density,
\begin{equation}
 q_i = \sum_{a=1}^{n_s} I_{Z_i,a,0}\,c_{i,a,00},
 \qquad
 \mathbf p_i = \sum_{a=1}^{n_s} J_{Z_i,a,1}\,\mathbf c_{i,a,1} .
 \label{eq:ch3b_qp}
\end{equation}
Enforcing the weighted linear projection
$\sum_{i,a} I_{Z_i,a,0}\,c_{i,a,00} = 0$ inside both the trial multipole state
and the variational SCF shift space guarantees $\int_\Omega \Delta\rho(\mathbf r)\,d^3r = 0$
analytically, closing the gap noted in Section~\ref{sec:discussion} where a
separate neural grid decoder did not inherit the multipole sum rule. Moreover,
the exact same $(q_i,\mathbf p_i)$ enter the Yukawa/Ewald electrostatic terms of
the strictly convex SCF energy $\mathcal E(\RR,\cc)$ (Section~\ref{sec:scf}),
ensuring zero electrostatic drift between the latent variational solver and the
decoded 3D grid.

\paragraph{Adapter architecture and \texttt{DFT-1616} training protocol.}
Frozen dual-parity features from \texttt{EquiformerV3 OMat24} at depths $2$, $4$,
and $7$ (cached over $1{,}616$ structures containing $24{,}468$ atoms across $87$
elements: $1{,}544$ bulk crystals, $40$ W-rich structures, and $32$
low-dimensional systems) feed a dual-parity bridge ($764{,}656$ parameters,
warm-started from the upstream \texttt{DFT-1616} bridge state), a single-step
$32$-channel equivariant flow ($115{,}201$ parameters), a species-conditioned
multipole head ($52{,}864$ parameters predicting $8\times 49=392$ coefficients
per atom without seeing probe coordinates), and the variational SCF layer
($93{,}272$ parameters, width $96$, initial drive scale $0.01$, minimum hardness
$\eta_{\min}=3.0$, solver caps $100$ SCF and $160$ adjoint iterations)---totaling
$1{,}025{,}993$ trainable parameters. Training runs for $56$ cosine-scheduled
epochs (batch size $8$, $512$ uniform $+$ $512$ importance probes per cell,
holding out $2\%$ of each grid up to $2{,}048$ probes for validation) with a
composite loss combining converged $L_1$ density error, RMSE (weight $0.12$),
mean residual ($0.05$), trial $L_1$ ($0.20$), and flow regularization. Total
wall-clock training time on a single NVIDIA L40 GPU (Appendix~\ref{app:archives}) is
$3378.3$~s ($56.31$~min), reaching a minimum held-out uniform error of
$0.2228\%$ at epoch $56$.

\subsubsection{Results}

\begin{figure*}[t]
\centering
\includegraphics[width=17.78cm]{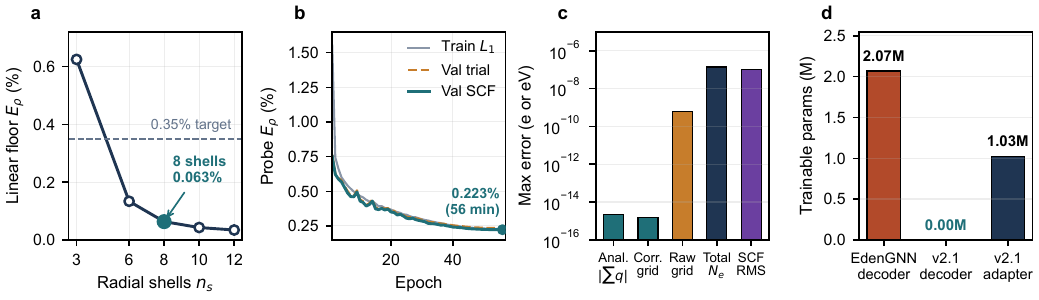}
\caption{\label{fig:ch3b_basis}\textbf{Basis expressivity, training dynamics, exact neutrality, and parameter efficiency of \texttt{PxD-World v2.1}.}
(a)~20-cell FP64 neutrality-constrained linear projection floor $E_\rho$ vs.\ radial shell count $n_s$, dropping $10\times$ from $0.625\%$ ($3$ shells) to $0.063\%$ at the selected $n_s=8$.
(b)~56-epoch \texttt{DFT-1616} training $L_1$ and held-out uniform probe validation curves ($0.223\%$ best validation error in $56.3$~min on one NVIDIA L40).
(c)~Maximum charge-neutrality and SCF stationarity residuals across all $1{,}156$ blind grids: analytical $|\sum_i q_i|\le \sciv{2.22}{-15}$~e, corrected grid $|\int\Delta\rho|\le \sciv{1.47}{-15}$~e, raw grid quadrature $\le \sciv{5.96}{-10}$~e, total electron count (including FP32 $\rho_{\rm SAD}$) $\le \sciv{1.38}{-7}$~e, and SCF RMS residual $\le \sciv{9.99}{-8}$~eV.
(d)~Trainable parameter comparison showing complete elimination of the $2.07\times 10^6$-parameter \texttt{EdenGNN} neural decoder.}
\end{figure*}

\paragraph{Linear basis expressivity audit.}
Before training any model, we measured the linear expressivity ceiling of the
analytical radial basis in FP64 across the full periodic FFT grids of $20$
small \texttt{DFT-1616} crystals ($1\text{--}6$ sites, spanning BN, GaSb, CoN,
AgO, AlOTa, MoW, Pu, and Hg; $38.38$~s on GPU) by solving ridge-regularized
($10^{-11}$) neutrality-constrained least squares. As summarized in
Table~\ref{tab:ch3b_audit} and Fig.~\ref{fig:ch3b_basis}(a), expanding from the
$3$-shell \texttt{v2.0} baseline ($0.6246\%$ neutral $E_\rho$) to $6$ shells
cuts the linear floor to $0.1334\%$, and $8$ orthonormalized shells lowers it by
an order of magnitude to $0.0628\%$ ($0.00995$ relative $L_2$)---far below the
$0.35\%$ target while keeping the per-atom representation compact ($392$
coefficients). All subsequent \texttt{v2.1} benchmarks therefore lock $n_s=8$.

\begin{table}[t]
\caption{\label{tab:ch3b_audit}FP64 linear expressivity audit across $20$ full-grid
\texttt{DFT-1616} crystals versus radial shell count $n_s$. Three shells use the
$4.0~\text{\AA}$ \texttt{v2.0} basis; $6\text{--}12$ shells use the
$4.5~\text{\AA}$ QR-orthonormalized PAW basis (selected $n_s=8$ in bold).}
\centering
\footnotesize
\setlength{\tabcolsep}{3pt}
\begin{tabular*}{\columnwidth}{@{\extracolsep{\fill}}rrrr@{}}
\toprule
Shells $n_s$ & Free $E_\rho$ (\%) & Neutral $E_\rho$ (\%) & Relative $L_2$\\
\midrule
3  & 0.6262 & 0.6246 & 0.1123\\
6  & 0.1334 & 0.1334 & 0.0229\\
\textbf{8}  & \textbf{0.0628} & \textbf{0.0628} & \textbf{0.0100}\\
10 & 0.0425 & 0.0425 & 0.0072\\
12 & 0.0339 & 0.0339 & 0.0056\\
\bottomrule
\end{tabular*}
\end{table}

\begin{figure*}[t]
\centering
\includegraphics[width=17.78cm]{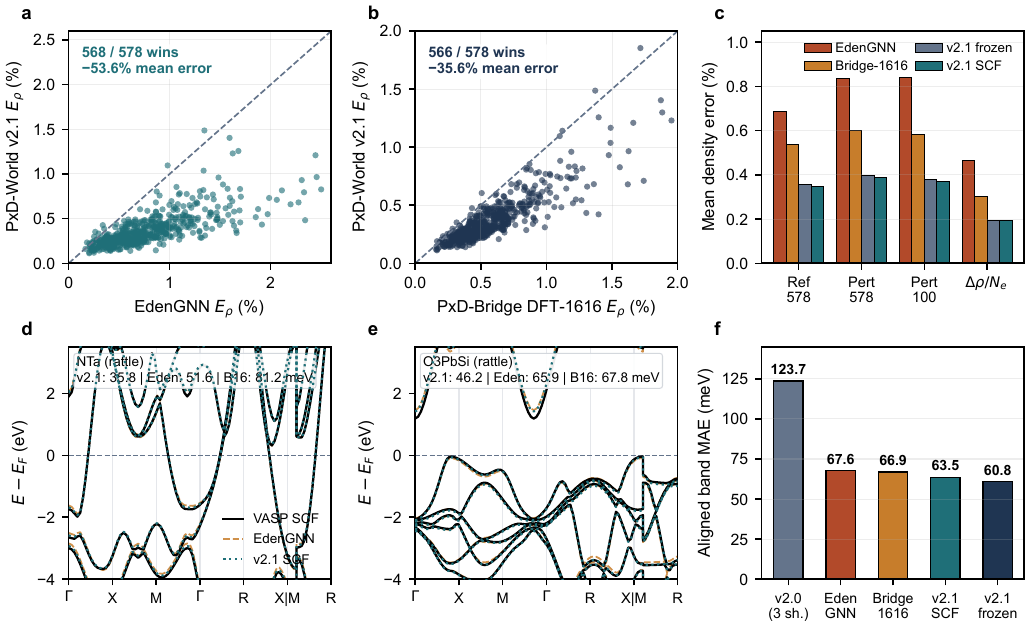}
\caption{\label{fig:ch3b_blind}\textbf{Blind periodic-table density generalization ($578$ crystals, $79$ elements) and H-free VASP \texttt{ICHARG=11} band verification.}
(a)--(b)~Per-crystal perturbed $E_\rho$ scatter plots for converged \texttt{PxD-World v2.1} versus \texttt{EdenGNN} ($568/578$ wins, $-53.6\%$ mean error) and neural-decoder \texttt{PxD-Bridge DFT-1616} ($566/578$ wins, $-35.6\%$ mean error).
(c)~Mean density error comparison across Ref 578, Pert 578, Pert 100, and paired redistribution $\Delta\rho/N_e$.
(d)--(e)~Representative aligned VASP \texttt{ICHARG=11} Kohn--Sham bands along high-symmetry paths ($\Gamma\text{--}X\text{--}M\text{--}\Gamma\text{--}R\text{--}X|M\text{--}R$) for rattled metallic \texttt{NTa} (\texttt{mp-1009831}, aligned MAE $35.8$~meV vs.\ $51.6$~meV \texttt{EdenGNN} and $81.2$~meV \texttt{Bridge-1616}) and rattled semiconducting $\mathrm{O_3PbSi}$ (\texttt{mp-978489}, $46.2$~meV vs.\ $65.9$ and $67.8$~meV).
(f)~Ten-crystal mean aligned band MAE across all five models under identical \texttt{ICHARG=12} atomic PAW occupancies.}
\end{figure*}

\paragraph{Blind periodic-table density benchmark ($578$ pairs, $79$ elements).}
Table~\ref{tab:ch3b_bench} and Fig.~\ref{fig:ch3b_blind}(a)--(c) evaluate
\texttt{PxD-World v2.1} strictly blind (zero shared material IDs with
\texttt{DFT-1616}) across $578$ equilibrium reference crystals and $578$
perturbed (strained or rattled) crystals spanning $79$ elements, plus the
$100$-crystal \texttt{Pert100} subset. Relative to the atomic superposition
baseline ($6.4227\%$ reference, $6.4399\%$ perturbed), converged
\texttt{PxD-World v2.1} achieves $0.3462\%$ mean $E_\rho$ on the $578$
references, $0.3877\%$ on the $578$ perturbed crystals, $0.1928\%$ on
perturbation-induced charge redistribution ($\Delta\rho/N_e$), and $0.3711\%$ on
\texttt{Pert100}. Across the $578$ blind perturbed crystals, this represents a
$53.58\%$ mean error reduction over \texttt{EdenGNN} ($0.8352\%$, winning on
$568/578$ crystals and $100/100$ \texttt{Pert100} cases) and a $35.59\%$
reduction over neural-decoder \texttt{PxD-Bridge DFT-1616} ($0.6019\%$, winning
on $566/578$ crystals and $99/100$ \texttt{Pert100} cases), while cutting the
$3$-shell \texttt{v2.0} error ($1.5617\%$) by $4.0\times$.

\begin{table*}[t]
\caption{\label{tab:ch3b_bench}Blind periodic-table valence-density accuracy
($578$ reference and $578$ perturbed crystals across $79$ elements, plus the
$100$-crystal \texttt{Pert100} subset) and VASP 6.3.2 \texttt{ICHARG=11}
near-Fermi band errors ($E\ge E_F-4$~eV, unified \texttt{ICHARG=12} atomic PAW
occupancies) on ten strictly H-free non-hydride crystals. Redistribution error
$\Delta\rho/N_e$ measures the paired perturbed-minus-reference density
difference as a percentage of valence electrons.}
\centering
\small
\setlength{\tabcolsep}{3pt}
\begin{tabular*}{\textwidth}{@{\extracolsep{\fill}}lrrrrrr@{}}
\toprule
Model & Ref 578 (\%) & Pert 578 (\%) & $\Delta\rho/N_e$ (\%) & Pert 100 (\%) & Raw band (meV) & Aligned band (meV)\\
\midrule
\texttt{EdenGNN} (2.07M neural decoder) & 0.6845 & 0.8352 & 0.4652 & 0.8417 & 116.07 & 67.57\\
\texttt{PxD-Bridge DFT-1616} (neural decoder) & 0.5370 & 0.6019 & 0.3002 & 0.5807 & \textbf{111.79} & 66.89\\
\texttt{PxD-World v2.0} (3-shell analytical) & 1.5031 & 1.5617 & 0.5009 & 1.5585 & 249.69 & 123.74\\
\texttt{PxD-World v2.1} (frozen trial, 0 iter.) & 0.3545 & 0.3953 & 0.1947 & 0.3774 & 121.40 & \textbf{60.75}\\
\textbf{\texttt{PxD-World v2.1} (SCF converged)} & \textbf{0.3462} & \textbf{0.3877} & \textbf{0.1928} & \textbf{0.3711} & 122.96 & \textbf{63.55}\\
\bottomrule
\end{tabular*}
\end{table*}

\paragraph{SCF convergence and exact charge conservation.}
Across all $1{,}156$ blind crystal solves ($578$ references $+$ $578$ perturbed),
variational SCF converged on $1{,}156/1{,}156$ ($100.0\%$) with zero FP64
retries, requiring a mean of $6.36$ iterations ($6.08$ reference, $6.63$
perturbed, maximum $13$; Table~\ref{tab:ch3b_diag}). At identical trained
weights, turning on variational SCF improved $E_\rho$ over the zero-iteration
frozen trial on $447/578$ perturbed crystals ($0.3953\% \to 0.3877\%$) and
$75/100$ \texttt{Pert100} cases. Native and accelerated batched field
evaluations agree to $\sciv{2.13}{-14}$~e/\AA$^3$, and tightening the SCF
tolerance to $10^{-11}$ on independent FP64 verification grids changes $E_\rho$
by at most $\sciv{1.98}{-8}$ percentage points. Maximum analytical neutrality
residuals stay below $\sciv{2.22}{-15}$~e across every grid
[Fig.~\ref{fig:ch3b_basis}(c)].

\begin{table*}[t]
\caption{\label{tab:ch3b_diag}Blind SCF convergence and charge-conservation
diagnostics for \texttt{PxD-World v2.1} across all $1{,}156$ grids of
\texttt{Bench578} and the $100$-crystal \texttt{Pert100} subset.}
\centering
\footnotesize
\setlength{\tabcolsep}{3pt}
\begin{tabular*}{\textwidth}{@{\extracolsep{\fill}}lrrrrrr@{}}
\toprule
Suite and mode & Converged & Mean iters & Max analytic (e) & Max raw grid (e) & Max corr.\ grid (e) & Max total $N_e$ err (e)\\
\midrule
\texttt{Bench578} ref (SCF) & 578/578 & 6.08 & $\sciv{2.00}{-15}$ & $\sciv{5.47}{-10}$ & $\sciv{1.24}{-15}$ & $\sciv{1.38}{-7}$\\
\texttt{Bench578} pert (SCF) & 578/578 & 6.63 & $\sciv{2.22}{-15}$ & $\sciv{5.96}{-10}$ & $\sciv{1.47}{-15}$ & $\sciv{4.82}{-8}$\\
\texttt{Pert100} (SCF) & 100/100 & 6.57 & $\sciv{9.99}{-16}$ & $\sciv{2.50}{-10}$ & $\sciv{7.59}{-16}$ & $\sciv{2.26}{-8}$\\
\texttt{Bench578} pert (frozen) & 0/578 & 0.00 & $\sciv{1.72}{-15}$ & $\sciv{5.90}{-10}$ & $\sciv{1.61}{-15}$ & $\sciv{4.82}{-8}$\\
\bottomrule
\end{tabular*}
\end{table*}

\paragraph{Non-hydride VASP \texttt{ICHARG=11} band verification.}
To test downstream electronic-structure transfer outside hydrides without
learned PAW augmentation networks, we ran $20$ VASP 6.3.2 \texttt{ICHARG=11}
band calculations ($10$ locked strictly H-free perturbed crystals: \texttt{NTa},
\texttt{BaSb$_2$}, \texttt{O$_3$PbSi}, \texttt{O$_3$Sm$_2$}, \texttt{Fe$_2$N$_4$},
\texttt{BaCaRu$_2$}, \texttt{F$_2$Li$_3$O$_3$V}, \texttt{O$_3$Tm$_2$},
\texttt{Cr$_2$Nb$_2$V$_2$}, and \texttt{Ge$_2$Hf$_2$Se$_2$}) pairing each
predicted valence grid with identical \texttt{ICHARG=12} atomic PAW occupancies.
Both \texttt{v2.1} modes beat both neural baselines in mean aligned band MAE
($60.75$~meV frozen, $63.55$~meV converged vs.\ $67.57$~meV \texttt{EdenGNN} and
$66.89$~meV \texttt{PxD-Bridge DFT-1616}; Table~\ref{tab:ch3b_bench} and
Fig.~\ref{fig:ch3b_blind}(d)--(f)), cutting the $3$-shell \texttt{v2.0} error
($123.74$~meV) in half. On individual rattled crystals such as metallic
\texttt{NTa} ($35.84$ vs.\ $51.63$ and $81.24$~meV) and semiconducting
$\mathrm{O_3PbSi}$ ($46.21$ vs.\ $65.94$ and $67.78$~meV), the zero-parameter
analytical projector tracks the full Kohn--Sham dispersion cleanly.

\subsubsection{Discussion and Limitations}

\texttt{PxD-World v2.1} answers the two architectural questions left open by the
hydride-only study: a heavy neural density decoder is \emph{not} required for
universal periodic-table charge-density prediction, and a zero-parameter
orthonormal PAW physical basis paired with a frozen foundation MLIP backbone
surpasses both standalone neural density predictors and grafted neural decoders
by $35.6\%$--$53.6\%$ after less than one hour of single-GPU adapter training.
Eliminating neural density pretraining removes a major computational barrier to
building universal electro-atomic world models.

Two honest limitations remain. First, while both \texttt{v2.1} modes outperform
\texttt{EdenGNN} and \texttt{PxD-Bridge DFT-1616} on aligned band dispersion,
both exhibit slightly larger raw unaligned band MAE ($121.4\text{--}123.0$~meV
vs.\ $111.8\text{--}116.1$~meV, driven by a $-88.6$~meV mean constant potential
shift relative to the \texttt{ICHARG=12} atomic PAW occupancies). Second,
although test-time SCF improves density error on $447/578$ blind perturbed
crystals, the $10$-crystal aligned band average is $2.79$~meV higher for
converged SCF ($63.55$~meV) than for its frozen trial ($60.75$~meV, splitting
$5/10$ vs.\ $5/10$), reflecting the strong $0.20$-weighted trial loss used
during single-frame density training. Incorporating paired perturbation-response
supervision and joint force/band objectives into periodic-table SCF training is
therefore the natural next step to amplify the band-structure gain of test-time
relaxation across all elements.

\subsection{Band-Free Real-Space Superconductivity, Ambient-Pressure GNoME Prototype Screening (112 of 554,054 Entries), and Van Hove Doping Engineering}\label{sec:ch3b_supercond}

\subsubsection{Introduction}

Discovering phonon-mediated superconductors with high critical temperatures at
\emph{ambient pressure} ($0$~GPa) is one of the grand challenges of
condensed-matter physics and materials discovery. Although megabar polyhydrides
such as $\mathrm{H_3S}$ and $\mathrm{LaH_{10}}$ have realized near-room-temperature
$T_c$ values of $200$--$260$~K~\cite{Errea2015}, their $>150$~GPa stabilization
pressures preclude technological deployment. Ashcroft's chemical-precompression
hypothesis---using electropositive metals and transition-metal frameworks to
stabilize dense, high-frequency hydrogen sublattices at $0$~GPa---has gained
fresh urgency with AI-driven crystal-discovery catalogs containing hundreds of
thousands of thermodynamically plausible inorganic phases~\cite{Merchant2023}.
Yet turning structural catalogs into verified superconductor discoveries has
remained deadlocked by the prohibitive cost and fragility of first-principles
electron--phonon coupling (EPC) workflows---computing the Eliashberg spectral
function $\alpha^2 F(\omega)$, coupling constant $\lambda$, logarithmic average
frequency $\omega_{\log}$, and Allen--Dynes $T_c$~\cite{Allen1975,Giustino2017}.
Conventional DFPT+Wannier interpolation pipelines (\texttt{Quantum ESPRESSO}~\cite{Giannozzi2017}
coupled to \texttt{Wannier90}~\cite{Pizzi2020} and \texttt{EPW}) face three
compounding barriers: (i)~evaluating dynamical matrices and perturbed Kohn--Sham
potentials across dense $\mathbf{q}$ grids demands hundreds of linear-response
solves per crystal; (ii)~Wannier interpolation requires manual, material-specific
energy windows and orbital projections that fail or silently drift in entangled
multi-element $d$-band hydrides; and (iii)~surrogate $T_c$ regressors trained on
small literature tables lack physical deformation potentials, cannot diagnose
competing phonon soft modes or itinerant magnetism, and offer no mechanistic
guidance for chemical doping toward nearby Van Hove singularities.

\begin{figure*}[t]
\centering
\includegraphics[width=17.78cm]{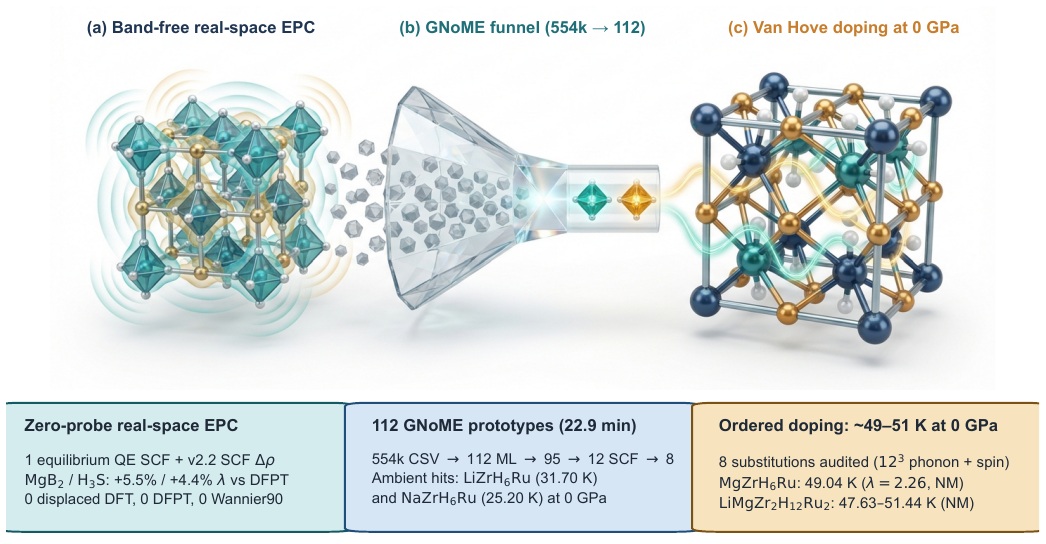}
\caption{\label{fig:ch3b_epc_concept}\textbf{Band-free real-space superconductivity, ambient-pressure GNoME prototype screening, and Van Hove doping engineering.}
(a)~Combining a single equilibrium norm-conserving \texttt{pw.x} wavefunction with \texttt{PxD-World v2.2} GPU density derivatives yields analytical deformation potentials and dense-$\mathbf{q}$ electron--phonon couplings within $4.4\%$--$5.5\%$ of full DFPT on $\mathrm{H_3S}$ and $\mathrm{MgB_2}$ using zero displaced DFT probes, zero DFPT, and zero Wannier90.
(b)~Deterministic metadata filtering narrows the $554{,}054$-entry GNoME catalog to $112$ light-element, high-symmetry prototypes, which complete $0$~GPa GPU relaxation, harmonic phonons, $\Gamma$-point SCF softening scoring ($95$ stable), single-SCF metallicity checks ($12$ runs), and dense-$\mathbf{q}$ EPC ($8$ metals) in $22.9$~min, discovering $\mathrm{LiZrH_6Ru}$ ($31.70$~K) and $\mathrm{NaZrH_6Ru}$ ($25.20$~K).
(c)~Auditing eight ordered electron-doped substitutions for $12^3$ harmonic stability and \texttt{nspin=2} magnetism elevates ambient-pressure $T_c$ to $49.04$~K in $\mathrm{MgZrH_6Ru}$ and $47.63$--$51.44$~K in $\mathrm{LiMgZr_2H_{12}Ru_2}$.}
\end{figure*}

Section~\ref{sec:ch3b_v21} removes the central obstacle to bypassing both DFPT response calculations and Wannier band fitting altogether. Because \texttt{PxD-World v2.1} (and its paired-displacement fine-tuned successor \texttt{PxD-World v2.2}) reconstructs neutral, three-dimensional valence deformation densities $\Delta\rho(\mathbf{r})$ with exact analytical charge conservation ($|\int\Delta\rho\,d^3r|\le \sciv{2.22}{-15}$~e) using only a frozen potential backbone and a zero-parameter analytical basis, we can evaluate the real-space deformation density derivative $\partial\rho/\partial u_{I\gamma}$ for every atomic displacement on a GPU in seconds, assemble the exact norm-conserving (NC) effective deformation potential $\partial V_{\mathrm{eff}}/\partial u_{I\gamma}$ analytically in real and reciprocal space, and contract it directly against the wavefunctions $\psi_{n\mathbf{k}}(\mathbf{r})$ from a \emph{single} equilibrium \texttt{pw.x} SCF calculation (Fig.~\ref{fig:ch3b_epc_concept}). Zero displaced DFT probes, zero non-self-consistent band runs, zero DFPT runs, and zero Wannier90 projections are required.

We validate this band-free, zero-probe real-space EPC engine quantitatively on canonical benchmarks ($\mathrm{MgB_2}$ and megabar $\mathrm{H_3S}$), apply it to $112$ light-element, small-cell, high-symmetry prototypes preselected by deterministic metadata filters from the $554{,}054$-entry expanded GNoME crystal catalog~\cite{Merchant2023}---completing $0$~GPa GPU relaxation, harmonic phonons, $\Gamma$-point SCF softening scoring ($95$ stable phases), and dense-$\mathbf{q}$ zero-probe EPC ($8$ confirmed parent metals) in $1{,}376.3$~s ($22.9$~min) of total wall-clock time to uncover two ambient-pressure $F\bar{4}3m$ hydride superconductors, $\mathrm{LiZrH_6Ru}$ ($T_c = 31.70$~K) and $\mathrm{NaZrH_6Ru}$ ($T_c = 25.20$~K)---and finally perform a systematic rigid-band and ordered chemical-doping study of both discoveries that elevates ambient-pressure $T_c$ to $49.04$~K in nonmagnetic, harmonically stable $\mathrm{MgZrH_6Ru}$ and $47.63$--$51.44$~K in $\mathrm{LiMgZr_2H_{12}Ru_2}$.

\subsubsection{Model and Methods}

\begin{figure*}[t]
\centering
\includegraphics[width=17.78cm]{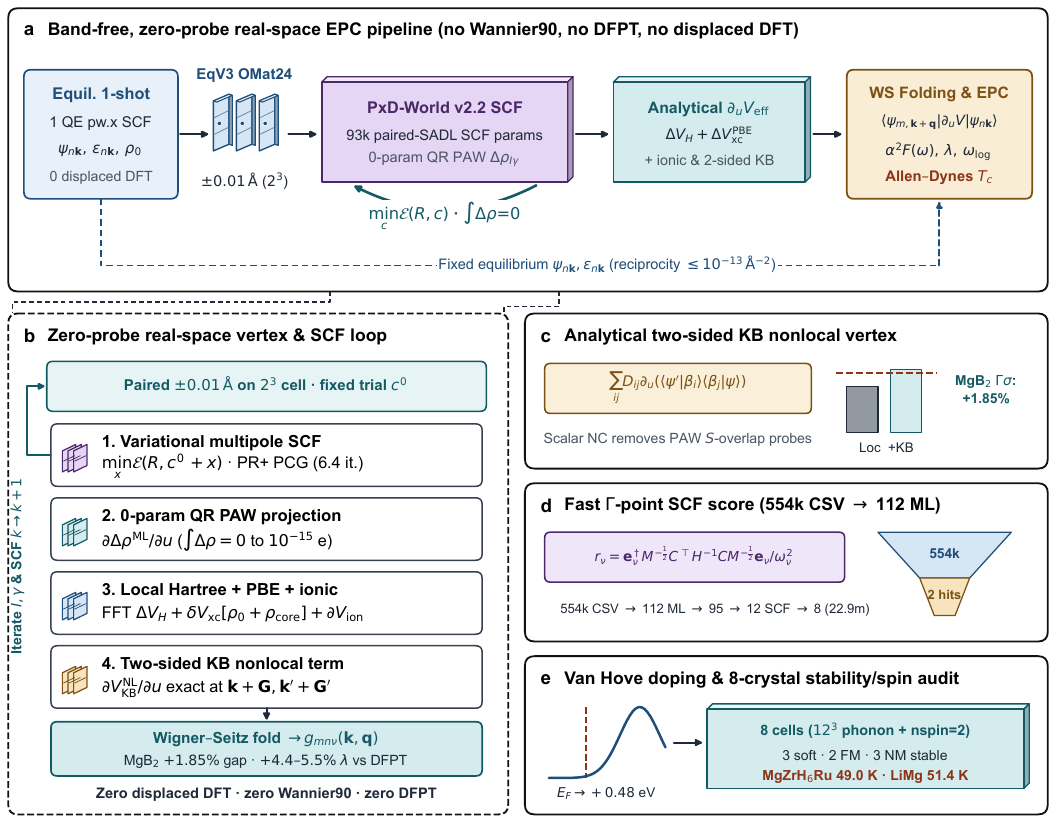}
\caption{\label{fig:ch3b_epc_arch}\textbf{Five-panel algorithmic architecture of the band-free real-space EPC engine and the GNoME prototype screening--doping pipeline.}
(a)~End-to-end dataflow: a single equilibrium norm-conserving \texttt{pw.x} SCF provides fixed wavefunctions $\psi_{n\mathbf{k}}$ and eigenvalues $\varepsilon_{n\mathbf{k}}$ (dashed bottom bypass), while paired $\pm 0.01~\text{\AA}$ displacements pass through \texttt{PxD-World v2.2} with live variational SCF relaxation ($\min_c \mathcal{E}(R,c)$, $\int\Delta\rho\,d^3r = 0$, downward return arc), analytical $\partial_u V_{\mathrm{eff}}$ assembly, and Wigner--Seitz folding into $g_{mn\nu}(\mathbf{k},\mathbf{q})$.
(b)~Four-stage real-space vertex and SCF inner loop showing the explicit $I,\gamma$ and SCF $k\to k+1$ iteration return path.
(c)~Analytical two-sided Kleinman--Bylander (KB) nonlocal projector derivative recovering the $\mathrm{MgB_2}$ $\Gamma\sigma$ splitting within $+1.85\%$.
(d)~Catalog preselection ($554{,}054\to 112$ prototypes) followed by zero-DFT $\Gamma$-point electronic-softening scoring ($r_\nu$) and dense-$\mathbf{q}$ EPC ($112\to 95\to 12\to 8$ in $22.9$~min).
(e)~Rigid-band Van Hove doping ($E_F\to +0.48$~eV) followed by the $8$-crystal ordered-substitution stability and collinear spin audit.}
\end{figure*}

\paragraph{Zero-probe real-space deformation-potential EPC.}
Figure~\ref{fig:ch3b_epc_arch}(a) summarizes the real-space electron--phonon coupling engine. For each candidate crystal, we run exactly \emph{one} scalar-relativistic norm-conserving (NC) \texttt{Quantum ESPRESSO} 7.6~\cite{Giannozzi2017} equilibrium SCF calculation using PseudoDojo PBE standard UPF~2 pseudopotentials~\cite{vanSetten2018} ($96/384$~Ry wavefunction/density cutoffs, $10^{-10}$~Ry threshold, unshifted full $\mathbf{k}$ mesh without symmetry reduction) to obtain the equilibrium valence density $\rho_0(\mathbf{r})$, Kohn--Sham eigenvalues $\varepsilon_{n\mathbf{k}}$, and plane-wave wavefunctions $\psi_{n\mathbf{k}}(\mathbf{r})$. Adopting scalar NC pseudopotentials eliminates PAW augmentation overlap and occupation-dependent one-center response probes.

To obtain the electron--phonon vertex without DFPT or Wannier fitting, we evaluate \texttt{PxD-World v2.2} on paired $\pm 0.01~\text{\AA}$ Cartesian atomic displacements inside a $2\times 2\times 2$ response supercell. The model supplies the charge-neutral bonding deformation derivative $\partial\Delta\rho^{\mathrm{ML}}/\partial u_{I\gamma}$, to which we add the exact rigid NC atomic valence derivative to form $\partial\rho/\partial u_{I\gamma}$. From $\partial\rho/\partial u_{I\gamma}$, the local effective potential derivative is assembled analytically: (i) the Hartree response $\partial V_{\mathrm{H}}/\partial u_{I\gamma}$ via one-step FFT Poisson inversion; (ii) the PBE exchange--correlation directional derivative $\partial V_{\mathrm{xc}}/\partial u_{I\gamma}$ evaluated around the equilibrium QE valence plus nonlinear core density; and (iii) the analytical local ionic potential derivative $\partial V_{\mathrm{ion}}/\partial u_{I\gamma}$. Crucially, we include the exact analytical two-sided Kleinman--Bylander (KB) nonlocal pseudopotential projector derivative $\partial V_{\mathrm{KB}}^{\mathrm{NL}}/\partial u_{I\gamma}$ directly at $\mathbf{k}+\mathbf{G}$ and $\mathbf{k}'+\mathbf{G}'$. Atom-centered Wigner--Seitz real-space folding maps the $2^3$-supercell potential derivatives onto any commensurate or interpolated phonon $\mathbf{q}$ grid (achieving maximum commensurate folding errors $\le \sciv{4.33}{-13}~\mathrm{eV/\AA}$ and vertex reciprocity errors $\le \sciv{1.03}{-13}~\text{\AA}^{-2}$). Contracting directly against the equilibrium wavefunctions yields the band-free matrix elements
\begin{equation}
 g_{mn\nu}(\mathbf{k},\mathbf{q}) =
 \sqrt{\frac{\hbar}{2\omega_{\mathbf{q}\nu}}}
 \sum_{I\gamma} \frac{e_{\mathbf{q}\nu,I\gamma}}{\sqrt{M_I}}
 \left\langle \psi_{m,\mathbf{k}+\mathbf{q}} \middle|
 \frac{\partial V_{\mathrm{eff}}}{\partial u_{I\gamma}}
 \middle| \psi_{n\mathbf{k}} \right\rangle ,
 \label{eq:ch3b_gmn}
\end{equation}
from which $\alpha^2 F(\omega)$, $\lambda = 2\sum_i w_i/\omega_i$, $\omega_{\log}$, and the full Allen--Dynes $T_c$ (including both strong-coupling $f_1$ and shape $f_2$ factors at $\mu^* = 0.10$) are integrated over Gaussian smearing widths $\sigma \in \{15, 20, 25\}$~mRy (retaining non-translational modes with $\hbar\omega > 0.1$~meV and a five-width electronic energy window around the charge-neutral Gaussian chemical potential).

\paragraph{Paired-displacement fine-tuning (\texttt{PxD-World v2.2}).}
To sharpen the finite-difference density response $\partial\Delta\rho/\partial u$ needed by Eq.~\eqref{eq:ch3b_gmn}, we fine-tuned only the $93{,}272$ trainable variational SCF parameters of \texttt{PxD-World v2.1} (excluding the $6$ fixed monopole/dipole integral buffer entries in \texttt{scf\_layer}; keeping the \texttt{EquiformerV3 OMat24} backbone, trial head, $8$-shell QR basis, and zero-parameter analytical decoder strictly frozen) for $32$ epochs ($2{,}048$ AdamW steps, $2{,}419.7$~s on one NVIDIA L40) on $24$ paired $\mathrm{CaH_6}/\mathrm{LaH_{10}}$ periodic perturbations replayed alongside $512$ ambient \texttt{DFT-1616} structures (excluding all blind material IDs), combining a paired same-voxel deformation-difference loss with a $0.01$-weighted polar \texttt{PxD-SADL} regularizer (SCF gradient norm $1.415$). On the $12$ held-out paired hydride perturbations, paired deformation-difference error drops from $0.6066\%$ to $0.1643\%$ of the electron count ($0.1667\%$ full-grid vs.\ $0.6202\%$ for \texttt{v2.1} and $0.6306\%$ frozen), while preserving blind periodic-table accuracy on all $578$ perturbed crystals ($0.3931\%$ $E_\rho$, $0.1931\%$ redistribution, $1{,}156/1{,}156$ SCF converged).

\paragraph{Catalog preselection ($554{,}054\to 112$) and fast $\Gamma$-point SCF screening.}
Starting from all $554{,}054$ rows of the expanded Google DeepMind GNoME catalog~\cite{Merchant2023}, we apply deterministic catalog filters (Fig.~\ref{fig:ch3b_epc_arch}(d)): decomposition energy $\le 0.025$~eV/atom ($553{,}887$), low-magnetic-risk element subset ($72{,}993$), light-element fraction $\mathrm{B+C+N+H} \ge 0.45$ ($3{,}905$), at most $10$ sites ($305$), space-group number $\ge 75$ ($182$), and cubic, tetragonal, or hexagonal symmetry with verified PseudoDojo UPFs and unique reduced-formula/space-group prototypes ($112$ structures). All $112$ prototypes undergo unconstrained variable-cell BFGS relaxation at $0$~GPa using frozen \texttt{EquiformerV3 OMat24} forces and stresses ($F_{\max} \le 0.00789~\mathrm{eV/\AA}$, $|P_{\mathrm{ML}}| \le 0.120$~GPa), followed by $2\times 2\times 2$ Phonopy~\cite{Togo2023} central-difference harmonic force constants ($2{,}528$ GPU force evaluations total). Rejecting structures with any non-translational frequency below $-0.5$~meV on the commensurate $2^3$ grid ($14$ rejected) or $6^3$ Wigner--Seitz mesh ($3$ more rejected) leaves $95$ dynamically stable ambient crystals.

Each of the $95$ stable crystals is ranked without any electronic calculation using the \texttt{PxD-World v2.2} $\Gamma$-point electronic relaxation softening ratio $r_\nu = \mathbf{e}_\nu^\dagger M^{-1/2} C^\top H^{-1} C M^{-1/2} \mathbf{e}_\nu / \omega_\nu^2$, multiplying the arithmetic mean of $r_\nu$ over positive optical modes by their geometric mean energy $\bar{\omega}_{\mathrm{opt}}$ (meV) and a catalog-gap penalty $(0.2~\mathrm{eV}/E_g)^2$ whenever $E_g > 0.2$~eV. The top $12$ ranked candidates undergo a single equilibrium QE SCF metallicity audit on a full $6^3$ $\mathbf{k}$ mesh; the $8$ confirmed metals immediately enter the dense $6^3$-$\mathbf{q}$ zero-probe EPC calculation.

\paragraph{Rigid-band and ordered chemical-doping protocol.}
For the two ambient discoveries ($\mathrm{LiZrH_6Ru}$ and $\mathrm{NaZrH_6Ru}$), we first perform an exact zero-DFT rigid-band electron-doping sweep ($\Delta n_e \in [0, +1.0]~e/\mathrm{f.u.}$, $66$ samples across $15/20/25$~mRy) by rebuilding state-resolved electron--phonon vertices once from the archived equilibrium QE saves and \texttt{v2.2} response potentials, solving for the shifted chemical potential $\mu(\Delta n_e)$ (charge residual $\le \sciv{2.42}{-12}~e/\mathrm{f.u.}$), and recomputing both Fermi-surface delta factors and per-spin $N(E_F)$. Because rigid-band shifts ignore bonding, phonon-softening, and magnetic instabilities, we next construct $8$ explicit charge-neutral ordered substitutions at $0$~GPa---four full $+1.0~e/\mathrm{f.u.}$ $9$-atom $F\bar{4}3m$ cells ($\mathrm{MgZrH_6Ru}$, $\mathrm{CaZrH_6Ru}$, $\mathrm{LiNbH_6Ru}$, $\mathrm{NaNbH_6Ru}$) and four half $+0.5~e/\mathrm{f.u.}$ $18$-atom $2\times 1\times 1$ supercells ($\mathrm{LiMgZr_2H_{12}Ru_2}$, $\mathrm{Li_2ZrNbH_{12}Ru_2}$, $\mathrm{NaCaZr_2H_{12}Ru_2}$, $\mathrm{Na_2ZrNbH_{12}Ru_2}$). Every cell is relaxed at $0$~GPa ($F_{\max} < 0.006~\mathrm{eV/\AA}$), audited for harmonic stability on a dense $12^3$ $\mathbf{q}$ mesh using full $2\times 2\times 2$ supercell IFCs (explicitly upgrading $18$-atom cells from $1\times 2\times 2$ to $2\times 2\times 2$, $144$ sites, to check ordering-direction range), and audited for itinerant magnetism via collinear \texttt{nspin=2} QE SCF seeded with $0.10$ polarization on all Zr, Nb, and Ru atoms (excluding candidates with $|M_{\mathrm{abs}}| \ge 0.10~\mu_B/\mathrm{f.u.}$).

\subsubsection{Results}

\begin{figure*}[t]
\centering
\includegraphics[width=17.78cm]{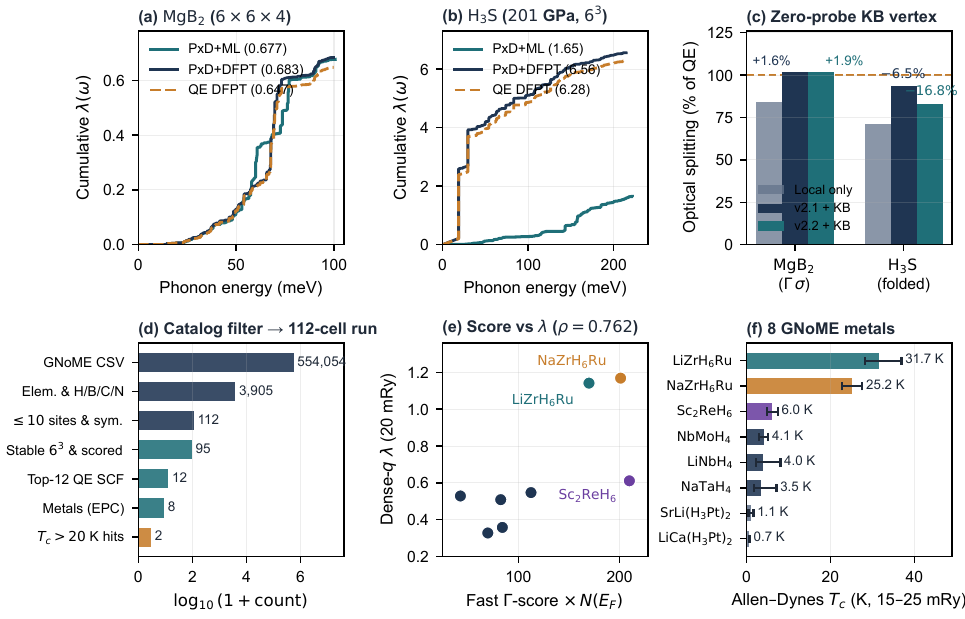}
\caption{\label{fig:ch3b_val_gnome}\textbf{Zero-probe EPC benchmark validation and ambient-pressure screening of $112$ preselected GNoME prototypes.}
(a),(b)~Cumulative $\lambda(\omega)$ at $20$~mRy for $\mathrm{MgB_2}$ ($6\times 6\times 4$) and megabar $\mathrm{H_3S}$ ($6^3$), comparing fully ML-phonon \texttt{PxD+ML} (teal), hybrid \texttt{PxD+DFPT} (navy), and direct QE DFPT (dashed gold).
(c)~Optical band-splitting accuracy normalized to independent QE SCF ($251.55$~meV in $\mathrm{MgB_2}$, $61.54$~meV in folded $\mathrm{H_3S}$), showing the essential role of the analytical two-sided Kleinman--Bylander (KB) nonlocal derivative.
(d)~Logarithmic candidate-count funnel from $554{,}054$ GNoME catalog entries (deterministic metadata filtering to $112$ prototypes) through GPU relaxation/phonons ($95$ stable) and $12$ equilibrium SCFs to $8$ confirmed metals and $2$ ambient-pressure hits with $T_c > 20$~K.
(e)~Fast $\Gamma$-point SCF softening score multiplied by both-spin $N(E_F)$ versus dense-$\mathbf{q}$ $\lambda$ across the $8$ metals (Spearman $\rho = 0.762$; $\rho = 0.786$ with $T_c$).
(f)~Dense $6^3$-$\mathbf{q}$ Allen--Dynes $T_c$ at $20$~mRy (whiskers span $15$--$25$~mRy) for all $8$ shortlisted GNoME metals, led by $\mathrm{LiZrH_6Ru}$ ($31.70$~K) and $\mathrm{NaZrH_6Ru}$ ($25.20$~K).}
\end{figure*}

\paragraph{Zero-probe real-space EPC validation on $\mathrm{MgB_2}$ and megabar $\mathrm{H_3S}$.}
Table~\ref{tab:ch3b_epc_bench} and Fig.~\ref{fig:ch3b_val_gnome}(a)--(c) benchmark the band-free real-space EPC engine against direct QE DFPT at $\sigma = 20$~mRy and $\mu^* = 0.10$. First, on the $\mathrm{MgB_2}$ $\Gamma$-point optical B-stretching $\sigma$-band doublet (bands $7$--$8$, $0.010~\text{\AA}$ displacement), omitting the nonlocal KB projector underestimates the splitting ($211.82$ vs.\ $251.55$~meV QE SCF), whereas adding the analytical two-sided KB derivative brings zero-probe predictions to $255.61$~meV (\texttt{v2.1}, $+1.61\%$) and $256.21$~meV (\texttt{v2.2}, $+1.85\%$), passing a $3\%$ accuracy target with zero displaced DFT inputs. Substituting the held-out QE density derivatives into the same operator reproduces both $\mathrm{MgB_2}$ ($251.65$ vs.\ $251.55$~meV) and folded $\mathrm{H_3S}$ ($61.540$ vs.\ $61.544$~meV) splittings within $0.04\%$, verifying exactness of the local+KB operator itself.

On dense $\mathbf{q}$ grids ($6\times 6\times 4$ for $\mathrm{MgB_2}$, $6^3$ for $\mathrm{H_3S}$ at $a = 2.98~\text{\AA}$, $201$--$205$~GPa), pairing the zero-probe \texttt{PxD-World v2.2} deformation potential with DFPT phonons matches direct QE DFPT within $+5.52\%$ in $\lambda$ for $\mathrm{MgB_2}$ ($0.6831$ vs.\ $0.6473$; $T_c = 23.88$ vs.\ $20.70$~K) and $+4.43\%$ in $\lambda$ for $\mathrm{H_3S}$ ($6.5571$ vs.\ $6.2787$; formal Allen--Dynes $T_c = 248.98$ vs.\ $243.38$~K), tracking the full cumulative $\lambda(\omega)$ curves across the entire phonon spectrum (Fig.~\ref{fig:ch3b_val_gnome}(a),(b)). Note that in harmonic $\mathrm{H_3S}$ at $a = 2.98~\text{\AA}$, $24^3$ QE \texttt{matdyn.x} exhibits $19$ imaginary modes; retaining positive modes ($\hbar\omega > 0.1$~meV) inflates harmonic $\lambda$ via $1/\omega^2$ near-instability softening and pushes $f_1 f_2 \approx 2.28$ beyond the empirical validity domain of the Allen--Dynes formula (whereas quantum anharmonic stabilization yields physical $\lambda \approx 1.8$--$2.2$~\cite{Errea2015}). The $+4.43\%$ agreement on $\mathrm{H_3S}$ is therefore strictly a controlled operator test of the real-space deformation-potential vertex $\partial V_{\mathrm{eff}}/\partial u$ under an identical harmonic dynamical matrix. Using fully ML-predicted \texttt{OMat24} phonons yields $\lambda = 0.6766$ ($T_c = 23.37$~K) for $\mathrm{MgB_2}$ and $\lambda = 1.6454$ ($T_c = 217.65$~K) for $\mathrm{H_3S}$, transparently exposing that ML phonon softening accuracy ($0.732$~meV MAE in $\mathrm{MgB_2}$ vs.\ $11.554$~meV in near-instability harmonic $\mathrm{H_3S}$) dominates the remaining gap in strongly anharmonic hydrides.

\begin{table*}[t]
\caption{\label{tab:ch3b_epc_bench}Zero-probe real-space EPC validation on $\mathrm{MgB_2}$ ($6\times 6\times 4$ $\mathbf{q}$ grid) and $\mathrm{H_3S}$ ($a = 2.98~\text{\AA}$, $201$--$205$~GPa, $6^3$ $\mathbf{q}$ grid) at $20$~mRy Gaussian smearing and $\mu^* = 0.10$ using formal Allen--Dynes $f_1, f_2$ factors. Both \texttt{PxD} arms use a single equilibrium NC \texttt{pw.x} SCF and zero displaced DFT probes, zero DFPT vertices, and zero Wannier90 runs. In harmonic $\mathrm{H_3S}$, near-instability soft modes ($19$ imaginary modes excluded on $24^3$) inflate both DFPT and \texttt{PxD+DFPT} $\lambda$ above physical anharmonic values ($\approx 1.8$--$2.2$), serving strictly as a shared-phonon vertex comparison.}
\centering
\footnotesize
\setlength{\tabcolsep}{6pt}
\begin{tabular*}{\textwidth}{@{\extracolsep{\fill}}lllrrr@{}}
\toprule
Material & $\mathbf{q}$ grid & Vertex \& phonons & $\lambda$ & $\omega_{\log}$ (K) & $T_c$ (K)\\
\midrule
$\mathrm{MgB_2}$ & $6\times 6\times 4$ & \texttt{PxD v2.2} + ML phonons & $0.6766$ & $708.49$ & $23.37$\\
$\mathrm{MgB_2}$ & $6\times 6\times 4$ & \texttt{PxD v2.2} + DFPT phonons & $0.6831$ & $706.63$ & $23.88$\\
$\mathrm{MgB_2}$ & $6\times 6\times 4$ & QE DFPT direct (reference) & $0.6473$ & $706.76$ & $20.70$\\
\midrule
$\mathrm{H_3S}$ & $6\times 6\times 6$ & \texttt{PxD v2.2} + ML phonons & $1.6454$ & $1551.32$ & $217.65$\\
$\mathrm{H_3S}$ & $6\times 6\times 6$ & \texttt{PxD v2.2} + DFPT phonons & $6.5571$ & $465.77$ & $248.98$\\
$\mathrm{H_3S}$ & $6\times 6\times 6$ & QE DFPT direct (reference) & $6.2787$ & $473.89$ & $243.38$\\
\bottomrule
\end{tabular*}
\end{table*}

\paragraph{Ambient-pressure discovery across $112$ preselected GNoME prototypes.}
After deterministic catalog filtering narrowed the $554{,}054$-entry GNoME CSV to $112$ light-element, small-cell, high-symmetry prototypes, the physics-based GPU-to-QE funnel completed from first material launch to final numerical export in an end-to-end wall-clock span of $1{,}376.3$~s ($22.9$~min across three pipelined stage spans: $599.9$~s GPU relaxation, harmonic phonons, and fast $\Gamma$-point SCF scoring across the $112$ prototypes; $192.7$~s parallel equilibrium QE SCF audit on the top $12$ candidates, overlapping the trailing GPU batch by $94.9$~s before a $22.0$~s scheduler handoff; and $656.5$~s dense $6^3$-$\mathbf{q}$ zero-probe EPC on the $8$ confirmed metals), consuming only $12$ equilibrium QE SCF runs in total (Table~\ref{tab:ch3b_gnome} and Fig.~\ref{fig:ch3b_val_gnome}(d)--(f)). Four of the top $12$ fast-ranked candidates ($\mathrm{LuAgH_6Ru}$, $\mathrm{Li_2HfH_6}$, $\mathrm{LaAgH_6Ru}$, $\mathrm{Li_2H_4Pt}$) proved gapped ($E_g = 2.12$--$3.41$~eV) at the single-SCF metallicity check, leaving $8$ confirmed metals with residual QE pressures $|P_{\mathrm{QE}}| \le 1.22$~GPa and forces $F_{\max} \le 0.032~\mathrm{eV/\AA}$.

Across the $8$ metals, the fast $\Gamma$-point SCF softening score multiplied by both-spin $N(E_F)$ correlates strongly with dense-$\mathbf{q}$ $\lambda$ ($\rho = 0.762$) and $T_c$ ($\rho = 0.786$) at $20$~mRy (Fig.~\ref{fig:ch3b_val_gnome}(e)). Two isostructural $9$-atom cubic $F\bar{4}3m$ hydrides stand out sharply above the rest of the screen: $\mathrm{LiZrH_6Ru}$ (GNoME ID \texttt{0f97a7734c}, $\lambda = 1.1416$, $\omega_{\log} = 343.28$~K, $T_c = 31.70$~K at $20$~mRy; $36.95 / 31.70 / 28.19$~K across $15/20/25$~mRy) and $\mathrm{NaZrH_6Ru}$ (\texttt{1681f14701}, $\lambda = 1.1687$, $\omega_{\log} = 263.99$~K, $T_c = 25.20$~K; $27.63 / 25.20 / 22.82$~K). Both exhibit stable nested $\mathbf{q}$-grid convergence ($1.136 / 1.135 / 1.142$ and $1.142 / 1.165 / 1.169$ across $2^3 / 3^3 / 6^3$) with $\le 1.02\%$ of $\lambda$ below $5$~meV and $\le 0.64\%$ from any single $\mathbf{q}$ point. The remaining six metals ($\mathrm{Sc_2ReH_6}$, $\mathrm{NbMoH_4}$, $\mathrm{LiNbH_4}$, $\mathrm{NaTaH_4}$, $\mathrm{SrLi(H_3Pt)_2}$, $\mathrm{LiCa(H_3Pt)_2}$) fall in $T_c = 0.65$--$6.00$~K.

\begin{table*}[t]
\caption{\label{tab:ch3b_gnome}Dense $6^3$-$\mathbf{q}$ zero-probe EPC predictions for all $8$ confirmed ambient-pressure ($0$~GPa) metals shortlisted from $112$ prototypes preselected out of the $554{,}054$-entry GNoME catalog (sorted by $20$~mRy $T_c$, $\mu^* = 0.10$). Triples denote $15 / 20 / 25$~mRy Gaussian broadening; $N(E_F)$ is both-spin DOS in states/eV per primitive cell at $20$~mRy; nested $\lambda$ spans $2^3 / 3^3 / 6^3$ $\mathbf{q}$ grids.}
\centering
\scriptsize
\setlength{\tabcolsep}{3.5pt}
\begin{tabular*}{\textwidth}{@{\extracolsep{\fill}}lllrrrrl@{}}
\toprule
Material & GNoME ID & $P_{\mathrm{QE}}$ (GPa) & $N(E_F)$ & $\lambda$ ($15/20/25$~mRy) & $\omega_{\log}$ (K, $20$~mRy) & $T_c$ (K, $15/20/25$~mRy) & Nested $\lambda$ ($2^3/3^3/6^3$)\\
\midrule
$\mathrm{LiZrH_6Ru}$ & \texttt{0f97a7734c} & $+0.24$ & $3.44$ & $1.268 / \mathbf{1.142} / 1.061$ & $343.28$ & $36.95 / \mathbf{31.70} / 28.19$ & $1.136 / 1.135 / 1.142$\\
$\mathrm{NaZrH_6Ru}$ & \texttt{1681f14701} & $+0.18$ & $3.81$ & $1.252 / \mathbf{1.169} / 1.092$ & $263.99$ & $27.63 / \mathbf{25.20} / 22.82$ & $1.142 / 1.165 / 1.169$\\
$\mathrm{Sc_2ReH_6}$ & \texttt{e7cf86c3f4} & $-0.68$ & $3.50$ & $0.661 / 0.611 / 0.573$ & $239.78$ & $7.44 / 6.00 / 4.94$ & $0.607 / 0.587 / 0.611$\\
$\mathrm{NbMoH_4}$ & \texttt{2cfcca8bd6} & $-1.22$ & $1.71$ & $0.507 / 0.547 / 0.589$ & $233.52$ & $3.07 / 4.08 / 5.20$ & $0.543 / 0.593 / 0.547$\\
$\mathrm{LiNbH_4}$ & \texttt{d643242a4b} & $-0.56$ & $0.87$ & $0.630 / 0.509 / 0.448$ & $297.64$ & $8.09 / 3.97 / 2.32$ & $0.293 / 1.422 / 0.509$\\
$\mathrm{NaTaH_4}$ & \texttt{fa1295d01a} & $+0.01$ & $0.82$ & $0.663 / 0.529 / 0.452$ & $226.65$ & $7.15 / 3.50 / 1.85$ & $0.420 / 1.720 / 0.529$\\
$\mathrm{SrLi(H_3Pt)_2}$ & \texttt{20ec23fb02} & $+0.06$ & $1.12$ & $0.322 / 0.358 / 0.381$ & $504.91$ & $0.46 / 1.07 / 1.66$ & $0.339 / 0.549 / 0.358$\\
$\mathrm{LiCa(H_3Pt)_2}$ & \texttt{f19c8bcd10} & $+0.29$ & $1.18$ & $0.338 / 0.328 / 0.327$ & $601.41$ & $0.82 / 0.65 / 0.65$ & $0.251 / 0.449 / 0.328$\\
\bottomrule
\end{tabular*}
\end{table*}

\begin{figure*}[t]
\centering
\includegraphics[width=17.78cm]{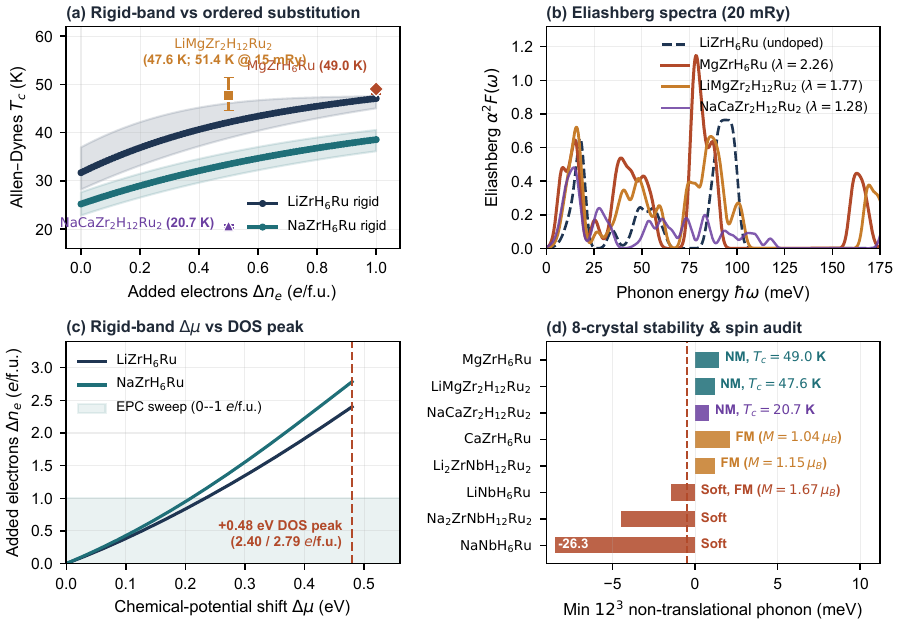}
\caption{\label{fig:ch3b_doping}\textbf{Van Hove electron doping and ordered chemical substitution of $\mathrm{LiZrH_6Ru}$ and $\mathrm{NaZrH_6Ru}$ at $0$~GPa.}
(a)~Zero-DFT rigid-band Allen--Dynes $T_c(\Delta n_e)$ curves at $20$~mRy (shaded bands span $15$--$25$~mRy) overlaid with the three nonmagnetic, harmonically stable ordered crystals (vertical bars span $15$--$25$~mRy): $\mathrm{MgZrH_6Ru}$ ($49.04$~K), $\mathrm{LiMgZr_2H_{12}Ru_2}$ ($47.63$~K; $51.44$~K at $15$~mRy), and $\mathrm{NaCaZr_2H_{12}Ru_2}$ ($20.67$~K).
(b)~Smoothed Eliashberg spectral functions $\alpha^2 F(\omega)$ at $20$~mRy comparing undoped $\mathrm{LiZrH_6Ru}$ (dashed) against the three eligible ordered substitutions.
(c)~Both-spin integrated charge $\Delta n_e$ versus rigid-band chemical-potential shift $\Delta\mu$, locating the $+0.48$~eV DOS maximum at $2.40$--$2.79~e/\mathrm{f.u.}$ outside the $+1.0~e/\mathrm{f.u.}$ sweep.
(d)~Complete $8$-crystal physics audit combining $12^3$ minimum non-translational phonon energy (dashed threshold at $-0.5$~meV) and \texttt{nspin=2} magnetization $M_{\mathrm{abs}}$, cleanly separating harmonically soft phases ($3$), itinerant ferromagnets ($2$), and nonmagnetic stable superconductors ($3$).}
\end{figure*}

\paragraph{Van Hove electron doping and ordered chemical substitution at $0$~GPa.}
Inspection of the electronic structure of $\mathrm{LiZrH_6Ru}$ and $\mathrm{NaZrH_6Ru}$ reveals that $E_F$ sits on a steeply rising flank of the density of states, roughly $0.48$~eV below a prominent Zr~$d$ / Ru~$d$ / H~$s$ DOS peak ($6.29$--$7.28~\mathrm{states\,eV^{-1}\,f.u.^{-1}}$). Our zero-DFT rigid-band sweep from $\Delta n_e = 0.0$ to $+1.0~e/\mathrm{f.u.}$ confirms monotonic enhancement of both $N(E_F)$ and superconductivity (Fig.~\ref{fig:ch3b_doping}(a),(c)): at $\Delta n_e = +1.0~e/\mathrm{f.u.}$ ($20$~mRy), $\mathrm{LiZrH_6Ru}$ rises from $31.70$ to $47.07$~K ($\lambda = 1.5039$, $\omega_{\log} = 356.36$~K, $\Delta\mu = +0.233$~eV) and $\mathrm{NaZrH_6Ru}$ rises from $25.20$ to $38.55$~K ($\lambda = 1.5523$, $\omega_{\log} = 281.39$~K, $\Delta\mu = +0.209$~eV). Notably, the charge integration curve (Fig.~\ref{fig:ch3b_doping}(c)) proves that reaching the $+0.48$~eV DOS maximum itself would require $+2.40$ to $+2.79~e/\mathrm{f.u.}$, well beyond single-electron substitution.

Testing $8$ explicit charge-neutral ordered substitutions exposes why real crystal chemistry cannot be reduced to rigid-band electron counting (Table~\ref{tab:ch3b_doping} and Fig.~\ref{fig:ch3b_doping}(a),(b),(d)). Three Nb-substituted phases fail $12^3$ harmonic stability ($\mathrm{NaNbH_6Ru}$ at $-26.35$~meV, $\mathrm{Na_2ZrNbH_{12}Ru_2}$ at $-4.47$~meV, and $\mathrm{LiNbH_6Ru}$ at $-1.46$~meV, which also develops $1.67~\mu_B$ magnetism). Two further phases pass harmonic phonons but succumb to energy-lowering itinerant ferromagnetism in \texttt{nspin=2} QE checks ($\mathrm{CaZrH_6Ru}$: $M_{\mathrm{abs}} = 1.04~\mu_B/\mathrm{f.u.}$, $\Delta E_{\mathrm{FM-NM}} = -7.34$~meV/f.u.; $\mathrm{Li_2ZrNbH_{12}Ru_2}$: $M_{\mathrm{abs}} = 1.15~\mu_B/\mathrm{f.u.}$, $\Delta E_{\mathrm{FM-NM}} = -40.02$~meV/f.u.).

Only $3$ of the $8$ ordered crystals pass \emph{both} $12^3$ harmonic stability and nonmagnetic checks ($M_{\mathrm{abs}} \le 0.003~\mu_B/\mathrm{f.u.}$, $\Delta E_{\mathrm{FM-NM}} = +0.05$--$+0.06$~meV/f.u.), and two of them dramatically surpass the undoped parents:
\begin{itemize}
 \item \textbf{$\mathrm{MgZrH_6Ru}$} ($9$-atom $F\bar{4}3m$, $+1.0~e/\mathrm{f.u.}$, $P_{\mathrm{QE}} = +0.325$~GPa, $\omega_{\min}^{12^3} = +1.47$~meV): achieves $\lambda = 2.2649$, $\omega_{\log} = 241.31$~K, and $T_c = \mathbf{49.04}$~K at $20$~mRy ($47.98 / 49.04 / 49.13$~K across $15/20/25$~mRy), gaining $+17.34$~K over $\mathrm{LiZrH_6Ru}$ and exceeding the rigid-band $+1.0~e/\mathrm{f.u.}$ estimate by $+1.97$~K. Strong coupling in the $5$--$10$~meV band ($0.600$ vs.\ $0.070$ in $\mathrm{LiZrH_6Ru}$) and optical H modes around $75$--$90$~meV (Fig.~\ref{fig:ch3b_doping}(b)) makes the Allen--Dynes strong-coupling factors ($f_1 = 1.156$, $f_2 = 1.129$) decisive ($37.58$~K base McMillan $\to 49.04$~K).
 \item \textbf{$\mathrm{LiMgZr_2H_{12}Ru_2}$} ($18$-atom $R3m$, $+0.5~e/\mathrm{f.u.}$, $P_{\mathrm{QE}} = +0.476$~GPa, $\omega_{\min}^{12^3} = +1.18$~meV): achieves $\lambda = 1.7742$, $\omega_{\log} = 300.12$~K, and $T_c = \mathbf{47.63}$~K at $20$~mRy, climbing to $\mathbf{51.44}$~K at $15$~mRy ($51.44 / 47.63 / 44.54$~K)---exceeding the rigid-band $+0.5~e/\mathrm{f.u.}$ prediction ($42.13$~K) by $+5.50$~K at $20$~mRy.
 \item \textbf{$\mathrm{NaCaZr_2H_{12}Ru_2}$} ($18$-atom $R3$, $+0.5~e/\mathrm{f.u.}$, provisional supercell-sensitive: $-3.54$~meV on $1\times 2\times 2$ vs.\ $+0.87$~meV on $2\times 2\times 2$): although $\lambda$ rises slightly ($1.2761$ vs.\ $1.1687$ in $\mathrm{NaZrH_6Ru}$), lattice softening drops $\omega_{\log}$ from $263.99$ to $192.15$~K, lowering $T_c$ to $20.67$~K ($-4.53$~K below parent and $-12.77$~K below rigid-band $+0.5~e/\mathrm{f.u.}$).
\end{itemize}

\begin{table*}[t]
\caption{\label{tab:ch3b_doping}Complete $0$~GPa stability, magnetism, and zero-probe dense-$\mathbf{q}$ EPC audit of all $8$ ordered electron-doped substitutions derived from $\mathrm{LiZrH_6Ru}$ ($31.70$~K) and $\mathrm{NaZrH_6Ru}$ ($25.20$~K). All extensive quantities are per $9$-atom parent formula unit; $\omega_{\min}^{12^3}$ uses full $2\times 2\times 2$ IFCs; $T_c$ triples denote $15 / 20 / 25$~mRy at $\mu^* = 0.10$.}
\centering
\scriptsize
\setlength{\tabcolsep}{3.2pt}
\begin{tabular*}{\textwidth}{@{\extracolsep{\fill}}lclrrrrrl@{}}
\toprule
Crystal & $\Delta n_e$ & SG & $\omega_{\min}^{12^3}$ (meV) & $N(E_F)$ & $M_{\mathrm{abs}}$ ($\mu_B$) & $\Delta E_{\mathrm{FM-NM}}$ (meV) & $\lambda$ / $\omega_{\log}$ (K) & Verdict / $T_c$ (K, $15/20/25$~mRy)\\
\midrule
$\mathrm{MgZrH_6Ru}$ & $+1.0$ & $F\bar{4}3m$ & $+1.47$ & $4.11$ & $0.001$ & $+0.06$ & $2.265 / 241.3$ & \textbf{NM stable}: $47.98 / \mathbf{49.04} / 49.13$\\
$\mathrm{LiMgZr_2H_{12}Ru_2}$ & $+0.5$ & $R3m$ & $+1.18$ & $4.03$ & $0.003$ & $+0.05$ & $1.774 / 300.1$ & \textbf{NM stable}: $\mathbf{51.44} / \mathbf{47.63} / 44.54$\\
$\mathrm{NaCaZr_2H_{12}Ru_2}$ & $+0.5$ & $R3$ & $+0.87$ & $3.85$ & $0.001$ & $+0.06$ & $1.276 / 192.2$ & NM provis.: $20.86 / 20.67 / 20.24$\\
\midrule
$\mathrm{CaZrH_6Ru}$ & $+1.0$ & $F\bar{4}3m$ & $+2.10$ & $4.95$ & $1.040$ & $-7.34$ & --- & Excluded (itinerant FM)\\
$\mathrm{Li_2ZrNbH_{12}Ru_2}$ & $+0.5$ & $R3$ & $+1.20$ & $3.99$ & $1.151$ & $-40.02$ & --- & Excluded (itinerant FM)\\
$\mathrm{LiNbH_6Ru}$ & $+1.0$ & $F\bar{4}3m$ & $-1.46$ & $5.10$ & $1.668$ & $-27.96$ & --- & Excluded (soft + FM)\\
$\mathrm{Na_2ZrNbH_{12}Ru_2}$ & $+0.5$ & $R3$ & $-4.47$ & --- & --- & --- & --- & Excluded (soft phonon)\\
$\mathrm{NaNbH_6Ru}$ & $+1.0$ & $F\bar{4}3m$ & $-26.35$ & --- & --- & --- & --- & Excluded (soft phonon)\\
\bottomrule
\end{tabular*}
\end{table*}

\subsubsection{Discussion and Limitations}

Together, Secs.~\ref{sec:ch3b_v21} and \ref{sec:ch3b_supercond} demonstrate a complete end-to-end consequence of replacing neural density decoders with a zero-parameter physical basis and latent SCF loop: once a frozen foundation potential reconstructs charge-conserving density derivatives on demand, conventional superconductivity can be computed directly in real space without Wannier fitting, DFPT perturbation grids, or displaced DFT probes---turning a multi-week cluster campaign into a $22.9$-minute evaluation of $112$ preselected GNoME prototypes (narrowed from $554{,}054$ catalog entries) and an explicit, magnetism- and stability-audited doping study ($120$ relaxed structures and $11$ dense-$\mathbf{q}$ EPC evaluations in total) that predicts ambient-pressure $T_c \approx 49$--$51$~K in $\mathrm{MgZrH_6Ru}$ and $\mathrm{LiMgZr_2H_{12}Ru_2}$.

In keeping with the falsification discipline of this monograph, four clear physical boundaries delimit these predictions and define the exact real-space verification still required before claiming experimental ambient-pressure superconductivity:
(1)~\emph{Harmonic, isotropic, scalar-relativistic scope}: all EPC integrals assume harmonic phonons, isotropic Allen--Dynes pairing ($\mu^* = 0.10$), and scalar relativity without spin--orbit coupling or quantum nuclear anharmonicity (which can substantially renormalize light hydrogen vibrations);
(2)~\emph{Smearing and mesh sensitivity}: the $T_c$ ranking between $\mathrm{MgZrH_6Ru}$ ($49.04$~K at $20$~mRy; $52.85 / 50.95 / 49.04$~K across nested $2^3 / 3^3 / 6^3$ $\mathbf{q}$ grids) and $\mathrm{LiMgZr_2H_{12}Ru_2}$ ($51.44$~K at $15$~mRy vs.\ $47.63$~K at $20$~mRy) shifts around the $50$~K mark with smearing and sampling, and $\mathrm{NaCaZr_2H_{12}Ru_2}$ is sensitive to supercell length along the ordering axis;
(3)~\emph{PAW-to-NC transfer and residual stresses}: the bonding deformation response trained on PAW densities is transferred approximately onto NC states at ML-relaxed geometries carrying small residual QE pressures ($+0.33$ to $+0.48$~GPa in the winning doped cells); and
(4)~\emph{Thermodynamic and magnetic phase competition}: our audit checked one collinear ferromagnetic seed per ordered stoichiometry without full convex-hull phase-diagram synthesis analysis or antiferromagnetic/spin-spiral searches. Full DFT structural relaxation, anharmonic SSCHA phonons, and experimental synthesis remain the decisive next tests for $\mathrm{MgZrH_6Ru}$ and $\mathrm{LiMgZr_2H_{12}Ru_2}$.

\part{Latent Atomistic Dynamics and Kinetics}

\section{Latent-Space Adiabatic Molecular Dynamics (\texttt{PxD-LatentMD v0.2.0})}\label{sec:ch4_md}

\subsection{Introduction}

Anharmonic lattice dynamics, finite-temperature phonon spectra, and proton
fluctuations govern thermal conductivity, dielectric loss, and phase stability
across wide-bandgap power semiconductors ($\mathrm{GaN}$, $\mathrm{AlN}$,
$\mathrm{SiC}$), refractory oxides ($\mathrm{MgO}$), and high-pressure
superconducting hydrides (\hs{}). Resolving low-frequency vibrational spectra
and long-time mechanical conservation requires trajectories spanning tens of
thousands of femtosecond steps without systematic energy drift. Yet conventional
molecular dynamics ``opens the box'' at every $0.5$--$1$~fs increment: even when
a vibrating crystal revisits nearly identical bonding environments thousands of
times, Born--Oppenheimer \emph{ab initio} molecular dynamics (AIMD) re-solves
the Kohn--Sham ground state from scratch at exported Cartesian coordinates
(restricting runs to picoseconds), classical empirical potentials miss
deformation-induced electronic softening altogether, and modern equivariant
machine-learned interatomic potentials (MLIPs)~\citep{Batzner2022,EqV3}
repeatedly rebuild periodic neighbor graphs and execute tens of tensor-product
message-passing layers ($483$--$729$~ms/step for foundation backbones) merely to
shift nuclei by fractions of a picometer. Conversely, direct coarse-step
trajectory generators that skip Hamiltonian force integration lose symplectic
energy conservation, while naive local Taylor expansions around reference
configurations inject discontinuous, nonconservative potential-energy jumps
whenever anharmonic excursions force a switch between reference charts.

The variational \texttt{PxD-World} architecture offers a clean structural way
out of this dilemma because it separates deep geometric feature extraction from
fast test-time self-consistent field (SCF) relaxation of $147N$ atom-centered
multipoles. This separation invites a direct question: can we keep the
trajectory device-resident inside a local electro-atomic latent chart---avoiding
per-step coordinate re-import, graph reconstruction, and deep backbone passes
altogether---while keeping live electronic multipole relaxation active and
stitching chart transitions smoothly enough to eliminate switching work errors?

\texttt{PxD-LatentMD v0.2.0} realizes this zero-reimport adiabatic evolution
around cached reference geometries, or \emph{anchors}. Within an anchor chart,
the periodic graph topology and deep trial features remain cached on the
accelerator while bond vectors, reciprocal phases, and the variational
multipole minimum $x_*(\RR)$ evolve continuously with nuclear motion, decoding
unwrapped Cartesian trajectories and forces without invoking the full backbone.
The fundamental challenge arises when anharmonic excursions or proton motion
drive the crystal toward the boundary of a chart's trust region, forcing the
box to open briefly to establish or restore a neighboring anchor. Because two
local Taylor-corrected charts need not assign identical energies to the same
coordinates, switching charts instantaneously injects a nonconservative
potential-energy jump without mechanical work.

\begin{figure*}[t]
\centering
\includegraphics[width=17.78cm]{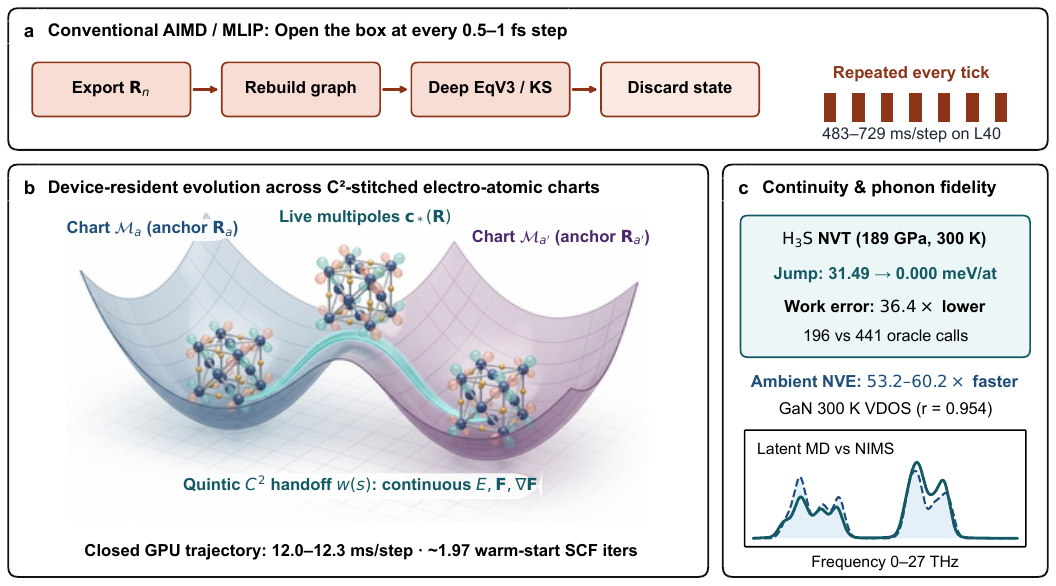}
\caption{\label{fig:ch4_concept}Paradigm of device-resident adiabatic dynamics across
$C^2$-stitched electro-atomic charts.
(a) Conventional AIMD and deep-MLIP loops repeatedly export Cartesian snapshots,
rebuild periodic neighbor graphs, evaluate deep backbones, and discard electronic
state at every $0.5$--$1$~fs step ($483$--$729$~ms/step on an NVIDIA L40).
(b) \texttt{PxD-LatentMD v0.2.0} evolves trajectories inside local anchored
electro-atomic charts $(\mathcal{M}_a, \mathcal{M}_{a'})$ with live warm-started
multipole relaxation $\cc_*(\RR)$ ($\sim 1.97$ SCF iterations/step) and smooth
quintic $C^2$ chart handoffs $w(s)$ ($12.0$--$12.3$~ms/step).
(c) Summary payoffs: eliminating switching energy jumps ($31.49 \to 0.000$~meV/atom)
and lowering peak discrete work errors by $36.4\times$ in $189$~GPa \hs{} NVT,
while accelerating ambient-crystal NVE dynamics by $53.2\times$--$60.2\times$
and preserving the mass-weighted wurtzite GaN VDOS ($r_{\rm fold}=0.954$).}
\end{figure*}

Figure~\ref{fig:ch4_concept} illustrates how \texttt{PxD-LatentMD v0.2.0}
resolves this handoff by blending overlapping charts through a $C^2$ quintic
transition while maintaining live electronic stationarity on each active branch.
We test this latent-evolution engine in two complementary regimes against the
full frozen Hyd81 \texttt{PxD-SCF} + \texttt{SADL} model (denoted below as the
oracle). First, large-amplitude hydrogen motion in megabar \hs{} at $300$~K
repeatedly triggers chart handoffs, directly testing switching continuity,
discrete mechanical work conservation, and oracle rebuild economy between
v0.1.0 and v0.2.0. Second, $2000$-step trajectories within a single fixed chart
across four ambient polar and covalent crystals (GaN, AlN, SiC, and MgO) and
compressed hydrides measure the pure per-step latent speedup ($53\times$--$60\times$
on ambient crystals) and test whether broadened mass-weighted vibrational
densities of states (VDOS) match independent first-principles harmonic
benchmarks.

\subsection{Model and Methods}

\begin{figure*}[t]
\centering
\includegraphics[width=17.78cm]{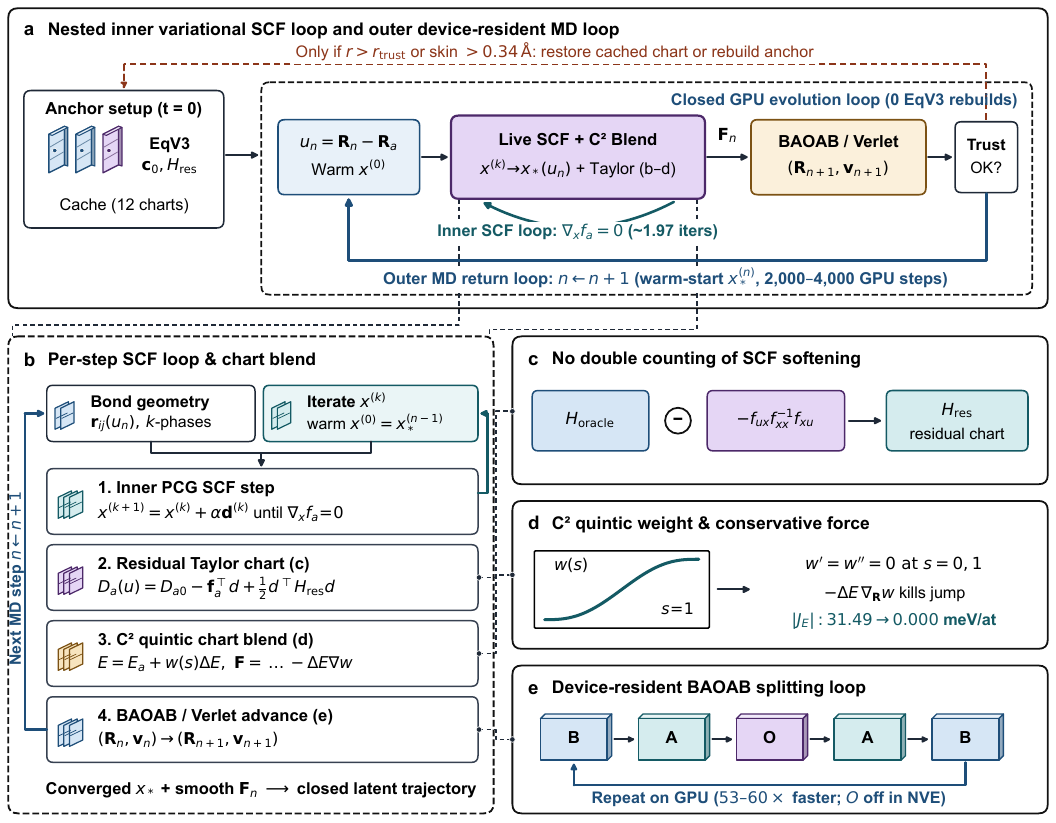}
\caption{\label{fig:ch4_arch}Nested inner SCF loop and outer device-resident
propagation loop in \texttt{PxD-LatentMD v0.2.0}.
(a) Frozen EqV3 anchor setup ($t=0$, outside the MD loop) caches up to 12 charts;
inside the closed GPU loop, each step $n\leftarrow n+1$ runs an inner variational
SCF loop ($\nabla_x f_a=0$, $\sim 1.97$ PCG iterations from warm start $x_*^{(n-1)}$),
evaluates BAOAB/Verlet updates, and returns to the next step without EqV3 graph
rebuilds unless the trust radius or neighbor skin ($0.34~\AAu$ half-skin) triggers
chart restore/rebuild.
(b) Zoomed per-step workflow showing both the inner PCG SCF loop ($k\leftarrow k+1$)
and the outer time-step return loop ($n\leftarrow n+1$).
(c) Residual Hessian subtraction removing implicit electronic softening
$-f_{ux}f_{xx}^{-1}f_{xu}$ from $H_{\rm oracle}$ to prevent double counting.
(d) Exact $C^2$ quintic weight $w(s)$ ($w'=w''=0$ at $s=0,1$) and conservative
product-rule force $-\Delta E\,\nabla_{\RR}w$.
(e) Repeated BAOAB splitting loop on GPU ($O$ disabled in NVE).}
\end{figure*}

\paragraph{What an anchor stores.}
Consider $N$ atoms at unwrapped Cartesian positions $\RR$ in a fixed
periodic cell with row vectors collected in $L$. At $\RR_a$ the oracle
supplies an energy $U_a$, forces $\mathbf F_a$, relaxed coefficients
$\cc_a^*$ and the corresponding SCF shift $x_a^*$. We store the trial
features $h_{1a},s_{1a}$ and reconstruct the screening inputs from
them. Using the relaxed field as input would count the SCF shift twice.
We retain the edge indices and integer image shifts $\mathbf n_{ij}$.
At displacement $u=\RR-\RR_a$, the bond vectors
$\mathbf R_j-\mathbf R_i+\mathbf n_{ij}L$, the bond projections,
cutoff weights and reciprocal phases are recomputed
[Fig.~\ref{fig:ch4_arch}(a,b)].

Let $f_a(u,x)$ be the variational functional with these inputs, where
$x$ is the multipole shift from the trial coefficients. The electronic
part of the chart is
\begin{align}
 x_*(u)&=\arg\min_x f_a(u,x), &
 \bar f_a(u)&=f_a(u,x_*(u)).
 \label{eq:ch4_min}
\end{align}
The stationarity condition $f_x=0$ gives
$\nabla_u\bar f_a=f_u$ at the root. Differentiating the condition
gives $\partial_u x_*=-f_{xx}^{-1}f_{xu}$. Thus the curvature of
$\bar f_a$ contains the electronic relaxation term
$-f_{ux}f_{xx}^{-1}f_{xu}$. We must subtract this curvature when
building the residual Hessian to avoid counting the response twice.

\paragraph{Taylor expansion of the missing energy.}
Define $D_a(u)=U(\RR_a+u)-\bar f_a(u)$, where $U$ is the full
oracle energy. In unweighted Cartesian coordinates let
$P=(I_N-\mathbf 1\mathbf 1^\top/N)\otimes I_3$ and $d=Pu$.
The coefficients are
\begin{align}
 D_{a0}&=U_a-\bar f_a(0),\nonumber\\
 \mathbf f_a&=P[\mathbf F_a+\nabla_u\bar f_a(0)],\nonumber\\
 \mathbf K_a&=\sym[P\nabla_u^2 D_a(0)P].
 \label{eq:ch4_coeff}
\end{align}
Here $\sym A=(A+A^\top)/2$. Projection imposes the acoustic sum
rule on the correction. The local potential is
\begin{align}
 E_a(\RR)={}&\bar f_a(u)+D_{a0}-\mathbf f_a^\top d
             +\tfrac12 d^\top\mathbf K_a d \nonumber\\
            &+E_\theta(u,x_*(u))+V_{\rm wall}(\RR).
 \label{eq:ch4_chart}
\end{align}
The optional equivariant scalar $E_\theta$ multiplies cubic and
quartic relative displacements by learned coefficients that depend
on the relaxed shift. It leaves the harmonic expansion at the
origin intact. Its force requires
$\partial_u x_*$ even for a first derivative. The optional repulsive
wall uses absolute pair geometry so that its calibration survives
a change of origin. We differentiate the complete scalar to obtain
$\mathbf F^{(a)}=-\nabla_{\RR}E_a$.

The implementation supports force differentiation or central
differences. In the latter case, with residual force
$\mathbf g(u)=-\nabla_uD_a(u)$, column $j$ before projection is
$[\mathbf g(-\delta\mathbf e_j)-\mathbf g(+\delta\mathbf e_j)]/
(2\delta)$. Without symmetry reduction, one reference and two displacements per coordinate cost
$1+6N$ oracle evaluations. The dense residual Hessian requires
quadratic storage even though each evaluation reuses the graph.

\paragraph{Electronic prediction and acceptance.}
Each active chart maintains its own SCF history. A warm start uses
the last solution. The undamped extended-Lagrangian predictor
\citep{Niklasson2008,Steneteg2010} instead supplies the next seed
\begin{equation}
 y_{n+1}=2y_n-y_{n-1}+\kappa(x_{*,n}-y_n),
 \qquad \kappa=(h\omega_{\rm XL})^2,
 \label{eq:ch4_xl}
\end{equation}
where $h$ is the ionic time step. Both initial auxiliary values equal
the first converged root. A preconditioned Polak--Ribi\`ere$^+$
iteration with Armijo backtracking \citep{Polak1969,Gilbert1992,Armijo1966}
refines the seed. In the single-precision tests the root-mean-square
(RMS) electronic gradient must be at most $2\times10^{-6}$ within
60 iterations. Failure stops force evaluation. A small residual
certifies stationarity within the chart but says little about the
error introduced by freezing features.

\paragraph{When to change charts.}
At each monitored frame, including the initial frame, the displacement
test uses the largest unwrapped atomic excursion,
\begin{equation}
 \rho_a(\RR)=\max_i\|\mathbf R_i-\mathbf R_{a,i}\|>r_{\rm trust}.
 \label{eq:ch4_trust}
\end{equation}
Two optional tests flag a shortest periodic pair distance below a
fraction of its anchor value, or a changed neighbor list, including
image shifts, after motion exceeding half the neighbor skin. The
algorithm searches the cache for an admissible reference before
building a new one. A smaller return radius permits restoration of
the initial chart when no transition is in progress. This hysteresis
reduces repeated switches near the boundary.

\paragraph{Joining two energies.}
Let $\RR_t$ be the fixed configuration at which a transition to chart
$a'$ is triggered. This need not coincide with $\RR_{a'}$ on a cache
hit. For blend width $b>0$ define
\begin{align}
 q&=P(\RR-\RR_t), & s&=\min\{1,\|q\|/(\sqrt{N}b)\},\nonumber\\
 w(s)&=10s^3-15s^4+6s^5.&&
 \label{eq:ch4_w}
\end{align}
For one atom or a purely rigid nonzero shift between anchors, the
code uses $P=I$ in $q$ to allow completion by translation. The
switch thus measures RMS motion from the trigger. It can reverse
before completion if the trajectory turns back. A zero width selects
the legacy instantaneous exchange.

Writing $\Delta E=E_{a'}-E_a$ at the current geometry, the energy
and force during a transition are
\begin{align}
 E&=E_a+w\Delta E,\nonumber\\
 \mathbf F&=(1-w)\mathbf F^{(a)}+w\mathbf F^{(a')}
             -\Delta E\,\nabla_{\RR}w,\nonumber\\
 \nabla_{\RR}w&=\frac{30s(1-s)^2}{Nb^2}\,q,\qquad 0<s<1 .
 \label{eq:ch4_mix}
\end{align}
The last force term accounts for work associated with the change
of weights. At $s=0,1$ the code directly selects the corresponding
branch. Both $w'=30s^2(1-s)^2$ and
$w''=60s(1-s)(1-2s)$ vanish there. In particular, the leading
correction at the origin is $O(\|q\|^3)$ despite the norm in $s$.
For smooth branches, energy, force and curvature therefore match
at each endpoint [Fig.~\ref{fig:ch4_arch}(d)]. If a second trigger
occurs during a transition, its source is the entire current mixture.
Blends compose in order and older branches can be retired once the
new weight reaches unity.

\paragraph{Ionic propagation.}
Let $M$ denote the diagonal mass matrix and use consistent mechanical
units. A half kick is $B\colon\mathbf v\leftarrow\mathbf v+
(h/2)M^{-1}\mathbf F$, and a half drift is
$A\colon\RR\leftarrow\RR+(h/2)\mathbf v$. Velocity Verlet applies
$B\,A\,A\,B$ with a fresh force at the new position. This map is
symplectic for a fixed Hamiltonian \citep{Hairer2006}. For a
Langevin bath at temperature $T$, the BAOAB sequence \citep{ch4_Leimkuhler2013} inserts
\begin{align}
 O\colon\quad \mathbf v&\leftarrow
 \lambda\mathbf v+\sqrt{1-\lambda^2}\,\boldsymbol\eta,\nonumber\\
 \lambda&=e^{-\gamma h},\qquad
 \boldsymbol\eta=\Pi_{\rm cm}(k_{\rm B}T M^{-1})^{1/2}\boldsymbol\xi
 \label{eq:ch4_ou}
\end{align}
between the two half drifts [Fig.~\ref{fig:ch4_arch}(e)].
Here $\boldsymbol\xi$ is a standard normal vector and $\Pi_{\rm cm}$
subtracts the mass-weighted mean velocity, as for the initial draw.
The stochastic step exchanges energy with the bath. Even in isolated
dynamics the history of chart selection precludes inferring a global
symplectic map from the local Verlet update.

\subsection{Results and Discussion}

\paragraph{Hydrogen motion at high pressure.}
The eight-atom $Im\bar{3}m$ \hs{} cell has a lattice parameter of
$3.00~\AAu$ and an oracle pressure of $188.56$~GPa at equilibrium.
The pressure characterizes the starting structure. The cell remains
fixed. Both releases started from this structure with the same
center-of-mass-free velocities and Langevin noise sequence (seed
2027). We used 4000 steps of $0.5$~fs, a 300~K bath,
$\gamma=0.05~{\rm fs}^{-1}$ and $\kappa=1.8$. Both runs used an
NVIDIA L40. A central force difference with
$\delta=0.001~\AAu$ costs 49 oracle evaluations per anchor.

The legacy run switched immediately when the trust test failed.
Both releases used $r_{\rm trust}=0.35~\AAu$ and a return radius
of $0.30~\AAu$. Version 0.2.0 checked every step, with a cache of
12 anchors, a minimum separation ratio of 0.78, a neighbor skin
of $0.68~\AAu$ and blend width $b=0.055~\AAu$.
The first new trigger occurred at step 993, when the largest
displacement was only $0.34781~\AAu$. The neighbor list had
changed beyond half the skin. Of the four rebuilds, three followed
topology changes and one followed a radius violation. Each was
followed by a return to the cached base.

\begin{figure}[!t]
\centering
\includegraphics[width=8.60cm]{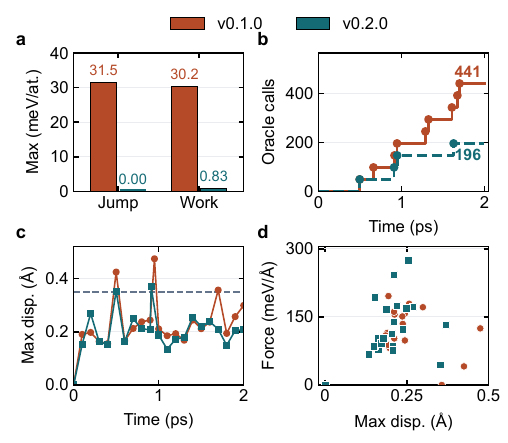}
\caption{\label{fig:ch4_h3s}Changing the reference in \hs{} at
188.56~GPa, 300~K and fixed volume over 2~ps on an NVIDIA L40.
Rust denotes v0.1.0 and teal v0.2.0. (a) Maximum absolute
same-position energy jump and maximum one-step work discrepancy.
(b) Cumulative oracle calls to rebuild anchors ($49$ calls/rebuild;
restores add zero calls; dashed curve tracks v0.2.0).
(c) Largest atomic displacement from equilibrium at audited frames
(dashed line: $0.35~\AAu$).
(d) Force-component RMSE against the full oracle at those coordinates.}
\end{figure}

\begin{table}[t]
\caption{\label{tab:ch4_h3s}Matched 2~ps \hs{} NVT runs at 300~K.
$J_E$ and $J_F$ compare the same geometry across a switch.
Energy quantities are in meV/atom. The last two rows compare each
trajectory with oracle evaluations on its own 22 audited frames.
Temperature and bond length are means and standard deviations.}
\centering
\small
\begin{ruledtabular}
\begin{tabular}{lrr}
Quantity & v0.1.0 & v0.2.0\\
\hline
Maximum $|J_E|$ & 31.487 & 0.000\\
Maximum $J_F$ (eV/$\AAu$) & 1.6343 & 0.0000\\
Maximum $\epsilon_n$ & 30.240 & 0.830\\
Median $\epsilon_n$ & 0.001161 & 0.000685\\
New builds / restores & 9 / 9 & 4 / 4\\
Rollout oracle calls & 441 & 196\\
Time (ms/step) & 139.521 & 90.982\\
Mean SCF iterations & 1.9125 & 1.97375\\
Peak H excursion ($\AAu$) & 0.47459 & 0.36942\\
Frames beyond $0.35~\AAu$ & 114 & 15\\
Mean H MSD ($\AAu^2$) & 0.023756 & 0.021732\\
Final H MSD ($\AAu^2$) & 0.030264 & 0.020071\\
H--S distance ($\AAu$) & $1.507\pm0.076$ & $1.505\pm0.084$\\
Temperature (K) & $301.98\pm98.35$ & $297.88\pm94.85$\\
Energy RMSE & 2.947 & 3.381\\
Force RMSE ($\mf$) & 121.463 & 138.700\\
\end{tabular}
\end{ruledtabular}
\end{table}

\paragraph{Separating a switch from an integration step.}
We measure $J_E=(E_{\rm after}-E_{\rm before})/N$ and
$J_F=\max_i\|\mathbf F_{i,\rm after}-\mathbf F_{i,\rm before}\|$
while holding the trigger positions fixed. For a finite step we
instead compare the potential increment with trapezoidal force work,
\begin{align}
 \epsilon_n=\frac{1}{N}\Big|&E_{n+1}-E_n \nonumber\\
 &+\tfrac12(\mathbf F_{n+1}+\mathbf F_n)^\top
                  (\RR_{n+1}-\RR_n)\Big| .
 \label{eq:ch4_work}
\end{align}
This diagnostic remains meaningful with a thermostat because it
involves potential energy and conservative forces alone.

The largest instantaneous jump fell from 31.487 to
0.000~meV/atom [Table~\ref{tab:ch4_h3s},
Fig.~\ref{fig:ch4_h3s}(a), and Fig.~\ref{fig:ch4_dynamics}(a)]. The archived incoming energies show
why the distinction matters. An instantaneous exchange at the
\emph{new} run's own trigger positions would have produced a maximum
absolute jump of 18.987~meV/atom. All eight blended activations
instead preserved both energy and force exactly. Each transition
reached unit weight within 4--10 steps. The largest work discrepancy
fell from 30.240 to 0.830~meV/atom, a factor of 36.454 using the
unrounded values. The finite remainder measures an error that
endpoint matching alone cannot eliminate.

The staircase in Fig.~\ref{fig:ch4_h3s}(b) follows directly from
the rebuild cost. Nine builds required 441 calls and four required
196. Restoring an anchor cost no full evaluation. The synchronized
times include those rebuilds and exclude initial preparation, fitting
and oracle audits. The lower cost coincided with fewer large hydrogen
excursions [Fig.~\ref{fig:ch4_h3s}(c)]. The hydrogen mean-square
displacement (MSD) is the mean over H sites of the squared distance
from their initial positions. The mean H--S distance changed by less
than $0.002~\AAu$, while its distribution broadened.

\paragraph{Continuity and prediction accuracy.}
Several changes accompany the switch. The archived v0.1.0 correction
used 16 channels and 50 thermal samples. The new fit used 32 channels,
192 thermal, 32 amplified and 32 compressed configurations, followed
by supervision over four-step trajectories. A short-range wall adds
$40~{\rm eV}\,[\max(0,0.85r_0-r)/r]^3$ per interacting pair image
at distance $r$, where $r_0$ is the original reference minimum for
that pair type. Thus the version comparison cannot assign the
reduction in rebuild count to the switching polynomial alone.

At 100~fs intervals and at the largest excursion, the oracle was
reevaluated on each trajectory [Fig.~\ref{fig:ch4_h3s}(d)]. The
root-mean-square error (RMSE) of force components increased from
$121.463$ to $138.700~\mf$. Since the two trajectories diverge,
we also scored the equilibrium charts on the same 1001 oracle
frames from an independent 0.5~ps NVE test. Force RMSE rose from
$124.842$ to $137.455~\mf$ and energy RMSE from 2.400 to
2.678~meV/atom. Neither independent latent NVE run changed charts.
The maximum absolute drift in total energy was 0.1353 and
0.1174~meV/atom, respectively. The improved work balance thus
coexists with larger errors in the local forces.

\paragraph{Vibrations within one chart.}
For wurtzite GaN, AlN and SiC and rocksalt MgO, we retained the
NIMS PBE cell and relaxed the symmetry-allowed internal coordinate
where applicable. The vibrational references come from NIMS
finite-displacement data \citep{TogoNIMS,Togo2015}. We used the
same frozen checkpoint as in \hs{}, with a distinct anchor per
crystal and no fitted anharmonic correction. Pure translations of
the supercell reduce the number of inequivalent sites to four for
the wurtzites and two for MgO. Central differences at
$0.003~\AAu$ thus required 25 and 13 oracle calls, respectively,
including the reference.

The MD cells contained 72 atoms for each wurtzite and 64 for MgO.
Starting from thermal displacements and velocities initialized at
300~K, we propagated each system for 2000 NVE steps of 1~fs.
The mean kinetic temperatures were 287.79--288.39~K. The temperature
specifies the preparation, with no thermostat during propagation.
All four runs used one chart and made zero rollout oracle calls.
Each full-oracle comparison started from the same positions and
velocities and ran for 200 steps.

\begin{figure*}[t]
\centering
\includegraphics[width=17.78cm]{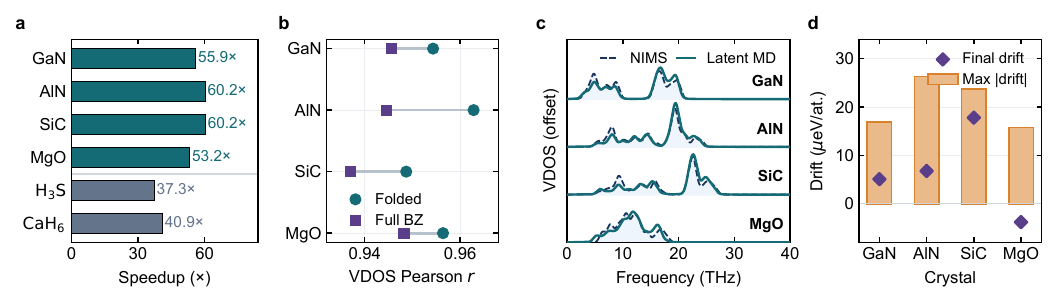}
\caption{\label{fig:ch4_ambient}Cost and accuracy of fixed-chart
NVE dynamics initialized at 300~K. (a) Per-step speedup on the
NVIDIA L40 for ambient crystals (teal) and separate high-pressure
hydride tests (slate), excluding setup. (b) Pearson correlation of
mass-weighted MD spectra with harmonic NIMS spectra folded into
the MD cell (teal circles) or sampled over the full Brillouin zone
(plum squares). Lines pair results for the same material.
(c) Unit-area spectra in $\mathrm{THz}^{-1}$, vertically offset for
clarity. Solid teal denotes MD and dashed navy with shading denotes
the folded harmonic reference, both with $0.5$~THz Gaussian broadening
and no frequency alignment.
(d) Total-energy drift relative to the initial frame over 2000 latent
steps (in $\mu\mathrm{eV}/\text{atom}$; orange bars show the largest
absolute drift and plum diamonds the signed final drift; same-geometry
force RMSEs are listed in Table~\ref{tab:ch4_ambient}).}
\end{figure*}

\begin{table*}[t]
\caption{\label{tab:ch4_ambient}Fixed-anchor NVE dynamics on an NVIDIA
L40. The setup time $t_a$ is in seconds. Oracle and latent times
$t_U,t_L$ are in ms/step and their ratio excludes setup.
$\sigma_R$ is the position RMSE in $\AAu$ between trajectories over
the first 201 frames. $\sigma_F$ is the force-component RMSE in
$\mf$ on those same oracle geometries. $\delta H$ is the signed
final change of total energy per atom and $D_H$ the largest absolute
change, both in meV/atom over the full latent run. The last two
columns give Pearson correlations with folded and full-zone harmonic
spectra after mass weighting the MD signal.}
\centering
\begin{ruledtabular}
\begin{tabular}{lrrrrrrrrrrr}
Crystal & $N$ & $t_a$ & $t_U$ & $t_L$ & $t_U/t_L$ &
$\sigma_R$ & $\sigma_F$ & $\delta H$ & $D_H$ &
$r_{\rm fold}$ & $r_{\rm BZ}$\\
\hline
GaN & 72 & 16.923 & 681.974 & 12.190 & 55.94 & 0.01053 & 113.433 & $+0.005086$ & 0.016954 & 0.9543 & 0.9456\\
AlN & 72 & 18.567 & 728.804 & 12.108 & 60.19 & 0.00966 & 113.223 & $+0.006782$ & 0.026279 & 0.9628 & 0.9445\\
SiC & 72 & 18.571 & 724.092 & 12.020 & 60.24 & 0.00900 & 105.425 & $+0.017802$ & 0.023736 & 0.9487 & 0.9371\\
MgO & 64 &  8.598 & 652.173 & 12.257 & 53.21 & 0.02542 & 101.305 & $-0.003815$ & 0.015736 & 0.9564 & 0.9482\\
\end{tabular}
\end{ruledtabular}
\end{table*}

The cost per step fell by factors of 53.21--60.24
[Table~\ref{tab:ch4_ambient} and Fig.~\ref{fig:ch4_ambient}(a)].
These ratios divide the measured time per oracle step by the time
per latent step. Both include the initial force evaluation in the
run time. The setup cost matters on this time scale. For example,
the SiC chart took 18.571~s to construct and the subsequent 2~ps
trajectory took 24.040~s to propagate.

Separate high-pressure NVE timings provide two smaller-cell
comparisons with the same type of quadratic residual. For eight-atom
\hs{}, the oracle and latent costs were 482.840 and
12.959~ms/step over 1000 steps ($37.26\times$). For 14-atom
\ca{} at 185.00~GPa, they were 636.567 and 15.551~ms/step over
200 steps ($40.93\times$). Both used $0.5$~fs steps and a 300~K
velocity initialization. The \ca{} anchor alone cost 85 oracle
calls. These benchmarks differ in composition and duration and
cannot determine a scaling exponent. The \hs{} timing here belongs
to the earlier fixed-chart study, separate from the matched NVT
release comparison.

\paragraph{Which spectrum does MD reproduce?}
For $L_t=2001$ velocity samples we compute the mass-weighted power
\begin{equation}
 S_k=\frac{1}{N L_t}\sum_{i=1}^{N}m_i
 \left\|\sum_{n=0}^{L_t-1}\mathbf v_i(nh)
  e^{-2\pi {\rm i}kn/(2L_t)}\right\|^2 .
 \label{eq:ch4_vdos}
\end{equation}
The transform uses zero padding to $2L_t$ without subtracting the
sample mean. We discard the zero-frequency bin, apply a Gaussian
of standard deviation $0.5$~THz and normalize each spectrum to unit
area. We compare all 2001 points of the common 0--40~THz grid
without shifting peaks. The folded harmonic reference includes only
wave vectors commensurate with the MD supercell. A second reference
samples the full Brillouin zone (BZ) on a $\Gamma$-centered
$24^3$ mesh.

The folded correlations span 0.9487--0.9628. Each full-zone
correlation is lower, with values of 0.9371--0.9482
[Fig.~\ref{fig:ch4_ambient}(b)]. The mass weighting is consequential.
For GaN, the original equal-weight velocity spectrum gives a folded
correlation of 0.7853. Weighting the same trajectory by the atomic
masses raises it to 0.9543. The MD spectrum still underestimates
the low-frequency peak near 5~THz [Fig.~\ref{fig:ch4_ambient}(c)].

Small drift and spectral agreement probe different properties from
instantaneous force accuracy. Figure~\ref{fig:ch4_dynamics}(b--d) illustrates
the 72-atom wurtzite GaN $3\times 3\times 2$ supercell rollout in detail:
over $2000$ NVE steps on a single anchored chart, total energy oscillates
within $\pm 0.0170$~meV/atom while the live self-consistent multipole vector
$\Delta\|\cc_*\|$ breathes continuously with the thermal lattice motion and
the mass-weighted velocity spectrum reproduces both the acoustic and high-frequency
optical phonon branches up to $28$~THz ($r_{\rm fold}=0.9543$). Although the largest absolute change
in total energy never exceeded 0.02628~meV/atom across the four crystals
[Fig.~\ref{fig:ch4_ambient}(d)], the force RMSE on the oracle geometries
spanned $101.305$--$113.433~\mf$ (Table~\ref{tab:ch4_ambient}). Comparing forces at equal times
on the two independently evolving trajectories gives still larger
errors of $202.066$--$263.602~\mf$, since these include the effect
of the separating trajectories.

\begin{figure*}[!tbp]
\centering
\includegraphics[width=17.78cm]{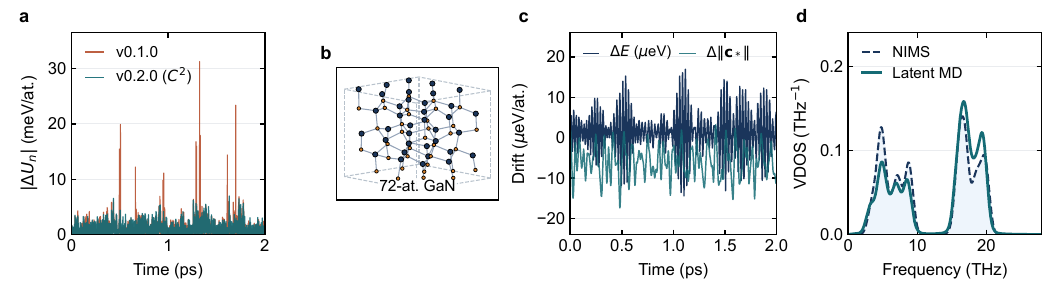}
\caption{\label{fig:ch4_dynamics}Stepwise continuity in high-pressure \hs{}
and live multipole NVE dynamics in 72-atom wurtzite GaN.
(a) Step-to-step potential-energy increments $|\Delta U_n|$ across 4000
Langevin steps ($2$~ps) of $188.56$~GPa \hs{} at $300$~K, showing discrete
chart-switching spikes up to $31.49$~meV/atom in v0.1.0 (rust) eliminated by
$C^2$ quintic blending in v0.2.0 (teal).
(b) Three-dimensional view of the 72-atom wurtzite GaN $3\times 3\times 2$
supercell at $t=1.0$~ps (Ga navy, N orange) with $3\times$ magnified
instantaneous $300$~K thermal displacements.
(c) Microcanonical total-energy drift $\Delta E_{\rm tot}(t)$ (navy,
bounded within $\pm 17~\mu\mathrm{eV}/\text{atom}$) overlaid with the
rescaled live variational multipole shift $\Delta\|\cc_*\|$ (teal) over
$2$~ps without rollout oracle rebuilds.
(d) Mass-weighted GaN vibrational density of states ($0$--$28$~THz) from
the $2$~ps latent NVE rollout (teal solid) versus the supercell-folded NIMS
harmonic reference (navy dashed, $r_{\rm fold}=0.9543$).}
\end{figure*}

\paragraph{Data provenance.}
The matched release test uses
\path{v020_h3s_upgrade_benchmark.json}. The ambient timings, drift
and force tests use \path{ambient_nims_300k_benchmark.json}.
The mass-weighted spectra come from the \texttt{ambient} block of
\path{paper_benchmark_summary.json}, matched by trajectory archive
hash. The additional hydride timings use
\path{hyd81_300k_gpu_benchmark.json} and
\path{hyd81_cah6_scaling.json}. The plotting script
\path{plot_ch4_adiabatic_md.py} recomputes the eight spectral
correlations from the saved curves.

\subsection{Discussion and Limitations}

Taken together, the \hs{} and ambient-crystal benchmarks clarify what
device-resident latent evolution buys and where the box must still be reopened.
Eliminating per-step structure re-imports and deep equivariant graph passes
accelerates propagation by $53.21\times$--$60.24\times$ per step on ambient
crystals (and $37.26\times$--$40.93\times$ on compressed hydrides) while
retaining live variational multipole relaxation and reproducing folded
first-principles VDOS envelopes ($r = 0.9487$--$0.9628$). When thermal motion
leaves a chart's trust radius, $C^2$ quintic blending with the explicit weight
gradient $-\Delta E\,\nabla w$ removes instantaneous switching energy jumps
($31.487 \to 0.000$~meV/atom) and cuts peak single-step discrete work errors by
$36.4\times$, showing that local latent charts can be stitched into a
twice-differentiable global trajectory.

At the same time, the main approximation remains intrinsically local. Freezing
upstream graph features and truncating the oracle residual at second order
works best while coordination topology persists. Large-amplitude anharmonic
motion, ionic diffusion, phase compression, or bond breaking eventually drives
atoms beyond that neighborhood; even a single fast proton can trigger an anchor
rebuild when the bulk RMS displacement remains modest. Frequent rebuilds consume
oracle calls, and overlapping transitions require solving the SCF subproblem on
each active branch. Conversely, disabling trust-radius monitoring keeps the
trajectory fast even after its local Taylor expansion has lost validity.

Furthermore, $C^2$ continuity at chart boundaries must not be conflated with
uniform force accuracy away from the anchor. Narrowing the blend width $b$ at a
fixed inter-chart energy mismatch amplifies the switching force gradient in
Eq.~\eqref{eq:ch4_mix}, potentially requiring smaller integration steps, and on
audited NVE frames the local-chart force RMSE remains $101.3$--$113.4~\mf$ across
the four ambient crystals ($\mathrm{MgO}$, $\mathrm{GaN}$, $\mathrm{AlN}$,
$\mathrm{SiC}$) and $124.8$--$137.5~\mf$ in megabar \hs{} relative to
full per-step oracle evaluation. The archived \hs{} comparison samples one
$2$~ps noise realization, and the ambient benchmarks report single-GPU runs
without statistical error bars. Finally, all trajectories assume classical
nuclei, fixed simulation cells, and instantaneous electronic ground-state
stationarity---motivating both path-integral extensions for quantum protons and
the explicit non-adiabatic electronic reservoir introduced in
Section~\ref{sec:ch5_ttm}.

\section{Latent-Space Non-Adiabatic Two-Temperature Dynamics (\texttt{MDEF/TTM-MD})}\label{sec:ch5_ttm}

\subsection{Introduction}

Ultrafast non-equilibrium energy exchange between excited electrons and a
crystal lattice lies at the heart of femtosecond laser micromachining, warm
dense matter, radiation-damage cascades in fusion materials, and time-resolved
X-ray and ultrafast electron diffraction (UED)~\cite{Waldecker2016}. When a
femtosecond optical pulse strikes a metal, it deposits energy almost exclusively
into the conduction electrons, driving the electronic temperature $T_e$ to
thousands of kelvins within tens of femtoseconds while the ionic lattice remains
near ambient temperature. Capturing the ensuing picosecond equilibration has
remained a classic multi-decade challenge across theoretical physics because
existing tools break down from opposite sides. Continuum two-temperature PDEs
track macroscopic $T_e(t)$ and $T_l(t)$ profiles but lack atomic coordinates,
anharmonic force fields, and direct access to reciprocal-space diffraction
intensities; real-time time-dependent DFT and Ehrenfest dynamics are restricted
to dozens of atoms for $<100$~fs and miss spontaneous phonon emission; and
conventional Born--Oppenheimer AIMD or standard adiabatic MLIPs fail
\emph{physically} by projecting electrons back onto their $T_e = 0$ ground state
at every step---possessing neither an internal state variable to store thermal
electronic excitation nor a nonconservative dissipative channel to transfer heat
into lattice vibrations.

Keeping evolution inside an electro-atomic world model naturally bridges this
divide by augmenting the anchored latent state with an explicit,
energy-conserving electronic thermal reservoir: molecular dynamics with
electronic friction (MDEF) introduces electron--hole drag and fluctuating
Langevin forces~\cite{HeadGordon1995}, and coupling that stochastic exchange
step to a finite Sommerfeld electronic bath yields a closed two-temperature
molecular dynamics (\texttt{MDEF/TTM-MD}) engine in which hot electrons cool
self-consistently as lattice phonons warm~\cite{Duffy2007,ch5_phillips2009}.

We test this non-adiabatic latent dynamics zero-shot---reusing the frozen
hydride-trained \texttt{PxD-World} checkpoint without aluminum-specific weight
fitting---against the benchmark ultrafast electron diffraction (UED) experiment
of Waldecker \emph{et al.}~\cite{Waldecker2016} on a laser-pumped $30$~nm
polycrystalline face-centered cubic (fcc) Al film. Decoding real-space Bragg
attenuation on demand separates two distinct physical constraints: the late
steady-state increase in mean-squared displacement ($\Delta\mathrm{MSD}$) probes
strict total-energy bookkeeping and lattice stiffness under the absorbed optical
dose, whereas the sub-picosecond diffraction rise time probes how rapidly---and
into which phonon branches---the electronic reservoir deposits its energy. We
ask whether an anchored latent potential paired with an exact discrete energy
ledger and scalar electron--phonon coupling can reproduce the experimental
observable without fitting any parameter to the UED trajectory.

\subsection{Model and Methods}

\begin{figure*}[!t]
\centering
\includegraphics[width=17.78cm]{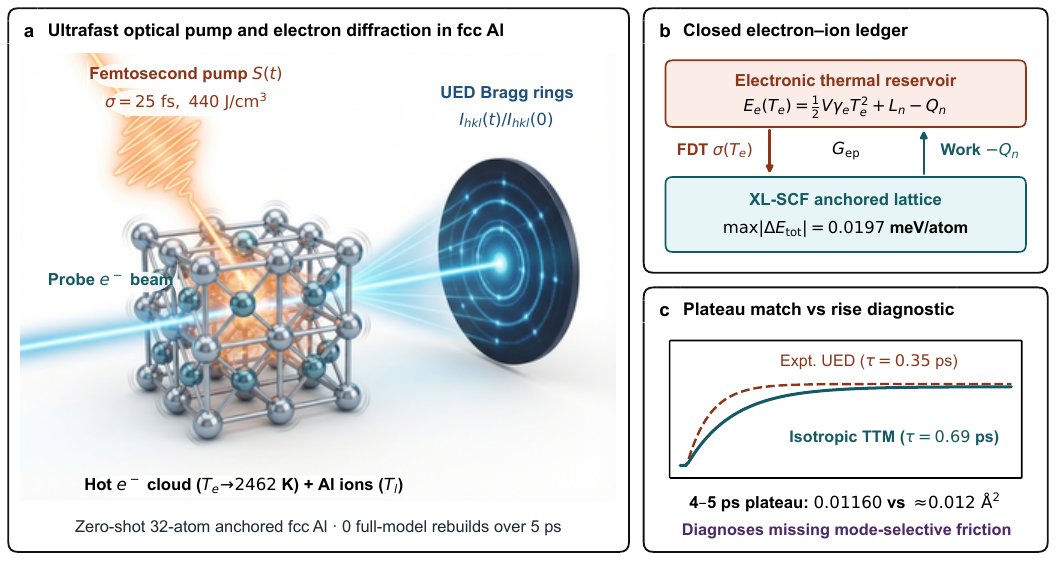}
\caption{\label{fig:ch5_concept}Ultrafast laser heating and electron-diffraction
readout in \texttt{MDEF/TTM-MD}.
(a) Schematic pump--probe experiment on zero-shot anchored 32-atom fcc Al: a
femtosecond optical pulse $S(t)$ ($\sigma=25$~fs, $440~\mathrm{J/cm^3}$) excites
a hot electronic bath ($T_e\to 2462$~K) permeating the initially cold lattice,
while a high-energy electron beam probes Debye--Waller Bragg ring attenuation
$I_{hkl}(t)/I_{hkl}(0)$.
(b) Closed two-reservoir energy ledger coupling the Sommerfeld electron bath
$E_e(T_e)$ to the XL-SCF anchored lattice via fluctuation--dissipation noise
$\sigma(T_e)$ and realized kinetic work $-Q_n$ ($\max|\Delta E_{\rm tot}|=0.0197$~meV/atom).
(c) Diagnostic contrast between the matched $4$--$5$~ps thermalized UED plateau
($0.01160$ vs.\ $\approx 0.012~\text{\AA}^2$) and the slower simulated MSD rise
under isotropic friction ($\tau=0.691$~ps vs.\ $0.350\pm 0.045$~ps~\cite{Waldecker2016}).}
\end{figure*}

\paragraph{Electronic reservoir and ionic dynamics.}
Figure~\ref{fig:ch5_concept} follows the energy from the pump to
the diffraction signal. Let $V$ be the cell volume and let $S(t)$
denote the absorbed power \emph{per cell}. For a Gaussian pulse of
energy density $D$, center $t_0$, and standard deviation $\sigma$,
we use
\begin{align}
 S(t)&=\frac{VD}{\sqrt{2\pi}\sigma}
       \exp\!\left[-\frac{(t-t_0)^2}{2\sigma^2}\right],\\
 C_e(T_e)&=V\gamma_e T_e,\qquad
 E_e(T_e)=\tfrac12 V\gamma_e T_e^2 .
 \label{eq:ch5_bath}
\end{align}
Here $\gamma_e$ is the volumetric Sommerfeld coefficient and the
electronic energy vanishes at zero temperature. The thermal
reservoir is distinct from the latent degrees of freedom used to
evaluate the conservative potential $U$. With ionic coordinates
$\mathbf R$, momenta $\mathbf P$, and diagonal mass matrix $M$,
the ionic energy is $E_{\rm ion}=U+K$, where
$K=\mathbf P^{\mathsf T}M^{-1}\mathbf P/2$.

In mass-weighted momentum coordinates
$\mathbf p=M^{-1/2}\mathbf P$, the Langevin equations are
\begin{align}
 \dot{\mathbf R}&=M^{-1/2}\mathbf p,\\
 \dot{\mathbf p}&=M^{-1/2}\mathbf F-\Gamma\mathbf p
                      +\boldsymbol\xi(t),\\
 \langle\boldsymbol\xi(t)\boldsymbol\xi(t')^{\mathsf T}\rangle
   &=2k_{\rm B}T_e\,\Gamma\,\delta(t-t').
 \label{eq:ch5_fdt}
\end{align}
The Gaussian force has zero conditional mean. Its covariance
uses the current electronic temperature. This fluctuation--dissipation
relation fixes the noise amplitude once the friction is specified. The conservative force is
$\mathbf F=-\nabla_{\mathbf R}U$. For $N$ atoms let $\Pi$ project
out the three mass-weighted translations and set $f=3N-3$.
The Al calculation takes
\begin{equation}
 \Gamma=\gamma_{\rm ep}\Pi,\qquad
 \gamma_{\rm ep}=\frac{VG_{\rm ep}}{f k_{\rm B}},\qquad
 T_l=\frac{2K}{f k_{\rm B}} .
 \label{eq:ch5_rate}
\end{equation}
The center of mass is at rest. All internal directions have the
same constant rate. In the continuous-time limit the conditional
mean power delivered to the ions by drag and noise is
\begin{equation}
 -2\gamma_{\rm ep}K+f\gamma_{\rm ep}k_{\rm B}T_e
 =VG_{\rm ep}(T_e-T_l).
\end{equation}
This identity connects the friction to the macroscopic
two-temperature equations
\begin{align}
 C_e\dot T_e&=S(t)-VG_{\rm ep}(T_e-T_l),\\
 C_l\dot T_l&=VG_{\rm ep}(T_e-T_l).
 \label{eq:ch5_ttm}
\end{align}
For comparison we integrate these equations separately with
$C_l=f k_{\rm B}$ for a classical harmonic reference. In the
atomistic calculation the instantaneous kinetic temperature can
fluctuate even at fixed total ionic energy.

\begin{figure*}[!t]
\centering
\includegraphics[width=17.78cm]{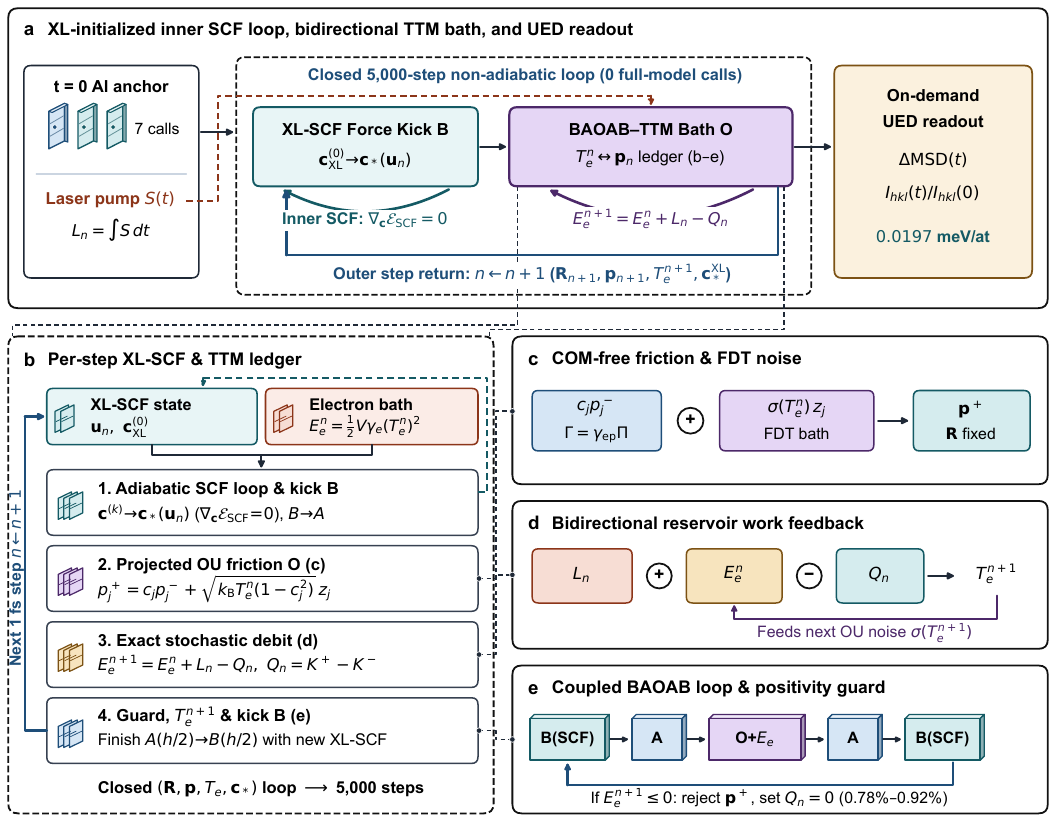}
\caption{\label{fig:ch5_architecture}Nested XL-SCF loop, bidirectional reservoir
feedback, and 5000-step latent loop in \texttt{MDEF/TTM-MD}.
(a) After a one-time $t=0$ Al anchor construction ($7$ oracle calls), the closed
5000-step loop pairs an inner adiabatic SCF loop ($\cc^{(0)}_{\rm XL}\to\cc_*(\mathbf{u}_n)$,
$\nabla_{\cc}\mathcal{E}_{\rm SCF}=0$, initialized by an extended-Lagrangian predictor)
with bidirectional BAOAB--TTM bath exchange ($E_e^{n+1}=E_e^n+L_n-Q_n$), returning
$(\RR_{n+1},\mathbf{p}_{n+1},T_e^{n+1},\cc_*^{\rm XL})$ at every $1$~fs step and
decoding UED intensities on demand.
(b) Zoomed per-step non-adiabatic cycle showing both the inner adiabatic SCF
return loop and the outer $1$~fs step return loop ($n\leftarrow n+1$).
(c) Center-of-mass-free Ornstein--Uhlenbeck friction $\Gamma=\gamma_{\rm ep}\Pi$
and FDT noise $\sigma(T_e^n)z_j$ at fixed positions.
(d) Bidirectional reservoir work feedback updating $T_e^{n+1}$ for the next step.
(e) Coupled BAOAB splitting loop with positivity guard rejecting proposals with
$E_e^{n+1}\le 0$ ($0.78\%$--$0.92\%$).}
\end{figure*}

\paragraph{Energy exchange in one time step.}
Figure~\ref{fig:ch5_architecture} shows the BAOAB
splitting~\cite{ch4_Leimkuhler2013}. Half force kicks (B) and
half position drifts (A) surround an Ornstein--Uhlenbeck (O)
step. The conservative kick and drift are symplectic. The full
step includes dissipation and noise. In an eigenbasis of
$\Gamma$, component $j$ with rate $\lambda_j$ evolves at the
incoming $T_e^n$ over a step $h$ as
\begin{align}
 c_j&=\exp(-\lambda_j h),\\
 p_j^+&=c_j p_j^-+
       \sqrt{k_{\rm B}T_e^n(1-c_j^2)}\,z_j ,
 \qquad z_j\sim\mathcal N(0,1).
 \label{eq:ch5_ou}
\end{align}
The $z_j$ are independent. Translation modes have $c_j=1$.
Since positions are fixed during O, its entire energy transfer
is a kinetic increment. For each realization we use
\begin{align}
 Q_n&=K^+-K^-,\qquad
 L_n=\int_{t_n}^{t_{n+1}}S(t)\,dt,\\
 E_e^{n+1}&=E_e^n+L_n-Q_n,\qquad
 T_e^{n+1}=\sqrt{\frac{2E_e^{n+1}}{V\gamma_e}} .
 \label{eq:ch5_exchange}
\end{align}
We integrate the Gaussian source analytically and compute
$Q_n$ from the factored difference of squared velocities to
reduce cancellation.
A proposal with $E_e^{n+1}\leq0$ leaves the velocities unchanged
and sets $Q_n=0$ while retaining $L_n$. Subtracting the realized
$Q_n$ accounts exactly for the stochastic exchange. Applying
the mean power in Eq.~(\ref{eq:ch5_ttm}) as a second energy
debit would count that exchange twice.

We test the entire integration, including the conservative
substeps, with the per-atom residual
\begin{align}
 H(t)&=E_{\rm ion}(t)+E_e(t),\\
 \Delta E_{\rm tot}(t)
 &=\frac{H(t)-H(0)-\int_0^t S(s)\,ds}{N}.
 \label{eq:ch5_balance}
\end{align}
We take the maximum absolute value over all times and all seeds
before any averaging. This test retains finite-step and
floating-point errors that could cancel in an ensemble mean.

\paragraph{Zero-shot Al protocol.}
We transfer the frozen PxD-SCF-v1 weights to Al without
retraining. This zero-shot test still requires a local Al
reference and prescribed thermal parameters. We repeat the
conventional fcc cell
$2\times2\times2$ times ($N=32$) and locate the root of its
hydrostatic pressure with Brent's method, starting at
$4.05~\text{\AA}$. The resulting cell remains fixed during MD.

At the reference sites $\boldsymbol\tau$ we construct the local
potential for displacements $\mathbf u=\mathbf R-\boldsymbol\tau$,
\begin{align}
 U(\mathbf u)&=\min_{\mathbf c}\mathcal E_{\rm SCF}(\mathbf u,\mathbf c)
                  + U_{\rm res}^{(2)}(\mathbf u),\\
 U_{\rm res}^{(2)}&=U_0-\mathbf f_0^{\mathsf T}\mathbf d
                    +\tfrac12\mathbf d^{\mathsf T}H_{\rm res}\mathbf d .
 \label{eq:ch5_anchor}
\end{align}
Here $\mathbf d_i=\mathbf u_i-N^{-1}\sum_j\mathbf u_j$. The residual
energy, force, and Hessian are the differences between the full frozen model and the relaxed local
functional at the reference. We compute both force responses by
central differences with a $0.003~\text{\AA}$ displacement.
One representative site and 32 translations supply all columns
from seven full-model calls including the reference. We enforce
the acoustic sum rule and diagonalize the mass-weighted total
Hessian on the internal subspace. An extended-Lagrangian
predictor~\cite{Niklasson2008} initializes each subsequent self-consistent
field (SCF) solve for the multipoles $\mathbf c$. The force uses the
converged solution. The nonadiabatic channel therefore enters
through the reservoir and the momentum update, while the
multipoles follow the ionic configuration adiabatically.

We initialize $T_e=T_l=300$~K. Independent Gaussian draws in the
93 harmonic coordinates and momenta are rescaled separately to
give $f k_{\rm B}(300~\mathrm K)/2$ in each quadratic part.
For each coupling we use the same six noise seeds 1301--1306 and
add $10^6$ to each seed for its initial phase-space draw.
Each trajectory spans 5000 steps of $1$~fs. The full model is
never called during these trajectories and the anchor is never
replaced.

We take $\gamma_e=135~\mathrm{J\,m^{-3}\,K^{-2}}$ and hold
$G_{\rm ep}$ fixed at $2.45$ or $3.10$ in units of
$10^{17}~\mathrm{W\,m^{-3}\,K^{-1}}$. The first value is the
baseline and the second tests sensitivity. The low-temperature
Sommerfeld slope and baseline coupling are consistent with the
Al parameters discussed by Lin \emph{et al.}~\cite{ch5_lin2008}.
We prescribe $D=440~\mathrm{J\,cm^{-3}}$, the absorbed dose of
Fig.~2(b) in Ref.~\cite{Waldecker2016}, with $t_0=100$~fs
and $\sigma=25$~fs. The nominal pulse energy is $1.444$~eV
in the $525.74~\text{\AA}^3$ cell. The simulated pulse has a
full width at half maximum of 58.9~fs, slightly longer than
the approximately 50~fs experimental pump~\cite{Waldecker2016}.
Equation~(\ref{eq:ch5_balance})
counts only the part deposited since the initial frame.

\paragraph{Diffraction and time constants.}
We average over seeds and sites at fixed reference positions,
then subtract the first frame,
\begin{align}
 M_2(t)&=\frac{1}{N}\sum_i
       \left\langle |\mathbf R_i(t)-\boldsymbol\tau_i|^2
       \right\rangle_{\rm seeds},\\
 \Delta\mathrm{MSD}(t)&=M_2(t)-M_2(0).
 \label{eq:ch5_msd}
\end{align}
For isotropic displacements the Debye--Waller relation gives
\begin{align}
 q_{hkl}&=\frac{2\pi}{a}\sqrt{h^2+k^2+l^2},\\
 \frac{I_{hkl}(t)}{I_{hkl}(0)}
 &=\exp[-q_{hkl}^2\Delta\mathrm{MSD}(t)/3].
 \label{eq:ch5_ued}
\end{align}
The reference intensity in experiment is the prepump value.
The late simulation value is the arithmetic mean from 4 through
5~ps, including both endpoints.

We fit two distinct times. Starting at the maximum of the mean
temperature gap ($t_\ast=0.150$~ps), we fit $T_e-T_l$ to
$B+A\exp[-(t-t_\ast)/\tau_{\rm gap}]$ through 5~ps, allowing
a free offset $B$. For diffraction we fit
$A_u[1-\exp(-\max(t-t_0,0)/\tau_{\rm MSD})]$ over the full
trajectory. We convolve both this function and the simulated
$\Delta\mathrm{MSD}$ with a Gaussian of 150~fs full width at
half maximum, using zero padding. This matches the response width
used in the experimental analysis~\cite{Waldecker2016}.
The plotted MD traces and late averages use the unbroadened data.

\subsection{Results and Discussion}

\paragraph{The lattice before excitation.}
The pressure root gives $a=4.03547~\text{\AA}$, a deviation of
$-0.36\%$ from the nominal $4.05~\text{\AA}$. The residual
pressure is $-2.70\times10^{-6}$~GPa and the largest atomic
force is $4.13\times10^{-7}~\mathrm{eV}/\text{\AA}$.
After removing the three translations, all 93 squared frequencies
are positive. The folded modes span 3.92--9.43~THz and the highest
lies $1.75\%$ below the 9.6~THz reference. The lower edge reflects
the finite wave-vector sampling of this supercell. It does not
imply an acoustic gap in bulk Al.

A separate unpumped 1~ps microcanonical trajectory has a maximum
absolute energy drift of $0.00453$~meV/atom, and its velocity power
spectrum remains cleanly bounded by the $9.43$~THz harmonic cutoff within
$1.75\%$ of the $9.6$~THz experimental reference [Fig.~\ref{fig:ch5_bragg}(d)]. On 16 frames,
independent evaluations of the frozen full model give root-mean-square
differences of $2.33$~meV/atom in potential energy and
$110.1~\mathrm{meV}/\text{\AA}$ in force components, with no
energy offset removed. Thus the small drift measures the accuracy
of propagation on the local potential. Appreciable differences
from the full model remain even before pumping. All Al simulations run
zero-shot on a single NVIDIA L40 GPU without model retraining: one-time
anchor setup takes $3.08$~s, the unpumped NVE control runs at
$12.27$~ms/step, and the six $5$~ps MDEF/TTM trajectories ($30{,}000$
steps total) complete in $587.5$~s ($19.58$~ms/step) at the baseline
coupling and $447.5$~s ($14.92$~ms/step) in the sensitivity run.

\begin{figure}[!t]
\centering
\includegraphics[width=8.60cm]{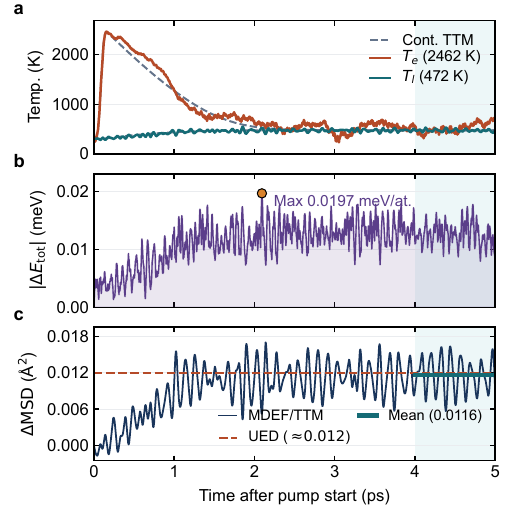}
\caption{\label{fig:ch5_al_ued}Pulsed fcc Al at
$G_{\rm ep}=2.45\times10^{17}~\mathrm{W\,m^{-3}\,K^{-1}}$
(shading marks the 4--5~ps window).
(a) Six-seed mean electron (rust) and kinetic lattice (teal)
temperatures with continuum TTM solutions (gray dashed).
(b) Largest absolute per-atom energy residual across seeds (plum;
orange peak $0.0197$~meV/atom at $2.093$~ps).
(c) Six-seed $\Delta\mathrm{MSD}$ (navy) with its 4--5~ps mean
(teal segment) and the graphical UED plateau ($\approx 0.012~\text{\AA}^2$,
rust dashed) from Ref.~\cite{Waldecker2016}.}
\end{figure}

\paragraph{Temperature and energy balance.}
At the baseline coupling the mean electron temperature peaks at
2462~K at 0.157~ps [Fig.~\ref{fig:ch5_al_ued}(a)]. The ionic
temperature rises more slowly. Over the full trajectory the
root-mean-square deviations of the ensemble means from the
continuum solution are 114~K for electrons and 26~K for ions.
Between 4 and 5~ps the corresponding MD temperatures average
525 and 472~K. Their remaining separation cautions against
identifying a displacement plateau with complete thermal
equilibration.

The largest absolute residual over the six trajectories is
$0.0197$~meV/atom at 2.093~ps [Fig.~\ref{fig:ch5_al_ued}(b)].
This is about $0.044\%$ of the nominal deposited energy per atom
($45.1$~meV). At the larger coupling the maximum is
$0.0202$~meV/atom. The finite reservoir rejects 233 and 277 of
30\,000 proposed exchanges, respectively. These events leave
the energy accounting intact but change the transition
probabilities near depletion. We retain every seed in the
temperature and diffraction averages.

\paragraph{Displacement amplitude and kinetics.}
The late baseline mean is
$0.01160~\text{\AA}^2$ [Fig.~\ref{fig:ch5_al_ued}(c)].
Evaluating Eq.~(\ref{eq:ch5_ued}) directly across individual fcc Bragg
peaks produces smooth, order-selective intensity attenuation for $(200)$,
$(220)$, and $(311)$ at both couplings and strict linear Debye--Waller
scaling $-\ln[I_{hkl}(4\text{--}5~\mathrm{ps})/I_{hkl}(0)] \propto q_{hkl}^2/3$
across all five reflections $(111)$--$(222)$ [Fig.~\ref{fig:ch5_bragg}(a--c)].
As a graphical check, the roughly 7--8\% loss of (220) intensity in
Fig.~2(b) of Waldecker \emph{et al.}~\cite{Waldecker2016}
corresponds to about $0.012~\text{\AA}^2$ by
Eq.~(\ref{eq:ch5_ued}) with $a\simeq4.05~\text{\AA}$.
The plateau is a graphical estimate with insufficient precision
to resolve the small difference between these amplitudes.

\begin{figure}[!t]
\centering
\includegraphics[width=8.60cm]{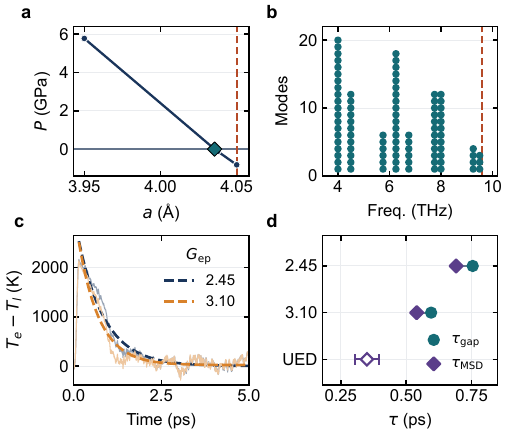}
\caption{\label{fig:ch5_phonons}Structural checks and coupling sensitivity for fcc Al.
(a) Hydrostatic pressures (navy) and zero-pressure lattice constant
($4.03547~\text{\AA}$, teal diamond; rust dashed: $4.05~\text{\AA}$).
(b) Internal eigenmode histogram in $0.25$~THz bins ($93$ real modes;
rust dashed: $9.6$~THz).
(c) Mean temperature gaps $T_e-T_l$ (thin) and exponential fits (dashed)
for $G_{\rm ep}=2.45$ (navy) and $3.10$ (orange), in
$10^{17}~\mathrm{W\,m^{-3}\,K^{-1}}$.
(d) Gap decay (teal circles) and MSD rise times (filled plum diamonds)
versus measured UED rise ($0.350\pm0.045$~ps, open diamond)~\cite{Waldecker2016}.}
\end{figure}

Figure~\ref{fig:ch5_phonons}(a,b) shows the pressure and
frequency checks underlying both runs. With this potential and
the dose held fixed, increasing $G_{\rm ep}$ by $27\%$ changes
the late MSD by only $0.27\%$ but shortens both fitted times
by about one fifth [Fig.~\ref{fig:ch5_phonons}(c,d) and
Table~\ref{tab:ch5_sensitivity}]. The late amplitude alone
therefore constrains the coupling only weakly.

\begin{table}[t]
\caption{\label{tab:ch5_sensitivity}Response of 32-atom fcc Al to the
same absorbed dose for two prescribed couplings. Temperatures
are six-seed means. Late values span 4--5~ps. The energy row
reports the worst seed and time.}
\centering
\begin{ruledtabular}
\begin{tabular}{lrr}
$G_{\rm ep}$ ($10^{17}~\mathrm{W\,m^{-3}\,K^{-1}}$) & 2.45 & 3.10 \\
\hline
Peak $T_e$ (K) & 2462 & 2438 \\
Late $T_e$ (K) & 525 & 531 \\
Late $T_l$ (K) & 472 & 472 \\
Late $\Delta\mathrm{MSD}$ ($\text{\AA}^2$) & 0.01160 & 0.01163 \\
$\tau_{\rm gap}$ (ps) & 0.754 & 0.595 \\
$\tau_{\rm MSD}$ (ps) & 0.691 & 0.540 \\
$\max|\Delta E_{\rm tot}|$ (meV/atom) & 0.0197 & 0.0202 \\
Rejected exchanges (\%) & 0.78 & 0.92 \\
\end{tabular}
\end{ruledtabular}
\end{table}

Waldecker \emph{et al.} measured an MSD rise time of
$0.350\pm0.045$~ps~\cite{Waldecker2016}. The baseline rise
takes $0.691$~ps, nearly twice the experimental central value.
Even at the larger coupling the rise takes $0.540$~ps, about
$54\%$ longer. The calculated lattice response is therefore too
slow despite the similar late amplitude. Neither the decay of
$T_e-T_l$ nor the equilibration time among phonon branches is
measured by this diffraction rise alone.

\begin{figure*}[!tbp]
\centering
\includegraphics[width=17.78cm]{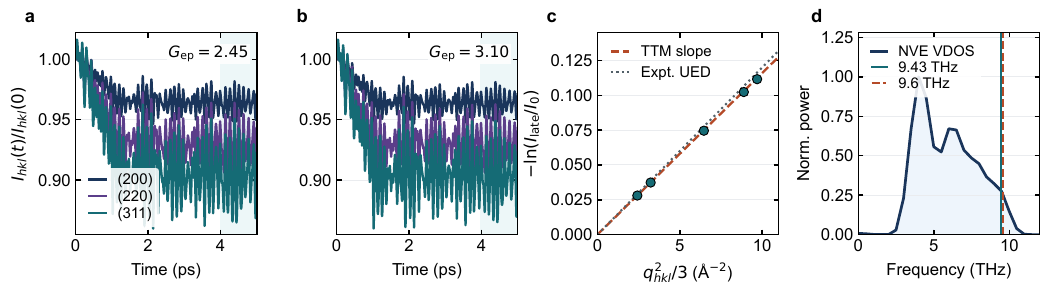}
\caption{\label{fig:ch5_bragg}Time-resolved fcc Al Bragg diffraction decay,
Debye--Waller scaling, and unpumped phonon spectrum.
(a,b) Six-seed ensemble-averaged normalized Bragg intensities
$I_{hkl}(t)/I_{hkl}(0)$ for $(200)$ (navy), $(220)$ (plum), and $(311)$ (teal)
at $G_{\rm ep}=2.45\times 10^{17}$ and
$3.10\times 10^{17}~\mathrm{W\,m^{-3}\,K^{-1}}$ ($D=440~\mathrm{J\,cm^{-3}}$);
shading indicates the $4$--$5$~ps late-time window.
(c) Late-time Debye--Waller attenuation $-\ln[I_{hkl}(4\text{--}5~\mathrm{ps})/I_{hkl}(0)]$
versus $q_{hkl}^2/3$ across $(111)$, $(200)$, $(220)$, $(311)$, and $(222)$,
comparing the MDEF/TTM-MD ensemble (teal circles) and linear slope
$\Delta\mathrm{MSD}=0.01160~\text{\AA}^2$ (rust dashed) against the graphical
UED estimate ($\approx 0.012~\text{\AA}^2$, gray dotted)~\cite{Waldecker2016}.
(d) Zero-shot $300$~K microcanonical velocity power spectrum (navy) prior to
laser excitation, bounded by the $9.43$~THz anchored harmonic cutoff (teal solid)
near the $9.6$~THz experimental Al zone-boundary frequency (rust dashed).}
\end{figure*}

\subsection{Discussion and Limitations}

The fcc Al UED study illustrates both the reach of non-adiabatic latent
world models beyond ground-state DFT and the diagnostic power of comparing
internal conservation laws against time-resolved experimental readouts. Within
the anchored latent manifold, the zero-shot potential reproduces the fcc Al
lattice constant to $-0.36\%$ ($4.03547~\text{\AA}$) with $93$ dynamically
stable internal modes, while the projected BAOAB ledger closes the coupled
electron--ion energy balance to $0.0197$~meV/atom across $5000$ steps. That
strict energy conservation, combined with realistic harmonic stiffness, yields
a $4$--$5$~ps thermalized displacement plateau ($\Delta\mathrm{MSD} = 0.01160~\text{\AA}^2$)
matching the graphical UED plateau ($\approx 0.012~\text{\AA}^2$) without
empirical trajectory calibration.

Yet opening the box along the sub-picosecond transient exposes a clear physical
boundary: isotropic scalar coupling fixes the mean energy-transfer rate without
distinguishing which phonon branches absorb energy first. Because each harmonic
mode contributes to mean-squared displacement in proportion to $\omega_\nu^{-2}$,
two nonthermal phonon populations carrying identical total energy produce
markedly different Debye--Waller diffraction signals. The slower simulated MSD
rise ($0.691$ and $0.540$~ps vs.\ $0.350\pm 0.045$~ps in Waldecker
\emph{et al.}~\cite{Waldecker2016}) reflects this missing mode selectivity,
compounded in a $32$-atom cell by discrete Brillouin-zone sampling, reservoir
depletion rejections ($0.78\%$--$0.92\%$), and local-chart force approximations.

Finally, the present reservoir assumes a single spatially uniform thermal
electron bath, omitting ballistic carrier transport, depth-dependent film
diffusion, and early non-Fermi electron distributions, while keeping the
conservative potential fixed at its $T_e=0$ multipole surface. Extending the
variational \texttt{PxD-SCF} functional itself to Mermin finite-$T_e$
electronic free energies and anisotropic mode-resolved friction tensors
$\boldsymbol{\Lambda}(\RR)$---so that laser heating simultaneously softens
interatomic forces, updates $C_e(T_e)$, and channels energy preferentially into
strongly coupled phonon branches within the same closed energy ledger---is a
natural next step for non-adiabatic electro-atomic world models.

\section{Latent-Space Transition-State Search (\texttt{PxD-TransJEPA v0.3.1})}\label{sec:ch6_neb}

\subsection{Introduction}

First-order saddle points on high-dimensional potential-energy surfaces govern
the activation barriers $\Delta E^\ddagger$---and hence exponentially control
diffusivity, selectivity, and turnover rates via Eyring--Arrhenius
kinetics---across fast-ion solid-state battery electrolytes ($\mathrm{Li^+}$,
$\mathrm{Na^+}$, $\mathrm{Ca^{2+}}$ migration), heterogeneous catalysis
(adsorbate dissociation, rotation, and C--O/C--H bond rearrangement), and
defect-mediated materials aging. Unlike equilibrium molecular dynamics, locating
a transition state between known reactant and product basins is a boundary-value
problem across a rarely visited high-energy ridge where brute-force thermal MD
would wait microseconds to years for a single barrier crossing. Conventional
real-space saddle-search algorithms solve this boundary-value problem only by
repeatedly ``opening the box'' across the entire reaction coordinate:
climbing-image nudged elastic band (CI-NEB) calculations relax a spring-coupled
chain of Cartesian images through hundreds of sequential DFT or foundation-MLIP
force evaluations~\cite{Henkelman2000,ch6_tangent}, local minimum-mode dimer and
Lanczos searches frequently diverge or converge to spurious rotational saddles
unless initialized inside the narrow quadratic basin of the true transition
state~\cite{ch6_dimer}, and purely geometric preconditioning such as the
image-dependent pair potential (IDPP)~\cite{Smidstrup2014} avoids gross atomic
overlaps at negligible cost yet carries zero electronic or chemical-bonding
information about where the low-energy reaction valley actually bends.

\begin{figure*}[t]
\centering
\includegraphics[width=17.78cm]{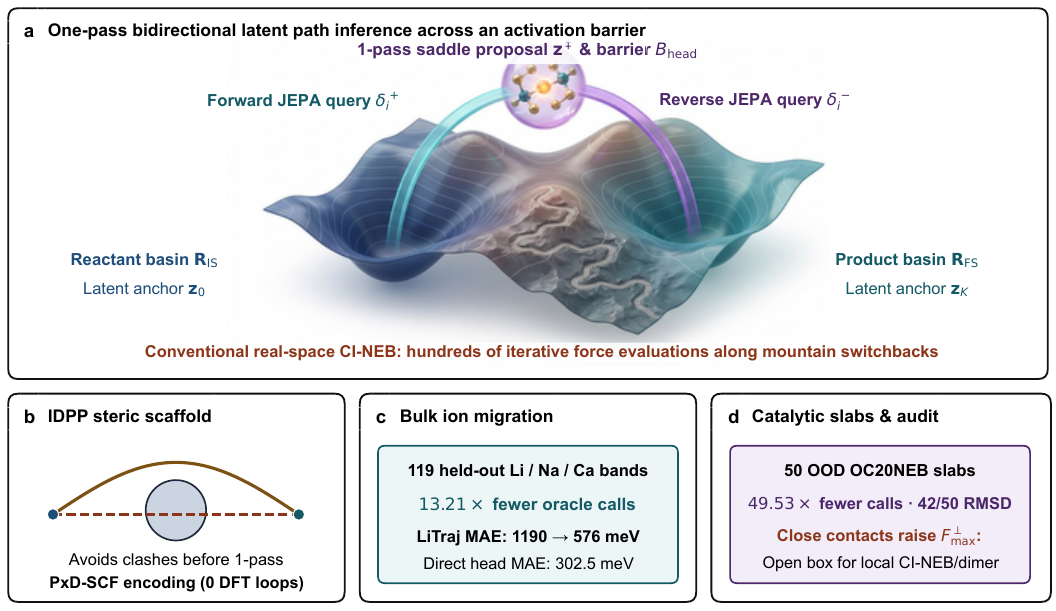}
\caption{\textbf{One-pass bidirectional latent path inference versus iterative real-space search.}
(a) Conceptual contrast across an activation landscape: conventional real-space
CI-NEB relaxes images through hundreds of iterative force calls along mountain
switchbacks, whereas \texttt{PxD-TransJEPA v0.3.1} launches opposing forward
($\delta_i^+$) and reverse ($\delta_i^-$) latent queries from the encoded
reactant ($\RR_{\rm IS}, \mathbf{z}_0$) and product ($\RR_{\rm FS}, \mathbf{z}_K$)
basins to propose a candidate transition path, saddle index $\mathbf{z}^\ddagger$,
and direct barrier $B_{\rm head}$ in one pass.
(b) Purely geometric IDPP preconditioning avoids gross steric clashes prior to
one-pass \texttt{PxD-SCF} encoding.
(c) Bulk ion migration across $119$ held-out Li, Na, and Ca pathways ($13.21\times$
fewer oracle calls than matched converged CI-NEB; LiTraj path MAE $1190\to 576$~meV,
head $302.5$~meV).
(d) Out-of-distribution catalytic slabs ($50$ OC20NEB pathways built on OC20~\cite{Chanussot2021,Wander2025}; $49.53\times$
fewer calls and closer active-site RMSD on $42/50$ slabs), illustrating where
steric close contacts raise $F_{\max}^\perp$ and motivate local CI-NEB or dimer
refinement.}
\label{fig:ch6_1_concept}
\end{figure*}

Here we ask how much of the reaction pathway and barrier can instead be
inferred \emph{in one latent pass before any iterative real-space relaxation}.
\texttt{PxD-TransJEPA v0.3.1} adapts the joint-embedding predictive
architecture (JEPA) world-model paradigm~\cite{LeCun2022,ch6_jepa} to equivariant electro-atomic
representations: encoding the endpoints and IDPP guide scaffold once, a
bidirectional latent predictor estimates how atoms evolve along reaction
progress conditioned simultaneously on local history and the distant goal,
decoding a candidate transition band and a direct barrier readout without
intermediate DFT or NEB loops (Fig.~\ref{fig:ch6_1_concept}). Crucially,
evaluating 169 held-out solid-state ion-migration and heterogeneous-catalysis
pathways separates global path geometry from local saddle stationarity: while
one-pass latent proposals consistently improve bulk migration barriers and
geometries, out-of-distribution catalytic slabs improve active-site adsorbate
RMSD on $42$ of $50$ pathways yet lower the peak transverse force on only
seven---sharply delineating where latent path inference accelerates discovery
and where reopening the box for force-driven refinement remains indispensable.

\subsection{Model and Methods}

\paragraph{Reaction coordinate and oracle.}
Figure~\ref{fig:ch6_1_concept} separates path construction from verification.
Let $\mathbf X_0=\mathbf R_{\mathrm{IS}}$ and
$\mathbf X_K=\mathbf R_{\mathrm{FS}}$ be the initial and final states in
a common periodic cell. There are $N=K+1$ images. We preserve the supplied
site identities and minimum-image convention (MIC) for the endpoint
winding. The coordinate $s_i=i/K$ indexes an IDPP scaffold
$\{\mathbf X_i\}$ with target distances
$d_{ab}^{i}=(1-s_i)d_{ab}^{0}+s_i d_{ab}^{K}$. Its auxiliary potential
at separation $r_{ab}$ is
\begin{equation}
 V_i=\sum_{a<b}\frac{(r_{ab}-d_{ab}^{i})^2}{r_{ab}^{4}} .
\end{equation}
Relaxing this potential requires no electronic-structure calls.
The physical oracle $\mathcal O$ is a frozen, single-precision PxD-World
model with the OMat24 EqV3 backbone, DFT-1616 bridge and Eden readout.
At the universal initialization the energy corrections vanish. The
conservative force comes from the EqV3 energy, while the bridge also
supplies electronic features. Calculators and archived labels are removed
from the input structures. Training and evaluation reuse deposited
DFT data. No new DFT calculation or physical
CI-NEB run enters the v0.3.1 study.

\begin{figure*}[t]
\centering
\includegraphics[width=17.78cm]{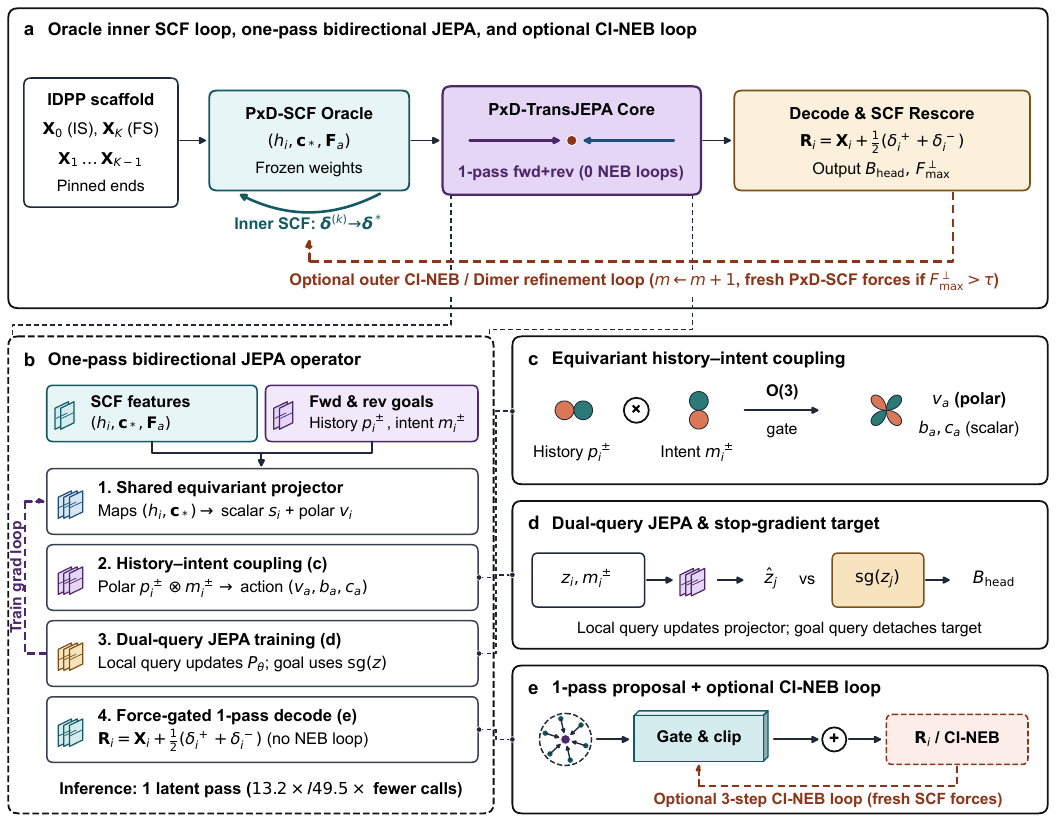}
\caption{\textbf{Oracle inner SCF loop, one-pass bidirectional JEPA core, and optional CI-NEB loop.}
(a) Frozen \texttt{PxD-SCF} oracle evaluations execute an inner variational SCF
loop ($\dx^{(k)}\to\dx^*$) when encoding the IDPP scaffold and rescoring the
decoded proposal; between them, the \texttt{PxD-TransJEPA} core performs a
single opposing forward/reverse pass ($0$ NEB loops), while an optional outer
CI-NEB or dimer feedback loop ($m\leftarrow m+1$, dashed rust) supplies fresh
\texttt{PxD-SCF} forces when $F_{\max}^\perp>\tau$.
(b) Zoomed equivariant JEPA operator contrasting the training-only gradient loop
(dashed plum) with one-pass inference.
(c) $O(3)$-equivariant coupling of polar history $p_i^\pm$ and intent $m_i^\pm$
into polar action $v_a$ and scalar gates $(b_a, c_a)$.
(d) Dual-query JEPA objective with stop-gradient target $\mathrm{sg}(z_j)$ and
direct barrier readout $B_{\rm head}$.
(e) Force-gated coordinate decoder with norm clipping, pinned endpoints, and
optional climbing-image refinement loop.}
\label{fig:ch6_2_architecture}
\end{figure*}

\paragraph{Shared embedding and action.}
For image $i$ and atom $a$ the trainable projector returns
\begin{equation}
 \mathbf z_{ia}=\mathcal P_\phi[\mathcal O(\mathbf X_i)]_a
 \in 96(0e\oplus 1o\oplus 2e).
\end{equation}
Two gated residual message-passing layers on the periodic graph couple
scalars, polar vectors and traceless rank-two tensors. Inputs include
species, shell norms, multipoles, fields and forces. Each complete
transition operator has $1\,081\,608$ trainable parameters, excluding
the frozen oracle. The v0.3.1 source defines 98 software test cases
after parametrization of 84 test functions, covering symmetry, constraints,
gradients and archive consistency. Figure~\ref{fig:ch6_2_architecture} shows the shared
local and goal queries.

The intent $m_{ig}$ combines the normalized difference
$\mathbf z_g-\mathbf z_i$, a regularized unit displacement toward goal
$g$, radial features of its log distance, a quadrupole and cell strain.
The fixed-cell strain vanishes here. A second term encodes the guide,
incoming step and force. The coupler receives
\begin{equation}
 [\mathbf z_i,\ m_{ig},\ \mathbf z_i\otimes_{\mathrm{CG}}m_{ig},
     \ \mathcal A(p_i)] ,
\end{equation}
where CG denotes channelwise Clebsch--Gordan products and $\mathcal A$
embeds the step history. Axial vectors enter through invariant powers.
The model predicts an equivariant Cartesian residual and scalar
coefficients. The latent path is the ordered sequence of image embeddings.
There is no geodesic optimization or climbing step in latent space.

\paragraph{Parallel coordinate decoder.}
Each interior image queries both endpoints. For the forward and reverse
queries the history is respectively
$p_i^\pm=\mathrm{MIC}(\mathbf X_i-\mathbf X_{i\mp1})/\ell$,
with $\ell=0.15$~\AA. Each query corrects its own image, so its guide
step is zero. Suppress $i,\pm$ temporarily. Write $v_a$ for the polar
channels, $W$ for their linear readout and $b_a,c_a$ for scalar outputs.
With forces $\mathbf F_a$ in eV/\AA, the deterministic decoder is
\begin{align}
 \alpha_a&=\frac{4\alpha_0\tanh c_a}
 {\sqrt{1+\|\mathbf F_a/F_0\|^2}},\\
 u&=\Pi\left\{\ell\left(Wv_a+
 \frac{b_a p_a}{\sqrt{1+\|p_a\|^2}}\right)+\alpha_a\mathbf F_a\right\}_a,\\
 \delta&=\frac{u}{[1+\sum_a(\|u_a\|/r_0)^8]^{1/8}},\\
 \mathbf R_i&=\mathbf X_i+\tfrac12(\delta_i^++\delta_i^-).
 \label{eq:ch6_decode}
\end{align}
Here $\alpha_0=0.02$~\AA$^2$/eV, $F_0=12$~eV/\AA\ and $r_0=1.5$~\AA.
For fully mobile cells $\Pi$ removes mass-weighted translation. With a
fixed substrate it zeros the fixed-site motion and preserves net motion
of the free atoms. The common scale preserves this projection. The
endpoints remain pinned.

\paragraph{Progress and barrier readouts.}
For fixed cells let $d_a$ be the aligned goal displacement and
$D^2=\sum_a\|d_a\|^2$. Pool free-site scalars with weights proportional
to $\|d_a\|^2+10^{-4}$ and append $\log(1+D^2)$ and
$\operatorname{asinh}(E_g-E_i)$, using numerical values in \AA\ and eV.
Two scalar outputs $h_q,h_B$ give
\begin{align}
 q&=\sigma\!\left(h_q-\log[(D^2+10^{-12})/0.25]\right),\\
 B_{\rm head}&=\operatorname{softplus}(h_B)
                  \frac{D^2}{D^2+\ell^2}.
\end{align}
The progress proxy $q$ learns fractional trajectory position.
A value of one half does not establish equal dynamical hitting
probabilities. The direct forward barrier comes from the initial query
with the first guide step. Independently, we rescore the corrected band
and compute $B_{\rm path}=\max_i E_{\mathcal O}(\mathbf R_i)
-E_{\mathcal O}(\mathbf R_0)$. An interior maximum supplies a trial
saddle. Its location need not coincide with the archived DFT peak.

\paragraph{Training objective.}
Both routes train on directed actions in both directions. Every epoch
covers terminal goals and cycles through shorter goals where available.
A local query sees the nearby reference target, whereas a goal query
sees a more distant state. The latter stops gradients through both
embeddings. Additional IDPP examples target the next reference image
or the reference at the same index. For target action $d^*$ define
$\rho(e)=\log[1+\|e\|^2/(0.1\,\text{\AA}^2+\|d^*\|^2)]$.
For a destination index $u$, the target adds the reference correction
$\mathbf R_u^{\rm DFT}-\mathbf X_u$ to the guide step $G$.
Let $d_l,d_g$ denote the two predicted actions and
$u_F=\Pi\{\mathbf F_a^{\rm IDPP}/\kappa_a\}_a$ with
$\kappa_a=24+\|\mathbf F_a^{\rm IDPP}\|/0.2$ in eV/\AA$^2$.
These are cached physical forces at the destination scaffold image.
The force term approximates a local quadratic energy minimum.
With $\operatorname{sg}$ denoting a stop gradient, the objective is
\begin{align}
 L_{\rm act}={}&\big\langle\rho(d_l-d^*)+\rho(d_g-d^*)\nonumber\\
 &+\tfrac14\rho(d_g-\operatorname{sg}(d_l))
 +\tfrac14\rho(d_g-G-u_F)\big\rangle_w,\\
 L={}&L_{\rm act}+L_{\rm strain}+0.001L_{\rm SADL}\nonumber\\
 &+0.025L_q+0.4L_B .
\end{align}
The normalized average gives same-index examples triple weight.
$L_{\rm strain}$ sums the mean squared strain rates of the two queries.
The PxD-SADL supply loss uses centered scalar and uncentered polar
features with demand 0.75. The progress loss $L_q$ is the mean squared
error against $i/g$ forward or $(K-i)/(K-g)$ in reverse.
$L_B$ compares $\log(1+B/S)$ by squared error with the corresponding
transform of the archived DFT energy maximum between $i$ and $g$ minus
the energy at $i$. It excludes off-path queries and weights full endpoint
pairs fourfold. The scales $S$ are 0.25 and 0.50~eV for bulk and slabs.

AdamW uses seed 173, cosine decay from $6\times10^{-4}$ to
$5\times10^{-5}$, weight decay $10^{-4}$ and gradient norm clipping at
one. We select the earliest minimum of
$D_{\rm act}/D_{\rm IDPP}+0.25\,\mathrm{MAE}_{\rm head}/S$ on the
full validation split. Here $D_{\rm act}$ averages the per-band ratio
of summed squared teacher-forced errors to summed squared reference
steps. $D_{\rm IDPP}$ uses the same normalization for the guide.
BulkIon selects epoch 15 of 16 (score 0.79579, head MAE 364.36~meV)
and OC20Slab selects epoch 20 of 20 (0.41396, 589.88~meV).
The public fits use this supervised stage alone. The scored validation
rollouts are a separate check on a subset of the selection split.

\paragraph{Real-space check and cost accounting.}
With the improved energy-dependent tangent $\hat\tau_i$ in the free
Cartesian subspace~\cite{ch6_tangent}, define
\begin{align}
 \mathbf F_i^\perp &= \mathbf F_i-
       (\mathbf F_i\cdot\hat\tau_i)\hat\tau_i,\\
 \mathbf F_i^{\rm CI} &= \mathbf F_i-
       2(\mathbf F_i\cdot\hat\tau_i)\hat\tau_i .
\end{align}
The second expression replaces the spring force at the climbing image.
The implementation also supports an optional endpoint-only training
stage that penalizes squared normal forces, step-length variance, the
last gap squared and the squared parallel force at the highest interior
image. Its discrete peak index is detached. For a production search,
one can initialize CI-NEB from Eq.~(\ref{eq:ch6_decode}) and repeat force
evaluations to convergence, or use a peak and its tangent to seed an
external dimer search. Neither operation is included in the proposal cost.

Each frozen-oracle evaluation counts one geometry even in a batch.
A scored proposal costs $N$ calls on the scaffold plus $N-2$ independent
interior evaluations. Scored linear and IDPP bands each cost $N$ calls,
all for scoring. The cost ratio is
\begin{equation}
 C=\frac{\sum_{j\in\mathcal M} n^{\rm CI}_j}
         {\sum_{j\in\mathcal M}(2N_j-2)} .
 \label{eq:ch6_cost}
\end{equation}
The matched set $\mathcal M$ uses historical v0.3.0 IDPP-started
climbing runs with maximum effective force at most 0.05~eV/\AA.
Legacy records lack manifest hashes. We match keys, image counts and
both endpoint energies within 0.005~eV. Totals include continuations.
Wall times come from separate runs and include construction and scoring
but exclude training, loading, kernel warmup and reference encoding.
These ratios measure the cost of obtaining an initial proposal relative
to a converged search. The speedup at equal final force tolerance
remains unmeasured.

\subsection{Results and Discussion}

\paragraph{Evaluation design.}
The audited cache contains 2,489 bands and 16,822 frames. The public
test covers 169 bands, including every intermediate image in each
selected band. Within each stratum, the sampler prioritizes converged
historical CI cases and orders the remaining keys by a seeded SHA-256
ranking (seed 31), without consulting predictions. Each data set is
capped at 50 bands. This design can favor easier paths. Reported means
describe the selected sample.

We compare corresponding image indices after sitewise MIC alignment,
removing mass-weighted translation only in fully free cells. Each band
contributes one root-mean-square displacement (RMSD) over its interiors
and selected sites. Active sites are the named ion with largest endpoint
MIC displacement or all free tag-2 adsorbates. The saddle RMSD uses all
free sites at the \emph{archived DFT peak index}, restricted to paths
whose maximum strictly exceeds both endpoint energies. This measures
geometry at a known reaction coordinate, without testing whether the
model located the peak. We average the largest per-atom transverse
force norm over bands after taking the maximum over interior images
and free atoms within each band.

The acceptance test requires strictly lower mean free, active and saddle
RMSDs, raw oracle barrier and maximum transverse force than both
interpolations on each primary set. A lower raw barrier alone need not
improve accuracy. We therefore also report mean absolute errors (MAEs)
relative to the DFT forward barrier and to the frozen oracle on the
archived geometries. All forward barriers use the reactant as zero.
A separate, predetermined 25-band validation sample per route adds a
sixth comparison between the direct head's DFT error and the scored
interpolations' DFT errors. Failed checks leave the test keys unchanged.

\paragraph{Route A. Bulk ion migration.}
BulkIon trains on 1,220 LiTraj bands, selects on 241 and tests on 50
of 220 (36 five-image and 14 seven-image bands)~\cite{Dembitskiy2025}.
The external tests use 25 Li and 25 Na paths from the 154-band FP-DeErr
pool~\cite{Amirian2026} and all 19 Ca paths~\cite{Tekliye2026}.
The FP-DeErr subset excludes reduced formulas shared with LiTraj.
Formula screening does not establish structural independence. Transfer
to Na and Ca concerns the transition operator, whose frozen oracle has
its own pretraining history.

\begin{table*}[t]
\caption{\textbf{BulkIon on held-out migration bands.}
Counts give all bands and those with an internal DFT peak.
Free, active and peak columns are mean RMSDs (\AA). $B_{\rm path}$ is
the mean oracle forward barrier (eV) and $F_{\max}^{\perp}$ the mean
band maximum (eV/\AA). The last three columns are MAEs (meV) of the
scored path against DFT, the scored path against the oracle on the
archived band, and the direct head against DFT. Dashes indicate no
direct head. FP Li and FP Na partition the FP-DeErr row.}
\label{tab:ch6_bulk}
\centering
\small
\setlength{\tabcolsep}{2pt}
\begin{tabular*}{\textwidth}{@{\extracolsep{\fill}}lllrrrrrrrr@{}}
\toprule
Set & $n/n_{\rm pk}$ & Method & Free & Active & Peak & $B_{\rm path}$ & $F_{\max}^{\perp}$ &
 $e_{\rm DFT}$ & $e_{\rm oracle}$ & $e_{\rm head}$ \\
\midrule
LiTraj & 50/47 & Linear & 0.0860 & 0.5406 & 0.1089 & 3.5590 & 15.8216 & 2851.83 & 2794.82 & --- \\
 &  & IDPP & 0.0818 & 0.4845 & 0.1023 & 1.8853 & 4.1280 & 1189.50 & 1150.01 & --- \\
 &  & TransJEPA & 0.0760 & 0.4348 & 0.0957 & 1.0887 & 2.7927 & 575.98 & 782.60 & 302.51 \\
\midrule
FP-DeErr & 50/50 & Linear & 0.0570 & 0.2917 & 0.0625 & 2.0284 & 7.3810 & 1758.99 & 1781.79 & --- \\
 &  & IDPP & 0.0531 & 0.2644 & 0.0576 & 0.8963 & 2.4773 & 626.85 & 649.65 & --- \\
 &  & TransJEPA & 0.0485 & 0.2043 & 0.0527 & 0.6619 & 1.6682 & 404.95 & 415.30 & 318.80 \\
\midrule
FP Li & 25/25 & Linear & 0.0563 & 0.3451 & 0.0600 & 2.1260 & 7.9247 & 1824.34 & 1863.75 & --- \\
 &  & IDPP & 0.0524 & 0.3119 & 0.0552 & 0.9424 & 2.5880 & 640.74 & 680.15 & --- \\
 &  & TransJEPA & 0.0467 & 0.2533 & 0.0491 & 0.6369 & 1.7055 & 359.00 & 374.66 & 301.16 \\
\midrule
FP Na & 25/25 & Linear & 0.0578 & 0.2383 & 0.0651 & 1.9308 & 6.8372 & 1693.65 & 1699.84 & --- \\
 &  & IDPP & 0.0538 & 0.2169 & 0.0599 & 0.8501 & 2.3666 & 612.96 & 619.16 & --- \\
 &  & TransJEPA & 0.0503 & 0.1553 & 0.0562 & 0.6869 & 1.6309 & 450.91 & 455.94 & 336.44 \\
\midrule
Ca & 19/14 & Linear & 0.1876 & 0.9120 & 0.2183 & 5.0882 & 15.7611 & 4661.24 & 4394.64 & --- \\
 &  & IDPP & 0.1841 & 0.8732 & 0.2119 & 2.5301 & 4.1555 & 2103.16 & 1836.57 & --- \\
 &  & TransJEPA & 0.1784 & 0.8088 & 0.2032 & 1.9107 & 3.2520 & 1483.77 & 1217.18 & 324.61 \\
\bottomrule
\end{tabular*}
\end{table*}

\begin{figure*}[t]
\centering
\includegraphics[width=17.78cm]{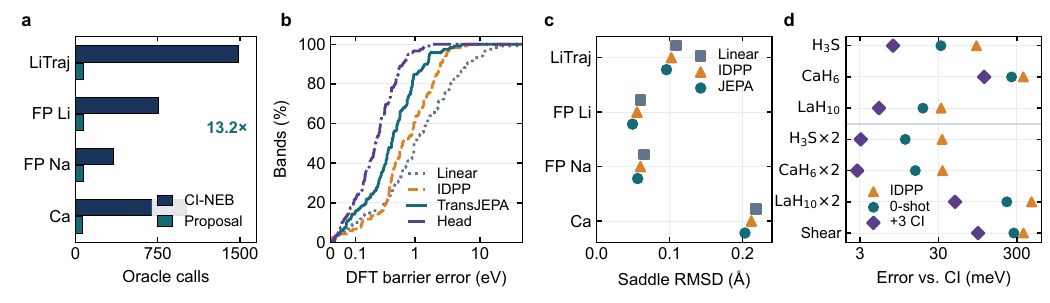}
\caption{\textbf{Bulk migration and a separate hydride transfer test.}
(a) Total oracle calls for converged historical CI-NEB runs (navy) and
scored proposals (teal) on the same keys ($13.21\times$ overall reduction;
$25/30$ historical CI runs converged).
(b) Empirical cumulative distributions over 119 bands. The dotted gray,
dashed orange and solid teal curves compare scored bands with DFT.
The dash-dotted purple curve uses the initial query. The horizontal
coordinate is $\operatorname{asinh}(e/0.1\,\mathrm{eV})$, labeled in eV.
(c) Free-site RMSD at the DFT peak across the four ion strata (eligible
internal-peak counts are listed in Table~\ref{tab:ch6_bulk}).
(d) Absolute barrier errors on a logarithmic scale for the earlier
Hyd81 operator, relative to frozen CI-NEB. Orange triangles denote
IDPP, teal circles denote zero-shot predictions and purple diamonds
include three CI steps. The horizontal rule separates pressure and cell transfer.}
\label{fig:ch6_3_bulk_ion}
\end{figure*}

\begin{figure*}[!tbp]
\centering
\includegraphics[width=17.78cm]{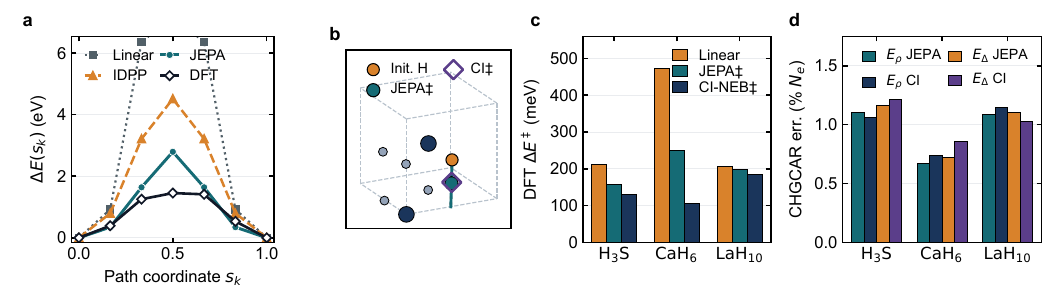}
\caption{\textbf{Representative migration energy profile and DFT saddle density audit.}
(a) Held-out Li-ion migration energy profile (\texttt{li1463}) across
normalized path coordinate $s_k$, comparing archived DFT CI-NEB (black open
diamonds), Linear interpolation (gray dotted squares), IDPP (orange dashed
triangles), and one-pass \texttt{PxD-TransJEPA} (teal solid circles).
(b) Three-dimensional view of the one-pass predicted proton-vacancy saddle
configuration in $175$~GPa $Im\bar{3}m$ \hs{}, showing the initial proton
(orange), the predicted \texttt{TransJEPA} saddle (teal circle), and the
frozen-oracle CI-NEB saddle (plum open diamond) inside the host S (navy)
and H (slate) cage.
(c) Single-point VASP 6.3.2 DFT energies $\Delta E^{\rm DFT}$ relative to the
reactant across held-out \hs{} ($175$~GPa), \ca{} ($185$~GPa), and \la{}
($195$~GPa) vacancy hops for Linear midpoint (orange), one-pass
\texttt{TransJEPA} (teal), and frozen-oracle CI-NEB (navy) peaks.
(d) Self-consistent \texttt{PxD-SCF} real-space valence-density error $E_\rho$
(teal for \texttt{TransJEPA}, navy for CI-NEB) and electron-normalized
deformation-density error $E_{\Delta,N_e}$ (orange for \texttt{TransJEPA},
plum for CI-NEB) evaluated against VASP \texttt{CHGCAR} references directly
at the saddle geometries.}
\label{fig:ch6_5_pathway_profiles}
\end{figure*}

BulkIon passes all six validation comparisons and all five test
comparisons on LiTraj, FP-DeErr, its two ion subsets and pooled Ca
(Table~\ref{tab:ch6_bulk}). The 25 validation rollouts give mean free,
active and saddle errors of 0.08027, 0.39350 and 0.07240~\AA,
respectively, with 19 internal peaks. The mean barrier is 0.94212~eV,
the mean maximum force is 2.50880~eV/\AA\ and the head MAE is
292.43~meV. On LiTraj test bands the mean active error decreases
from 0.4845~\AA\ for IDPP to 0.4348~\AA. The corresponding path MAE
against DFT falls from 1189.50 to 575.98~meV, as illustrated for a
representative held-out Li-ion migration band (\texttt{li1463}) in
Fig.~\ref{fig:ch6_5_pathway_profiles}(a). The direct head reaches
302.51~meV, but it cannot rank individual images within that band.
Of the 50 LiTraj paths, three have an endpoint maximum and only two
are monotonic. Five Ca paths also have endpoint maxima.

Transfer is uneven. On Na, active RMSD falls from 0.2169 to
0.1553~\AA\ relative to IDPP. On Ca, the learned active RMSD is
0.8088~\AA\ and its 90th percentile reaches 2.5830~\AA. Six Ca bands
change a cell entry by more than $10^{-5}$~\AA. We map geometries
fractionally to the initial cell but retain the original reference
energies. On the three eligible peaks in this subset, the learned
saddle RMSD (0.1667~\AA) slightly exceeds IDPP (0.1665~\AA).

Figure~\ref{fig:ch6_3_bulk_ion} puts the errors alongside cost.
Of 30 archived bulk attempts, 25 converged, comprising eight LiTraj,
twelve FP-DeErr and five Ca bands. Only 15 of these 25 CI profiles
have an internal oracle peak. Applying Eq.~(\ref{eq:ch6_cost}) gives 272 proposal calls against
3,594 for CI-NEB ($13.21\times$), or 154.88 against 1295.29~s
($8.36\times$). The mean cost on all LiTraj test bands is 9.12
calls for the scored proposal and 5.56 for either scored interpolation.

\paragraph{Independent Hyd81 check.}
The earlier v0.2.0 experiment trains a chord-conditioned operator on
six vacancy pairs. It uses seven images and eight frozen force calls,
including a midpoint query. On three unseen pressures and four changed
cells, mean absolute barrier errors against frozen CI-NEB are 102.75
and 131.17~meV, respectively, compared with 162.35 and 223.28~meV
for IDPP. Three additional climbing steps bring the total to 30 calls
and lower the errors to 42.73 and 37.69~meV. Individual zero-shot
errors span 11.34--274.66~meV.

The companion VASP 6.3.2 audit evaluates four fixed geometries per
held-out unit cell [Table~\ref{tab:ch6_hyd} and
Fig.~\ref{fig:ch6_5_pathway_profiles}(b--d)]. Figure~\ref{fig:ch6_5_pathway_profiles}(b)
displays the predicted $175$~GPa \hs{} proton-vacancy saddle geometry
($0.072~\text{\AA}$ from the frozen-oracle CI-NEB peak), while
Fig.~\ref{fig:ch6_5_pathway_profiles}(c,d) compares single-point VASP DFT
barriers alongside real-space VASP \texttt{CHGCAR} valence-density
($E_\rho = 0.67\%$--$1.11\%$ at the predicted saddles, $0.74\%$--$1.14\%$
at the CI-NEB saddles) and electron-normalized hop deformation-density
($E_{\Delta,N_e} = 0.72\%$--$1.17\%$ predicted, $0.86\%$--$1.22\%$ CI-NEB)
errors evaluated directly at the unrefined saddle images. Table~\ref{tab:ch6_hyd} shows why the distinction
between a single point and a saddle matters. For CaH$_6$, the learned
image lies 144.76~meV above the frozen-oracle CI image when both are
scored with VASP. No VASP path relaxation enters this comparison.

\begin{table}[t]
\caption{\textbf{Hyd81 single points.} VASP energies extrapolated to
zero smearing, in meV relative to the reactant. Columns use the linear
midpoint, the v0.2.0 peak and the frozen CI-NEB peak.}
\label{tab:ch6_hyd}
\centering
\small
\setlength{\tabcolsep}{3pt}
\begin{tabular*}{\columnwidth}{@{\extracolsep{\fill}}lrrrr@{}}
\toprule
Cell & GPa & Linear & Learned & CI \\
\midrule
H$_3$S & 175 & 211.42 & 158.64 & 129.27 \\
CaH$_6$ & 185 & 472.87 & 250.05 & 105.29 \\
LaH$_{10}$ & 195 & 207.14 & 198.13 & 185.54 \\
\bottomrule
\end{tabular*}
\end{table}

\paragraph{Route B. Catalytic slabs.}
OC20Slab uses 635 ten-image OC20NEB bands with matched internal
transition states~\cite{Wander2025}. Grouping by bulk identifier gives
260 training and 63 validation bands. The official out-of-distribution
(OOD) pool contains 312 bands with no shared bulk identifiers or reduced
slab formulas with the in-domain split. The sample retains all five
desorptions, 23 dissociations and 22 transfers. Barrierless, unmatched
and quarantined records are excluded. Endpoint energies come from the
manifest and missing endpoint forces remain masked.

\begin{table*}[t]
\caption{\textbf{OC20Slab on held-out catalysts.}
Counts report all bands and internal peaks. The three RMSDs (\AA)
cover free sites, adsorbates and free sites at the DFT peak.
$B_{\rm path}$ (eV) and $F_{\max}^{\perp}$ (eV/\AA) are means.
The last three columns give barrier MAEs (meV) against DFT, against
the oracle on the archived path and for the direct head against DFT,
respectively. The three reaction classes partition the OOD sample.}
\label{tab:ch6_slab}
\centering
\small
\setlength{\tabcolsep}{2pt}
\begin{tabular*}{\textwidth}{@{\extracolsep{\fill}}lllrrrrrrrr@{}}
\toprule
Set & $n/n_{\rm pk}$ & Method & Free & Active & Peak & $B_{\rm path}$ & $F_{\max}^{\perp}$ &
 $e_{\rm DFT}$ & $e_{\rm oracle}$ & $e_{\rm head}$ \\
\midrule
All OOD & 50/50 & Linear & 0.4505 & 0.9170 & 0.4056 & 34.8306 & 130.7382 & 33408.90 & 31674.28 & --- \\
 &  & IDPP & 0.4547 & 0.9287 & 0.4011 & 5.4164 & 12.9100 & 3994.69 & 2260.07 & --- \\
 &  & TransJEPA & 0.4415 & 0.9005 & 0.3876 & 14.0330 & 66.6576 & 12611.35 & 10876.72 & 650.37 \\
\midrule
Desorption & 5/5 & Linear & 0.2775 & 0.5469 & 0.2638 & 2.5931 & 8.6180 & 1552.19 & 1190.38 & --- \\
 &  & IDPP & 0.2776 & 0.5470 & 0.2640 & 2.1068 & 4.0200 & 1065.91 & 704.10 & --- \\
 &  & TransJEPA & 0.2632 & 0.5131 & 0.2433 & 3.2103 & 20.0146 & 2169.45 & 1807.64 & 961.25 \\
\midrule
Dissociation & 23/23 & Linear & 0.4408 & 0.9677 & 0.3678 & 50.8255 & 220.9341 & 49263.56 & 46209.38 & --- \\
 &  & IDPP & 0.4457 & 0.9826 & 0.3568 & 6.2224 & 19.5562 & 4660.47 & 1606.29 & --- \\
 &  & TransJEPA & 0.4358 & 0.9607 & 0.3549 & 21.3947 & 107.5773 & 19832.71 & 16778.54 & 700.87 \\
\midrule
Transfer & 22/22 & Linear & 0.4999 & 0.9481 & 0.4775 & 25.4353 & 64.1971 & 24073.74 & 23406.65 & --- \\
 &  & IDPP & 0.5045 & 0.9590 & 0.4786 & 5.3258 & 7.9822 & 3964.29 & 3297.20 & --- \\
 &  & TransJEPA & 0.4880 & 0.9256 & 0.4546 & 8.7964 & 34.4786 & 7434.90 & 6767.80 & 526.91 \\
\bottomrule
\end{tabular*}
\end{table*}

\begin{figure}[!t]
\centering
\includegraphics[width=8.60cm]{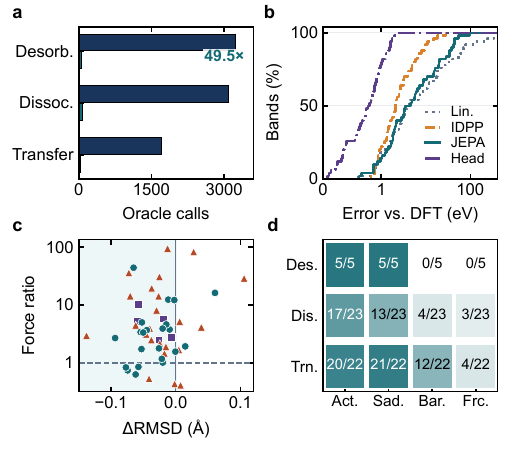}
\caption{\textbf{Where slab geometry and forces disagree.}
(a) Matched oracle calls on converged historical CI runs (navy CI,
teal proposal; $49.53\times$).
(b) Cumulative fractions of 50 OOD barriers within each absolute DFT
error [line styles as in Fig.~\ref{fig:ch6_3_bulk_ion}(b)].
(c) Transverse force ratio versus active RMSD change relative to IDPP
(purple squares: desorption; rust triangles: dissociation; teal circles:
transfer).
(d) Counts of strictly lower active RMSD, saddle RMSD, raw barrier, and
maximum transverse force than IDPP.}
\label{fig:ch6_4_oc20_slab}
\end{figure}

OC20Slab fails the slab acceptance test. On the 25 validation rollouts,
the free, active and peak RMSDs (0.41059, 0.85436 and 0.40711~\AA)
and the direct head MAE (597.55~meV) improve over both baselines.
Yet the mean barrier and maximum transverse force rise from
3.29082~eV and 7.85122~eV/\AA\ for IDPP to 9.39093~eV and
45.81884~eV/\AA. On OOD bands (Table~\ref{tab:ch6_slab}), the
corresponding learned values of 14.0330~eV and 66.6576~eV/\AA\
exceed both IDPP and the prespecified strict limits of 4.97~eV and
18.26~eV/\AA. The mean DFT forward barrier is 1.4217~eV.
The direct head MAE of 650.37~meV is much smaller than the scored
path MAE of 12611.35~meV. Even holding the oracle fixed on both sets
of geometries leaves an MAE of 10876.72~meV.

Relative to IDPP, the learned path lowers free, active and peak RMSDs on
44, 42 and 39 bands, respectively. Its raw barrier is lower on 16,
tied on one and higher on 33. On 36 bands the active RMSD decreases
while the maximum transverse force increases
(Fig.~\ref{fig:ch6_4_oc20_slab}). Dissociation gives the largest mean
barrier discrepancy. In case \texttt{oc0465} the peak RMSD improves
from 0.56100 to 0.54654~\AA, yet the force maximum rises from 5.41
to 449.87~eV/\AA\ and the scored barrier rises from 3.77 to 97.16~eV.
The archived DFT barrier is 0.64935~eV. A short repulsive contact can
dominate energy while contributing little to a many-site RMSD.

Progress predictions are nondecreasing throughout 45 of 50 bands.
The mean nondecreasing fraction is 0.9867. The mean Frobenius norm of
the coefficient change into the DFT peak index is 0.1145 over all sites
and 0.0986 over adsorbates. The largest earlier adsorbate change averages
0.1367. These electronic and progress diagnostics cannot establish
stationarity.

Nine of 30 archived CI runs converged, including three desorptions,
four dissociations and two transfers. Six of the nine have an internal
oracle maximum. Their 8,024 calls compare with 162 for scoring and
generation ($49.53\times$). The wall-time ratio of 875.84 to
43.77~s ($20.01\times$) exceeds the $10\times$ target. The cost of
an individual proposal is 18 calls, compared with ten for either
scored interpolation. The remaining 21 CI attempts do not enter the
matched ratios in Figs.~\ref{fig:ch6_3_bulk_ion}(a) and \ref{fig:ch6_4_oc20_slab}(a),
which compare only converged historical CI runs. All \texttt{PxD-TransJEPA}
training and synchronized inference timings are measured on a single
NVIDIA L40 GPU (PyTorch 2.5.1+cu121): training the $1.08\times 10^6$-parameter
head requires $395.5$~s ($6.59$~min, 16 epochs) for Route~A and $163.8$~s
($2.73$~min, 20 epochs) for Route~B, while synchronized inference averages
$5.27$~s per held-out OC20NEB slab ($154.9$~s vs.\ $1295.3$~s, $8.36\times$
wall-clock speedup across the 25 matched bulk-ion CI bands). All 169 held-out IDPP guides converged on
their auxiliary pair potential, a distinct criterion.

\subsection{Discussion and Limitations}

Comparing Route~A (bulk ion migration and OOD megabar hydride vacancies) with
Route~B (heterogeneous catalytic slabs) provides a clear verdict on the role of
latent world models in transition-state search. In constrained crystalline
frameworks (Route~A), where steric channels couple endpoint displacements
tightly to the saddle geometry, bidirectional latent inference reduces forward
barrier errors, saddle-point RMSDs, and perpendicular forces simultaneously at
$13.21\times$ lower oracle call counts than historical converged CI-NEB runs
(and warm-starts compressed hydride vacancy barriers to within $3$--$99$~meV in
just three subsequent CI steps). On open catalytic surfaces (Route~B), by
contrast, one-pass proposals still require $49.53\times$ fewer oracle calls
than historical converged CI-NEB runs and move active adsorbate atoms closer to
the DFT transition geometry on $42/50$ held-out bands, yet fail strict
unrefined barrier and force acceptance targets.

This divergence highlights why ``keeping the box closed'' for one-shot proposal
generation must be followed by ``opening the box'' for real-space force
verification on complex energy landscapes. Surface adsorbates admit rotational
degeneracies, equivalent binding sites, and competing bond-scission orders
connecting identical endpoints through distinct valleys; an indexwise RMSD
improvement across dozens of atoms can coexist with a single sub-\AA ngstr\"om
steric contact that spikes the physical energy and transverse force, even while
the direct latent barrier head predicts a plausible scalar activation energy
($650.37$~meV MAE). Note also that our archive does not isolate conformational
branching from single-contact placement errors.

Practically, \texttt{PxD-TransJEPA} should therefore be deployed as a fast
latent path proposer inside a hybrid verification loop rather than a
replacement for saddle certification. Quantitative kinetics require checking
decoded short contacts and perpendicular forces ($\mathbf F_\perp$), flagging
discrepancies between the direct barrier head and oracle-scored path energies,
and relaxing candidate bands with CI-NEB or a local dimer solver to a strict
force tolerance: the minimum unrefined proposal force maxima here are
$0.2510$~eV/\AA\ in bulk and $2.6703$~eV/\AA\ on slabs, neither reaching the
$0.05$~eV/\AA\ CI-NEB stationarity threshold, and the archive does not measure
total calls after full post-proposal refinement. Certifying a true first-order
transition state ultimately requires confirming a single imaginary Hessian mode
bridging the intended basins on the target DFT surface.


\part{Microscopic Quantum Condensates}

\section{Superfluid \texorpdfstring{$^4\mathrm{He}$}{He-4} Complex-Symplectic Latent World Model (\texttt{CS-LWM})}\label{sec:ch7_he4}

\subsection{Introduction}

Superfluid $^4\mathrm{He}$ below $T_\lambda = 2.1768$~K is both the archetypal
strongly correlated Bose liquid and a unique frictionless quantum matrix for
ultracold molecular spectroscopy and metallic nanowire
self-assembly~\citep{Ancilotto2017,ch7_coppens2017}, where quantized vortex
lines act as sub-\AA ngstr\"om hydrodynamic traps that steer and coalesce
immersed dopants (such as $\mathrm{Ag}$ or $\mathrm{Au}$ atoms) into filamentary
structures. At the same time, macroscopic quantum fluids pose the sharpest
foundational challenge to traditional atomistic simulation: individual $^4\mathrm{He}$
atoms are delocalized, indistinguishable bosons condensed into a macroscopic
complex order parameter $\psi(\mathbf{r},t)=\sqrt{\rho}\,e^{i\phi}$ rather than
classical MD point masses. When a dopant approaches a quantized vortex core, the
depleted core density lowers the excluded-volume solvation energy while the
quantized phase circulation $\oint\nabla\phi\cdot d\mathbf{l}=2\pi n$ generates
nonlocal Bernoulli and Magnus-like hydrodynamic forces~\citep{Ancilotto2017}.
Reversing the vortex winding leaves the instantaneous real-space density
$\rho(\mathbf{r})=|\psi(\mathbf{r})|^2$ unchanged while inverting the superfluid
velocity field; any point-particle or density-only real-space projection that
discards the condensate phase $\phi$ destroys the off-diagonal long-range
order~\citep{Yang1962} and the dynamical state altogether.

Simulating real-time vortex--impurity dynamics in superfluid $^4\mathrm{He}$ has
consequently remained caught between incompatible methodological limits.
Classical force-field MD lacks Bose statistics, quantized circulation, and the
roton excitation minimum; exact path-integral Monte Carlo (PIMC) resolves
equilibrium thermodynamics in imaginary time but faces an exponential sign
problem in real-time $100+$~ps dynamics; fine-grid three-dimensional Orsay--Trento
time-dependent density-functional theory (OT-TDDFT) accurately captures
sub-\AA ngstr\"om vortex cores and the nonlocal phonon--maxon--roton dispersion,
yet stiff high-wavenumber kinetic modes restrict explicit time steps to
$\sim 0.5$--$1$~fs across million-voxel grids; and generic unconstrained neural
PDE surrogates or standard Fourier neural operators~\citep{Li2021FNO} learn
non-unitary step-to-step maps whose artificial numerical viscosity violates
$U(1)$ particle-number conservation and destroys dissipationless superflow below
Landau's critical velocity, whereas finite-dimensional Hamiltonian neural
networks~\citep{Greydanus2019} do not address gauge-covariant quantum fields.

\begin{figure*}[t]
\centering
\includegraphics[width=17.78cm]{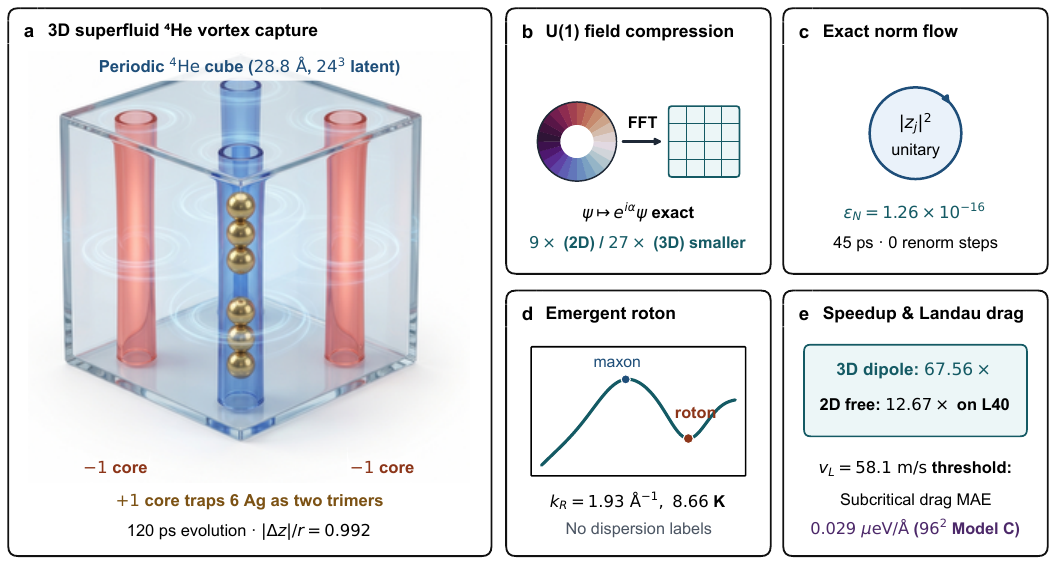}
\caption{\label{fig:ch7_concept}Complex-symplectic latent world model (\texttt{CS-LWM})
for superfluid $^4\mathrm{He}$ hydrodynamics and dopant capture.
(a) Three-dimensional periodic $^4\mathrm{He}$ cube ($28.8~\text{\AA}$, compressed
from $72^3$ to $24^3$ latent sites) hosting a balanced quadrupole of $+1$ (blue)
and $-1$ (coral) quantized vortex tubes that capture six mobile Ag atoms into
two aligned axial trimers ($|\Delta z|/r=0.992$) over $120$~ps.
(b) Global $U(1)$ phase-covariant spectral compression ($\psi\mapsto e^{i\alpha}\psi$,
$9\times$ fewer amplitudes in 2D and $27\times$ in 3D).
(c) Unitary phase flow preserving particle number to $\epsilon_N=1.26\times 10^{-16}$
over $45$~ps without artificial renormalization.
(d) Uncalibrated emergence of the phonon--maxon--roton dispersion minimum
($k_R=1.93~\text{\AA}^{-1}$, $\Delta_R/k_{\rm B}=8.66$~K) without dispersion labels.
(e) Synchronized L40 propagation speedup ($67.56\times$ in 3D, $12.67\times$ in 2D)
and subcritical Landau drag fidelity ($0.029~\mu\mathrm{eV}/\text{\AA}$ MAE in
$96^2$ Model~C).}
\end{figure*}

We bridge this gap with a complex-symplectic latent world model
(\texttt{CS-LWM}, Fig.~\ref{fig:ch7_concept}) that compresses the complex order
parameter $\psi(\mathbf r,t)=\sqrt{\rho}e^{i\phi}$ onto a $U(1)$
phase-equivariant spectral latent manifold and evolves the field jointly with
mobile Ag dopants under an explicit unitary--symplectic Strang splitting~\citep{Strang1968,Hairer2006} of a
learned nonlocal Hamiltonian---keeping the quantum fluid ``inside the box'' for
thousands of macro-steps ($67.56\times$ faster in 3D) and decoding real-space
densities, currents, and vortex lines only on demand. Crucially, our four-way
attribution study demonstrates that exact symplectic conservation laws and
accurate spatial force generators remain distinct: unitary phase updates
preserve particle number to machine precision ($\sciv{1.26}{-16}$) at any grid
compression, whereas eliminating spurious subgrid ``egg-box'' drag and capturing
six Ag atoms into 3D quadrupole vortex cores require sufficient spectral
bandwidth to resolve the moving impurity cloud.

\subsection{Model and Methods}

\paragraph{Reference fluid.}
Write $\psi(\mathbf r,t)=\sqrt{\rho(\mathbf r,t)}e^{i\phi(\mathbf r,t)}$.
The number current is
$\mathbf j=(\hbar/m_4)\operatorname{Im}(\psi^*\nabla\psi)$.
The Orsay--Trento functional includes a velocity-dependent backflow
term that affects the excitation spectrum \citep{Dalfovo1995}.
Our reference, denoted OT-GPE, is a simplified nonlocal
Gross--Pitaevskii model. It represents the bulk response through a
calibrated density kernel. Neither the reference nor the learned
functional evaluates a separate current--current backflow term.

The reference uses periodic boundaries, $m_4=4.002602~\mathrm{u}$,
and bulk number density $0.021836~\text{\AA}^{-3}$. In two dimensions
the density is integrated over a $1~\text{\AA}$ slab. The kinetic
symbol is $\epsilon_k=\hbar^2 k^2/(2m_4)$. For $k$ in inverse
angstroms, define $G_w(x)=\exp[-x^2/(2w^2)]$ and
$S_w(k,b)=G_w(k-b)+G_w(k+b)$. The reference kernel, with coefficients
rounded here, is
\begin{align}
 n_0 K_{\rm ref}(k)/k_{\rm B}
 &=26.35242943\,G_{0.60}(k) \nonumber\\
 &\quad+7.04977899\,S_{0.35}(k,0.81834923) \nonumber\\
 &\quad-11.56435140\,S_{0.46}(k,2.19279786)
 \label{eq:ch7_kernel}
\end{align}
in kelvin, where $n_0$ denotes the uniform density in the chosen
dimension. The kernel encodes a sound speed of $238~\mathrm{m/s}$
and stationary excitation energies of $13.8$ and $8.65$~K at
$1.10$ and $1.93~\text{\AA}^{-1}$. These constraints belong to the
generator of the training trajectories.

\begin{figure*}[t]
\centering
\includegraphics[width=17.78cm]{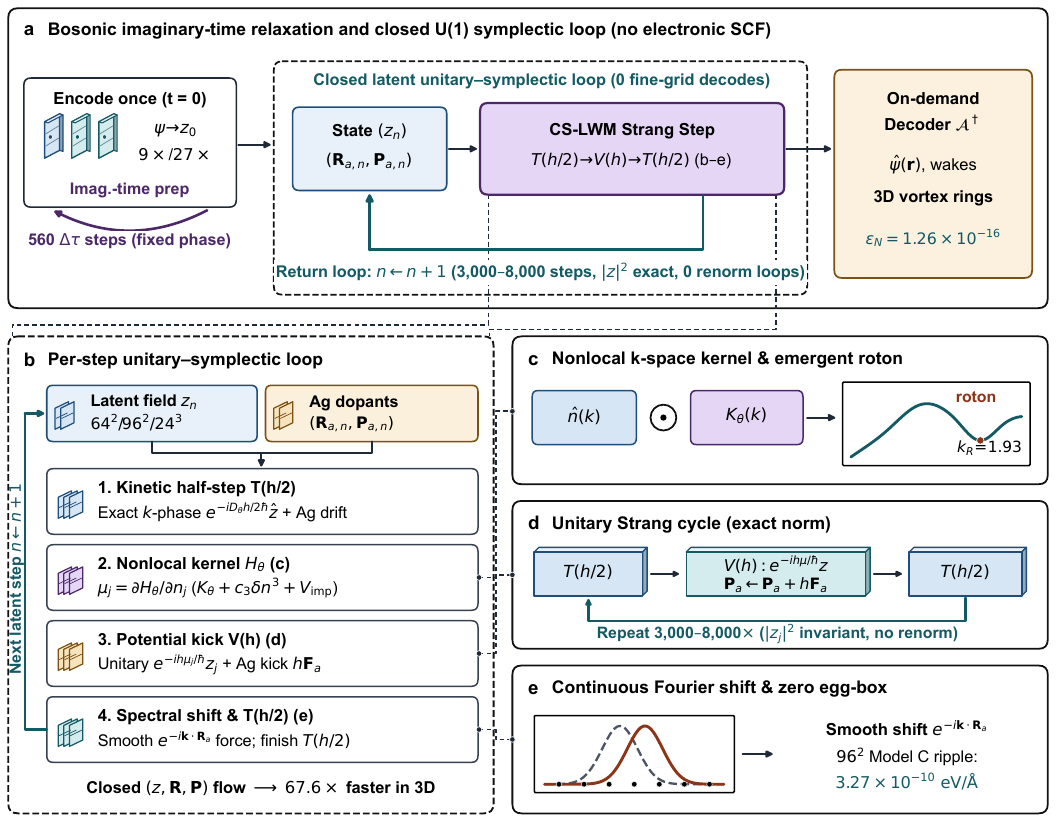}
\caption{\label{fig:ch7_architecture}Bosonic imaginary-time preparation loop and
closed real-time unitary--symplectic return loop in \texttt{CS-LWM}.
(a) Because superfluid $^4\mathrm{He}$ is governed by a macroscopic complex
condensate field rather than electronic site multipoles, initial state preparation
at $t=0$ replaces electronic SCF with a 560-step imaginary-time relaxation loop
at fixed vortex phase; subsequent dynamics evolve inside a closed latent
Strang-splitting loop ($n\leftarrow n+1$ for $3000$--$8000$ steps, zero fine-grid
decodes and zero norm-renormalization loops), applying $\mathcal{A}^\dagger$ only
on demand.
(b) Zoomed per-step unitary--symplectic loop updating $(z_n,\RR_{a,n},\mathbf{P}_{a,n})$.
(c) Nonlocal reciprocal-space kernel $\hat{n}(k)\odot K_\theta(k)$ generating the
emergent roton minimum.
(d) Repeated Strang cycle $T(h/2)\to V(h)\to T(h/2)$ conserving $|z_j|^2$ exactly.
(e) Continuous Fourier translation shift $e^{-i\mathbf{k}\cdot\RR_a}$ eliminating
subgrid egg-box force ripples ($3.27\times 10^{-10}~\mathrm{eV}/\text{\AA}$ in Model~C).}
\end{figure*}

\paragraph{Phase-covariant compression.}
The encoder $\mathcal A$ restricts the Fourier series to a central
Cartesian band and transforms it back on a coarse mesh
[Fig.~\ref{fig:ch7_architecture}(a)]. At a coarse Nyquist plane it
combines the two signed coefficients as $(a+b)/\sqrt{2}$, applying
this rule on each intersecting plane. A complex residual layer acts
on the restricted field $u$ as
\begin{equation}
 u\longmapsto u+G_\theta * [u\tanh(s|u|^2)] .
 \label{eq:ch7_gate}
\end{equation}
The multiplier of $G_\theta$ is quadratic in squared dimensionless
wave number. A real rescaling equates the mean squared moduli on
the two meshes. The decoder uses independent residuals before and
after adjoint spectral interpolation and the same number projection.
Every operation commutes with the global transformation
$\psi\mapsto e^{i\alpha}\psi$. This covariance retains phase
differences within the resolved band. The projection occurs at
encoding and decoding only.

\paragraph{Learned energy.}
Let $z=\mathcal A\psi$, $n_j=|z_j|^2$, $\delta n_j=n_j-n_0$,
$v$ be the volume or area per cell, and hats denote a unitary
discrete Fourier transform. In consistent mechanical units the
Hamiltonian for positions $\mathbf R=(\mathbf R_a)$ and momenta
$\mathbf P=(\mathbf P_a)$ is
\begin{align}
 H_\theta&=\mathcal E_\theta[z,\mathbf R]
                 +\sum_a\frac{|\mathbf P_a|^2}{2M_a},\nonumber\\
 \mathcal E_\theta&=v\sum_{\mathbf k}D_\theta(k)|\hat z_{\mathbf k}|^2
                        +U_\theta(n,\mathbf R),\nonumber\\
 U_\theta&=\frac{v}{2}\sum_{\mathbf k} K_\theta(k)
                |\widehat{\delta n}_{\mathbf k}|^2+U_{\rm pair}\nonumber\\
 &\quad+v\sum_j\left[\frac{g_3}{6}\delta n_j^3+
                   n_j\sum_a V_{aj}\right].
 \label{eq:ch7_energy}
\end{align}
Here $D_\theta=\epsilon_k(1+\sum_\ell d_\ell b_\ell)$ and
$K_\theta=K_0+\sum_\ell c_\ell b_\ell$. The even Gaussian shells
$b_\ell$ sum to unity, with width $1.25$ times their spacing.
The initial weights vanish, $K_0=0.03~\mathrm{eV}\,\text{\AA}^{d}$
for the adopted slab or bulk convention in $d$ dimensions, and
$g_3$ starts at zero. The reference instead uses
Eq.~(\ref{eq:ch7_kernel}) and a cubic coefficient with numerical
value $2$ in $\mathrm{eV}\,\text{\AA}^{2d}$. The learned energy is
invariant under a common phase rotation. Its field derivative
transforms covariantly.

\paragraph{Continuous impurity forces.}
Each Ag particle has mass $107.87~\mathrm{u}$. For a minimum-image
pair distance $r$, the pair energy is $D_p b(b-2)$ with
$b=\exp[2(1-r^2/r_p^2)]$, $D_p=3~\mathrm{meV}$, and
$r_p=2.9~\text{\AA}$. We keep this interaction fixed. The reference
He--Ag potential is a Gaussian of height $5~\mathrm{meV}$ and
width $1.00$~\AA{} in 2D or $1.25$~\AA{} in 3D. The learned form
starts at $1~\mathrm{meV}$ and $1.65$~\AA{} and adds radial
corrections. With the FFT normalization absorbed into $B_\theta$,
\begin{align}
 \hat V_{a\mathbf k}&=B_\theta(k)e^{-i\mathbf k\cdot\mathbf R_a},\nonumber\\
 \mathbf F_a^{\rm He}
 &=v\,\operatorname{Re}\sum_{\mathbf k}
      i\mathbf k\,\hat n_{\mathbf k}^{*}\hat V_{a\mathbf k}.
 \label{eq:ch7_force}
\end{align}
As illustrated in Fig.~\ref{fig:ch7_architecture}(e), translating
the impurity changes only the Fourier phases.
We omit unpaired Nyquist planes of $B_\theta$ to preserve conjugate
symmetry for arbitrary translations. This is exact interpolation
of the retained trigonometric polynomial. In a uniform fluid the
only contribution has $\mathbf k=0$ and the force vanishes. More
generally a joint translation cancels from the product in
Eq.~(\ref{eq:ch7_force}) if both factors translate exactly.
Forming $|z|^2$ after a finite crop and nonlinear encoding can alias
short wavelengths. A residual periodic force, often called the
egg-box effect, can therefore survive in a nonuniform cloud.

\paragraph{Exact subflows and their composition.}
Write $T=H_\theta-U_\theta$. With $i\hbar v\dot z_j=
\partial H_\theta/\partial z_j^*$, the field and particles have
the symplectic form
\begin{equation}
 2\hbar v\sum_j d\operatorname{Re}z_j\wedge d\operatorname{Im}z_j
       +\sum_{a,\nu}dR_{a\nu}\wedge dP_{a\nu}.
\end{equation}
For a duration $\tau$, the kinetic flow $\mathcal T_\tau$ acts by
\begin{align}
 \hat z_{\mathbf k}'&=e^{-i\tau D_\theta(k)/\hbar}\hat z_{\mathbf k},
 &\mathbf R_a'&=\mathbf R_a+\tau\mathbf P_a/M_a .
 \label{eq:ch7_kinetic}
\end{align}
The code evaluates the rotation as the identity plus an inverse
FFT of the increment, using $\operatorname{expm1}$ for small
arguments. This avoids repeatedly transforming the uniform mode.
For the interaction flow $\mathcal U_\tau$ we obtain both derivatives
from the same real scalar,
\begin{align}
 \mu_j&=v^{-1}\partial_{n_j}U_\theta,
 &\mathbf F_a&=-\nabla_{\mathbf R_a}U_\theta,\nonumber\\
 z_j'&=e^{-i\tau\mu_j/\hbar}z_j,
 &\mathbf P_a'&=\mathbf P_a+\tau\mathbf F_a .
 \label{eq:ch7_interaction}
\end{align}
Here $n$ and $\mathbf R$ are constant during the interaction.
Consequently the phase rotation and the impulse are exact even for
the nonlocal density term. In code units the impulse includes the
conversion from $\mathrm{eV}/\text{\AA}$ to
$\mathrm{u}\,\text{\AA}/\mathrm{fs}^2$.

The reversible Strang step
\begin{equation}
 \mathcal S_h=\mathcal T_{h/2}\circ\mathcal U_h\circ\mathcal T_{h/2}
 \label{eq:ch7_strang}
\end{equation}
couples two unitary kinetic half-steps to a single nonlinear phase
step [Fig.~\ref{fig:ch7_architecture}(b,d)]. For Ag this ordering
is the drift--kick--drift (position Verlet) member of the
St\"ormer--Verlet family, with a midpoint force. The conventional
velocity Verlet ordering exchanges the roles of kick and drift
\citep{Hairer2006}. Both subflows preserve
$N=v\sum_j |z_j|^2$ and the symplectic form. Their composition is
second order in $h$ and need not conserve $H_\theta$ exactly. These
statements apply to free propagation. Imposed towing and momentum
cooling change the equations of motion.

\paragraph{Trajectory supervision.}
For each dimension we generate 16 training and 8 independent test
movies, evenly divided among linear waves, nonlinear waves,
scattering and vortices. Each movie spans four $15$~fs intervals
of a $1$~fs reference calculation. The training and test seeds are
90402 and 90502 in 2D and 90403 and 90503 in 3D. We train the
encoder and decoder for three passes. Centered differences of weak
waves initialize the radial coefficients. Undoing the kinetic
half-steps isolates the phase increment, which constrains the
cubic term and impurity form. We refine the generator over 24
epochs using multistep field errors and forces inferred from
momentum increments. A real residual convolutional network on the
same latent grid predicts field rates and forces independently.
We reserve the analytic OT-GPE spectrum for evaluation after fitting.

\subsection{Results and Discussion}

\paragraph{What survives compression?}
The $192^2$ grid at $0.375$~\AA{} becomes $64^2$ at
$1.125$~\AA{}. In 3D, $72^3$ sites at $0.40$~\AA{} become
$24^3$ at $1.20$~\AA{}. The reductions are factors of 9 and 27
in complex amplitudes. Across 40 held-out frames per dimension the
relative $L^2$ density errors are 0.00151421 and 0.00290650.
Current errors are larger, 0.02630855 and 0.03271305. All 20 planar
and 1440 slice-resolved winding matches have zero plaquette-location
error, with no extra or missing windings. This discrete test cannot
resolve motion within a plaquette.

The root-mean-square (RMS) field errors per elapsed picosecond are
$0.000913857$ and $0.00135140$ in the respective field units,
compared with $0.0409685$ and $0.0377412$ for the residual network.
The corresponding force errors are $0.000918391$ and $0.000767287$
$\mathrm{meV}/\text{\AA}$ for \texttt{CS-LWM}, and $0.0150685$
and $0.0205899$ $\mathrm{meV}/\text{\AA}$ for the network.
A more stringent test is to evolve a freely moving particle far
beyond the training interval.

\begin{figure}[!t]
\centering
\includegraphics[width=8.60cm]{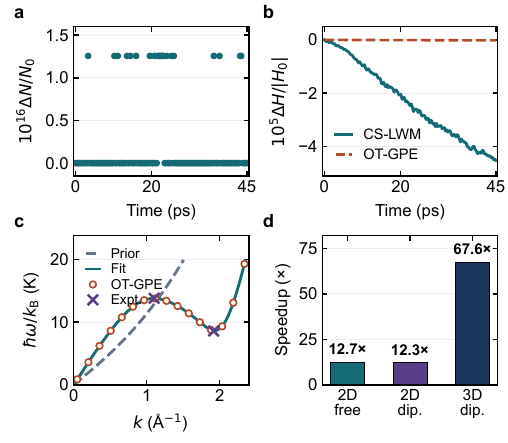}
\caption{\label{fig:ch7_conservation}Free evolution, linear response,
and propagation cost. (a) Relative particle-number change for the 2D
latent field ($0.30$~ps sampling). (b) Relative Hamiltonian change
for the same launch (teal solid: \texttt{CS-LWM}; rust dashed: OT-GPE).
(c) 2D prior (gray dashed), fit (teal solid), OT-GPE samples (open
circles), and experimental maxon/roton crosses~\citep{ch7_godfrin2021}.
(d) Synchronized NVIDIA L40 propagation speedups over OT-GPE.}
\end{figure}

\paragraph{Number and energy probe different errors.}
In the 2D free trajectory the Ag atom starts at $120~\mathrm{m/s}$.
Of 151 samples spanning 3000 latent steps ($45$~ps), 130 give
exactly the initial number in floating-point arithmetic. The other
21 differ by $1.2553999903038778\times10^{-16}$ in relative units.
The final number change is zero. The relative energy change reaches
$-4.515836814392719\times10^{-5}$ by the last sample
[Fig.~\ref{fig:ch7_conservation}(a,b)]. The reference maximum
absolute energy change is $2.013059843064931\times10^{-7}$.
For the unconstrained network the maximum relative number and
energy changes are $2.13908786840372$ and $95.51147516779845$,
respectively, scoring its fields and particles with the learned
Hamiltonian. The latent flow controls number without stepwise
renormalization, even as its energy error grows over this interval.

\paragraph{Emergence of the roton.}
Linearizing about $z=\sqrt{n_0}$ couples opposite wave vectors.
The positive-frequency branch has energy
\begin{equation}
 E_k=\hbar\omega_k=
 \sqrt{D_\theta(k)[D_\theta(k)+2n_0K_\theta(k)]}.
 \label{eq:ch7_bog}
\end{equation}
The initial contact model has no finite-$k$ extrema. Its minimum
phase velocities are $125.662777$ and $125.662776~\mathrm{m/s}$.
The fitted kernels yield both a maxon and a roton
[Fig.~\ref{fig:ch7_conservation}(c) and
Table~\ref{tab:ch7_bench}]. In 2D the minimum occurs at
$k_R=1.92940695~\text{\AA}^{-1}$ and
$\Delta_R/k_{\rm B}=8.66138366$~K. The 3D fit gives
$1.93217663~\text{\AA}^{-1}$ and $8.71813646$~K.
The cubic coefficients reach $1.96890338$ and $1.91283827$,
respectively. They do not enter Eq.~(\ref{eq:ch7_bog}) at linear
order.

For context, neutron measurements at saturated vapor pressure give
a maxon at $1.103(2)~\text{\AA}^{-1}$ with energy $1.191(1)$~meV
and a roton at $1.918(2)~\text{\AA}^{-1}$ with energy
$0.7418(10)$~meV \citep{ch7_godfrin2021}. The agreement with
OT-GPE measures recovery of correlations already present in the
movies. The term \emph{uncalibrated} refers to the latent
initialization and the absence of dispersion labels in the loss.

\begin{table*}[!tbp]
\caption{\label{tab:ch7_bench}Conservation, excitation spectrum and
synchronized L40 timing. In the first block $\epsilon_X$ is the
largest sampled $|X-X_0|/|X_0|$. In the second, $k_M$, $k_R$ and
$k_L$ are in $\text{\AA}^{-1}$, energies divided by $k_{\rm B}$ in
K, and $v_L=\min_{k>0} E_k/(\hbar k)$ in $\mathrm{m/s}$.
Extrema use 4097 radii up to the respective axial Nyquist frequency.
The last block reports elapsed seconds and milliseconds per
simulated picosecond. Free timings sum two $30$~ps runs.}
\centering\small
\setlength{\tabcolsep}{3pt}
\begin{tabular*}{\textwidth}{@{\extracolsep{\fill}}lrrrrrr@{}}
\toprule
Free motion & $N_0$ & $H_0$ (meV) & $\epsilon_N$ & $\epsilon_H$ &
\multicolumn{2}{c}{$K_{\rm Ag}(30~\mathrm{ps})/K_{\rm Ag}(0)$}\\
 & & & & & $35~\mathrm{m/s}$ & $120~\mathrm{m/s}$\\
\midrule
OT-GPE & 113.197824 & 8.34112423 & $1.25540\times10^{-16}$ & $2.01306\times10^{-7}$ & 0.979605 & 0.751919\\
\texttt{CS-LWM} & 113.197824 & 8.34253688 & $1.25540\times10^{-16}$ & $4.51584\times10^{-5}$ & 0.898097 & 0.714833\\
Residual network & 113.197824 & 8.34253688 & 2.139088 & 95.511475 & 0.899342 & 0.951478\\
\midrule
Dispersion & $k_M$ & $E_M/k_{\rm B}$ & $k_R$ & $\Delta_R/k_{\rm B}$ & $k_L$ & $v_L$\\
\midrule
2D OT-GPE & 1.099694 & 13.799999 & 1.930089 & 8.650000 & 1.966904 & 58.106093\\
2D fit & 1.101057 & 13.802268 & 1.929407 & 8.661384 & 1.966222 & 58.192283\\
3D OT-GPE & 1.099992 & 13.800000 & 1.930259 & 8.650004 & 1.966691 & 58.106096\\
3D fit & 1.099992 & 13.891989 & 1.932177 & 8.718136 & 1.969248 & 58.491476\\
\midrule
Propagation & Interval (ps) & OT-GPE (s) & Latent (s) & OT-GPE (ms/ps) & Latent (ms/ps) & Speedup\\
\midrule
2D free & $2\times30$ & 366.017266 & 28.879902 & 6100.287765 & 481.331693 & $12.673771\times$\\
2D dipole & 15 & 135.945311 & 11.042351 & 9063.020761 & 736.156711 & $12.311266\times$\\
3D dipole & 15 & 628.562694 & 9.303229 & 41904.179623 & 620.215272 & $67.563927\times$\\
\bottomrule
\end{tabular*}
\end{table*}

\paragraph{Cost at equal simulated time.}
Both solvers use synchronized CUDA graph replay on one NVIDIA L40
with double-precision real and complex arithmetic. Timings exclude
training, encoding, decoding and diagnostics. Replacing fifteen
fine steps by one latent step gives a $12.67\times$ speedup for
2D free motion and $67.56\times$ for the 3D dipole prefix
[Fig.~\ref{fig:ch7_conservation}(d)]. The 2D residual network takes
$36.924588$~s ($615.409801$~ms/ps) in the free test. For the 2D
and 3D dipoles the RMS position errors over the matched prefixes
are $0.0175842$ and $0.0566767$~\AA{}. Distances to a moving core
are more sensitive, with RMS errors of $0.862344$ and
$0.431650$~\AA{} across 306 and 156 matched radii. These timings
compare two implementations of a periodic model. They do not
measure the cost of full droplet TD-DFT.

\paragraph{Which change reduces the error in drag?}
The near coincidence of the fitted and reference roton minima
suggests a test at velocities below $v_L$. In a $72$~\AA{}
square, we tow a single Ag atom along $+x$ from
$(16.2,36.504)$~\AA{} for $30$~ps. For each speed $u$ we define
the late drag $f(u)=-\langle F_x\rangle$ over $4.8$--$30$~ps.
The subcritical mean absolute error (MAE) averages
$|f(u)-f_{\rm ref}(u)|$ over $20$, $35$, $48$ and
$55~\mathrm{m/s}$. The reference itself has a small signed force
over this finite interval. We keep its sign in the comparison.

The four latent models are the original fit (v1), the expanded
fit (A), its shorter-step evaluation (B), and the full refined
fit (C). The expanded set contains 48 movies of $1.2$~ps each,
including 12 subcritical and 12 supercritical tows and three wave packets
restricted to the roton band. Eight independent movies serve for
validation. Both time steps enter each fit
through disjoint windows within a given rate, eight steps at
$15$~fs or ten at $8$~fs. The training and validation seeds start at 250710 and 251710.
A and B share the same $64^2$ weights. C uses a $96^2$ crop at
$0.75$~\AA{} and a new fit with 42 radial shells in place of 28
along a coordinate axis. The axial cutoff rises from $2.792527$
to $4.188790~\text{\AA}^{-1}$.

\begin{figure*}[t]
\centering
\includegraphics[width=17.78cm]{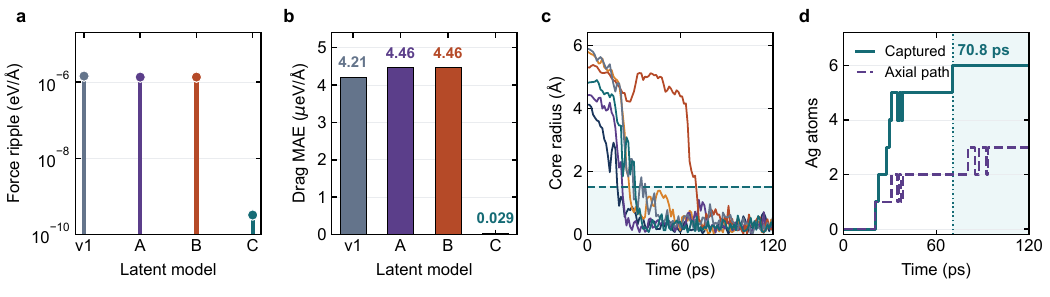}
\caption{\label{fig:ch7_ablation}Spatial resolution, towing and
capture. (a) RMS variation of the static force about its mean over
36 joint translations. (b) Mean absolute error in the late drag
below the OT-GPE Landau speed. Gray, plum, rust and teal denote v1,
A, B and C. Only A and B share all weights. (c) Each line follows
one Ag atom in the separate 3D quadrupole calculation. The shaded
region lies below the $1.5$~\AA{} capture cutoff (dashed).
(d) The solid curve counts captured atoms. The dashed curve counts
atoms in the longest qualifying axial contact path. Shading starts
at the first sampled six-atom capture. Steps connect saved counts
at $1.2$~ps intervals.}
\end{figure*}

\begin{table*}[!tbp]
\centering\small
\caption{\label{tab:ch7_ablation}Four-way 2D attribution with
OT-GPE as the comparator. The first block gives grid size, step,
static RMS force ripple $\sigma_F$ in $\mathrm{eV}/\text{\AA}$,
subcritical MAE in $\mu\mathrm{eV}/\text{\AA}$, first sampled speed
with a detached pair in $\mathrm{m/s}$, and propagation cost and
speedup for towing at 35 and $120~\mathrm{m/s}$. The second block
lists signed late drag in $\mu\mathrm{eV}/\text{\AA}$ and maximum
detached pair count for C and OT-GPE. The two timed reference
speeds were rerun. The other six reference values come from the
original benchmark.}
\setlength{\tabcolsep}{3pt}
\begin{tabular*}{\textwidth}{@{\extracolsep{\fill}}lrrrrrrr@{}}
\toprule
Model & Grid & $h$ (fs) & $\sigma_F$ & MAE & First pair & ms/ps & Speedup\\
\midrule
OT-GPE & $192^2$ & 1 & $2.61835014\times10^{-14}$ & 0 & 95 & 350.936012 & $1.0000\times$\\
v1 & $64^2$ & 15 & $1.45063893\times10^{-6}$ & 4.21177420 & 120 & 23.526420 & $14.9167\times$\\
A & $64^2$ & 15 & $1.36551319\times10^{-6}$ & 4.46104632 & 120 & 23.538350 & $14.9091\times$\\
B & $64^2$ & 8 & $1.36551319\times10^{-6}$ & 4.46286178 & 120 & 44.026874 & $7.9709\times$\\
C & $96^2$ & 8 & $3.27472134\times10^{-10}$ & 0.02915158 & 95 & 53.654427 & $6.5407\times$\\
\midrule
$u$ (m/s) & OT-GPE & v1 & A & B & C & C pairs & Ref. pairs\\
\midrule
20 & $-0.038468$ & 0.650900 & 0.862562 & 0.863726 & $-0.011813$ & 0 & 0\\
35 & $-0.187545$ & 5.512210 & 6.272297 & 6.275205 & $-0.150035$ & 0 & 0\\
48 & $-0.390625$ & 4.395003 & 4.555508 & 4.554142 & $-0.350028$ & 0 & 0\\
55 & $-0.487765$ & 5.184580 & 5.049414 & 5.053970 & $-0.475921$ & 0 & 0\\
62 & 1.307900 & 6.266200 & 7.542411 & 7.546196 & 1.201077 & 0 & 0\\
75 & 9.031297 & 15.070776 & 14.297021 & 14.306408 & 9.024507 & 0 & 0\\
95 & 36.823429 & 46.094115 & 41.648950 & 41.646942 & 37.603614 & 2 & 2\\
120 & 72.610625 & 90.195012 & 92.608599 & 92.621258 & 75.100732 & 5 & 5\\
\bottomrule
\end{tabular*}
\end{table*}

\begin{figure*}[!tbp]
\centering
\includegraphics[width=17.78cm]{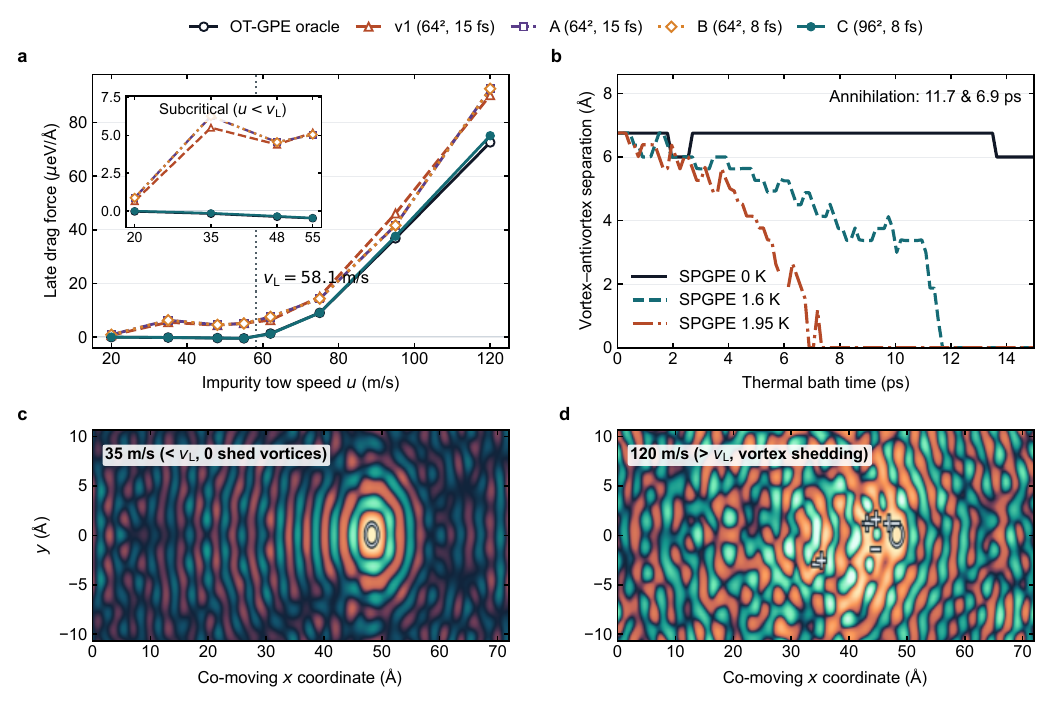}
\caption{\label{fig:ch7_landau_wake}Landau critical-velocity drag transition,
finite-temperature vortex annihilation, and 2D superfluid wakes.
(a) Late-time ($4.8$--$30$~ps) towing drag $-\langle F_x\rangle$ versus Ag
impurity velocity $u$ across the OT-GPE Landau speed $v_L=58.1~\mathrm{m/s}$
(vertical dotted line) for OT-GPE ($192^2$, black open circles), v1 ($64^2, 15$~fs,
rust triangles), Model~A ($64^2, 15$~fs, plum squares), Model~B ($64^2, 8$~fs,
orange diamonds), and Model~C ($96^2, 8$~fs, teal filled circles); inset magnifies
the subcritical zero-drag plateau ($20$--$55~\mathrm{m/s}$) where Model~C lowers
the subcritical MAE to $0.029~\mu\mathrm{eV}/\text{\AA}$.
(b) Exploratory finite-temperature SPGPE vortex-dipole core separation
$d_{+-}(t)$ in a $128~\text{\AA}$ slab at $T=0$~K (black solid), $1.6$~K (teal
dashed, annihilating by $11.7$~ps), and $1.95$~K (rust dash-dotted, annihilating
by $6.9$~ps).
(c,d) Decoded 2D superfluid density wakes $|\psi(x,y)|^2/n_0$ around the towed
Ag dopant (white-outlined core) at $30$~ps, contrasting subcritical frictionless
potential flow at $u=35~\mathrm{m/s}<v_L$ (zero detached vortices) with
supercritical quantized $\pm$ vortex-pair shedding at $u=120~\mathrm{m/s}>v_L$
($+$ and $-$ markers denote opposite-sign plaquette cores).}
\end{figure*}

The expanded training protocol alone raises the MAE from $4.212$
to $4.461~\mu\mathrm{eV}/\text{\AA}$. Reducing $h$ at fixed weights
changes it by only $0.00181546~\mu\mathrm{eV}/\text{\AA}$.
The large change occurs between B and C, from $4.462861781590959$
to $0.029151576117668356~\mu\mathrm{eV}/\text{\AA}$
[Fig.~\ref{fig:ch7_ablation}(a,b), Fig.~\ref{fig:ch7_landau_wake}(a), and
Table~\ref{tab:ch7_ablation}]. This gain costs throughput. C
advances the towed system $6.54$ times as fast as OT-GPE, compared
with $7.97$ for B. At $120~\mathrm{m/s}$ C still overestimates
the late drag by $2.490107~\mu\mathrm{eV}/\text{\AA}$. Defining
detachment to require both winding signs more than $3$~\AA{} from
the particle, C and OT-GPE first show a detached pair at
$95~\mathrm{m/s}$, contrasting the frictionless laminar density dipole below
$v_L$ ($35~\mathrm{m/s}$) with continuous quantized vortex-pair shedding above
$v_L$ ($120~\mathrm{m/s}$, five detached pairs) [Fig.~\ref{fig:ch7_landau_wake}(c,d)].
This is a sampled onset, distinct from the
minimum phase velocity of a homogeneous fluid.

\paragraph{A static test separates space from time.}
We translate the relaxed field and the Ag center together through
36 equally spaced offsets in $[0,2.25)$~\AA{}, without relaxation
or time integration. The RMS of $F_x-\langle F_x\rangle$ falls
from $1.3655131881744522\times10^{-6}$ for B to
$3.2747213378034804\times10^{-10}~\mathrm{eV}/\text{\AA}$ for C.
The corresponding peak-to-peak variations are
$3.84109671\times10^{-6}$ and $9.21176907\times10^{-10}$
$\mathrm{eV}/\text{\AA}$. The fraction of bare impurity-gradient
power outside the retained band falls from $1.809354\times10^{-3}$
to $1.671274\times10^{-7}$. Within the band the relative $L^2$
error of the impurity form falls from $0.0651833$ to $0.00683371$.

A second check comes from linearizing the discrete step. With
$\tau=h/\hbar$, its half trace gives
\begin{equation}
 \cos(\omega_h h)=\cos(D_\theta\tau)
      -n_0K_\theta\tau\sin(D_\theta\tau).
 \label{eq:ch7_discrete}
\end{equation}
The split-step minimum phase velocity changes from $59.251918$
to $59.237279~\mathrm{m/s}$ between A and B, compared with
$59.231458~\mathrm{m/s}$ for their common continuous generator.
For C the respective discrete and continuous values are
$58.624069$ and $58.616528~\mathrm{m/s}$. All sampled linear
branches are stable. The time-step control and the static force
test together implicate spatial resolution in the excess drag.
The B-to-C comparison also changes the fitted parameters. It
cannot isolate a single filter coefficient or establish that
the static force accounts for all of the dynamical error.
Each setting has one realization, with speeds paired across models.

The same trend appears in held-out moving clouds. Across 84 frames
the finer fit reduces the relative density error from $0.00345470$
to $0.000415016$ and the current error from $0.0892325$ to
$0.0126662$. The mean core-location error decreases from
$0.174566$ to $0.069716$~\AA{}. Both crops miss two windings,
while the number of extra windings falls from four to zero.
At $8$~fs the validation force RMS error over 750 force steps
falls from $0.00276978$ to $0.000168484~\mathrm{meV}/\text{\AA}$.
The moving cloud thus exposes spatial errors that were invisible
in the original plaquette test.

\paragraph{Six captures and two trimers.}
A static calculation gives an energetic reason to expect capture.
For a straight vortex dipole we subtract the energy of one Ag
atom a quarter box length off axis from its on-axis energy at
fixed number and winding phase. In 3D the difference is
$-0.399754$~meV in OT-GPE and $-0.398971$~meV after encoding
the relaxed fields. In 2D the values are $-0.0827236$ and
$-0.0825632$~meV. This preference for the core leaves open
whether several mobile atoms can reach it and form a chain.

The 3D test uses the original $24^3$ latent checkpoint. We imprint
four straight vortices on a square of side $14.4$~\AA{} in a
periodic cube of side $28.8$~\AA{}, with opposite charges on
neighboring sites. The target is the positive line at
$(7.2,7.2)$~\AA{}. The initial Ag distances to the imprint are
$4.1$, $5.8$, $4.4$, $5.3$, $5.9$ and $4.8$~\AA{}. We relax the
helium amplitude for 560 imaginary-time steps of $6$~fs at fixed
phase, then release all six particles from rest without pinning
the vortices. To remove energy from the particles we multiply
their momenta by $\exp(-\gamma h/2)$ on either side of each
Hamiltonian step, with $\gamma=5\times10^{-5}~\mathrm{fs}^{-1}$.
This cooled trajectory is outside the conservation test.

We identify positive winding plaquettes in each transverse slice
and locate the core by bilinear interpolation of the complex zero.
The tracking gate rejects jumps exceeding $3.6$~\AA{} from the
previous accepted location. We interpolate the line to each atom's
height and apply the minimum-image convention. Capture requires a
transverse distance below $1.5$~\AA{}. Contacts require a 3D
distance below $3.5$~\AA{}. An axial path is an unbranched contact
path of captured particles with mean $|\Delta z|/r>0.8$ over
its links. An isolated captured atom counts as a path of one.

\begin{table}[!htbp]
\centering\footnotesize
\caption{\label{tab:ch7_capture}Two cooled 3D preparations over
$120$~ps. Pairs of counts give the maximum and final values.
Tracking measures the fraction of slices with a positive crossing.
The quadrupole also passes the stricter target-line gate in every
slice. Alignment averages $|\Delta z|/r$ over all contacts.}
\setlength{\tabcolsep}{2pt}
\begin{tabular*}{\columnwidth}{@{\extracolsep{\fill}}lrr@{}}
\toprule
Observable & Dipole & Quadrupole\\
\midrule
Captured Ag & $3/0$ & $6/6$\\
Largest captured cluster & $2/0$ & $3/3$\\
Longest axial path & $2/0$ & $3/3$\\
Minimum tracking & 0.277778 & 1\\
Final tracking & 0.347222 & 1\\
First tracking loss (ps) & 93.6 & None\\
Final contacts & 4 & 4\\
Closest final pair (\AA) & 2.776272 & 2.632854\\
Final alignment & 0.673752 & 0.991752\\
Six-atom chain observed & No & No\\
\bottomrule
\end{tabular*}
\end{table}

Over 8000 steps at $15$~fs we sample every 80 steps. All six
particles first satisfy the capture criterion at $70.8$~ps and
remain inside the cutoff at all 42 saved times from then through
$120$~ps [Fig.~\ref{fig:ch7_ablation}(c,d)]. Their final radii
in atom order are $0.101809$, $0.298749$, $0.445567$, $0.134253$,
$0.576455$ and $0.256966$~\AA{}. Four contacts connect atoms
1--3 and 4--6 into two separate trimers. The high alignment
$0.9917524147049194$ thus coexists with a longest connected path
of only three atoms (Table~\ref{tab:ch7_capture}).

\begin{figure*}[!tbp]
\centering
\includegraphics[width=17.78cm]{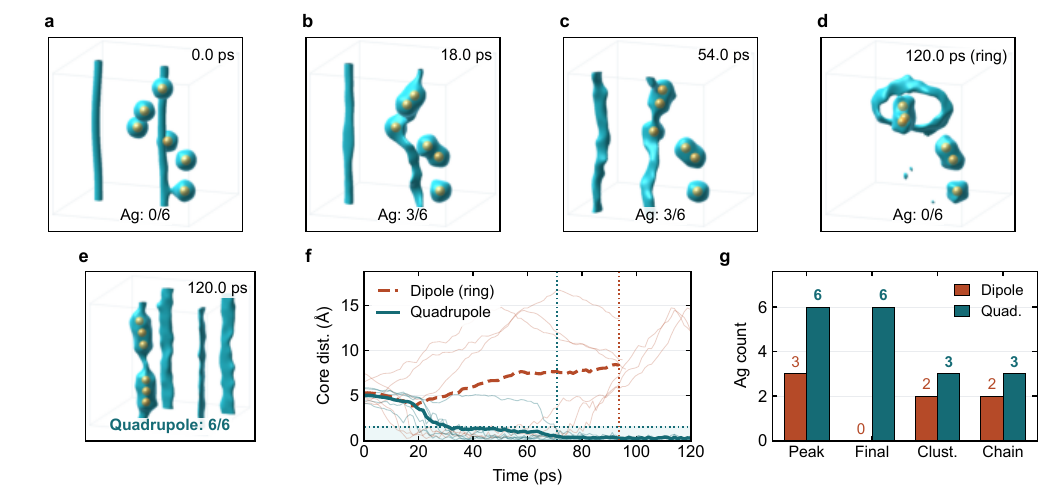}
\caption{\label{fig:ch7_vortex_ring}Three-dimensional vortex-tube reconnection
into a closed quantized vortex ring versus four-tube quadrupole dopant capture.
(a)--(d) Four-frame 3D time-lapse ($0.0$, $18.0$, $54.0$, and $120.0$~ps) of the
cooled 3D vortex-dipole trajectory in a $28.8~\text{\AA}$ periodic $^4\mathrm{He}$
cube, rendered from $|\psi(\mathbf{r})|^2/\rho_0=0.30$ core isosurfaces (cyan)
and gold Ag dopants: counter-rotating tubes bend, reconnect, and pinch off into
a closed 3D quantized vortex ring by $120.0$~ps ($0/6$ retained).
(e) Contrasting $120.0$~ps 3D snapshot of the balanced four-tube quadrupole
lattice suppressing reconnection and trapping all six Ag atoms ($6/6$) as two
axially aligned $\mathrm{Ag_3}$ trimers ($|\Delta z|/r = 0.992$).
(f) Individual and mean radial Ag--core distances over $0$--$120$~ps for the
reconnecting 3D dipole (rust dashed, axial tracking lost after $93.6$~ps) versus
the stable 3D quadrupole (teal solid, below $1.5~\text{\AA}$ from $70.8$ to
$120.0$~ps).
(g) Peak/final captured Ag counts, largest cluster size, and longest axial
chain length comparing the 3D dipole and quadrupole preparations.}
\end{figure*}

All 101 samples contain two axial cycles of each sign. Seven also
contain a loop with zero net winding. Sampling cannot exclude
reconnections between frames. The target line remains trackable
throughout, with final RMS transverse bending of $0.513409$~\AA{}
[Fig.~\ref{fig:ch7_vortex_ring}(e--g)].
In the earlier 3D dipole trajectory, by contrast, counter-rotating $\pm$
vortex tubes undergo Crow-like bending and reconnect into a closed
three-dimensional quantized vortex ring by $120$~ps
[Fig.~\ref{fig:ch7_vortex_ring}(a--d,f)]; axial slice tracking degrades after
$93.6$~ps and the reconnected ring releases the Ag dopants, so its final axial
capture count of zero warrants caution alongside this topological transition.
The quadrupole preparation also removes a $0.30$~\AA{} Kelvin perturbation, changes
two starting radii and holds the phase fixed throughout relaxation.
One trajectory per preparation cannot establish a geometry-only
effect or a capture probability.

\paragraph{Numerical record.}
The double-precision benchmark and expanded ablation are runs
328053 and 328083, respectively, using PyTorch 2.5.1 with CUDA
12.1. The ablation records the digest of the benchmark and the
3D checkpoint. Complete machine-precision records of sampled trajectories,
training histories, fitted coefficients, and timings reside in
\path{superfluid_he4_cslwm_benchmark.json} and
\path{superfluid_he4_ablation.json}; the tables round values for display.

\subsection{Discussion and Limitations}

Extending latent-space evolution from crystalline electro-atomic potentials to
superfluid $^4\mathrm{He}$ demonstrates that structure-preserving world models
are not tied to classical point-particle descriptors. By encoding global $U(1)$
gauge covariance into a complex spectral manifold and evolving fluid and
impurities under a single unitary--symplectic Hamiltonian splitting,
\texttt{CS-LWM} eliminates artificial neural viscosity---preserving particle
number to $\sciv{1.26}{-16}$ over $45$~ps, discovering the nonlocal
phonon--maxon--roton dispersion ($k_R = 1.9294~\text{\AA}^{-1}$,
$\Delta_R/k_{\rm B} = 8.6614$~K) from short trajectories without dispersion
labels, and accelerating 3D dopant-vortex propagation by $67.56\times$ on an
NVIDIA L40. At the same time, the four-way attribution ablation (v1, A, B, C)
proves that exact unitary norm conservation must be complemented by adequate
spectral bandwidth ($96^2$ in Model~C) to suppress subcell egg-box force
ripples ($\sciv{1.37}{-6} \to \sciv{3.27}{-10}~\mathrm{eV}/\text{\AA}$) and
recover near-vanishing subcritical superfluid drag error
($4.463 \to 0.029~\mu\mathrm{eV}/\text{\AA}$).

Several physical boundaries frame the scope of these results. First, our
ground-truth oracle (OT-GPE) is a calibrated zero-temperature nonlocal
Gross--Pitaevskii functional without explicit current--current backflow, in a
periodic box without a free droplet surface; quantitative comparisons against
experimental helium nanodroplet spectroscopy would require free-surface boundary
conditions, ab initio He--Ag pair potentials, backflow correlations, and
ensembles of initial impact geometries. Second, while the matched 3D dipole
audit verifies trajectory fidelity against OT-GPE over $15$~ps ($0.432~\text{\AA}$
radial RMSE), the $120$~ps 3D quadrupole simulation---which stably captures all
six Ag dopants into two aligned trimers by $70.8$~ps---evaluates long-time
cooled latent dynamics beyond the duration of a fine-grid 3D reference run.

Third, imposed dopant momentum cooling serves as a controlled trapping protocol
rather than a microscopic model of finite-temperature mutual friction. In our
exploratory stochastic projected Gross--Pitaevskii (SPGPE) slab tests
[$128~\text{\AA}$, initial dipole separation $6.75~\text{\AA}$;
Fig.~\ref{fig:ch7_landau_wake}(b)], zero-temperature
vortex plaquettes remain $6.0~\text{\AA}$ apart at $15$~ps whereas thermal baths
at $1.6$ and $1.95$~K annihilate the pair by $11.7$ and $6.9$~ps, respectively;
single noise realizations with an external bath cannot yet determine transport
friction coefficients or autonomous normal-fluid counterflow. Generalizing
complex-symplectic latent world models to $^3\mathrm{He}$--$^4\mathrm{He}$
mixtures, explicit backflow currents, or strongly correlated quantum fluids
will require multi-component gauge fields and phase-gradient-coupled interaction
steps, guided by the two benchmark criteria established here: machine-exact
charge conservation in time and subgrid-ripple-free impurity forces in space.

\section{Cryogenic High-Pressure Supersolid and Superglass $^4\mathrm{He}$: Dual Goldstone Modes, $^3\mathrm{He}$ Grain-Boundary Blockade, and 3D Vortex-Induced Melting}\label{sec:ch9_supersolid}

\subsection{Introduction and Mean-Field Mesoscopic Scope}\label{sec:ch9_intro}

Whether matter can simultaneously exhibit crystalline solidity and frictionless
superfluidity---a ``supersolid'' breaking both continuous translational symmetry
and global $U(1)$ gauge symmetry~\cite{Yang1962}---has been one of the most
celebrated and contentious open problems in quantum condensed-matter physics for
more than half a century. Following foundational theoretical proposals by
Andreev and Lifshitz, Chester, and Leggett around 1969--1970, and ignited by
reports of torsional-oscillator period drops and shear-modulus stiffening in
pressurized solid $^4\mathrm{He}$ in the 2000s, extensive experimental and
many-body path-integral Monte Carlo (PIMC) investigations revealed an intricate
defect- and disorder-governed landscape: while an ideal, defect-free hcp
$^4\mathrm{He}$ crystal is insulating against bulk superflow, coherent
superfluidity can emerge along disordered grain boundaries, dislocation networks,
and rapidly quenched amorphous ``superglass'' states, and is extraordinarily
sensitive to parts-per-million $^3\mathrm{He}$ impurities that bind to
structural defects. Yet directly simulating the \emph{real-time nonlinear
dynamics} of these high-pressure modulated quantum phases---how a single fluid
sound branch splits into dual Goldstone-like elastic and superfluid-phase modes,
how mobile $^3\mathrm{He}$ atoms dynamically segregate to and choke
grain-boundary supercurrents, how quantized 3D vortex lines reconnect or melt
periodic order at high density, and whether quenched topological disclinations
enhance or suppress superfluid stiffness---has remained locked in a severe
methodological gap. Classical MD cannot represent condensate phase coherence or
twisted-boundary superfluid fractions $f_s$; exact PIMC operates strictly in
imaginary time and cannot propagate real-time impulsive waves or 3D vortex
collisions; local contact Gross--Pitaevskii equations lack the short-wavelength
roton minimum required for spontaneous crystallization and suffer density
blowup under compression; and generic dissipative neural PDE surrogates destroy
both $U(1)$ norm conservation and sharp Bragg diffraction peaks.

\begin{figure*}[t]
\centering
\includegraphics[width=17.78cm]{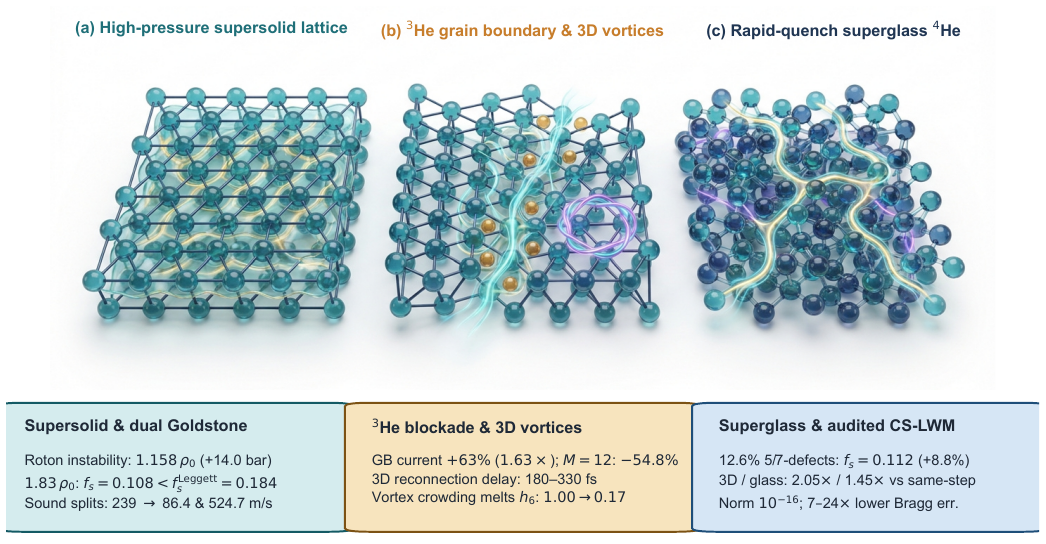}
\caption{\label{fig:ch9_concept}\textbf{Cryogenic high-pressure supersolid and superglass $^4\mathrm{He}$ campaigns.}
(a)~High-pressure hexagonal supersolid $^4\mathrm{He}$ lattice with simultaneous density modulation ($\max S/N = 0.385$) and superfluid stiffness ($f_s = 0.108 < f_s^{\mathrm{Leggett}} = 0.184$) whose fluid sound mode ($239~\mathrm{m/s}$) splits into slow phase ($86.4~\mathrm{m/s}$) and fast elastic ($524.7~\mathrm{m/s}$) branches.
(b)~Grain-boundary superfluid channels ($1.63\times$ bulk current) modulated by docked $^3\mathrm{He}$ impurities ($-54.8\%$ excess flow at $M=12$) alongside 3D interstitial vortex-ring pinning and reconnection delay ($180$--$330$~fs).
(c)~Rapid-quench amorphous superglass ($12.6\%$ 5/7 disclination defects) exhibiting $+8.8\%$ higher $f_s$ than slow-annealed crystals, paired with audited \texttt{CS-LWM} conservation ($10^{-16}$ norm) and matched-step 3D/large-grid speedups ($2.05\times$ / $1.45\times$).}
\end{figure*}

Here we extend the $U(1)$-equivariant complex-symplectic latent world model (\texttt{CS-LWM}) and nonlocal $^4\mathrm{He}$ density functional of Section~\ref{sec:ch7_he4} into the cryogenic high-pressure regime, executing five systematically audited campaigns (Figs.~\ref{fig:ch9_concept} and \ref{fig:ch9_arch}; $248$ passing unit tests, $186$ SHA-256-verified NPZ snapshot arrays): (1)~high-pressure roton softening, supersolid phase diagram, and Leggett-bounded superfluid stiffness $f_s$; (2)~dual low-$k$ Goldstone-like mode splitting and 2D vortex-pair pinning; (3)~grain-boundary superfluid channels and $^3\mathrm{He}$ impurity blockade; (4)~3D quantized vortex reconnection delay and vortex-induced lattice melting; and (5)~rapid-quench amorphous ``superglass'' formation and finite-temperature relaxation. Crucially, every result below reflects a full referee-grade audit that eliminated three numerical hazards (single-precision twist cancellation, validation reuse, and biased binding statistics) and introduced \emph{fair matched-step direct-solver timing} to establish the exact computational boundary of \texttt{CS-LWM}.

\subsection{Bounded High-Pressure Functional and Audited \texttt{CS-LWM} Surrogates}\label{sec:ch9_methods}

\paragraph{Bounded nonlocal high-pressure $^4\mathrm{He}$ TD-DFT.}
Building on the ambient SVP roton-calibrated nonlocal kernel $K_3(\mathbf{k})$ introduced in Section~\ref{sec:ch7_he4}, we stabilize high-density compression with bounded local bulk terms $c_4(\rho_3 - \rho_0)^4 + c_6(\rho_3 - \rho_0)^6$ ($c_4\in[0.18, 1.0]~\mathrm{eV\,\AA^9}$). Real-time evolution employs FP64/complex128 unitary-symplectic Strang splitting (conserving particle number $N$ to $2.22\times 10^{-16}$), augmented with grand-canonical Langevin SPGPE noise for finite-temperature runs and classical excluded-volume $^3\mathrm{He}$ impurities ($m_3 = 3.016029$~amu). Following our audit remediation, superfluid stiffness $f_s$ is computed strictly in FP64 via symmetric $\pm\theta$ twisted boundary conditions, $f_s = [E(+\theta)+E(-\theta)-2E(0)]/[2AN(\theta/L)^2]$---where $A = \hbar^2/(2m_4)$ is the $^4\mathrm{He}$ kinetic-energy prefactor and $\theta$ is the total macroscopic phase twist imposed across periodic box length $L$---rejecting any unconverged reference with eigen-residual $\ge 10^{-8}$~eV, and verified against the variational Leggett upper bound $1/(\langle\rho\rangle\langle 1/\rho_\perp\rangle)$.

\begin{figure*}[t]
\centering
\includegraphics[width=17.78cm]{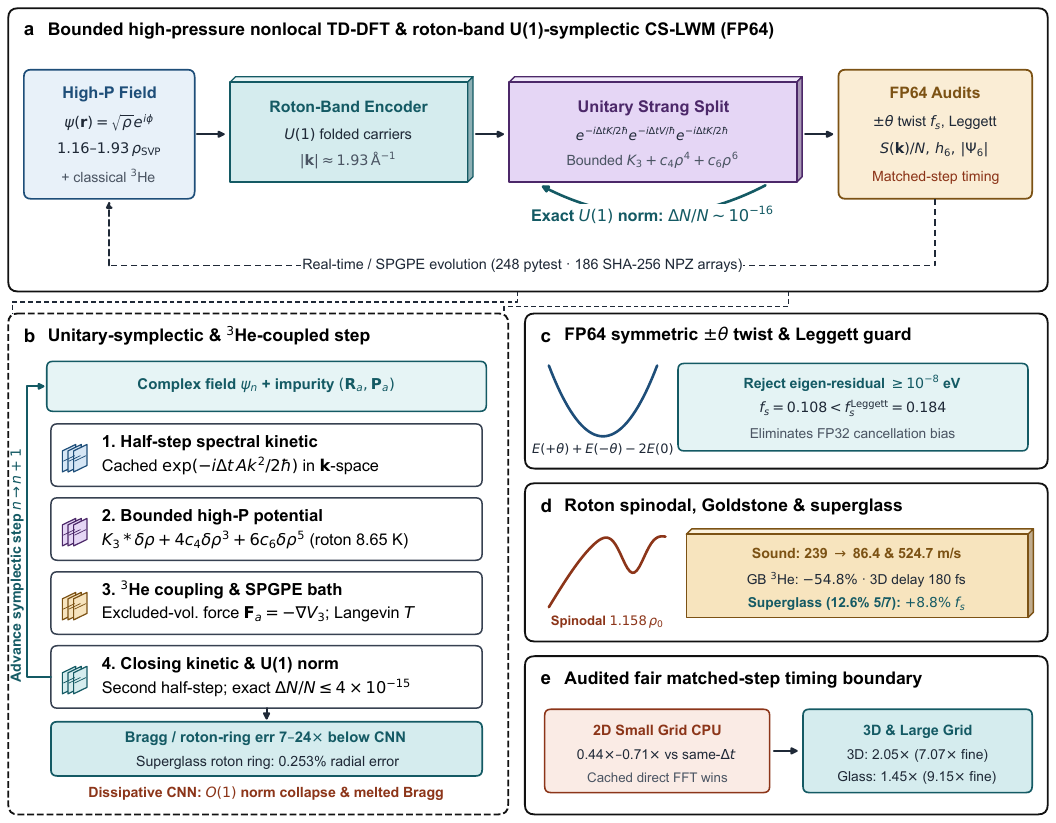}
\caption{\label{fig:ch9_arch}\textbf{Five-panel algorithmic architecture of high-pressure nonlocal TD-DFT and roton-band $U(1)$-symplectic \texttt{CS-LWM}.}
(a)~End-to-end FP64 dataflow: bounded nonlocal functional ($K_3 + c_4\rho^4 + c_6\rho^6$) feeding a folded roton-band $U(1)$-equivariant spectral encoder and unitary Strang integrator (downward arc: $\Delta N/N \sim 10^{-16}$), coupled to classical $^3\mathrm{He}$ impurities, SPGPE thermal baths, and FP64 $\pm\theta$ twist / Leggett audits.
(b)~Four-stage unitary-symplectic and $^3\mathrm{He}$-coupled time-stepping loop with explicit $n\to n+1$ return path, reducing Bragg and roton-ring errors $7$--$24\times$ below dissipative CNNs.
(c)~FP64 symmetric $\pm\theta$ twist and eigen-residual guard ($\ge 10^{-8}$~eV rejection) enforcing $f_s = 0.108 < f_s^{\mathrm{Leggett}} = 0.184$.
(d)~Roton spinodal ($1.158\,\rho_0$), dual Goldstone modes ($86.4$ and $524.7~\mathrm{m/s}$), $^3\mathrm{He}$ grain-boundary blockade ($-54.8\%$), and disorder-enhanced superglass stiffness ($+8.8\%$).
(e)~Audited fair matched-step CPU timing boundary showing where direct cached FFTs win in 2D ($0.44\times$--$0.71\times$) versus net matched-step acceleration in 3D ($2.05\times$) and large-grid superglass ($1.45\times$).}
\end{figure*}

\paragraph{Roton-band \texttt{CS-LWM} and fair matched-step benchmarking.}
Because high-pressure crystallization concentrates spectral power around the roton shell $|\mathbf{k}| \approx 2~\text{\AA}^{-1}$, our \texttt{CS-LWM} encoder folds the roton sub-band into a $U(1)$-equivariant complex latent field evolved by unitary-symplectic Strang splitting (Fig.~\ref{fig:ch9_arch}). To avoid unfair timing comparisons, all surrogate benchmarks use strictly held-out perturbations (never seen during development), single-thread FP64/complex128 CPU execution, cached kinetic propagators in the direct reference solver, and explicit comparison against \emph{both} the fine-step oracle and a \emph{matched-step} direct spectral solver at the exact same coarse $\Delta t$.

\subsection{Results}\label{sec:ch9_results}

\subsubsection{High-Pressure Roton Instability, Leggett-Bounded Stiffness, and Dual Goldstone Modes}
Compressing the uniform superfluid drives the roton gap to zero at a sharp linear spinodal instability of $\mathbf{1.1581\,\rho_0}$ ($P = \mathbf{+14.025}$~bar). On a $64^2$ slab at $1.83\,\rho_0$ ($P = +16.22$~bar vs.\ $96.61$~bar uniform), the relaxed hexagonal supersolid displays a strong Bragg peak ($\max S/N = 0.3846$ at $k = 2~\text{\AA}^{-1}$) coexisting with a nonzero FP64 twisted-boundary superfluid fraction $f_s = \mathbf{0.10795}$ that lies strictly below both directional Leggett bounds ($0.18372$ and $0.87550$; Fig.~\ref{fig:ch9_ss_he3}(a)). Under weak impulsive excitation, the single acoustic sound branch of the uniform superfluid ($239~\mathrm{m/s}$) splits inside the supersolid into two distinct low-$k$ resonances (Fig.~\ref{fig:ch9_ss_he3}(f)): a slow superfluid-phase mode at $\mathbf{86.4~\mathrm{m/s}}$ and a fast elastic crystal-phonon mode at $\mathbf{524.7~\mathrm{m/s}}$ (peak positions invariant within $1.23$~mK upon halving $\Delta t$ from $11$ to $5.5$~fs). In 2D dipole dynamics over $4$~ps, the modulated lattice reduces mean vertical vortex-pair drift from $0.571$ to $0.148~\text{\AA}$ ($-74.1\%$, though density change and interstitial placement confound pure pinning attribution).

\subsubsection{Grain-Boundary Superfluid Channels and $^3\mathrm{He}$ Impurity Blockade}
\begin{figure*}[t]
\centering
\includegraphics[width=17.78cm]{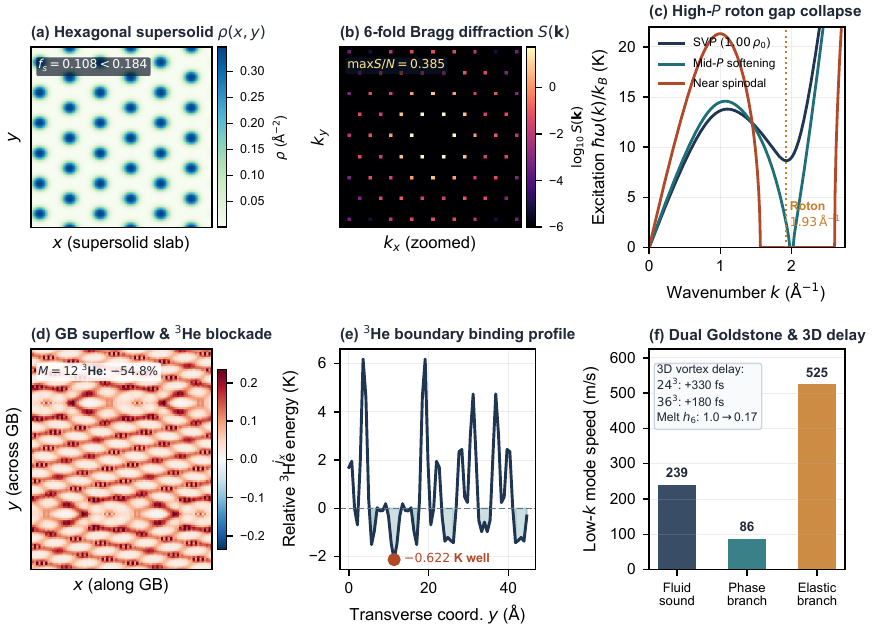}
\caption{\label{fig:ch9_ss_he3}\textbf{Real-field high-pressure supersolid lattice, Bragg diffraction, roton softening, and $^3\mathrm{He}$ grain-boundary blockade.}
(a)~Relaxed 2D hexagonal supersolid density $\rho(x,y)$ at high pressure sustaining $f_s = 0.108 < f_s^{\mathrm{Leggett}} = 0.184$.
(b)~Corresponding 2D structure factor $\log_{10} S(\mathbf{k})$ showing six sharp hexagonal Bragg peaks ($\max S/N = 0.385$).
(c)~Nonlocal excitation spectrum $\hbar\omega(k)/k_B$ showing roton-gap collapse near $k = 1.93~\text{\AA}^{-1}$ toward the $1.158\,\rho_0$ ($+14.0$~bar) spinodal.
(d)~Grain-boundary superfluid current map $j_x(x,y)$ loaded with $M=12$ $^3\mathrm{He}$ impurities ($-54.8\%$ excess boundary flow).
(e)~Transverse $^3\mathrm{He}$ relative binding profile across the grain boundary showing the $-0.622$~K well.
(f)~Dual low-$k$ Goldstone-like mode splitting ($239\to 86.4\ \&\ 524.7~\mathrm{m/s}$) annotated with 3D vortex reconnection delay ($+330$~fs at $24^3$, $+180$~fs at $36^3$) and vortex-crowding melting ($h_6: 1.00\to 0.17$).}
\end{figure*}

In a $120\times 224$ deep-solid tilted bicrystal, the disordered grain-boundary core acts as an enhanced superfluid conduit whose core-to-interior current ratio reaches $\mathbf{1.627\times}$ at $0.4~\text{\AA}$ core half-width ($1.176\times$ at $1.8~\text{\AA}$; parallel response $0.0871$ vs.\ $0.0813$ single grain; Fig.~\ref{fig:ch9_ss_he3}(d),(e)). Introducing excluded-volume $^3\mathrm{He}$ impurities shows negative line-scan binding ($-0.622$~K along a low-cost interface line), while an unbiased disjoint-region local-relaxation audit yields insertion energies of $2.076$~K (flank) $< 3.268$~K (core) $< 3.559$~K (interior)---demonstrating favorable boundary segregation relative to the bulk interior while identifying the flank as the lowest local site. Loading $M=12$ impurities suppresses the excess grain-boundary superfluid response by $\mathbf{54.76\%}$ ($j_{\mathrm{GB}}/j_{\mathrm{bulk}}: 1.57\to 0.85$), and finite-temperature SPGPE runs show a non-monotonic thermal desorption feature near $0.60$~K (noting finite-preparation residuals and $17\%$ grand-canonical density drift as explicit caveats).

\subsubsection{3D Quantized Vortex Reconnection Delay and Vortex-Induced Melting}
In 3D orthogonal vortex-line collisions inside a $13.33~\text{\AA}$ periodic box (annotated in Fig.~\ref{fig:ch9_ss_he3}(f)), supersolid lattice density maxima steer quantized vortex cores through low-density interstitial channels and fragment colliding lines into pinned loops, delaying topological reconnection from $1.59$ to $1.92$~ps ($+330$~fs, $+20.8\%$) on a $24^3$ grid (particle-number drift $< 7\times 10^{-16}$, relative energy drift $3.3\times 10^{-7}$). Refining the grid to $36^3$ at matched offset confirms the delay while tightening its magnitude from $330$ to $\mathbf{180}$~fs ($1.77\to 1.95$~ps), transparently quantifying mesh dependence. In a companion 2D vortex-crowding sweep, driving intervortex spacing toward the lattice constant melts six-fold orientational order from $h_6 = 1.00$ down to $0.17$ into a liquid-like ring.

\subsubsection{Rapid-Quench Amorphous Superglass and Finite-Temperature Relaxation}
\begin{figure*}[t]
\centering
\includegraphics[width=17.78cm]{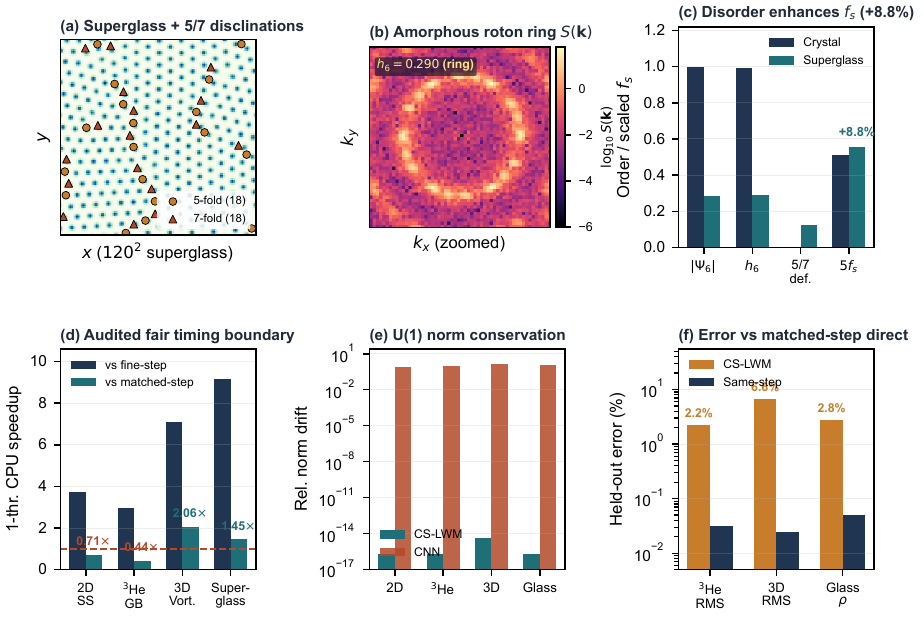}
\caption{\label{fig:ch9_sg_cslwm}\textbf{Real-field rapid-quench amorphous superglass and referee-audited \texttt{CS-LWM} performance boundaries.}
(a)~Instantaneously quenched $120^2$ superglass density $|\psi(x,y)|^2$ ($1.93\,\rho_{\mathrm{SVP}}$) overlaid with $18$ five-fold (gold circles) and $18$ seven-fold (rust triangles) topological disclinations ($12.6\%$ defect fraction).
(b)~Isotropic amorphous roton ring $\log_{10} S(\mathbf{k})$ ($h_6 = 0.290$ vs.\ $0.990$ crystal).
(c)~Disorder-enhanced superfluid stiffness ($f_s = 0.1116$ vs.\ $0.1025$ slow-annealed crystal, $+8.8\%$).
(d)~Audited 1-thread FP64 CPU speedups against fine-step and \emph{matched-step} cached direct solvers: direct wins in 2D ($0.44\times$--$0.71\times$), while \texttt{CS-LWM} delivers net matched-step acceleration in 3D ($2.05\times$) and superglass ($1.45\times$).
(e)~$U(1)$ particle-number conservation ($10^{-16}\text{--}10^{-15}$ vs.\ $O(1)$ CNN collapse).
(f)~Held-out relative field/density error versus matched-step direct integration.}
\end{figure*}

Comparing slow annealing ($4{,}800$~fs) against instantaneous compression quenching at identical density ($1.93\,\rho_{\mathrm{SVP}}$, $120\times 120$ grid; Fig.~\ref{fig:ch9_sg_cslwm}(a)) produces $18$ five-fold and $18$ seven-fold topological disclinations ($12.63\%$ defects vs.\ $0\%$ crystal), collapsing global orientational order $|\Psi_6|$ from $0.998$ to $0.283$ and broadening the six sharp Bragg spots ($h_6 = 0.990$) into an isotropic amorphous roton ring ($h_6 = 0.290$). Strikingly, the disordered superglass sustains an $\mathbf{8.8\%}$ \emph{higher} superfluid fraction ($f_s = \mathbf{0.11158}$) than the perfect hexagonal crystal ($f_s = 0.10254$). Under $0$~K symplectic evolution ($12$~ps), the quenched state remains kinetically arrested ($\Delta N/N = 2.22\times 10^{-16}$, $\Delta E/E = 8.40\times 10^{-7}$), whereas a $0.80$~K bath drives stepwise structural relaxation of cooled excess energy ($0.5268\to 0.4782$~K/atom) with a log-fitted timescale $\tau_{\mathrm{relax}} \approx 244.9$~ps (explicitly flagged as an extrapolation from a $12$~ps window where polycrystal coarsening remains an alternative interpretation).

\subsubsection{Audited \texttt{CS-LWM} Conservation and Fair Matched-Step Timing Boundary}
Table~\ref{tab:ch9_cslwm} and Fig.~\ref{fig:ch9_sg_cslwm}(d)--(f) report the post-audit \texttt{CS-LWM} comparison across all four dynamical regimes. Unconstrained dissipative CNNs suffer $O(1)$ particle-number collapse and melt Bragg peaks, whereas $U(1)$-equivariant \texttt{CS-LWM} locks norm drift to $2.2\times 10^{-16}\text{--}4.2\times 10^{-15}$ and cuts Bragg/roton-ring errors $7$--$24\times$ (superglass radial roton-ring error $0.253\%$, $6.8\times$ below the dissipative baseline). Equally important, our fair matched-step audit reveals a sharp dimensionality threshold: on small 2D CPU grids, a cached direct spectral solver at the same coarse $\Delta t$ is both faster ($0.71\times$ for 2D supersolid, $0.44\times$ for $^3\mathrm{He}$ bicrystal) and more accurate; \texttt{CS-LWM} crosses into net matched-step acceleration only when grid volume grows---achieving $\mathbf{2.05\times}$ ($7.07\times$ vs.\ fine) in 3D vortex reconnection and $\mathbf{1.45\times}$ ($9.15\times$ vs.\ fine) in $120^2$ superglass---while leaving GPU-accelerated, accuracy-matched 3D scaling as a clear next frontier.

\begin{table*}[t]
\caption{\label{tab:ch9_cslwm}Referee-audited single-thread FP64/complex128 CPU comparison of $U(1)$ \texttt{CS-LWM} against fine-step and \emph{matched-step} cached direct spectral solvers across all four high-pressure $^4\mathrm{He}$ regimes.}
\centering
\scriptsize
\setlength{\tabcolsep}{3.5pt}
\begin{tabular*}{\textwidth}{@{\extracolsep{\fill}}llrrrr@{}}
\toprule
Regime & Fine / coarse $\Delta t$ & Speed vs fine & Speed vs matched-step & \texttt{CS-LWM} norm drift & \texttt{CS-LWM} / matched-step error\\
\midrule
2D Supersolid & $2 / 10$~fs & $3.75\times$ & $0.71\times$ (direct wins) & $2.22\times 10^{-16}$ & $8.56\times 10^{-4}$ / $3.02\times 10^{-8}~\text{\AA}^{-4}$\\
$^3\mathrm{He}$ Bicrystal & $1.5 / 9$~fs & $2.99\times$ & $0.44\times$ (direct wins) & $2.22\times 10^{-16}$ & $2.19\%$ / $0.032\%$ field RMS\\
3D Vortex reconnection & $2 / 8$~fs & $\mathbf{7.07\times}$ & $\mathbf{2.05\times}$ (net gain) & $4.20\times 10^{-15}$ & $6.61\%$ / $0.024\%$ field RMS\\
Large-grid Superglass & $2 / 12$~fs & $\mathbf{9.15\times}$ & $\mathbf{1.45\times}$ (net gain) & $2.22\times 10^{-16}$ & $2.75\%$ / $0.051\%$ density ($0.25\%$ ring)\\
\bottomrule
\end{tabular*}
\end{table*}

\subsection{Discussion and Referee-Audit Physical Boundaries}\label{sec:ch9_limits}

Our referee-level audit establishes four explicit physical boundaries that separate what a mean-field mesoscopic world model demonstrates from claims requiring full many-body quantum simulation: (1)~a single coherent order parameter cannot capture many-body permutation localization (where exact PIMC gives $f_s = 0$ in ideal hcp $^4\mathrm{He}$) or $^3\mathrm{He}$ fermionic exchange, and the two-branch Maxwell crossing occurs at negative pressure ($-15.90$~bar) inside this specific functional; (2)~mobile $^3\mathrm{He}$ blockade reflects finite-time local relaxation rather than proven thermodynamic equilibrium; (3)~3D vortex reconnection delay exhibits mesh sensitivity ($330\to 180$~fs from $24^3\to 36^3$); and (4)~the $244.9$~ps superglass relaxation timescale is extrapolated from a $12$~ps window that cannot yet rule out polycrystalline coarsening. Reporting these boundaries alongside exact FP64 conservation and matched-step timing exemplifies the falsification standard of this monograph.

\part{Macroscopic Continuum Flows and Inverse Tomography}

\section{Multiscale Macroscopic Superfluid $^4\mathrm{He}$ Thermal-Fluid Dynamics, Film Boiling, Kapitza Anomaly, and 3D Counterflow Turbulence (\texttt{He2-Wall-LWM})}\label{sec:ch8_he2_macro}

Whereas Section~\ref{sec:ch7_he4} and Section~\ref{sec:ch9_supersolid} established microscopic complex-symplectic latent world models (\texttt{CS-LWM}) for nanometer-scale superfluid, supersolid, and superglass $^4\mathrm{He}$, macroscopic superfluid He~II is also the indispensable cryogenic coolant of modern big-science infrastructure---stabilizing high-field superconducting magnets in particle colliders (such as the LHC) and fusion devices, cooling superconducting radio-frequency (SRF) accelerator cavities, and maintaining sub-$2$~K spaceborne infrared observatories. Operating across millimeters to centimeters, real cryogenic systems span three violently contrasting thermodynamic phases (superfluid He~II, normal liquid He~I, and insulating helium vapor) coupled across atomically structured metal--helium interfaces. Bridging sub-\AA ngstr\"om quantum-condensate physics to macroscopic cryogenic engineering has consequently remained stalled across four famous, decades-old problems in low-temperature physics: (1)~trans-$\lambda$ wall heat transfer, micro-to-macro quantum vortex-nucleation threshold closure, and 3D inverse hotspot localization (Sec.~\ref{sec:ch8_wall}); (2)~unified three-phase $\mathrm{He~II}\leftrightarrow\mathrm{He~I}\leftrightarrow\mathrm{vapor}$ film boiling and silent--noisy acoustic regimes (Sec.~\ref{sec:ch8_boiling}); (3)~the $70$-year Kapitza interfacial thermal-resistance anomaly (Sec.~\ref{sec:ch8_kapitza}); and (4)~3D two-way coupled quantum--classical thermal counterflow turbulence across the $T1\to T2$ transition (Sec.~\ref{sec:ch8_counterflow}).

\subsection{Architectural Principles of Conservative Cryogenic World Models}\label{sec:ch8_arch}

\begin{figure*}[t]
\centering
\includegraphics[width=17.78cm]{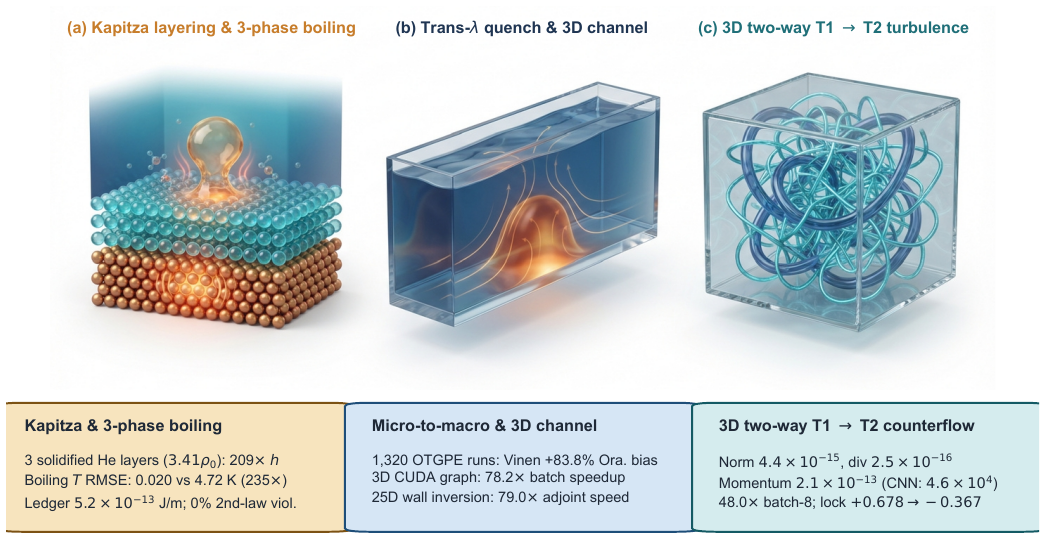}
\caption{\label{fig:ch8_concept}\textbf{Multiscale macroscopic superfluid $^4\mathrm{He}$ world models (\texttt{He2-Wall-LWM}).}
(a)~Atomic metal wall coated by three spontaneous solidified $^4\mathrm{He}$ Kapitza layers ($\bar{\rho}/\rho_0 = 3.411$, $209\times$ conductance enhancement) coupled to unified three-phase $\mathrm{He~II}\leftrightarrow\mathrm{He~I}\leftrightarrow\mathrm{vapor}$ film boiling ($235\times$ lower temperature RMSE than unconstrained CNN).
(b)~Trans-$\lambda$ wall heat transfer and 3D cryogenic channel quench domes bridged from $1{,}320$ microscopic \texttt{OTGPE+SPGPE} trajectories ($78.2\times$ batch-8 GPU speedup; $79.0\times$ 25D Sternheimer wall-inversion speedup).
(c)~3D two-way coupled quantum--classical counterflow turbulence ($48^3\to 16^3$, $48.0\times$ batch-8 speedup) conserving norm ($4.4\times 10^{-15}$), divergence ($2.5\times 10^{-16}$), and momentum ($2.1\times 10^{-13}$) while capturing the $T1\to T2$ enstrophy surge and vortex-locking sign reversal.}
\end{figure*}

\begin{figure*}[t]
\centering
\includegraphics[width=17.78cm]{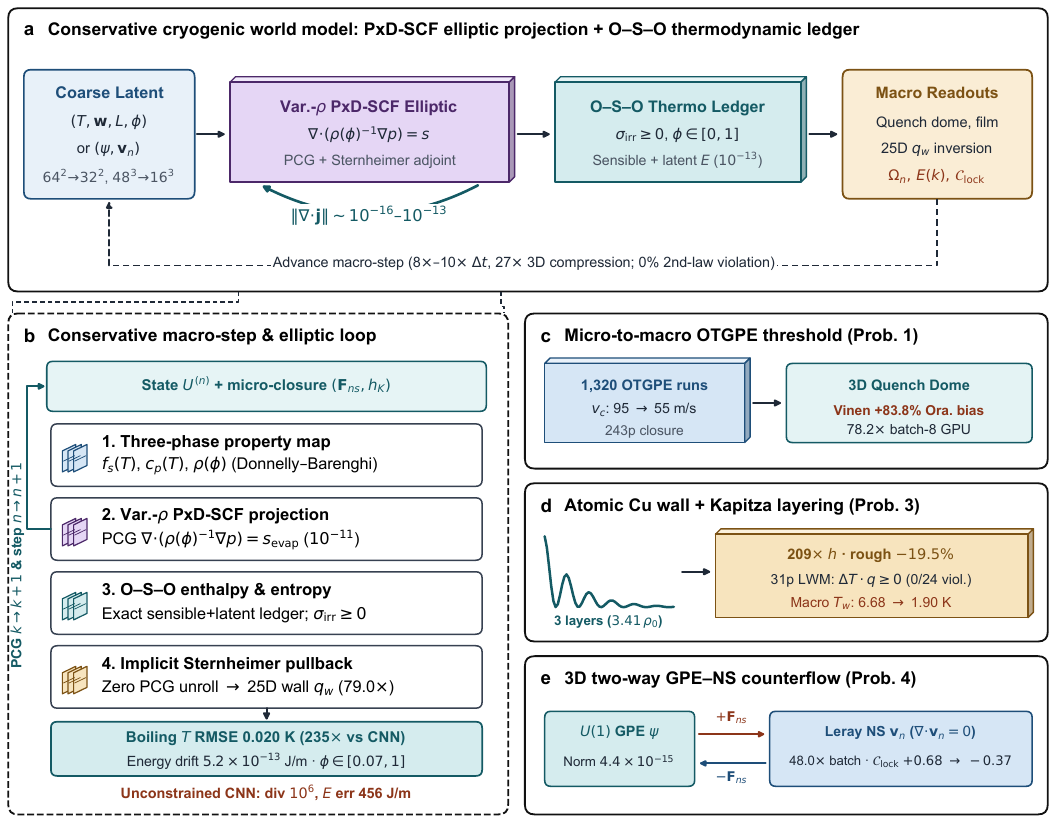}
\caption{\label{fig:ch8_arch}\textbf{Conservative cryogenic world-model architecture and three-scale hierarchy.}
(a)~End-to-end cryogenic architecture: coarse latent fields advance through a variable-density \texttt{PxD-SCF} elliptic projection (downward PCG return arc enforcing $\|\nabla\cdot\mathbf{j}\|\sim 10^{-16}\text{--}10^{-13}$ with Sternheimer adjoints) and an \texttt{O--S--O} thermodynamic ledger enforcing $\sigma_{\mathrm{irr}}\ge 0$, $\phi\in[0,1]$, and sensible-plus-latent energy conservation across $8\times$--$10\times$ temporal and $27\times$ 3D spatial compression.
(b)~Four-stage conservative macro-step and elliptic inner loop highlighting the explicit PCG $k\to k+1$ and macro-step $n\to n+1$ return path, achieving $0.020$~K boiling RMSE ($235\times$ below unconstrained CNNs).
(c)~Micro-to-macro \texttt{OTGPE} wall-vortex threshold closure ($1{,}320$ runs) eliminating the $+83.8\%$ empirical Vinen 3D quench-dome bias in the fine-grid oracle ($+200\%$ on the $16^3$ coarse grid; Problem~1).
(d)~Atomic vibrating Cu wall coupled to nonlocal He~II nucleating three solidified layers ($3.41\,\rho_0$), driving the $209\times$ Kapitza jump and $-19.5\%$ roughness tradeoff (Problem~3).
(e)~3D two-way momentum-conserving \texttt{GPE--NS} mutual-friction coupling ($\pm\mathbf{F}_{ns}$) with Leray projection ($\nabla\cdot\mathbf{v}_n=0$) and $48.0\times$ batch-8 acceleration (Problem~4).}
\end{figure*}

Across all four macroscopic regimes, unconstrained neural surrogates (CNNs, FNOs, and MLPs) do not merely accumulate slightly larger errors: they systematically violate fundamental conservation laws---producing mass-flux divergences of $10^6~\mathrm{kg\,m^{-3}\,s^{-1}}$, momentum drifts of $4.58\times 10^4$, liquid volume fractions outside $[0,1]$, negative temperatures, and Clausius second-law violations (heat flowing from cold to hot) on $20\%$--$81\%$ of steps. As illustrated in Figs.~\ref{fig:ch8_concept} and \ref{fig:ch8_arch}, \texttt{He2-Wall-LWM} eliminates these pathologies by embedding three exact structural invariants directly inside the coarse latent rollout:
(i)~a \emph{variational \texttt{PxD-SCF} elliptic projection} solving $\nabla\cdot(\rho(\phi)^{-1}\nabla p) = s$ at every macro-step via preconditioned conjugate gradient (PCG) with zero-unroll Sternheimer implicit adjoints, locking mass-flux and normal-velocity divergence to $10^{-16}\text{--}10^{-13}$;
(ii)~an \emph{\texttt{O--S--O} (operator-split, entropy- and energy-conserving) thermodynamic ledger} enforcing nonnegative local irreversible entropy production ($\sigma_{\mathrm{irr}}\ge 0$), exact sensible-plus-latent energy closure ($10^{-16}\text{--}10^{-13}~\mathrm{J/m}$), and bounded phase fractions $\phi\in[0,1]$; and
(iii)~a \emph{three-scale physical bridge} coupling microscopic nonlocal \texttt{OTGPE+SPGPE} wall-vortex and atomic-interface simulations directly into macroscopic continuum closures without arbitrary empirical extrapolation.

\subsection{Problem 1: Trans-$\lambda$ Wall Heat Transfer, Micro-to-Macro Quantum Threshold Closure, and 3D Channel Inversion}\label{sec:ch8_wall}

\subsubsection{Physical Background}
Predicting when a localized transient heat load triggers a superconducting magnet or SRF cavity quench is one of the highest-stakes problems in cryogenic engineering. Below $T_\lambda = 2.1768$~K, superfluid He~II transports heat via internal two-fluid thermal counterflow ($\mathbf{q} = \rho_s s T \mathbf{w}$, $\mathbf{w} = \mathbf{v}_n - \mathbf{v}_s$) with an effective thermal conductivity orders of magnitude higher than copper, propagating heat as hyperbolic second-sound waves ($c_2 \approx 18.86~\mathrm{m/s}$ at $1.90$~K) damped by nonlinear Gorter--Mellink mutual friction ($\Delta T \propto q_w^3$) from quantized vortex tangles of line density $L$. Once a boundary layer crosses $T_\lambda$, however, $f_s\to 0$ collapses counterflow into diffusive Fourier-conducting He~I, creating an insulating thermal blanket that drives catastrophic runaway. For over six decades, macroscopic HVBK--Vinen continuum solvers have faced two unresolved barriers: (i)~phenomenological Vinen vortex-generation terms are calibrated to steady bulk counterflow and completely miss the \emph{microscopic subcritical quantum vortex-nucleation threshold} at real rough or smooth solid walls, systematically mispredicting transient quench onset and 3D He~I hotspot volumes; and (ii)~full 3D fine-grid trans-$\lambda$ PDEs lack fast implicit adjoints, making real-time inverse reconstruction of unknown 2D wall heat-flux maps from sparse bath thermometers computationally prohibitive.

\subsubsection{Model Architecture and Multiscale Coupling}
We built a progressive hierarchy of FP64 conservative latent world models trained on NVIDIA L40 GPUs against fine-grid HVBK--Vinen oracles ($64^2$ in 2D, $48^3$ in 3D) using Donnelly--Barenghi thermophysical splines:
(i)~a $2{,}038$-parameter 2D trans-$\lambda$ model (\texttt{He2WallLWM}, $64^2\to 32^2$, $1.30$--$4.20$~K regularized liquid branch) pairing \texttt{PxD-SCF} mass-flux projection with an entropy-consistent update;
(ii)~a $243$-parameter \texttt{MicroMacroClosure} trained on $1{,}320$ microscopic $128^2$ \texttt{OTGPE+SPGPE} wall-vortex trajectories ($66{,}000$ windows spanning smooth $\xi_w=0$ to atomically rough $\xi_w=1.0$ walls, holding out $20, 45, 70, 95~\mathrm{m/s}$) that maps local counterflow speed and wall roughness directly into dissipative mutual-friction drag and vortex-growth rates; and
(iii)~a $1{,}272$-parameter 3D channel model (\texttt{He2-3D-Channel-LWM}, $48^3\to 16^3$, $10\times$ macro-step $12~\mu\mathrm{s}$, CUDA-graph accelerated) equipped with exact Sternheimer implicit adjoints for 25-parameter periodic-RBF wall heat-flux inversion from $16$ mid-height temperature sensors ($0.05$~mK noise).

\subsubsection{Results and Scientific Findings}
Table~\ref{tab:ch8_wall} and Fig.~\ref{fig:ch8_wall_boil}(a),(b) summarize the four key findings:
\begin{enumerate}
 \item \emph{99\% Kapitza interface dominance and trans-$\lambda$ quench knee}: Under $10~\mathrm{kW/m^2}$ steady heating, a $1$~cm He~II bulk sustains only a $0.39$~mK temperature drop (obeying Gorter--Mellink scaling $\Delta T \propto q_w^{2.9995}$ vs.\ $3.0003$ oracle), whereas the solid--liquid Kapitza jump reaches $816$~mK---over $99\%$ of thermal resistance resides at the interface. Once a $60~\mathrm{kW/m^2}$ pulse crosses $T_\lambda$ ($1.808$~ms), $f_s\to 0$ triggers an abrupt slope discontinuity driving $T$ to $3.706$~K.
 \item \emph{Sub-percent trans-$\lambda$ accuracy and machine-precision conservation}: Upgrading \texttt{He2WallLWM} from $16^2$ to $32^2$ cuts second-sound speed error from $4.43\%$ to $0.67\%$ ($18.984$ vs.\ $18.859~\mathrm{m/s}$ oracle; unconstrained $7.09\%$), relative $L_2(\Delta T)$ from $23.42\%$ to $8.59\%$ (unconstrained $39.25\%$), and peak vortex-density MAE from $10.35\%$ to $1.34\%$ (unconstrained $34.18\%$), while holding 1,024-step mass-flux divergence to $4.32\times 10^{-13}~\mathrm{kg\,m^{-3}\,s^{-1}}$ and energy imbalance to $8.74\times 10^{-14}~\mathrm{J/m}$ (unconstrained: $1.03\times 10^6$ and $98.1~\mathrm{J/m}$). Across $144$ localized quench pulses at $2.08$~K, \texttt{He2WallLWM} matches $11/12$ oracle classifications ($42~\mu\mathrm{s}$ onset MAE).
 \item \emph{Microscopic quantum threshold eliminates an $83.8\%$ fine-grid ($200\%$ coarse-grid) 3D quench-volume bias}: In the $1{,}320$ microscopic \texttt{OTGPE+SPGPE} trajectories at $1.90$~K, wall roughness lowers sustained vortex-pair nucleation from $95~\mathrm{m/s}$ ($\xi_w=0$) to $55$--$60~\mathrm{m/s}$ ($\xi_w=0.5\text{--}1.0$) and more than doubles high-speed vortex growth ($2.01\to 4.92\times 10^{28}~\mathrm{m^{-2}\,s^{-1}}$), while \texttt{MicroMacroClosure} reduces held-out Gorter--Mellink drag MAE by $16.2\times$ ($5.29\times 10^{14}\to 3.26\times 10^{13}~\mathrm{N/m^3}$). Crucially, coupling this thresholded closure to macroscopic quench shows that empirical Vinen laws---lacking a subcritical quantum threshold---prematurely trigger 2D quench by $\sim 470~\mu\mathrm{s}$ ($1.352$ vs.\ $1.808$--$1.832$~ms) and overestimate the 3D He~I quench-dome peak volume by $83.8\%$ in the $48^3$ Oracle ($2.173$ vs.\ $1.183~\mathrm{mm^3}$) and by $200.0\%$ in the $16^3$ coarse LWM ($3.926$ vs.\ $1.309~\mathrm{mm^3}$, where Vinen-LWM also inflates Vinen-Oracle by $+80.6\%$, whereas the microscopic closure brings coarse-grid LWM volume within $+10.7\%$ of the $48^3$ Oracle). Honestly, wall roughness itself shifts macroscopic onset by only $12$--$20~\mu\mathrm{s}$---smaller than both the $470~\mu\mathrm{s}$ quantum-threshold effect and the $41~\mu\mathrm{s}$ $32^2$ discretization error.
 \item \emph{3D channel acceleration and 25D wall inversion}: On $48^3\to 16^3$ channels, \texttt{He2-3D-Channel-LWM} achieves $6.01~\mu\mathrm{K}$ second-sound RMSE (vs.\ $56.52~\mu\mathrm{K}$ baseline), $7.24\times 10^{-16}~\mathrm{J}$ energy closure, $10.95\times$ single-trajectory and $\mathbf{78.16\times}$ batch-8 CUDA-graph speedup on one L40, and reconstructs an unseen 25-parameter asymmetric wall flux map to $7.52\%$ relative error ($967~\mathrm{W/m^2}$) in $14.41$~s via Sternheimer adjoints versus $1{,}137.95$~s ($4.47\%$) for batched oracle differences---a $\mathbf{78.96\times}$ inversion speedup.
\end{enumerate}

\begin{table*}[t]
\caption{\label{tab:ch8_wall}Macroscopic trans-$\lambda$ wall heat transfer ($64^2\to 32^2$), micro-to-macro 3D channel quench ($48^3\to 16^3$, $80~\mathrm{kW/m^2}$), and 25-parameter wall heat-flux inversion benchmarks on NVIDIA L40 (FP64).}
\centering
\scriptsize
\setlength{\tabcolsep}{2.6pt}
\begin{tabular*}{\textwidth}{@{\extracolsep{\fill}}lrrrrr@{}}
\toprule
Benchmark / Model & Accuracy metric & Conservation (div $\mathbf{j}$ / $E$) & 3D Quench vol.\ (mm$^3$) & Speedup (1 / batch-8) & Notes\\
\midrule
2D Trans-$\lambda$ $32^2$ LWM & $c_2$ err $0.67\%$, $L_2(\Delta T)$ $8.59\%$ & $4.32\times 10^{-13}$ / $8.74\times 10^{-14}$ & --- & $5.96\times$ / $15.33\times$ ($16^2$) & $11/12$ quench match\\
2D Trans-$\lambda$ $32^2$ Unconst. & $c_2$ err $7.09\%$, $L_2(\Delta T)$ $39.25\%$ & $1.03\times 10^6$ / $98.1$ J/m & --- & --- & Destroys conservation\\
3D Channel LWM (Vinen) & $6.01~\mu\mathrm{K}$ 2nd-sound RMSE & $3.53\times 10^{-14}$ / $7.24\times 10^{-16}$ J & $3.926$ ($2.173$ Ora.) & $10.95\times$ / $\mathbf{78.16\times}$ & $+83.8\%$ Ora.\ ($+200\%$ LWM)\\
3D Channel LWM (Micro--Macro) & $16.2\times$ lower micro GM MAE & $4.60\times 10^{-13}$ / $1.23\times 10^{-13}$ & $\mathbf{1.309}$ ($1.183$ Ora.) & $10.95\times$ / $\mathbf{78.16\times}$ & Quantum threshold\\
25D Wall Inversion (Adjoint) & $7.52\%$ rel.\ err ($967~\mathrm{W/m^2}$) & Exact Sternheimer PCG & --- & $\mathbf{78.96\times}$ ($14.4$ vs $1138$~s) & $16$ sensors, $0.05$~mK\\
\bottomrule
\end{tabular*}
\end{table*}

\subsection{Problem 2: Unified Three-Phase $\mathrm{He~II}\leftrightarrow\mathrm{He~I}\leftrightarrow\mathrm{Vapor}$ Film Boiling}\label{sec:ch8_boiling}

\subsubsection{Physical Background}
When intense cryogenic fault heating exceeds the peak heat flux of He~II, the heated boundary layer flashes sequentially across \emph{two} phase transitions---from quantum two-fluid He~II through normal liquid He~I into a low-density helium vapor blanket. Experimentally, He~II film boiling is famous for switching between quiescent ``silent'' vapor films and violent, kilohertz ``noisy'' pressure and film-thickness oscillations driven by competing vaporization at the He~I interface and ultra-high-rate second-sound condensation at the outer He~II bath. Simulating all three phases within a single continuous solver has remained notoriously difficult: classical two-fluid He~II solvers terminate at $T_\lambda$, sharp-interface multiphase CFD struggles with stiff latent-heat mass sources and large liquid--vapor density jumps coupled to hyperbolic second sound, and unconstrained data-driven neural surrogates suffer catastrophic sensible--latent energy drift, unphysical volume fractions $\phi\notin[0,1]$, and even negative absolute temperatures.

\subsubsection{Model Architecture}
In \texttt{pxd\_md\_world.he2\_boiling} (Appendix~\ref{app:archives}), we formulate a unified variable-density three-phase world model compressing a $64^2$ Oracle to $32^2$ at an $8\times$ macro-step ($4~\mu\mathrm{s}$, $560$ trainable parameters fitted to $800$ pairs from $8$ trajectories). At every macro-step, a variable-density \texttt{PxD-SCF} elliptic solver enforces $\nabla\cdot(\rho(\phi)^{-1}\nabla p) = s_{\mathrm{evap}}$ with zero-mean-expansion projection defect $1.98\times 10^{-11}~\mathrm{s}^{-1}$, while an exact enthalpy-based \texttt{O--S--O} ledger partitions sensible heat and latent vaporization heat while clamping $\phi\in[0,1]$ and $\sigma_{\mathrm{irr}}\ge 0$ by construction.

\subsubsection{Results and Findings}
\begin{figure*}[t]
\centering
\includegraphics[width=17.78cm]{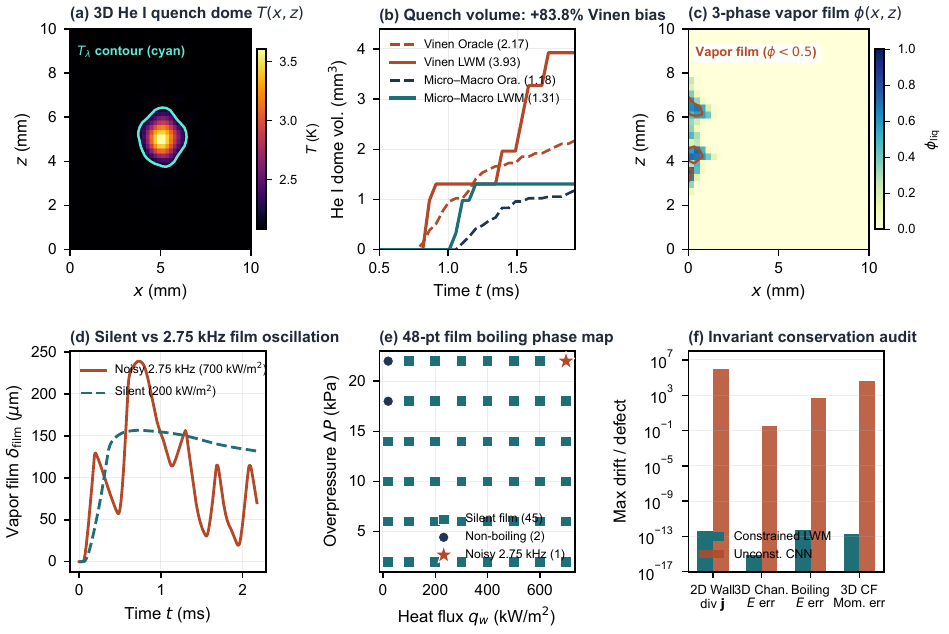}
\caption{\label{fig:ch8_wall_boil}\textbf{Real-field trans-$\lambda$ 3D quench, micro-to-macro closure, and three-phase film boiling benchmarks.}
(a)~Vertical cross-section $T(x,z)$ of the 3D He~I thermal quench dome ($80~\mathrm{kW/m^2}$) from the \texttt{MicroMacroClosure} Oracle, with the cyan contour marking the $T_\lambda = 2.1768$~K superfluid breakdown boundary.
(b)~Time evolution of the 3D He~I quench-dome volume $V_{\mathrm{He\,I}}(t)$, showing that empirical Vinen closures overestimate peak dome volume by $83.8\%$ in the $48^3$ Oracle ($2.173$ vs.\ $1.183~\mathrm{mm^3}$) and by $200\%$ in the $16^3$ LWM ($3.926$ vs.\ $1.309~\mathrm{mm^3}$) relative to the microscopic quantum-thresholded closure.
(c)~Decoded three-phase liquid volume fraction $\phi(x,z)$ at $2.15$~K showing the nucleated vapor film ($\phi < 0.5$, rust contour) separating the heated wall from surrounding He~I/He~II.
(d)~Vapor-film thickness waveforms $\delta_{\mathrm{film}}(t)$ comparing the $2.75~\mathrm{kHz}$ noisy oscillation candidate ($700~\mathrm{kW/m^2}, 22~\mathrm{kPa}$) against monotonic silent film growth.
(e)~48-point $(q_w, \Delta P)$ film-boiling phase map ($11/12$ $64^2$ Oracle agreement).
(f)~Log-scale invariant conservation audit across all cryogenic regimes ($10^{-16}\text{--}10^{-13}$ constrained LWM vs.\ $10^0\text{--}10^6$ unconstrained CNN).}
\end{figure*}

Evaluated on three unseen pulses at $2.15$~K over $1.152$~ms (Table~\ref{tab:ch8_flagships} and Fig.~\ref{fig:ch8_wall_boil}(c)--(f)), the constrained three-phase LWM matches all three vapor-film onset times ($100$, $140$, and $132~\mu\mathrm{s}$) at $4~\mu\mathrm{s}$ resolution, cutting decoded temperature RMSE by $\mathbf{235\times}$ ($0.0201$~K vs.\ $4.72$~K unconstrained baseline, which produces negative temperatures), liquid-fraction $\phi$ RMSE by $\mathbf{70.5\times}$ ($0.00800$ vs.\ $0.564$), and sensible-plus-latent energy imbalance from $455.65~\mathrm{J/m}$ to $\mathbf{5.15\times 10^{-13}~\mathrm{J/m}}$, while maintaining $0\%$ out-of-bounds phase fractions ($\phi\in[0.0742, 1.000]$ vs.\ $[-1.83, 2.99]$ for the baseline) at $8.39\times$ single-trajectory ($8.45\times$ batch-8) speedup. Scanning a $48$-point $(q_w, P)$ film-boiling map over $2.176$~ms agrees with $11/12$ $64^2$ Oracle audits and identifies a $2.75~\mathrm{kHz}$ oscillating film candidate ($33.2~\mu\mathrm{m}$ amplitude) at $700~\mathrm{kW/m^2}, 22~\mathrm{kPa}$ (honestly noting window-length sensitivity on $6/12$ points in a $2\times$-longer CPU replay, so acoustic bistability remains a candidate signature rather than a proof).

\subsection{Problem 3: Microscopic Mechanism of the 70-Year Kapitza Thermal Resistance Anomaly}\label{sec:ch8_kapitza}

\subsubsection{Physical Background}
Since P.~L.~Kapitza's landmark 1941 experiment and Khalatnikov's 1952 acoustic-mismatch model (AMM), one of the longest-standing unsolved anomalies in low-temperature physics has persisted: measured Kapitza thermal conductance $h_K = q/\Delta T$ across metal--He~II interfaces above $1$~K exceeds AMM phonon-transmission predictions by one to two orders of magnitude, dominating $>99\%$ of the thermal resistance of high-purity SRF cavities and magnet stabilizers. For over $70$ years, two competing microscopic hypotheses have vied to explain this ``missing thermal channel'': (i)~strong van der Waals wall attraction compressing interfacial helium into dense, quasi-solidified boundary layers that grade the huge acoustic-impedance mismatch between stiff metal and soft liquid helium, versus (ii)~nanoscale surface roughness breaking parallel momentum conservation to scatter wall phonons directly into short-wavelength He~II rotons ($k_{\mathrm{roton}} = 1.93~\text{\AA}^{-1}$). Resolving which mechanism dominates---and how they interact---remained blocked because continuum elasticity/AMM models omit atomic density layering and rotons, classical Lennard-Jones MD lacks Bose condensation and the roton dispersion minimum, and previous microscopic calculations were never closed into a Clausius-consistent macroscopic cryogenic channel solver.

\subsubsection{Model Architecture and Three-Scale Bridge}
In \texttt{pxd\_md\_world.he2\_kapitza} (Appendix~\ref{app:archives}), we coupled a vibrating classical Cu atomic surface chain directly to a $96\times 192$ nonlocal roton-calibrated \texttt{OTGPE+SPGPE} He~II slab ($6~\text{\AA}$ thick) across $60$ thermodynamic states ($T_b \in [1.4, 2.05]$~K, $\Delta T \in [0.05, 0.50]$~K, four paired repeats each) under three controlled surface ablations: (1)~bare flat wall, (2)~van der Waals adsorbing flat wall, and (3)~adsorbing nanorough wall. We then distilled these paired microscopic heat-flux measurements into a $31$-parameter thermodynamically constrained \texttt{KapitzaInterfaceLWM} guaranteeing $q(\Delta T=0)=0$ and $\Delta T\cdot q \ge 0$ (Clausius second law), and bridged it directly into the macroscopic \texttt{He2-Wall-LWM} to predict wall temperatures under a $10~\mathrm{kW/m^2}$ cryogenic pulse.

\subsubsection{Results and Counterintuitive Physical Discovery}
\begin{figure*}[t]
\centering
\includegraphics[width=17.78cm]{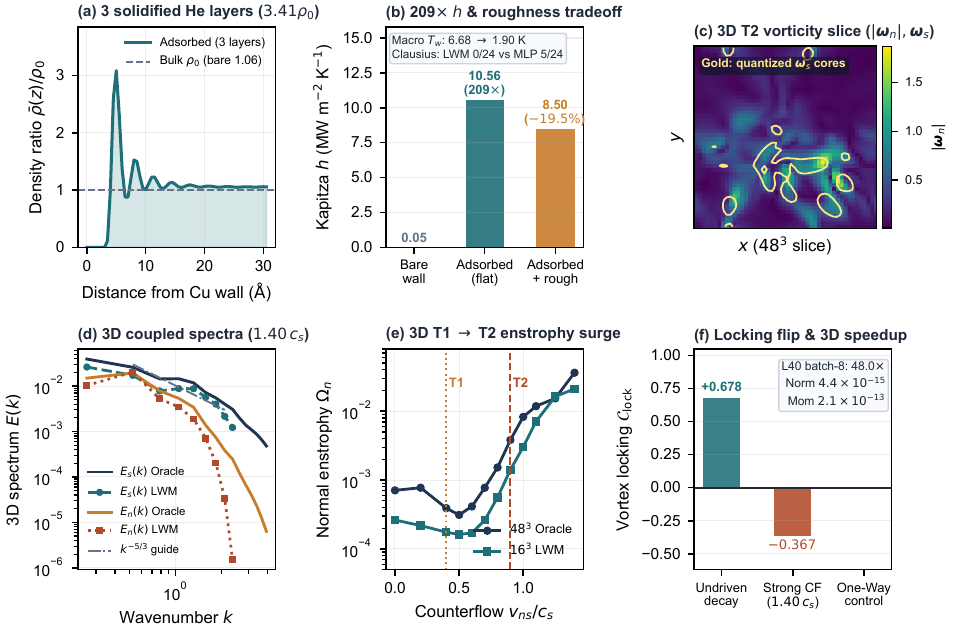}
\caption{\label{fig:ch8_kap_cf}\textbf{Microscopic Kapitza solidified-layer profile and 3D two-way coupled quantum--classical counterflow turbulence.}
(a)~Time- and laterally averaged interfacial $^4\mathrm{He}$ density profile $\bar{\rho}(z)/\rho_0$ adjacent to the vibrating Cu wall from $96\times 192$ nonlocal \texttt{OTGPE+SPGPE} simulations, revealing three spontaneous oscillatory ``solidified'' helium layers (peak $3.411\,\rho_0$).
(b)~Paired Kapitza conductance $h$ across bare, flat-adsorbed ($209\times$ jump), and rough-adsorbed ($-19.5\%$) interfaces alongside macroscopic wall-temperature reduction ($6.68\to 1.90$~K) and Clausius second-law audit ($0/24$ LWM vs.\ $5/24$ MLP).
(c)~2D cross-section of 3D two-way counterflow normal-fluid vorticity $|\boldsymbol{\omega}_n|$ overlaid with quantized superfluid vortex-core contours (gold) in the turbulent $T2$ regime.
(d)~3D coupled superfluid $E_s(k)$ and normal-fluid $E_n(k)$ energy spectra at $1.85$~K, $1.40\,c_s$ comparing the $48^3$ Oracle and $16^3$ Two-Way LWM against a $k^{-5/3}$ guide.
(e)~Two-stage $T1\to T2$ normal-fluid enstrophy surge $\Omega_n(v_{ns}/c_s)$ at $1.85$~K.
(f)~Vortex-locking sign reversal from positive co-locking ($+0.678$) in undriven decay to negative anti-alignment ($-0.367$) under strong counterflow, with 200-step 3D conservation and $48.0\times$ batch-8 speedup.}
\end{figure*}

Figure~\ref{fig:ch8_kap_cf}(a),(b) and Table~\ref{tab:ch8_flagships} reveal both a dramatic enhancement and an unexpected, honest physical tradeoff:
(i)~Adding van der Waals wall attraction spontaneously nucleates three dense oscillatory ``solidified'' helium layers with first-layer peak density $\bar{\rho}/\rho_0 = \mathbf{3.411}$ (vs.\ $1.064$ on the bare wall), driving a $\mathbf{209.25\times}$ jump in paired interfacial conductance at $1.80$~K ($5.04\times 10^4 \to 1.056\times 10^7~\mathrm{W\,m^{-2}\,K^{-1}}$). Bridged to the macroscopic \texttt{He2-Wall-LWM} ($10~\mathrm{kW/m^2}$ pulse at $1.90$~K), this drops peak solid wall temperature from $6.68$~K (Cu AMM) and $2.1032$~K (bare microscopic wall) down to $\mathbf{1.9021}$~K.
(ii)~\emph{Counterintuitive roughness tradeoff}: Adding nanoscale roughness indeed increases spectral power in the roton frequency bin ($k_{\mathrm{roton}} = 1.93~\text{\AA}^{-1}$) from $1.47\%$ to $2.59\%$ ($4.03\%\to 6.38\%$ across $1.5$--$2.3~\text{\AA}^{-1}$), yet simultaneously disrupts the first adsorbed helium peak ($\bar{\rho}/\rho_0: 3.411\to 3.081$), causing net conductance to \emph{drop} by $19.5\%$ ($8.50\times 10^6~\mathrm{W\,m^{-2}\,K^{-1}}$, $168.45\times$ bare). Within this coupled model, adsorbed-layer acoustic impedance matching dominates over roughness-induced roton scattering.
(iii)~On $24$ held-out states, \texttt{KapitzaInterfaceLWM} achieves $0\%$ equilibrium drift and $0/24$ Clausius sign violations ($267~\mathrm{kW/m^2}$ RMSE vs.\ $2{,}357~\mathrm{kW/m^2}$ AMM), whereas a parameter-matched unconstrained MLP achieves lower raw MSE ($71.1~\mathrm{kW/m^2}$) only by violating the second law of thermodynamics on $5/24$ states.

\subsection{Problem 4: 3D Two-Way Coupled Quantum--Classical Thermal Counterflow Turbulence ($T1\to T2$)}\label{sec:ch8_counterflow}

\subsubsection{Physical Background}
Unlike classical single-fluid turbulence, finite-temperature He~II thermal counterflow involves two interpenetrating, counter-streaming fluids---an inviscid quantum condensate hosting discrete $\kappa = h/m_4$ vortex lines and a viscous classical normal fluid of thermal excitations---coupled by mutual friction $\mathbf{F}_{ns}$. Classic experiments by Vinen, Tough, and modern particle-tracking/second-sound probes established that counterflow turbulence develops in two distinct stages as counterflow speed $v_{ns}$ rises: a $T1$ state where only the superfluid forms a quantized vortex tangle while the normal fluid stays laminar, followed above a second critical velocity by a $T2$ transition into a doubly turbulent state where mutual-friction forcing drives the normal fluid itself unstable, generating coupled energy spectra $E_s(k), E_n(k)$ and scale-dependent vorticity correlations (``vortex locking''). Yet because integrating 3D quantum vortex dynamics simultaneously with 3D incompressible Navier--Stokes equations under exact action--reaction momentum conservation is orders of magnitude costlier than single-fluid DNS, the vast majority of quantum-turbulence simulations over the past four decades relied on a \emph{one-way kinematic approximation} with a frozen, prescribed normal-fluid profile $\mathbf{v}_n$---rendering normal-fluid enstrophy generation ($\Omega_n > 0$), the $T1\to T2$ transition, and driven counterflow vortex-alignment reversals mathematically inaccessible.

\subsubsection{Model Architecture}
In \texttt{pxd\_md\_world.he2\_counterflow\_3d} (Appendix~\ref{app:archives}), we built a periodic $48^3$ two-way momentum-conserving GPE--Navier--Stokes Oracle and a $27\times$-compressed $16^3$ latent world model (\texttt{TwoWayCounterflow3DLWM}, $785$ trainable parameters, $6\times$ macro-step, trained on $18$ Oracle trajectories across $T\in\{1.60, 1.85, 2.00\}$~K and $12$ speeds) alongside one-way controls and a parameter-matched unconstrained 3D CNN. At every macro-step, the latent superfluid evolves via $U(1)$-equivariant unitary splitting while the latent normal fluid undergoes exact spectral Leray projection ($\nabla\cdot\mathbf{v}_n = 0$) and receives the equal-and-opposite mutual-friction reaction force $-\mathbf{F}_{ns}$ guaranteeing exact global momentum conservation.

\subsubsection{Results and Vortex-Locking Sign Reversal}
Table~\ref{tab:ch8_flagships} and Fig.~\ref{fig:ch8_kap_cf}(c)--(f) establish three concrete results:
(i)~\emph{Machine-precision 3D conservation at $48\times$ speedup}: Over $200$ undriven macro-steps, \texttt{TwoWayCounterflow3DLWM} maintains peak relative norm drift $\mathbf{4.44\times 10^{-15}}$ (CNN: $5.28$), normal-fluid divergence $\mathbf{2.49\times 10^{-16}}$ (CNN: $0.869$), and integrated momentum error $\mathbf{2.06\times 10^{-13}}$ (CNN: $4.58\times 10^4$), with held-out spectral errors $0.300$ (superfluid) and $0.206$ (normal) versus $2.426$ and $0.787$ for the CNN, while accelerating 3D rollout by $11.07\times$ (single) and $\mathbf{47.97\times}$ (batch of $8$) on one L40.
(ii)~\emph{Two-stage $T1\to T2$ enstrophy surge}: At $1.85$~K, one-way controls yield $\Omega_n \equiv 0$ everywhere, whereas both the $48^3$ Oracle and $16^3$ LWM capture a sharp two-stage response: superfluid vortex lines persist above $v_{ns} \ge 0.40\,c_s$ ($T1$) while normal-fluid fluctuation energy and enstrophy surge $>5\times$ above baseline at $v_{ns} \ge 0.90\,c_s$ ($T2$, Fig.~\ref{fig:ch8_kap_cf}(e)).
(iii)~\emph{Vortex-locking sign reversal}: In undriven free decay at $1.85$~K, superfluid and normal-fluid vorticities exhibit strong positive co-locking ($\mathcal{C}_{\mathrm{lock}} = \mathbf{+0.678}$ at $t=0.54$; Fig.~\ref{fig:ch8_kap_cf}(f)). Under strong opposing thermal counterflow ($1.40\,c_s$), however, opposing mean shear drives the late-time vorticity correlation to a stable \emph{negative} anti-alignment ($\mathcal{C}_{\mathrm{lock}} = \mathbf{-0.367}$, confirmed by half-step audit), clearly distinguishing co-flow/decay vortex locking from strongly driven counterflow anti-locking.

\begin{table*}[t]
\caption{\label{tab:ch8_flagships}Summary of the three flagship cryogenic superfluid $^4\mathrm{He}$ studies on NVIDIA L40 (FP64): three-phase film boiling, microscopic Kapitza anomaly, and 3D two-way counterflow turbulence (cluster archive provenance in Appendix~\ref{app:archives}).}
\centering
\scriptsize
\setlength{\tabcolsep}{3.2pt}
\begin{tabular*}{\textwidth}{@{\extracolsep{\fill}}lllll@{}}
\toprule
Flagship Study & Compression & Key accuracy / physical discovery & Conservation / 2nd-law audit & Speedup (L40)\\
\midrule
1. Three-phase boiling & $64^2\to 32^2$, $8\times\,\Delta t$ & $T$ RMSE $0.0201$ vs $4.72$~K ($235\times$); $100\%$ onset & $E$ err $5.15\times 10^{-13}$~J/m; $\phi\in[0.07,1]$ & $8.39\times$ / $8.45\times$\\
2. Kapitza anomaly & $96\times 192$ $\to$ $31$p LWM & 3 layers ($3.41\rho_0$): $\mathbf{209\times}$ $h$; rough $-19.5\%$ & $0/24$ Clausius viol.\ (MLP $5/24$) & Direct 3-scale bridge\\
3. 3D Counterflow & $48^3\to 16^3$, $6\times\,\Delta t$ & T1 ($0.4\,c_s$)$\to$T2 ($0.9\,c_s$); $\mathcal{C}_{\mathrm{lock}}$ $+0.678\to -0.367$ & Norm $4.4\times 10^{-15}$, Mom $2.1\times 10^{-13}$ & $11.07\times$ / $\mathbf{47.97\times}$\\
\bottomrule
\end{tabular*}
\end{table*}

\subsection{Synthesis and Falsification Boundaries}\label{sec:ch8_limits}

Across all four macroscopic cryogenic studies, hard-coded variational projections and thermodynamic ledgers prove indispensable for physical fidelity, while explicit external audits expose four boundaries requiring continued real-space verification: (i)~the micro-to-macro bridge maps $58~\mathrm{m/s}$ to $50~\mathrm{kW/m^2}$ across a fixed $156.25~\mu\mathrm{m}$ wall layer and clamps neural temperature features above $2.00$~K; (ii)~film-boiling oscillation labels depend on observation-window length ($6/12$ flips on $2\times$ window) and a phenomenological rewetting hysteresis law; (iii)~the $24.6$~ps Kapitza slab runs leave long-time steady-state phonon transport and crystalline order of the adsorbed layers open; and (iv)~finite-time 3D counterflow sweeps resolve $T1/T2$ indicators rather than infinite-time stationary phase boundaries.

\section{Macroscopic Incompressible Fluid Dynamics and Sparse-Probe 4D-Var Inverse Tomography (\texttt{PxD-Fluid-World})}\label{sec:ch10_fluid}

\subsection{Introduction}\label{sec:ch10_intro}

Reconstructing hidden solid boundaries, porous obstructions, and transport
parameters inside an incompressible fluid flow from sparse, noisy velocity
measurements---variational data assimilation or four-dimensional inverse
tomography (4D-Var)---is a central inverse problem across cardiovascular
hemodynamics (locating vascular stenoses or thrombi from sparse Doppler probes),
subsurface hydrology and chemical reactors ($100{:}1$ permeability contrasts),
ocean--atmosphere assimilation, and wake-based underwater sensing. Despite
decades of classical adjoint CFD and recent differentiable-physics and
neural-operator research, sparse-probe incompressible flow tomography remains
hindered by three fundamental difficulties:
(i)~\emph{elliptic solver stiffness and adjoint memory blowup}: enforcing
incompressibility ($\nabla\cdot\mathbf{u}=0$) around sharp or $100{:}1$
variable-permeability obstacles requires solving an ill-conditioned
variable-coefficient Poisson equation at every time substep, where standard
Jacobi or unpreconditioned conjugate-gradient solvers hit a severe iteration
cliff ($>1{,}800$ iterations at $256^2$) while unrolling solver iterations inside
automatic differentiation explodes GPU memory;
(ii)~\emph{soft-constraint pathologies in neural surrogates}: physics-informed
neural networks (PINNs) and unconstrained spectral or convolutional neural
operators~\cite{Li2021FNO} penalize $\nabla\cdot\mathbf{u}$ only softly, allowing
large mass-conservation defects that corrupt wake vorticity and hallucinate
spurious solid obstacles when inverted from sparse sensors; and
(iii)~\emph{methodological ``inverse crimes'' and confounded speedups}: many
learned inverse benchmarks invert synthetic data generated at the same coarse
discretization without equal-resolution classical PDE controls, obscuring
whether accuracy and speedups genuinely come from learned neural physics, from
coarse-grid discretization, or from the instantaneous nonlocal elliptic pressure
field itself.

In the preceding chapters, variational self-consistent relaxation
(\texttt{PxD-SCF}) and zero-unroll Sternheimer implicit differentiation were
established for atomic multipoles (Secs.~\ref{sec:methods}--\ref{sec:ch4_density_sc})
and cryogenic two-fluid channels (Sec.~\ref{sec:ch8_he2_macro}). Here we show
that the exact same mathematical engine generalizes directly to classical
macroscopic incompressible Navier--Stokes tomography around arbitrary complex
geometries, while using a strict equal-resolution control matrix to separate
hard physical laws from surrogate illusions.

\begin{figure*}[t]
\centering
\includegraphics[width=17.78cm]{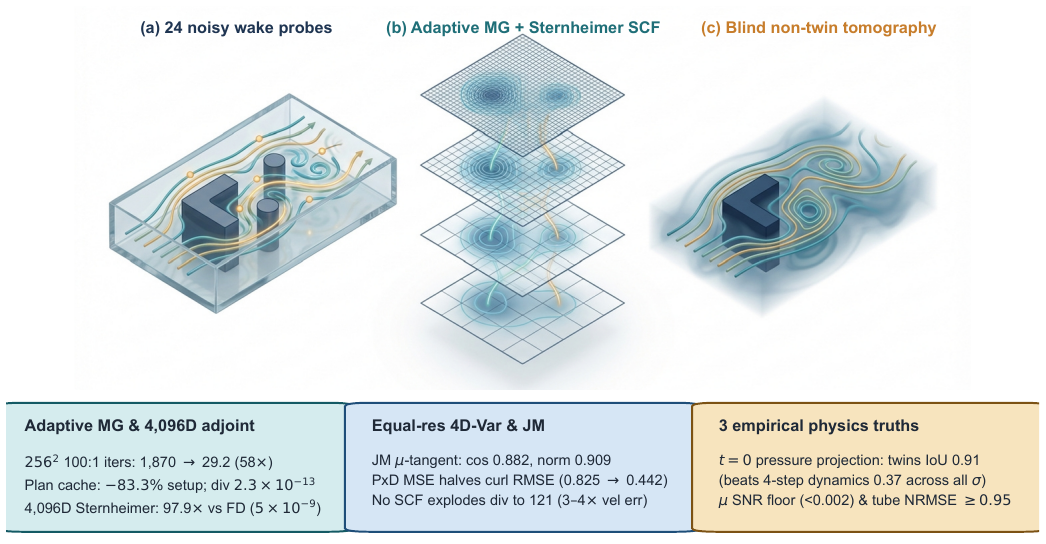}
\caption{\label{fig:ch10_concept}\textbf{Macroscopic incompressible fluid dynamics and sparse-probe 4D-Var tomography (\texttt{PxD-Fluid-World v0.5.0}).}
(a)~24 noisy wake velocity probes ($\sigma = 0.002$) around unseen sharp-wall obstacles (non-convex L-shape and dual staggered cylinders).
(b)~Adaptive 5-level multigrid \texttt{MaskedEllipticSCF} ($256^2\to 16^2$) with \texttt{solver.prepare($\alpha$)} plan caching ($58\times$ fewer iterations than Jacobi; $97.9\times$ faster 4,096D Sternheimer adjoint than finite differences).
(c)~Blind non-twin obstacle reconstruction and wake vorticity recovery, establishing the dominant role of $t=0$ elliptic pressure tomography ($\mathrm{IoU} = 0.91$ on dual bodies) and exact physical identifiability boundaries.}
\end{figure*}

In \texttt{PxD-Fluid-World} (v0.1.0--v0.5.0; $143$ passing unit tests, NVIDIA L40 GPU benchmarks), we port \texttt{PxD-SCF} and Sternheimer adjoints to staggered Marker-and-Cell (MAC) incompressible Navier--Stokes flows with spatially varying permeability $\alpha(\mathbf{r})$ (up to $100{:}1$ contrast) and arbitrary solid masks (Fig.~\ref{fig:ch10_concept}). Beyond eliminating the $256^2$ multigrid iteration cliff and reconstructing unseen non-convex obstacles from just $24$ noisy velocity probes ($0.586\%$ of grid cells) without shape priors or twin-model inverse crimes, our controlled equal-resolution 4D-Var matrix uncovers three general empirical truths for differentiable physics and scientific ML: (1)~instantaneous elliptic pressure projection dominates short-horizon obstacle geometry recovery; (2)~hard conservation prevents inversion hallucinations while grid coarsening---not neural inference---accounts for the wall-clock speedup over fine PDEs; and (3)~sparse-probe viscosity unidentifiability and dataset continuity incompatibility represent hard physical/mathematical lower bounds rather than optimizer failures.

\subsection{Model and Methods}\label{sec:ch10_methods}

\begin{figure*}[t]
\centering
\includegraphics[width=17.78cm]{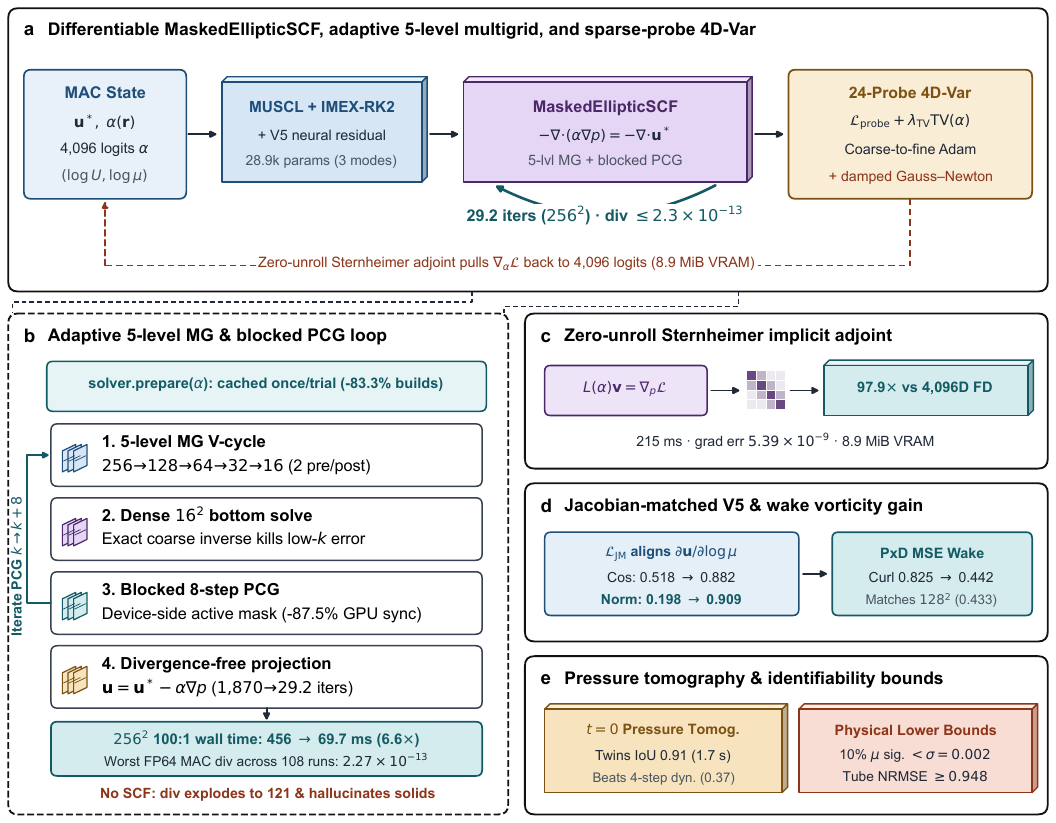}
\caption{\label{fig:ch10_arch}\textbf{Five-panel algorithmic architecture of differentiable \texttt{MaskedEllipticSCF}, adaptive multigrid, and sparse-probe 4D-Var.}
(a)~End-to-end MAC fluid loop: conservative MUSCL + IMEX-RK2 + V5 neural residual feeding \texttt{MaskedEllipticSCF} (downward return arc enforcing $29.2$ iterations at $256^2$ and $\|\nabla\cdot\mathbf{u}\|_\infty \le 2.3\times 10^{-13}$) into $24$-probe coarse-to-fine 4D-Var with a zero-unroll Sternheimer adjoint return path ($8.9$~MiB VRAM).
(b)~Four-stage adaptive 5-level multigrid V-cycle ($256\to 16$), dense $16^2$ bottom solve, and blocked 8-step PCG inner loop cached via \texttt{solver.prepare($\alpha$)} ($-83.3\%$ hierarchy builds, $6.6\times$ wall-time speedup at $256^2$).
(c)~Zero-unroll Sternheimer implicit adjoint solve ($L(\alpha)\mathbf{v}=\nabla_p\mathcal{L}$) running $97.9\times$ faster than $4{,}096$D finite differences ($5.39\times 10^{-9}$ gradient error).
(d)~Jacobian-matched V5 viscosity-tangent alignment ($\cos: 0.518\to 0.882$) and \texttt{PxD MSE} wake vorticity improvement ($0.825\to 0.442$).
(e)~Instantaneous $t=0$ elliptic pressure tomography ($\mathrm{IoU} = 0.91$ vs.\ $0.37$ 4-step dynamics) alongside the physical viscosity SNR floor and CFDBench continuity lower bound.}
\end{figure*}

\paragraph{Differentiable \texttt{MaskedEllipticSCF} and adaptive 5-level multigrid.}
Figure~\ref{fig:ch10_arch}(a) illustrates the core variational engine. At every Runge--Kutta substep of a conservative second-order MUSCL + L-stable IMEX-RK2 solver on a staggered MAC grid, enforcing discrete incompressibility ($\nabla\cdot\mathbf{u} = 0$) with variable permeability/mobility $\alpha(\mathbf{r})$ requires solving the symmetric positive-definite elliptic system
\begin{equation}
 -\nabla\cdot\big(\alpha(\mathbf{r})\,\nabla p\big) = -\nabla\cdot\mathbf{u}^* ,
 \qquad \mathbf{u} = \mathbf{u}^* - \alpha(\mathbf{r})\,\nabla p .
 \label{eq:ch10_elliptic}
\end{equation}
In \texttt{PxD-Fluid-World v0.5.0}, we eliminate three GPU bottlenecks identified by line-by-line profiling: (i)~an \emph{adaptive multi-level symmetric V-cycle multigrid preconditioner} coarsening recursively down to $16^2$ ($256\to 128\to 64\to 32\to 16$, two pre-/post-smoothing sweeps) before a dense coarse solve; (ii)~\emph{blocked PCG convergence checks} every $8$ iterations with device-side active masking, eliminating $87.5\%$ of within-block GPU--CPU synchronizations; and (iii)~\emph{variable-coefficient plan caching} via \texttt{solver.prepare($\alpha$)}, building the multigrid hierarchy once per parameter trial and reusing it across all rollout steps and checkpoints while keeping exact autograd paths to face coefficients. Backward differentiation uses a zero-unroll Sternheimer implicit adjoint solve, requiring only $8.9$~MiB of GPU memory for $4{,}096$-dimensional pixelwise permeability gradients.

\paragraph{Jacobian-matched \texttt{PxDFluidWorldModelV5} and equal-resolution 4D-Var protocol.}
To isolate the true contribution of learned neural dynamics from grid coarsening and conservation, we construct three $28{,}884$-parameter ($16$-channel, $3$-Fourier-mode) residual architectures sharing identical initialization and $36$-geometry training sets ($U\in[0.85, 1.15]$, $\mu\in[0.001, 0.0022]$): (i)~\texttt{PxD JM}, trained with state MSE plus a $0.003$-weighted Jacobian-Matching loss aligning $\partial\mathbf{u}/\partial\log\mu$, $\partial\mathbf{u}/\partial\log U$, and $\partial\mathbf{u}/\partial\alpha$ against sharp $128^2$ centered tangents; (ii)~\texttt{PxD MSE}, identical architecture without the tangent term; and (iii)~\texttt{No SCF}, retaining the weighted projected initialization and JM loss but omitting pressure projection during evolution. All three are benchmarked head-to-head against \texttt{Fixed-Init}, \texttt{128$^2$ Fine PDE}, and \texttt{64$^2$ Coarse PDE} on $4$ held-out sharp-wall geometries (disk, tilted bar, L, staggered pair) observed solely through $24$ noisy velocity probes ($\sigma = 0.002$) over $48$ coarse-to-fine ($16^2\to 32^2\to 64^2$) geometry updates plus damped Gauss--Newton updates for $(\log U, \log\mu)$.

\subsection{Results}\label{sec:ch10_results}

\subsubsection{Eliminating the $256^2$ Iteration Cliff and 4,096D Sternheimer Adjoint Scaling}
\begin{figure*}[t]
\centering
\includegraphics[width=17.78cm]{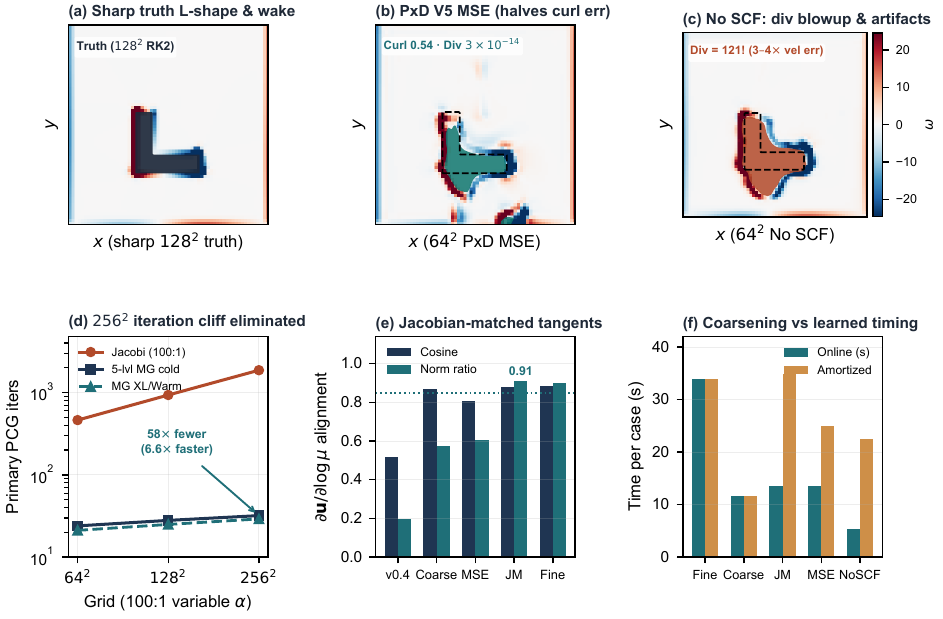}
\caption{\label{fig:ch10_solver_4dvar}\textbf{Real-field 4D-Var L-shape wake reconstructions, adaptive multigrid scaling, and Jacobian matching on NVIDIA L40.}
(a)~Sharp $128^2$ RK2 truth wake vorticity $\omega(x,y)$ and L-shape obstacle mask.
(b)~$64^2$ \texttt{PxD V5 (MSE)} blind reconstruction (teal solid, dashed truth outline) reproducing wake vortices ($0.442$ four-case curl RMSE vs.\ $0.825$ coarse PDE) at $3\times 10^{-14}$ divergence.
(c)~$64^2$ \texttt{No SCF} ablation showing severe wake distortion and divergence blowup ($121$).
(d)~Adaptive 5-level multigrid eliminating the $256^2$ $100{:}1$ variable-coefficient iteration cliff ($1{,}870\to 29.2$ iterations, $6.6\times$ faster).
(e)~Full-field viscosity tangent alignment ($\partial\mathbf{u}/\partial\log\mu$): Jacobian Matching lifts cosine to $0.882$ and norm ratio to $0.909$.
(f)~Online versus amortized wall-clock time per case, demonstrating that grid coarsening drives the online speedup over \texttt{128$^2$ Fine PDE}.}
\end{figure*}

Table~\ref{tab:ch10_solver} and Fig.~\ref{fig:ch10_solver_4dvar}(d) quantify the orthogonal solver ablation across $108$ timed sequences on one NVIDIA L40 (FP64). On $256^2$ masked geometries with $100{:}1$ variable permeability, adaptive 5-level multigrid slashes mean primary PCG iterations from $1{,}870.0$ (Jacobi cold) to $\mathbf{32.0}$ (MG cold) and $\mathbf{29.17}$ (MG Warm-1 / XL)---a $\mathbf{58\times}$ iteration reduction and $\mathbf{6.6\times}$ per-frame speedup ($456.2\to 69.72$~ms), completely eliminating the $256^2$ cliff while maintaining worst-case FP64 divergence $\mathbf{2.27\times 10^{-13}}$ across all $108$ sequences. Caching variable-coefficient plans with \texttt{solver.prepare($\alpha$)} cuts hierarchy builds by $83.3\%$ ($6.0\times$--$6.2\times$ setup speedup; $1.04\times$--$1.09\times$ total wall-clock speedup since PCG dominates). For a full $4{,}096$-dimensional pixelwise permeability gradient, the zero-unroll Sternheimer adjoint completes in $\sim 215$~ms ($8.9$~MiB VRAM), running $\mathbf{97.93\times}$ faster than $8{,}193$ centered finite-difference trajectories with relative gradient error $\mathbf{5.39\times 10^{-9}}$.

\begin{table*}[t]
\caption{\label{tab:ch10_solver}Orthogonal solver ablation for $100{:}1$ variable-coefficient L-shape masked pressure projection on NVIDIA L40 (FP64): mean primary PCG iterations, per-frame setup and total times (ms), and worst-case divergence ($2.27\times 10^{-13}$ across all $108$ sequences).}
\centering
\scriptsize
\setlength{\tabcolsep}{4pt}
\begin{tabular*}{\textwidth}{@{\extracolsep{\fill}}lrrrrrrr@{}}
\toprule
Grid & Jacobi cold iters & MG cold iters & MG Warm-1 / XL iters & Build / Reuse setup (ms) & Setup ratio & Reuse total (ms/frame) & Speedup vs Jacobi\\
\midrule
$64^2$ & $463.0$ & $24.0$ & $21.50 / 21.17$ & $2.406 / 0.388$ & $6.20\times$ & $23.07$ & $2.5\times$\\
$128^2$ & $934.0$ & $28.0$ & $25.33 / 25.00$ & $2.698 / 0.436$ & $6.19\times$ & $38.98$ & $3.5\times$\\
$256^2$ & $1{,}870.0$ & $\mathbf{32.0}$ & $\mathbf{29.17 / 29.17}$ & $3.080 / 0.515$ & $\mathbf{5.98\times}$ & $\mathbf{69.72}$ & $\mathbf{6.6\times}$\\
\bottomrule
\end{tabular*}
\end{table*}

\subsubsection{Equal-Resolution 4D-Var Control Matrix and Jacobian Matching}
Table~\ref{tab:ch10_4dvar} and Fig.~\ref{fig:ch10_solver_4dvar}(a)--(c),(e),(f) expose the exact division of labor between grid coarsening, hard conservation, and learned corrections:
(i)~Jacobian Matching succeeds completely at tangent alignment, raising full-field viscosity tangent cosine from $0.518$ (v0.4) to $\mathbf{0.882}$ and norm ratio from $0.198$ to $\mathbf{0.909}$, matching \texttt{128$^2$ Fine PDE} ($0.884 / 0.899$).
(ii)~At the \emph{same} $64^2$ resolution, however, \texttt{PxD JM} ($13.50$~s) and \texttt{PxD MSE} ($13.49$~s) are slightly slower than \texttt{64$^2$ Coarse PDE} ($11.73$~s)---proving that the $2.5\times$--$2.9\times$ online speedup over \texttt{128$^2$ Fine PDE} ($33.96$~s) comes from \emph{grid coarsening}, not neural inference.
(iii)~The genuine value of the neural correction is \emph{subgrid wake accuracy}: \texttt{PxD MSE} cuts coarse-PDE strict wake vorticity RMSE nearly in half ($0.8245\to \mathbf{0.4417}$, rivaling \texttt{Fine PDE} $0.4328$) and lowers inflow $U$ error to $0.18\%$ while preserving $4.26\times 10^{-14}$ divergence.
(iv)~Removing \texttt{PxD-SCF} during evolution (\texttt{No SCF V5}) allows unconstrained 4-step dynamics (aided by its projected $t=0$ initialization) to overfit sparse probe velocities and score a higher coarse-mask overlap ($\mathrm{IoU} = 0.681$), but at the cost of catastrophic physical breakdown: peak MAC divergence explodes to $\mathbf{121}$, downstream strict wake velocity RMSE degrades nearly fourfold ($0.0319$ vs.\ $0.0083$), wake curl RMSE worsens to $1.196$, and unphysical mass sources/sinks corrupt the flow field (Fig.~\ref{fig:ch10_solver_4dvar}(c)).

\begin{table*}[t]
\caption{\label{tab:ch10_4dvar}Four-case mean holdout metrics (disk, tilted bar, L, staggered pair) for the equal-resolution 4D-Var control matrix on NVIDIA L40 ($24$ noisy probes, $\sigma = 0.002$). Peak divergence is the maximum native MAC divergence across all four cases; \texttt{No SCF V5} attains higher short-window mask IoU via unconstrained overfitting from a projected $t=0$ start while violating mass conservation by $15$ orders of magnitude ($\mathrm{div} = 121$) and degrading downstream wake velocity nearly $4\times$.}
\centering
\scriptsize
\setlength{\tabcolsep}{3.5pt}
\begin{tabular*}{\textwidth}{@{\extracolsep{\fill}}lrrrrrrrrr@{}}
\toprule
Method & IoU & Wake Vel. & Wake Curl & $U$ err (\%) & $\mu$ err (\%) & $\mu$-Tan Cos & $\mu$-Tan Ratio & Peak Div. & Online / Amort.\ (s)\\
\midrule
Fixed-Init & $0.000$ & $0.06751$ & $0.9674$ & $4.76$ & $\mathbf{15.42}$ & $0.806$ & $0.502$ & $2.94\times 10^{-14}$ & $0.10 / 0.10$\\
$128^2$ Fine PDE & $0.535$ & $\mathbf{0.00668}$ & $\mathbf{0.4328}$ & $0.34$ & $27.05$ & $\mathbf{0.884}$ & $0.899$ & $8.53\times 10^{-14}$ & $33.96 / 33.96$\\
$64^2$ Coarse PDE & $0.525$ & $0.00935$ & $0.8245$ & $0.29$ & $20.23$ & $0.870$ & $0.574$ & $4.26\times 10^{-14}$ & $11.73 / 11.73$\\
\texttt{PxD V5} (JM) & $0.498$ & $0.01199$ & $0.7530$ & $0.53$ & $52.28$ & $\mathbf{0.882}$ & $\mathbf{0.909}$ & $4.26\times 10^{-14}$ & $13.50 / 34.96$\\
\texttt{PxD V5} (MSE) & $0.521$ & $0.00827$ & $\mathbf{0.4417}$ & $\mathbf{0.18}$ & $27.78$ & $0.809$ & $0.605$ & $4.26\times 10^{-14}$ & $13.49 / 24.92$\\
\texttt{No SCF V5} & $0.681$ & $0.03194$ & $1.1956$ & $2.17$ & $21.48$ & $0.857$ & $0.717$ & $\mathbf{1.21\times 10^{2}}$ & $5.27 / 22.44$\\
\bottomrule
\end{tabular*}
\end{table*}

\subsubsection{Instantaneous Elliptic Pressure Tomography, Far-Wake Sensing, and Physical Lower Bounds}
\begin{figure*}[t]
\centering
\includegraphics[width=17.78cm]{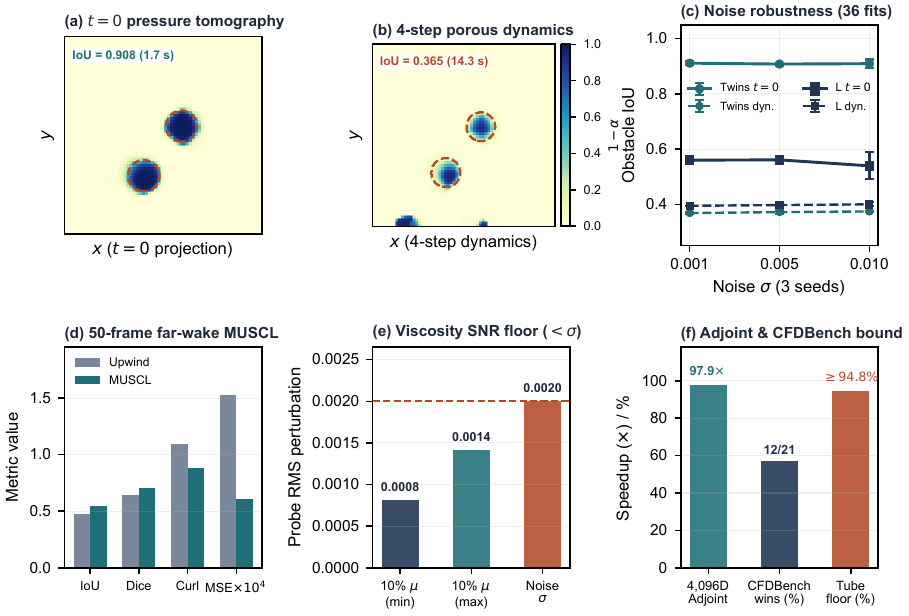}
\caption{\label{fig:ch10_tomo}\textbf{Real-field $t=0$ elliptic pressure tomography vs.\ 4-step dynamics, far-wake MUSCL sensing, and physical identifiability bounds.}
(a)~Single-step $t=0$ elliptic pressure-tomography reconstruction ($1-\alpha$, dashed rust truth outline) of dual staggered cylinders from $24$ noisy probes ($\mathrm{IoU} = 0.91$, $1.7$~s).
(b)~Four-step porous dynamics reconstruction of the identical target ($\mathrm{IoU} = 0.37$, $14.3$~s), visually confirming that instantaneous nonlocal pressure projection carries the dominant short-window geometric signal.
(c)~Noise-robustness across $\sigma\in\{0.001, 0.005, 0.010\}$ ($36$ fits, $3$ seeds each).
(d)~50-frame far-wake disk inversion: second-order MUSCL improves IoU, Dice, wake curl, and probe MSE over upwind.
(e)~Physical viscosity SNR floor: $10\%$ $\mu$ perturbations induce $0.00081$--$0.00141$ RMS probe signals, strictly below $\sigma = 0.002$.
(f)~4,096D Sternheimer adjoint speedup ($97.9\times$), CFDBench blind win rate ($12/21$), and the mathematical $\mathrm{NRMSE}\ge 94.8\%$ continuity lower bound on \texttt{tube} startup.}
\end{figure*}

Figure~\ref{fig:ch10_tomo} documents three striking physical discoveries from our non-twin ($256^2\to 64^2$), far-wake, and CFDBench experiments:
\begin{enumerate}
 \item \emph{Instantaneous $t=0$ elliptic pressure tomography dominates short-window geometry recovery}: Across $36$ independent fits spanning three noise levels ($\sigma \in \{0.001, 0.005, 0.010\}$) on sharp $256^2$ observations, inverting solely the \emph{single} $t=0$ elliptic pressure projection (zero time stepping, $1.7$--$1.8$~s) reconstructs the staggered twin bodies to $\mathbf{\mathrm{IoU} = 0.908\text{--}0.911}$ (Chamfer $0.24$--$0.26$ coarse cells) and the non-convex L-shape to $\mathbf{\mathrm{IoU} = 0.539\text{--}0.561}$---dramatically outperforming 4-step porous MUSCL dynamics ($\mathrm{IoU} = 0.368\text{--}0.374$ and $0.394\text{--}0.400$, $14.3$~s; Fig.~\ref{fig:ch10_tomo}(a)--(c)). Because incompressible pressure acts instantaneously and nonlocally across the entire domain, short-horizon obstacle geometry is encoded primarily in the elliptic projection, whereas porous advection mismatch degrades short-window fits.
 \item \emph{Physical SNR floor for viscosity identifiability}: Even after Jacobian Matching aligns $\partial\mathbf{u}/\partial\log\mu$ to $0.882$ cosine and $0.909$ norm ratio, and even when extending to $50$ far-wake frames with low-dissipation second-order MUSCL (which improves disk IoU $0.478\to 0.543$, wake curl $1.092\to 0.883$, and probe MSE $1.52\times 10^{-4}\to 6.08\times 10^{-5}$; Fig.~\ref{fig:ch10_tomo}(d)), every optimized engine still yields worse viscosity error ($20\%$--$76\%$) than \texttt{Fixed-Init} ($15.42\%$). The root cause is physical: a $10\%$ change in $\mu$ perturbs velocities at the $24$ probe sites by only $0.00081$--$0.00141$ RMS---strictly below the $\sigma = 0.002$ sensor noise floor (Fig.~\ref{fig:ch10_tomo}(e)).
 \item \emph{CFDBench generalization and mathematical continuity lower bound}: On real CFDBench rollouts (after SHA-256 audits exposed dropped transverse-velocity signs in \texttt{cylinder} and duplicate trajectories in \texttt{dam/prop}), \texttt{PxD} beats \texttt{FNO2d} on $12/21$ blind cases (leading long-horizon \texttt{cylinder} vortex streets and \texttt{cavity} flows with $15$ orders of magnitude lower divergence), whereas on \texttt{tube} startup non-conserved axial flux in the raw data imposes an unavoidable mathematical floor $\mathrm{NRMSE} \ge 0.948$ on any strictly divergence-free velocity field (Fig.~\ref{fig:ch10_tomo}(f)).
\end{enumerate}

\subsection{Discussion: Three Empirical Truths of Differentiable Neural Fluid Inversion}\label{sec:ch10_limits}

Taken together, \texttt{PxD-Fluid-World} establishes both a high-performance differentiable fluid engine (adaptive 5-level multigrid + $97.9\times$ Sternheimer adjoints) and a sobering scientific benchmark for neural 4D-Var: (i)~instantaneous elliptic pressure projection carries the dominant geometric signal in short-horizon obstacle tomography; (ii)~hard incompressibility prevents severe wake corruption and solid hallucinations while coarse-grid neural residuals halve vorticity error, yet raw wall-clock speedups over fine PDEs stem primarily from grid coarsening and must be amortized against training costs; and (iii)~no gradient-alignment loss can overcome a physical signal-to-noise floor or a dataset continuity violation.

\section{Discussion and Conclusions}\label{sec:conclusion}

\subsection{From static structural snapshots to self-consistent latent evolution}

Across electronic structure, periodic-table charge reconstruction, band-free
superconductivity, lattice dynamics, activated kinetics, microscopic quantum
condensates, and macroscopic cryogenic and Navier--Stokes flows, our results
demonstrate what becomes both computationally tractable and physically
accessible when simulations stop collapsing their internal state into
from-scratch real-space reconstructions at every step. At the electronic
foundation, combining \texttt{PxD-SCF-v1} with \texttt{PxD-SADL} completes the
transition from static structural descriptors to dynamic, variationally
self-consistent electro-atomic descriptors. Because atom-centered $O(3)$
multipoles minimize a strictly convex functional inside a live inference-time
self-consistent field (SCF) loop while directly driving the real-space
valence-density readout, a single stationary state $\cc_*(\RR)$
($\nabla_{\cc}\mathcal{E}=0$) simultaneously governs Hellmann--Feynman forces
and stresses, zero-unroll Sternheimer implicit adjoints, analytical DFPT
force-constant softening, and nonlocal charge redistribution---while
supply--demand susceptibility regularization prevents polar rank collapse during
training. On strongly deformed megabar hydrides, activating this test-time SCF
loop at identical trained weights cuts valence deformation-density error nearly
fourfold ($2.10\%$ to $0.55\%$) and brings one-shot fixed-density VASP
Kohn--Sham bands into near-indistinguishable agreement with full self-consistent
DFT ($8.04~\mathrm{meV}$ raw MAE; $5.88~\mathrm{meV}$ after Fermi alignment,
down from $51.94~\mathrm{meV}$). Even more remarkably, Section~\ref{sec:ch4_density_sc}
reveals an asymmetric physical division of labor: once a frozen foundation
interatomic potential implicitly supplies the short-range quantum kinetic energy
and Pauli repulsion that dominate mechanical restoring forces, pairing it with
the latent SCF loop renders a separate, million-parameter neural density decoder
unnecessary---a zero-parameter orthonormal PAW physical basis suffices to
reconstruct charge-conserving three-dimensional densities across the periodic
table and to drive band-free real-space electron--phonon coupling directly.
Beyond atomistic simulation, this variational core offers three broader lessons
for representation-space world models~\cite{Ha2018,LeCun2022,ch6_jepa}: first,
equipping feed-forward predictors with fast, implicitly differentiated test-time
self-consistent minimization restores exact fast-variable equilibrium, elliptic
incompressibility, and second-order response softening that fixed-depth networks
miss; second, matching directional excitation and canonical transmission against
adaptive physical demand (\texttt{PxD-SADL}) prevents representation collapse
without violating symmetry selection rules; and third, the exact same
variational-SCF plus Sternheimer-adjoint mathematical triad transfers cleanly
from sub-\AA ngstr\"om electronic multipoles to centimeter-scale continuum
hydrodynamics and inverse tomography.

Across the four parts of this monograph, testing self-consistent latent
world models directly against these long-standing physical and computational
deadlocks yields concrete breakthroughs where step-by-step real-space workflows
stall:
\begin{itemize}
\item \emph{Zero-decoder periodic-table density reconstruction}
(\texttt{PxD-World v2.1}, Sec.~\ref{sec:ch3b_v21}): Replacing the
$2.07\times 10^6$-parameter \texttt{EdenGNN} neural decoder with a
zero-parameter QR-orthonormalized $8$-shell PAW physical basis cuts blind
perturbed valence-density error across $578$ crystals ($79$ elements) to
$0.388\%$ ($53.6\%$ below \texttt{EdenGNN}, winning $568/578$; $35.6\%$ below
\texttt{PxD-Bridge DFT-1616}, winning $566/578$), converges $100\%$ of all
$1{,}156$ blind SCF solves with analytical charge neutrality
($|\int\Delta\rho\,d^3r|\le 2.2\times 10^{-15}$~e), and lowers aligned H-free
non-hydride VASP band error to $60.8$--$63.5$~meV after $56.3$~min of single-L40
adapter training.
\item \emph{Band-free real-space superconductivity and Van Hove doping}
(\texttt{PxD-World v2.2}, Sec.~\ref{sec:ch3b_supercond}): Contracting analytical
Hartree, PBE, local-ionic, and two-sided Kleinman--Bylander deformation
potentials from paired-SADL SCF density derivatives against a single equilibrium
wavefunction matches full QE DFPT within $+5.5\%$ ($\mathrm{MgB_2}$) and
$+4.4\%$ (shared-harmonic-matrix $\mathrm{H_3S}$) in $\lambda$ using zero displaced DFT probes, zero
DFPT, and zero Wannier90 runs; evaluates $112$ light-element, high-symmetry
prototypes preselected from the $554{,}054$-entry GNoME catalog at $0$~GPa in
$22.9$~min ($12$ equilibrium SCFs total) to discover $\mathrm{LiZrH_6Ru}$
($31.70$~K) and $\mathrm{NaZrH_6Ru}$ ($25.20$~K); and guides $12^3$-phonon and
\texttt{nspin=2}-audited Van Hove doping across $8$ ordered substitutions to
$49.04$~K in $\mathrm{MgZrH_6Ru}$ and $47.63$--$51.44$~K in
$\mathrm{LiMgZr_2H_{12}Ru_2}$.
\item \emph{Adiabatic crystal dynamics} (\texttt{PxD-LatentMD},
Sec.~\ref{sec:ch4_md}): Evolving trajectories inside local anchored
electro-atomic charts with live warm-started multipole relaxation ($\sim 2$ SCF
iterations/step) and $C^2$ quintic chart handoffs bypasses per-step periodic
graph rebuilds and deep equivariant backbone evaluations---eliminating
chart-switching energy jumps ($31.49 \to 0.00~\mathrm{meV/atom}$), reducing peak
discrete work error by $36.4\times$ in megabar $\mathrm{H_3S}$, and accelerating
ambient crystal dynamics by $53.2\times$--$60.2\times$ per step while preserving
folded phonon spectra ($r = 0.949$--$0.963$).
\item \emph{Non-adiabatic ultrafast heating} (\texttt{MDEF/TTM-MD},
Sec.~\ref{sec:ch5_ttm}): Augmenting the anchored latent state with a dynamical
electronic thermal reservoir captures laser-excited electron--lattice
equilibration inaccessible to ground-state DFT, closing the discrete
total-energy ledger to $0.0197~\mathrm{meV/atom}$ over $5000$ steps and
reproducing the experimental ultrafast electron-diffraction displacement plateau
in fcc Al zero-shot ($0.0116$ vs.\ $\approx 0.012~\text{\AA}^2$).
\item \emph{One-pass transition-state inference} (\texttt{PxD-TransJEPA},
Sec.~\ref{sec:ch6_neb}): Replacing hundreds of iterative real-space band
relaxations with bidirectional endpoint-conditioned latent queries yields
candidate reaction pathways and direct barrier readouts using $13.2\times$ (bulk
ions) and $49.5\times$ (catalytic slabs) fewer oracle evaluations than
historical converged CI-NEB runs prior to local refinement.
\item \emph{Superfluid $^4\mathrm{He}$ quantum hydrodynamics} (\texttt{CS-LWM},
Sec.~\ref{sec:ch7_he4}): Where classical atomistic MD breaks down altogether,
evolving a $U(1)$ phase-equivariant complex spectral field under
unitary--symplectic Strang splitting~\cite{Strang1968,Hairer2006} conserves
particle number to $1.26 \times 10^{-16}$ without artificial renormalization,
recovers the nonlocal roton minimum ($1.93~\text{\AA}^{-1}$, $8.66~\mathrm{K}$)
without dispersion supervision, accelerates 3D propagation by $67.6\times$ over
fine-grid Gross--Pitaevskii integration, and captures six Ag dopants into
quantized quadrupole vortex cores over $120~\mathrm{ps}$.
\item \emph{Cryogenic high-pressure supersolid and superglass $^4\mathrm{He}$}
(Sec.~\ref{sec:ch9_supersolid}): Extending bounded nonlocal TD-DFT and
roton-band \texttt{CS-LWM} to high pressure under FP64 symmetric-twist Leggett
guards resolves dual Goldstone-like modes ($86.4$ and $524.7~\mathrm{m/s}$),
$^3\mathrm{He}$ grain-boundary blockade ($-54.8\%$ excess flow), 3D vortex
reconnection delay ($180$--$330$~fs), and disorder-enhanced superglass stiffness
($+8.8\%$ $f_s$), while fair matched-step CPU audits pinpoint the dimensional
crossover where latent coarsening beats cached direct spectral integration
($2.05\times$ in 3D, $1.45\times$ in $120^2$ superglass).
\item \emph{Multiscale macroscopic superfluid $^4\mathrm{He}$ thermal-fluid
dynamics} (\texttt{He2-Wall-LWM}, Sec.~\ref{sec:ch8_he2_macro}): Embedding
variable-density \texttt{PxD-SCF} elliptic projections and \texttt{O--S--O}
entropy/energy ledgers into coarse cryogenic rollouts bridges $1{,}320$
microscopic \texttt{OTGPE+SPGPE} trajectories to eliminate an $83.8\%$ empirical
Vinen 3D quench-volume bias in the $48^3$ oracle ($200\%$ on the $16^3$ coarse
grid; $78.2\times$ batch-8 GPU speedup; $79.0\times$ 25D Sternheimer wall-flux inversion), cuts three-phase film-boiling temperature RMSE
by $235\times$ ($0.0201$ vs.\ $4.72$~K; $5.2\times 10^{-13}~\mathrm{J/m}$ energy
drift), traces the $70$-year Kapitza anomaly to a $209\times$ conductance jump
across three solidified helium layers ($0/24$ Clausius violations), and captures
3D two-way $T1\to T2$ counterflow enstrophy surges and vortex-locking sign
reversal ($+0.678\to -0.367$) at $48.0\times$ speedup.
\item \emph{Macroscopic incompressible fluid dynamics and 4D-Var tomography}
(\texttt{PxD-Fluid-World v0.5.0}, Sec.~\ref{sec:ch10_fluid}): Porting adaptive
$5$-level multigrid \texttt{MaskedEllipticSCF} and zero-unroll Sternheimer
adjoints to $100{:}1$ variable-coefficient masked Navier--Stokes flows
eliminates the $256^2$ iteration cliff ($1{,}870\to 29.2$ iterations,
$6.6\times$ faster), accelerates $4{,}096\mathrm{D}$ permeability gradients by
$97.9\times$ in $8.9$~MiB VRAM, halves coarse-grid wake vorticity RMSE
($0.825\to 0.442$), and reveals that instantaneous $t=0$ elliptic pressure
tomography ($\mathrm{IoU} = 0.91$) dominates short-horizon obstacle recovery.
\end{itemize}

\subsection{When to open the box: Internal invariants versus external observables}

A central methodological conclusion of this monograph is that an exact internal
latent invariant never automatically certifies every downstream physical
observable. Rather than treating latent evolution as an infallible surrogate,
pairing strict internal conservation checks with independent external readouts
delineates eight concrete falsification boundaries where latent evolution
suffices and where ``reopening the box'' for real-space verification or richer
physics becomes essential:
\begin{enumerate}
\item \emph{Analytical charge neutrality, band-free EPC, and competing superconducting instabilities}
(Sec.~\ref{sec:ch4_density_sc}): Zero-parameter QR PAW projection in
\texttt{PxD-World v2.1} locks in $10^{-15}$~e charge neutrality and cuts blind
$79$-element density error by $35.6\%$--$53.6\%$, while \texttt{PxD-World v2.2}
enables $22.9$-min zero-probe EPC evaluation of $112$ preselected GNoME
prototypes and Van Hove doping to $\sim 49$--$51$~K; yet unaligned non-hydride
VASP bands retain a $-88.6$~meV atomic-PAW reference offset, ML harmonic phonons
in near-instability hydrides dominate residual $\lambda$ gaps, and real chemical
substitutions expose competing soft modes ($3/8$) and itinerant ferromagnetism
($2/8$) that only explicit phonon, spin-polarized DFT, and anharmonic/synthesis
audits can adjudicate.
\item \emph{Chart smoothness versus away-from-anchor force accuracy}
(Sec.~\ref{sec:ch4_md}): $C^2$ quintic blending in \texttt{PxD-LatentMD}
eliminates switching discontinuities and reproduces broadened vibrational
densities of states, yet retains finite instantaneous force deviations
($101$--$113~\mathrm{meV}/\text{\AA}$ across the four ambient crystals;
$125$--$137~\mathrm{meV}/\text{\AA}$ in megabar \hs{}) relative to full per-step backbone
evaluation and requires anchor rebuilds whenever diffusive hops or large
anharmonic excursions exit the local Taylor trust region.
\item \emph{Total-energy balance versus mode-selective kinetics}
(Sec.~\ref{sec:ch5_ttm}): Exact discrete energy conservation
($0.0197~\mathrm{meV/atom}$) in \texttt{MDEF/TTM-MD} anchors the late
thermalized diffraction plateau in laser-pumped Al, yet isotropic scalar
friction warms the Debye--Waller signal more slowly ($0.691$--$0.540~\mathrm{ps}$)
than the experimental rise ($0.350 \pm 0.045~\mathrm{ps}$), directly diagnosing
the need for mode-resolved electron--phonon friction tensors and Mermin
finite-$T_e$ electronic free energies.
\item \emph{Global path geometry versus local saddle stationarity}
(Sec.~\ref{sec:ch6_neb}): Direct latent barrier heads in \texttt{PxD-TransJEPA}
achieve reasonable scalar accuracy ($650~\mathrm{meV}$ MAE on
out-of-distribution catalytic slabs) and move active adsorbates closer to the
DFT transition geometry on $42/50$ slabs, yet sub-\AA ngstr\"om steric contacts
on complex open surfaces spike transverse forces---demonstrating that one-pass
latent proposals must operate inside a hybrid loop followed by real-space force
audits and local CI-NEB or dimer refinement.
\item \emph{Temporal norm conservation versus spatial subgrid bandwidth}
(Sec.~\ref{sec:ch7_he4}): Unitary Strang subflows in \texttt{CS-LWM} preserve
$U(1)$ particle number to machine precision at any spectral truncation, yet
overly coarse grids generate spurious ``egg-box'' impurity force ripples
($1.37 \times 10^{-6}~\mathrm{eV}/\text{\AA}$) and subcritical drag
($4.46~\mu\mathrm{eV}/\text{\AA}$) that vanish only when paired with sufficient
spectral bandwidth ($3.27 \times 10^{-10}~\mathrm{eV}/\text{\AA}$ and
$0.029~\mu\mathrm{eV}/\text{\AA}$).
\item \emph{Mean-field phase coherence versus many-body exchange and 2D
matched-step parity} (Sec.~\ref{sec:ch9_supersolid}): A single coherent
condensate order parameter captures roton crystallization, Leggett-bounded
stiffness, and dual Goldstone modes at $10^{-16}$ norm precision, yet cannot
represent many-body PIMC permutation localization ($f_s = 0$ in defect-free hcp
$^4\mathrm{He}$) or $^3\mathrm{He}$ fermionic exchange, exhibits mesh
sensitivity in 3D reconnection delay ($330\to 180$~fs from $24^3\to 36^3$) and
finite-window uncertainty in superglass relaxation ($12$~ps vs.\ extrapolated
$245$~ps), and delivers net matched-step CPU speedups only once dimensionality
or grid size scales to 3D ($2.05\times$) and large-grid superglass ($1.45\times$).
\item \emph{Macroscopic thermodynamic ledgers versus microscopic quantum
thresholds and window-sensitive boiling} (Sec.~\ref{sec:ch8_he2_macro}):
Variable-density \texttt{PxD-SCF} projection and \texttt{O--S--O} ledgers
guarantee $10^{-16}\text{--}10^{-13}$ mass/energy conservation and $0\%$
Clausius violations, yet macroscopic quench predictions remain biased by $+83.8\%$
in fine-grid 3D He~I dome volume ($+200\%$ at $16^3$ coarse resolution) unless closed by microscopic \texttt{OTGPE} quantum
vortex-nucleation thresholds; nanoscale wall roughness enhances roton-band power
while disrupting the first solidified helium layer ($-19.5\%$ net Kapitza
conductance); and the $2.75~\mathrm{kHz}$ noisy film-boiling oscillation remains
window-length sensitive on $6/12$ extended replays.
\item \emph{Hard incompressibility and tangent matching versus physical SNR and
continuity floors} (Sec.~\ref{sec:ch10_fluid}): Adaptive multigrid
\texttt{MaskedEllipticSCF} prevents the divergence blowup ($121$) and solid
hallucinations of unconstrained rollouts while neural residuals halve coarse
wake vorticity error, yet equal-resolution controls prove that raw online
wall-clock speedups stem from grid coarsening rather than neural inference,
instantaneous $t=0$ elliptic pressure projection ($\mathrm{IoU} = 0.91$)
outperforms short-window porous advection ($\mathrm{IoU} = 0.37$), and not even
$0.882$-cosine Jacobian matching can recover viscosity perturbations buried
below sensor noise ($\sigma = 0.002$) or violate the $\mathrm{NRMSE}\ge 0.948$
mathematical floor of non-conserved experimental inflow data.
\end{enumerate}
Turning silent surrogate failures into explicit physical diagnostics provides an
actionable roadmap for next-generation world models: paired-perturbation and
band-aligned periodic-table SCF training, anharmonic and spin-fluctuation
superconductivity closures, mode-selective finite-$T_e$ potentials, certified
hybrid transition-state workflows, GPU accuracy-matched 3D quantum-fluid and
backflow functionals, and pressure-initialized multi-physics 4D-Var assimilation.

\subsection{Perspective: Evolution representations versus observation representations}

Stepping back, why does keeping matter ``inside the box''---and equilibrating
fast degrees of freedom through a live latent self-consistent loop---prove
simultaneously orders of magnitude faster and physically broader than
traditional step-by-step real-space simulation across scales spanning ten orders
of magnitude ($10^{-10}$ to $10^{-2}~\mathrm{m}$)? Modern computational physics
is shaped by a deep representational bias: because laboratory instruments probe
matter through localized real-space readouts---diffraction peaks, microscopy
images, surface thermometers, or sparse velocity probes---conventional
simulations adopt localized Cartesian coordinates, fine Eulerian meshes, and
instantaneous ground-state projections as their state variables inside the inner
integrator loop. In quantum, statistical, and continuum mechanics, however, the
representation most natural for continuous evolution is rarely the localized
observation basis in which measurements are recorded~\cite{Dirac1958}. Left
undisturbed, a physical system evolves smoothly under unitary, symplectic,
variationally stationary, or entropy-consistent flows in state
space~\cite{Hairer2006,Arnold1989}; mapping that rich internal state onto a
single real-space snapshot is an inherently \emph{many-to-one,
information-losing projection}. Just as developing a planar intensity photograph
from a hologram irreversibly discards optical phase, projecting a superfluid or
supersolid condensate onto its instantaneous density $\rho(\mathbf{r}) = |\psi(\mathbf{r})|^2$
erases the phase circulation $\nabla\phi$ and off-diagonal long-range
order~\cite{Yang1962} that drive vortex capture and dual Goldstone currents;
exporting bare nuclear positions $\RR$ erases self-consistent multipole
polarization $\cc_*(\RR)$ and hot electronic excitations $T_e$; and sampling
sparse Eulerian velocity probes erases hidden obstacle permeability
$\alpha(\mathbf{r})$, nonlocal elliptic pressure potentials, and interfacial
solidified-layer or vortex-tangle memory. Forcing the dynamical state through
this non-invertible real-space bottleneck at every micro-step enacts a continual
\emph{projective reset}---exacting a heavy computational tax while truncating
non-adiabatic, phase-coherent, and nonlocally coupled physics.

Crucially, the latent manifolds constructed here are neither opaque ``black
boxes'' nor the exponentially large many-body Hilbert space, and applying a
zero-parameter physical basis or observable decoder on demand performs a
\emph{non-destructive bypass query} rather than a physical wavefunction
collapse. In the spirit of renormalization and coarse-grained projection in
statistical mechanics~\cite{Wilson1975,Zwanzig2001}---now united with
representation-space world models~\cite{LeCun2022} and implicit self-consistent
equilibration---each latent manifold acts as a transparent, invariant-governed
effective theory across a smooth atlas of local, spectral, or multigrid charts.
Retaining only the collective multipole dress, electronic bath energy,
roton-band condensate amplitudes, or coarse conservative fluxes required to
propagate the relevant physics, these models enforce strict convexity, detailed
energy and Clausius balance, $U(1)$ symplectic geometry, and elliptic
divergence-free stationarity in full view. From this vantage point,
self-consistent physical world models naturally complement macro-step kinetic
planners such as AtomWorld-Mirror~\cite{Pan2026} and entity-linked trajectory
generators~\cite{Sestak2025}: whereas macro-step planners amortize rare
structural jumps across diffusive timescales, our framework preserves the
underlying electronic stationarity, band-free electron--phonon vertices,
non-adiabatic energy ledgers, saddle-point barriers, quantum phase flows, and
continuum elliptic projections that govern matter within, across, and beyond
atomistic events. Decoupling compact, symmetry-preserving~\cite{Bronstein2021},
self-consistently equilibrated \emph{evolution representations} from
non-invertible, on-demand \emph{observation representations} thus establishes a
foundational cross-scale blueprint for simulating electronic, atomistic,
quantum-fluid, and continuum matter beyond step-by-step coordinate collapse.

\begin{acknowledgments}
This work is supported by the National Natural Science Foundation of China (Grant No.~12604277) and Shandong Provincial Natural Science Foundation (ZR2024QA040). We would like to thank Shandong Institute of Advanced Technology, National Supercomputing Center (Shuguang), and the ChinaHPC cloud computing platform (\href{https://www.chinahpc.cn}{www.chinahpc.cn}) for providing computational resources. We thank the EquiformerV3~\cite{EqV3}, FAIR Chemistry~\cite{BarrosoLuque2024}, EdenGNN~\cite{Eden}, Wannier90~\cite{Pizzi2020}, Quantum ESPRESSO~\cite{Giannozzi2017}, Phonopy~\cite{Togo2023} and Materials Project~\cite{Jain2013} teams for openly releasing software, pretrained weights and first-principles datasets. The author also gratefully acknowledges the use of AI models---specifically Gemini~4 Carbon, Gemini~4 Neon, Hy~4 and ChatGPT~6.3 for assistance with code engineering, workflow orchestration and language polishing, as well as Nano Banana for generating schematic three-dimensional conceptual illustrations in the chapter overview figures (all quantitative data plots, physical field maps, algorithmic diagrams, derivations, implementations, numerical benchmarks and conclusions were produced from verified simulation archives and independently audited by the author, who takes full responsibility for the final manuscript).
\end{acknowledgments}

\section*{Code and model availability}
Source code, benchmark archives, and trained model checkpoints supporting this monograph are hosted on GitHub across six repositories (the first three are public; the remaining three are staged for public release):
\begin{itemize}
\item \textbf{Core variational SCF and \texttt{PxD-SADL} (\texttt{PxD-World}, Secs.~\ref{sec:methods}--\ref{sec:results}):} \url{https://github.com/klsk007/PxD-World}, including the trained Hyd81 checkpoints (\texttt{PxD-SCF-Hyd81-SADL.pt} and \texttt{PxD-EPC-Hyd81-SADL.pt}) under \texttt{checkpoints/}.
\item \textbf{Zero-parameter PAW basis and band-free real-space EPC (\texttt{PxD-World-v2}, Sec.~\ref{sec:ch4_density_sc}):} \url{https://github.com/klsk007/PxD-World-v2}, containing the \texttt{PxD-World v2.1}/\texttt{v2.2} implementation, zero-probe superconductivity engine, GNoME prototype screening and Van Hove doping scripts, and trained checkpoints (\texttt{PxD-World-v21-PAWBasis-DFT1616.pt} and \texttt{PxD-World-v22-Paired-SADL.pt}).
\item \textbf{Adiabatic latent MD, non-adiabatic \texttt{MDEF/TTM-MD}, and microscopic superfluid/supersolid $^4\mathrm{He}$ \texttt{CS-LWM} (\texttt{PxD-MD-World}, Secs.~\ref{sec:ch4_md}, \ref{sec:ch5_ttm}, \ref{sec:ch7_he4}, and \ref{sec:ch9_supersolid}):} \url{https://github.com/klsk007/PxD-MD-World}, including the \texttt{PxD-LatentMD} residual checkpoints, the 2D/3D \texttt{CS-LWM} checkpoints (\texttt{CS-LWM-He4-2D.pt} and \texttt{CS-LWM-He4-3D.pt}) under \texttt{checkpoints/}, and the audited high-pressure supersolid/superglass modules.
\item \textbf{Latent transition-state inference (\texttt{PxD-TransJEPA}, Sec.~\ref{sec:ch6_neb}):} \url{https://github.com/klsk007/PxD-TransJEPA}, including \texttt{PxD-TransJEPA-BulkIon-v0.3.1.pt}, \texttt{PxD-TransJEPA-OC20Slab-v0.3.1.pt}, and \texttt{PxD-TransJEPA-HydOOD-v0.2.0.pt} under \texttt{checkpoints/}.
\item \textbf{Multiscale macroscopic superfluid He~II (\texttt{PxD-He2-Fluid-World}, Sec.~\ref{sec:ch8_he2_macro}):} \url{https://github.com/klsk007/PxD-He2-Fluid-World}, containing the four conservative cryogenic flagship suites (\texttt{He2-Wall-LWM} trans-$\lambda$ wall heat transfer and 3D channel inversion, three-phase film boiling, atomic-wall Kapitza layering, and 3D two-way \texttt{GPE--NS} counterflow turbulence).
\item \textbf{Macroscopic incompressible fluid dynamics and 4D-Var tomography (\texttt{PxD-Fluid-World}, Sec.~\ref{sec:ch10_fluid}):} \url{https://github.com/klsk007/PxD-Fluid-World}, containing the differentiable \texttt{MaskedEllipticSCF} solver, adaptive 5-level multigrid preconditioner, zero-unroll Sternheimer adjoint, and sparse-probe 4D-Var benchmark suite (\texttt{v0.5.0}).
\end{itemize}
Appendices~\ref{app:training} and \ref{app:archives} document the SHA-256 artifact digests, benchmark records, and figure-generation scripts.

\appendix

\section{Strict convexity and the Sternheimer adjoint}\label{app:proof}

\subsection{A uniform lower bound}

For a single shell suppress the index $s$ and set $d=d_\ell$.
Differentiation of Eq.~\eqref{eq:xc} gives
$\phi'(z)=z/[r(1+r)]$ and $\phi''(z)=1/(2r^3)$. In coefficient
coordinates the gradient and Hessian of that term are
\begin{align}
 \nabla_x(u\phi)&=a x,\quad
 \nabla_x^2(u\phi)=a\Id+b xx^\top,\nonumber\\
 a&=\frac{2u z}{d r(1+r)},\qquad b=\frac{2u}{d^2r^3}.
 \label{eq:xcderiv}
\end{align}
Both coefficients are nonnegative. The identity
\begin{equation}
 \phi(z')-\phi(z)-\phi'(z)(z'-z)
 =\frac{(\sqrt{1+z'}-r)^2}{r}
\end{equation}
follows on factoring $z'-z$ as a difference of squares. It yields
Eq.~\eqref{eq:change} even when the accepted step is very small.

Write each bond projection as $l_\nu^\top x$, absorbing the edge,
shell, and degree into $\nu$. Let $S_{\mathbf G}$ denote the linear
map in Eq.~\eqref{eq:hartree}. For any real test vector $v$,
\begin{align}
 v^\top U_{xx}v
 &=v^\top Dv+\tfrac12\sum_\nu\kappa_\nu(l_\nu^\top v)^2
   +\sum_{\mathbf G}W_G|S_{\mathbf G}(v)|^2 \nonumber\\
 &\quad+\sum_s\left[a_s\|v_s\|^2+b_s(x_s^\top v_s)^2\right]
 \nonumber\\
 &\ge\eta_{\min}\|v\|^2 .
 \label{eq:convex}
\end{align}
The lower bound holds even for uniform charge shifts annihilated by
$M$. Also $\mathcal F(x)\ge\eta_{\min}\|x\|^2/2-\|\mathbf b\|\|x\|$.
Coercivity gives existence and strong convexity gives uniqueness.
For any approximate root with residual $g$, strong monotonicity and
the supporting quadratic bound imply
\begin{align}
 \|x-x_*\|&\le\|g\|/\eta_{\min},\nonumber\\
 0\le\mathcal F(x)-\mathcal F(x_*)&\le\|g\|^2/(2\eta_{\min}) .
\end{align}
These bounds use the Euclidean norm of the entire residual.

Uniqueness transfers symmetry from the energy to its minimizer.
Under a lattice-preserving relabeling or a joint orthogonal transformation
of cell and atoms, the transformed solution is stationary and hence is the
unique solution there. Under periodic replication, translation symmetry
likewise forces the minimum to repeat. The structure factors cancel on
additional reciprocal vectors and scale with the repeat count on the
original ones. The inverse volume in $W_G$ then makes $E_{\rm H}$
extensive. The repeated site and bond sums and the cell-independent
isolated-source subtraction have the same scaling.

\subsection{Implicit differentiation without storing iterations}

Let $g(x,\theta)=\nabla_x U$ with $\theta$ collecting any explicit
parameters. Wherever the trial path and coefficients are sufficiently
smooth, Eq.~\eqref{eq:convex} permits implicit differentiation,
\begin{equation}
 \HH\,d x_*=-g_\theta\,d\theta,\qquad
 d\mathcal L=(\partial_\theta\mathcal L)^\top d\theta+
                 (\nabla_x\mathcal L)^\top d x_* .
\end{equation}
Symmetry of $\HH$ moves its inverse onto the loss source, giving
Eq.~\eqref{eq:adjoint}. For a force-loss cotangent $w$ the source
from $\mathbf F=-U_{\RR}$ is $-\mathbf C w$. The explicit derivative
of the force and the adjoint contribution together give the exact
gradient in the converged limit. For the energy itself the source
vanishes. Setting $\theta=\RR$ and differentiating the first energy
derivative yields Eq.~\eqref{eq:soft}.

In a linear solve $\HH v=f$, the initial iterate is zero. With
$r=f-\HH v$, $z=D^{-1}r$, and initial $p=z$, PCG uses
\begin{align}
 \alpha&=\frac{r^\top z}{p^\top\HH p},&
 v'&=v+\alpha p,\quad r'=r-\alpha\HH p,\nonumber\\
 z'&=D^{-1}r',&
 p'&=z'+\frac{r'^\top z'}{r^\top z}p .
\end{align}
A zero source returns zero immediately. The stopping test compares
$\|r'\|$ with a relative tolerance times $\|f\|$. The code applies
$\HH$ through the quadratic operator and the shell actions in
Eq.~\eqref{eq:xcderiv}. Higher derivatives follow from
$\HH\,dv=df-(d\HH)v$, including the dependence of $\HH$ on $x_*$.
Only the solutions and functional tensors are needed for the backward
pass.

\section{Cholesky and triangular-solve smoothness at cubic degeneracies}
\label{app:chol}

The excitation normalizer follows from
$\tr G(X_U)\le nd\,e_U$. Applying concavity of $\log(1+t)$ to at most
$m_U$ nonzero eigenvalues bounds the log determinant in
Eq.~\eqref{eq:exc} by $m_U\log(1+\gamma d/m_U)$.
For transmission, the joint covariance of $[X_H,X_Z]$ plus the two
positive diagonal ridges is SPD. Whitening the blocks by the Cholesky
factors in Eq.~\eqref{eq:whiten} gives
\begin{equation}
 \begin{pmatrix}\Id&T\\ T^\top&\Id\end{pmatrix}\succ0,
 \qquad \Id-T^\top T\succ0 .
\end{equation}
The singular values of $T$ are bounded by unity. Since there are at
most $m$ nonzero values, the normalization in Eq.~\eqref{eq:tr} bounds
transmission by unity as well.

Consider a smooth SPD matrix $A=LL^\top$. Differentiating and
multiplying by $L^{-1}$ and $L^{-\top}$ yields
\begin{align}
 Y&=L^{-1}(dA)L^{-\top}=B+B^\top,\nonumber\\
 B&=L^{-1}dL=\operatorname{tril}(Y,-1)+\tfrac12\operatorname{diag}(Y).
\end{align}
Here $\operatorname{diag}$ retains the diagonal as a matrix. For a
triangular solve $LX=F$, $dX=L^{-1}(dF-dL\,X)$. The log determinant
obeys $d\log\det A=\tr(A^{-1}dA)$. These expressions contain no inverse
eigenvalue gaps. A triply degenerate cubic subspace therefore introduces
no singularity, even if its eigenvectors change discontinuously.
Positive ridges keep the factors well defined for vanishing signals.

For fixed dimensions, the two log-volume scores are $C^\infty$ on
each smooth branch of the normalization floors. This statement concerns
degeneracies of the spectrum. The floors and the minimum selecting the
limiting score can introduce kinks, and the squared positive part in
Eq.~\eqref{eq:gate} is $C^1$ at zero. The eigenvalues in
Eq.~\eqref{eq:rank} are evaluated without differentiation.

\section{Training and checkpoint provenance}
\label{app:training}

\begin{table*}[t]
\caption{\label{tab:hash}Verified SHA-256 artifact registry.
The first two hashes match the local checkpoint files. The last
two identify the joint checkpoint of the no-SADL SCF run and the
input manifest as recorded in the benchmark archive.}
\centering
\small
\setlength{\tabcolsep}{3pt}
\begin{tabular*}{\textwidth}{@{\extracolsep{\fill}}ll@{}}
\toprule
Artifact & SHA-256 digest\\
\midrule
\texttt{PxD-EPC-Hyd81-SADL.pt} & \texttt{1bdd07725c69ebf3f26a774fa75fb1814a70040c27a30da9965b6fa50fb696dd}\\
\texttt{PxD-SCF-Hyd81-SADL.pt} & \texttt{a98074e952805be27508881b45f423751ecfef27e103699831dfddf9e0eb42f2}\\
SCF without SADL, best joint & \texttt{4f780bb6d1b5fb8ea339b55a51947c8aa69a6d16f85d6d665d944abc715ee537}\\
\texttt{hydride\_vasp\_v1/manifest.json} & \texttt{21e4dad308089906590318e1be56006f06de5f36b5d5b705529a1b822a3cd0bd}\\
\texttt{PxD-World-v21-PAWBasis-DFT1616.pt} & \texttt{fdd20fa67183ee2a3ca4049de168ec237d79227e82446ddf680ce3ddbbce7b7a}\\
\bottomrule
\end{tabular*}
\end{table*}

\subsection{Training and selection}

The matched runs use eight epochs and \texttt{seed=42}. Each starts
from pretrained backbone and bridge weights. We fine-tune the upper
backbone block and use separate AdamW learning rates for the backbone,
bridge, decoder, and EPC parameter groups. The DOS and SCF layers share the EPC
learning rate. Training uses cosine annealing,
gradient clipping, and a quadratic penalty on changes to pretrained
bridge and decoder parameters.

For energy per atom, forces, stress, paired forces, and DOS per atom,
we use the smooth $L_1$ loss. For a residual $r$ with transition
scale $\beta$ the loss is $r^2/(2\beta)$ for $|r|<\beta$ and
$|r|-\beta/2$ otherwise. The density terms target the fractional
errors $\Er/100$ and $\EN/100$ of Eq.~\eqref{eq:density}. For a
grid of $M$ points and a probe distribution $p_j$ mixing uniform
and importance sampling, the weight of a sampled voxel $j$ is
$(Mp_j)^{-1}$. This preserves the uniform grid mean in expectation.
Both members of each pair use the same parameters and contribute
to the gradient. Additional terms penalize deviations from straight
flow trajectories and the kinetic cost of the flow. The SADL runs add
$\lambda_{\rm SD}(\ell_{\rm SD}^{\rm inv}+\ell_{\rm SD}^{\rm pol})$
when both branches are available. Controls set $\lambda_{\rm SD}=0$.
Training order and voxel sampling use separate random streams.
The joint selection score combines the validation force error in
$\mf$ with the weighted fixed-probe density error in percent. The polar rank does not enter selection.

The SADL run uses 1024 density probes per step with importance
fraction $0.5$. The backbone, bridge, decoder and EPC learning rates
are $\sciv{2}{-5}$, $\sciv{1}{-4}$, $\sciv{1.5}{-5}$ and
$\sciv{2}{-4}$, respectively. For the response loss,
$\lambda_{\rm SD}=0.0025$, $\gamma=9$ and $\rho_{\rm r}=0.001$.
The invariant history spans eight frames. The hardness floor is
$\eta_{\min}=0.25$. The nonlinear and linear solves use limits of
60 and 120 iterations, respectively, with an absolute RMS criterion
of $\sciv{2}{-6}$ for SCF and a relative criterion of
$\sciv{2}{-6}$ for PCG. Table~\ref{tab:hyd} uses the joint checkpoints for the
matched comparisons. The legacy column uses the archived
\texttt{v01\_arm3} evaluation. Epoch-8 convergence and representation
diagnostics are logged independently of the full-grid evaluations.

\subsection{Software, hardware, and compute cost}

Training and GPU inference use PyTorch~\cite{Paszke2019} with CUDA on single-GPU nodes
(NVIDIA L40 for all logged application benchmarks; single CUDA GPU for
the core hydride runs). We evaluate the spherical harmonics
with \texttt{e3nn}~\cite{Geiger2022} and process crystal structures and grids with ASE~\cite{Larsen2017},
NumPy~\cite{Harris2020}, and SciPy~\cite{Virtanen2020}. The production model uses EquiformerV3~\cite{EqV3} from
\texttt{fairchem-core} and the density decoder from \texttt{edengnn}~\cite{Eden}.
It requires the pretrained weights in \texttt{omat24\_gradient.pt}~\cite{BarrosoLuque2024} and
the corresponding readout in \texttt{eden-readout.yaml}. The FP64 tests
use the internal dual-parity backbone and native multipole decoder.

Table~\ref{tab:compute} summarizes the recorded hardware and wall-clock
training and inference timings across all nine studies. For the core
hydride runs (8 epochs over 81 training and 36 validation crystals,
including per-epoch validation), total wall-clock times are $2861.1$~s
($47.7$~min) for \texttt{PxD-SCF+SADL}, $2368.8$~s ($39.5$~min) for
\texttt{PxD-SCF} without SADL, $2476.3$~s ($41.3$~min) for
\texttt{PxD-EPC+SADL}, and $2770.6$~s ($46.2$~min) for the matched
\texttt{PxD-EPC} control.

\begin{table*}[t]
\caption{\label{tab:compute}Recorded computational hardware, wall-clock
training cost, and inference timings across all nine studies in this
monograph. All values are taken directly from the archived benchmark
JSON logs; dashes denote quantities not separately logged in the archive.}
\centering
\scriptsize
\setlength{\tabcolsep}{3pt}
\begin{tabular*}{\textwidth}{@{\extracolsep{\fill}}llll@{}}
\toprule
Study / Model & Hardware & Training / setup wall-clock & Inference / rollout timing\\
\midrule
Core \texttt{PxD-SCF+SADL} (Secs.~\ref{sec:methods}--\ref{sec:results}) & CUDA GPU & $2861.1$~s ($47.7$~min, 8 ep.) & $3.0$ SCF iters/frame (val.\ mean)\\
\quad \texttt{PxD-SCF} (no SADL) / \texttt{PxD-EPC+SADL} & CUDA GPU & $2368.8$~s / $2476.3$~s (8 ep.) & ---\\
Analytical \texttt{PxD-World v2.1} (Sec.~\ref{sec:ch3b_v21}) & NVIDIA L40 & $3378.3$~s ($56.3$~min, 56 ep.) & $6.36$ SCF iters/grid (1,156/1,156 conv.)\\
Band-free EPC \texttt{v2.2} + GNoME (Sec.~\ref{sec:ch3b_supercond}) & L40 + MPI & $2419.7$~s ($40.3$~min, 32 ep.) & $1376.3$~s ($22.9$~min) 112-prototype run (12 SCF)\\
Adiabatic \texttt{PxD-LatentMD} (Sec.~\ref{sec:ch4_md}) & NVIDIA L40 & $3.0$--$38.7$~s anchor setup & $12.0$--$12.3$~ms/step (ambient, $53$--$60\times$); $90.98$~ms/step (\hs{})\\
Non-adiabatic \texttt{MDEF/TTM-MD} (Sec.~\ref{sec:ch5_ttm}) & NVIDIA L40 & Zero-shot ($3.08$~s setup) & $12.27$~ms/step (NVE); $19.58$ / $14.92$~ms/step ($587.5$ / $447.5$~s)\\
Transition states \texttt{PxD-TransJEPA} (Sec.~\ref{sec:ch6_neb}) & NVIDIA L40 & $395.5$~s (Rt.~A) / $163.8$~s (Rt.~B) & $5.27$~s/path (OC20); $8.36\times$ (Rt.~A), $20.01\times$ (Rt.~B) wall\\
Superfluid $^4\mathrm{He}$ \texttt{CS-LWM} (Sec.~\ref{sec:ch7_he4}) & NVIDIA L40 & --- (16 movies, 2D/3D) & $736.2$~ms/ps (2D, $12.67\times$); $620.2$~ms/ps (3D, $67.56\times$)\\
Supersolid / Superglass (Sec.~\ref{sec:ch9_supersolid}) & 1-thr.\ CPU FP64 & 5 audited campaigns (248 tests) & $2.05\times$ (3D) / $1.45\times$ (glass) vs matched-step\\
Multiscale He~II \texttt{He2-Wall-LWM} (Sec.~\ref{sec:ch8_he2_macro}) & NVIDIA L40 & 4 flagship suites (Appendix~\ref{app:archives}) & $78.2\times$ 3D chan.; $79.0\times$ 25D adj.; $48.0\times$ 3D CF\\
Macro fluid \texttt{PxD-Fluid-World} (Sec.~\ref{sec:ch10_fluid}) & NVIDIA L40 & $25.0$~s (JM) / $18.6$~s (MSE) & $69.7$~ms/$256^2$ ($6.6\times$); $97.9\times$ 4,096D adj.\\
\bottomrule
\end{tabular*}
\end{table*}

The benchmark archive records the settings for each run. In the
SCF directory \texttt{hydride\_117\_plan\_b\_scf}, the
\texttt{arguments} field identifies the trial weights and flow
integrator. The field \texttt{train\_config} records the learning
rates, loss weights, probe count, $\gamma$, ridge, and history length.
The field \texttt{scf\_config} specifies the hardness floor, drive
scale, and solver tolerances. The finite-depth ablation records
in \texttt{hydride\_117\_sadl\_ablation} use the field \texttt{config}.
The summary file \texttt{metrics\_verified.json} preserves the
measurements and digests (Table~\ref{tab:hash}). The numerical training
settings described above reside in the individual run records. Exact
dependency versions are unavailable in the summary.

\section{Application archives and test inventories}\label{app:archives}
\begingroup
\raggedright

The core numerical summary is \path{metrics_verified.json}.
The band calculation is recorded separately in
\path{hydride_nscf_bands_5/nscf_band_bench5_results.json}.
The filenames below are relative to the respective benchmark
directories. We use the reported summary values at the precision
shown, with rounding for display. The core data figures are generated by \path{render_core_data_figures.py},
the bespoke concept figures and loop-explicit mechanism diagrams for
Sections~\ref{sec:ch4_md}--\ref{sec:ch7_he4} by \path{plot_concepts_v2.py} and
\path{plot_mechanisms_v2.py}, the compact chapter data figures by
\path{render_chapter_data_compact.py}, and the four \texttt{PxD-World v2.1}
analytical-basis figures by \path{render_ch3b_v21_figures.py} from
\path{benchmarks/pxd_world_v21_dft1616/} (\path{summary.json},
\path{metrics.json}, \path{bench500.json}, \path{bands.json}, and
\path{bands_eigenvalues.npz}).

\paragraph{Molecular dynamics.}
The two release records in \path{v020_h3s_upgrade_benchmark.json}
separate NVT, NVE, training and audit calls.
\path{ambient_nims_300k_benchmark.json} supplies the per-step costs.
The mass-weighted spectra come from the ambient block of
\path{paper_benchmark_summary.json}, matched by trajectory digest.
For Al the source is \path{epc_ttm_al_ued_validation.json}.
The temperature, energy and displacement histories are stored in
\path{outputs/epc_ttm_al_ued.npz} in the MD repository. Its SHA-256
is checked against the validation record before use. The graphical
experimental comparison in Fig.~\ref{fig:ch5_al_ued} uses the diffraction
intensity and Eq.~\eqref{eq:ch5_ued} as described in the MD benchmark
notes.

\paragraph{Reaction paths.}
The \path{public_neb_zero_dft} records
\path{routeA_bulk_ion_results.json} and
\path{routeB_oc20neb_results.json} contain group means and case
records. The primary groups are disjoint within each route. Counts
in diagnostic subgroups overlap. The cost ratios use the separate
matched CI summaries. The earlier Hyd81 vacancy study uses a
different operator and does not enter these groups.

\paragraph{Superfluid, supersolid, and macroscopic He~II.}
\path{superfluid_he4_cslwm_benchmark.json} contains training,
dispersion, free propagation and assembly data. The separate
\path{superfluid_he4_ablation.json} links to this benchmark by
digest. The static force test and the quadrupole control use this
completed comparison. For Section~\ref{sec:ch9_supersolid}, the five
high-pressure supersolid and superglass campaigns are audited in
\path{SUPERSOLID_AUDIT.md} with $248$ passing pytest cases and $186$
SHA-256-verified NPZ field archives. For Section~\ref{sec:ch8_he2_macro},
the four macroscopic He~II flagship suites (\path{he2_wall},
\path{he2_boiling}, \path{he2_kapitza}, and \path{he2_counterflow_3d};
cluster L40 batch IDs \texttt{328217}--\texttt{328617}, alongside
\texttt{328368} for \texttt{PxD-World v2.1}) are archived under
\path{benchmarks/} with $250$ repository pytest cases.

\paragraph{Macroscopic incompressible fluids.}
For Section~\ref{sec:ch10_fluid}, the $108$-sequence $256^2$ multigrid
scaling table, equal-resolution 4D-Var control matrix, $36$-fit $t=0$
pressure tomography study, far-wake MUSCL sweeps, and CFDBench audits are
archived in \path{v050_gpu_benchmark.json} and accompanying NPZ fields
under \path{PxD-Fluid-World}.

\paragraph{Suite inventory.}
Table~\ref{tab:models} counts unique collected identifiers in the
JSON arrays at \path{.pytest_cache/v/cache/nodeids}, restricted to
named modules under \path{tests/}. In the core repository these are
\path{test_variational_scf_physics.py} and \path{test_sadl_physics.py}.
In the MD repository we use \path{test_v020_upgrades.py},
\path{test_epc_mdef_ttm.py}, \path{test_epc_ttm_validation.py}
and \path{test_superfluid_cslwm.py}. The reaction entry uses
\path{test_v031_invariants.py} in the NEB repository. Parameterized
cases count separately. These inventories document the scope of
the named suites and contain no execution outcomes.

\par\endgroup
\bibliography{references}

\end{document}